\documentclass[11pt,a4paper]{article}
\usepackage[T1]{fontenc}
\usepackage{lmodern,microtype}
\usepackage[a4paper,margin=27mm,headheight=14pt]{geometry}
\usepackage{amsmath,amssymb,amsthm,mathtools,mathrsfs}
\usepackage{enumitem,booktabs,array}
\usepackage[dvipsnames]{xcolor}
\usepackage{float}
\usepackage{hyperref}
\usepackage{fancyhdr}

\usepackage{tikz}
\usetikzlibrary{arrows.meta,decorations.markings}

\definecolor{myblue}{RGB}{0,30,200}

\hypersetup{colorlinks=true,linkcolor=myblue,citecolor=myblue,urlcolor=myblue,
 pdftitle={Quantum BCOV Theory on Calabi--Yau manifolds},
 pdfauthor={Si Li and Minghao Wang}}
\allowdisplaybreaks[2]
\numberwithin{equation}{section}
\newtheorem{theorem}{Theorem}[section]
\newtheorem{proposition}[theorem]{Proposition}
\newtheorem{lemma}[theorem]{Lemma}
\newtheorem{corollary}[theorem]{Corollary}
\theoremstyle{definition}\newtheorem{definition}[theorem]{Definition}
\theoremstyle{remark}\newtheorem{remark}[theorem]{Remark}
\DeclareMathOperator{\PV}{PV}\DeclareMathOperator{\Tr}{Tr}
\DeclareMathOperator{\Aut}{Aut}\DeclareMathOperator{\Res}{Res}
\DeclareMathOperator{\Cont}{Cont}\DeclareMathOperator{\Sym}{Sym}
\DeclareMathOperator{\Div}{Div}
\DeclareMathOperator{\Span}{span}

\newcommand{\C}{\mathbb C}\newcommand{\R}{\mathbb R}
\newcommand{\Z}{\mathbb Z}
\newcommand{\cE}{\mathcal E}\newcommand{\cO}{\mathcal O}

\newcommand{\cA}{\mathcal A}\newcommand{\cU}{\mathcal U}
\newcommand{\cM}{\mathcal M}\newcommand{\Mbar}{\overline{\mathcal M}}
\newcommand{\Mhat}{\widehat{\mathcal M}}
\newcommand{\bdel}{\bar\partial}
\newcommand{\dbar}{\bdel}
\newcommand{\dd}{\mathrm d}\newcommand{\dc}{\dd^c}

\newcommand{\sfB}{\mathsf B}\newcommand{\sfC}{\mathsf C}
\newcommand{\eps}{\varepsilon}
\newcommand{\br}[2]{\{#1,#2\}}

\newcommand{\Deta}{D_\eta}
\newcommand{\rd}{\mathrm{red}}
\newcommand{\res}{\mathrm{res}}
\newcommand{\loc}{\mathrm{loc}}

\newcommand{\CE}{\mathrm{CE}}

\newcommand{\id}{\mathrm{id}}

\newcommand{\pp}{\textbf{p}}
\newcommand{\jj}{\textbf{j}}
\newcommand{\qq}{\textbf{q}}

\title{\vspace{-8mm}\textbf{Quantum BCOV Theory on Calabi--Yau Manifolds I : The Local Model}}
\author{Si Li and Minghao Wang}
\date{}
\begin{document}
\maketitle
\begin{abstract}

This is the first in a series of papers in which we construct
a canonical quantization of BCOV theory on Calabi--Yau manifolds
and the corresponding higher-genus $B$-model in the framework
developed by Costello and the first author \cite{CL}. Mirror symmetry conjecturally
identifies this $B$-model with the Gromov--Witten theory of
the mirror Calabi--Yau manifold.

In this paper we develop the local quantization of BCOV theory
on $\C^N$. We construct the quantum BCOV interaction at all
genera and with all descendants by explicit integration over
a logarithmic resolution of the Deligne--Mumford compactification
of the moduli space of marked curves. We also construct an
equivariant version of the local theory for formal holomorphic
volume-preserving changes of coordinates. In the second paper
\cite{LW-II}, we use this equivariance to globalize the local
theory to compact Calabi--Yau manifolds and derive the
holomorphic anomaly equation.

\end{abstract}
\tableofcontents

\section{Introduction}\label{sec:theory}

In their seminal work \cite{BCOV}, Bershadsky,
Cecotti, Ooguri, and Vafa (BCOV) introduced Kodaira--Spencer
theory of gravity as the closed string field theory of the
topological $B$-model on a Calabi--Yau threefold. Its classical
equations describe deformations of complex structure, while
its perturbative quantization is expected to capture the
higher-genus amplitudes of the topological $B$-model.
Mirror symmetry predicts that these amplitudes encode
enumerative invariants of higher-genus curves on the mirror
Calabi--Yau threefold. The genus-zero geometry underlying BCOV theory was developed by
Barannikov and Kontsevich \cite{BK}, who constructed a
Frobenius manifold structure on the extended moduli space
of complex structures of a Calabi--Yau manifold of arbitrary
dimension. A fundamental question is how to extend
this construction to higher genera through a rigorous
quantization of Kodaira--Spencer gravity.

In \cite{CL}, Costello and the first author proposed a generalization
of Kodaira--Spencer gravity to Calabi--Yau manifolds of arbitrary
dimension by incorporating gravitational descendants.
We refer to this generalized theory as \emph{BCOV theory}.
The same work formulated a precise mathematical notion of
quantization of BCOV theory using the effective
Batalin--Vilkovisky formalism developed in \cite{Costello}
and explained how such a quantization gives rise to the
higher-genus $B$-model. In this framework, the quantization
problem amounts to constructing a family of effective
interactions satisfying the homotopy renormalization group
equation and the quantum master equation, subject to locality
and a prescribed classical limit. In particular, the quantum
master equation ensures that the partition function defines
a state in a Fock space associated with the cohomology of
the Calabi--Yau manifold. This provides a $B$-model analogue
of Givental's quantization formalism \cite{Giv01,Giv04}. For elliptic curves, Costello and the first author studied
the quantization problem by obstruction theory \cite{CL}.
An explicit solution of the quantum master equation was
subsequently constructed by the first author using vertex
algebras, leading to a proof of mirror symmetry at all genera
\cite{LiElliptic,Li-VOA}. In odd complex dimension, Costello
and the first author obtained a quantization on flat space
by coupling BCOV theory to holomorphic Chern--Simons theory
and proving anomaly cancellation in the coupled theory
\cite{CLOpenClosed,CLAnomaly}. It was conjectured \cite{CLOpenClosed} that the
induced classical closed-string interaction is equivalent
to the descendant interaction \eqref{eq:classical}.

In this series of papers, we construct a canonical quantization
of BCOV theory on Calabi--Yau manifolds of arbitrary dimension
in the framework of \cite{CL}. For a compact Calabi--Yau
manifold $X$, this construction gives a generating function
on the cohomology of BCOV fields at each genus. With an
appropriate choice of splitting of the Hodge filtration,
mirror symmetry conjecturally identifies these generating
functions with the descendant Gromov--Witten potentials of
the mirror of $X$.  The present paper constructs the local theory on $\C^N$.
We give an explicit formula for the quantum interaction in
every complex dimension and prove the quantum master equation
at all genera and with all descendants. We also construct an
equivariant version of the local theory for formal holomorphic
volume-preserving vector fields. In the second paper
\cite{LW-II}, we use this equivariance to pass from the local
model to a general compact Calabi--Yau manifold and derive the
corresponding holomorphic anomaly equation. The quantization developed here and in \cite{LW-II} was
outlined in the earlier announcement \cite{LW}.

\subsection{The quantum interaction on flat space}

\begin{figure}[H]
\centering
\begin{tikzpicture}[
  x=1cm,y=1cm,>=Stealth,font=\small,line cap=round,line join=round,
  surface/.style={draw=blue!45!black,thick,
    top color=blue!5,bottom color=blue!20},
  rim/.style={draw=blue!50!black,thick,
    top color=blue!37,bottom color=blue!6},
  leg/.style={thick,densely dashed,blue!60!black}
]
\shade[surface]
  (-2.32, .64)
  .. controls (-1.01,.094) and (-1.01,-.094) .. (-2.32,-.64)
  -- (-1.96,-1.50)
  .. controls (-1.50,-1.30) and (-1.12,-.91) .. (0,-.91)
  .. controls (1.12,-.91) and (1.50,-1.30) .. (1.96,-1.50)
  -- (2.32,-.64)
  .. controls (1.01,-.094) and (1.01,.094) .. (2.32,.64)
  -- (1.96,1.50)
  .. controls (1.50,1.30) and (1.12,.91) .. (0,.91)
  .. controls (-1.12,.91) and (-1.50,1.30) .. (-1.96,1.50)
  -- cycle;
\foreach \sx/\sy/\i/\side in {-1/1/1/left,-1/-1/2/left,
                               1/1/3/right,1/-1/4/right}{
  \begin{scope}[shift={(\sx*2.14,\sy*1.07)},xscale=\sx,yscale=\sy]
    \begin{scope}[rotate=22.7]
      \draw[blue!45!black,opacity=.45,thin,densely dashed]
        (-.47,-.475) arc[start angle=-90,end angle=90,
                           x radius=.145,y radius=.451];
      \draw[blue!45!black,opacity=.58,thin]
        (-.47,-.475) arc[start angle=-90,end angle=-270,
                           x radius=.145,y radius=.451];
      \shade[rim] (0,0) ellipse (.15 and .466);
    \end{scope}
  \end{scope}
  \draw[-{Stealth[length=2mm]},thick,red!65!black]
    (\sx*3.18,\sy*1.51) -- (\sx*2.18,\sy*1.09);
    \node[red!65!black] at (\sx*2.88,\sy*1.72) {$\mathbf p_{\i}$};
  \node at (\sx*2.64,\sy*.93) {$x_{\i}$};
}
\draw[thick,blue!45!black]
  (-.96,.21) .. controls (-.51,-.39) and (.51,-.39) .. (.96,.21);
\filldraw[fill=white,draw=blue!45!black,thick]
  (-.60,-.090) .. controls (-.29,.19) and (.29,.19) .. (.60,-.090)
  .. controls (.24,-.29) and (-.24,-.29) .. cycle;

\draw[->,thick] (3.29,0) -- (6.06,0)
  node[midway,above=5pt] {$\displaystyle\int_{\Mhat_{1,4}}$}
  node[midway,below=6pt] {$p_i^a\mapsto\partial_{z_i^a}$};

\begin{scope}[shift={(9.24,0)}]
  \foreach \sx/\sy/\i/\side in {-1/1/1/left,-1/-1/2/left,
                                1/1/3/right,1/-1/4/right}{
    \draw[leg] (0,0) -- (\sx*1.52,\sy*1.07)
      node[\side,black] {$\zeta^{k_{\i}}\mu^{(\i)}_{k_{\i}}$};
  }
  \node[circle,draw=blue!45!black,thick,fill=blue!7,
        minimum size=1.03cm,inner sep=1pt] at (0,0) {$I_{1,4}$};
\end{scope}
\node at (0,-1.97) {Worldsheet};
\node at (9.24,-1.97) {BCOV Feynman vertex};
\end{tikzpicture}
\caption{The genus-one 4-point closed string vertex.
The source $\mathbf p_i$ enters at the marking $x_i$.}
\label{fig:closed-string-vertex}
\end{figure}
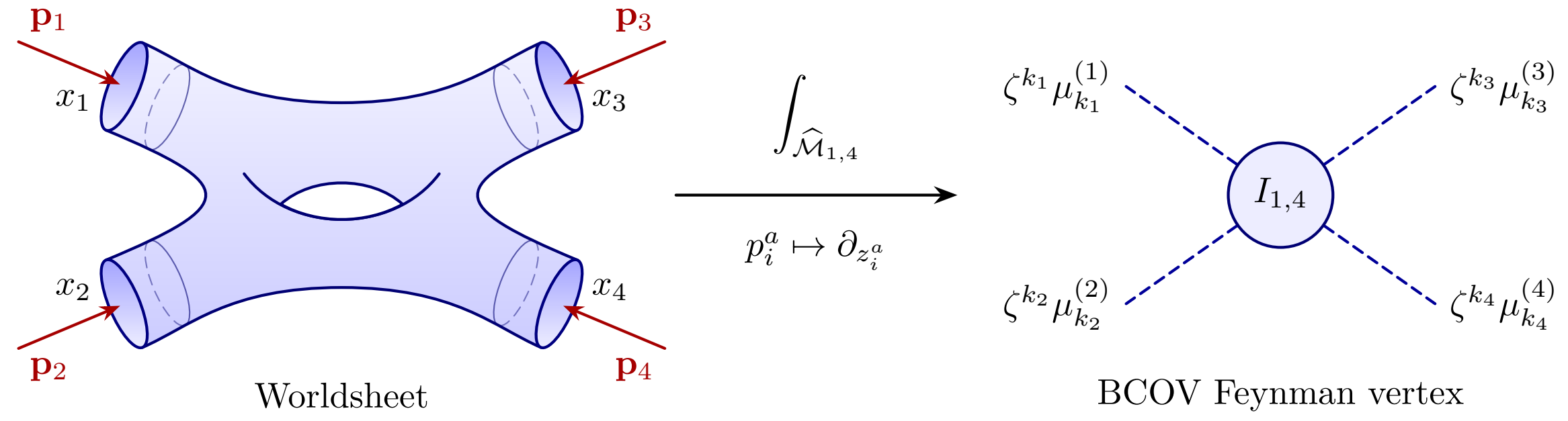

Our construction is motivated by the worldsheet description of the
$B$-model coupled to topological gravity. We interpret the genus-$g$,
$n$-point term of the local BCOV interaction as a \emph{closed string
vertex}. A punctured disk around each marking is conformally a
semi-infinite cylinder representing an external closed string.
Integration over the moduli space of marked curves gives a single
genus-$g$ Feynman vertex in the target-space theory, with one leg
for each marking, as illustrated in Figure~\ref{fig:closed-string-vertex}. A genus-$g$ amplitude
with $n$ insertions involves an integral over the moduli space of marked curves. To obtain an interaction on the target, the integral must also specify which derivatives act on the $n$ input fields. We encode these derivatives by assigning a source to each marking and solving a potential problem on the worldsheet.

Let $X=\C^N$ with its standard holomorphic volume form $\Omega$.
The complex of BCOV fields, defined in \eqref{eq:fields}, is
\[
  \cE(X)=\PV(X)[[\zeta]][2],
  \qquad Q=\dbar-\zeta\Div.
\]
Here $\PV(X)$ denotes the Dolbeault complex of holomorphic
polyvector fields, $\Div$ is the divergence operator with respect to $\Omega$,
and $\zeta$ has degree two. We write a field as
$\mu=\sum_{k\geq0}\zeta^k\mu_k$, where $\mu_0$ is its primary
component and $\mu_k$ is its component of descendant index $k$.

Fix a smooth marked curve $(C;x_1,\ldots,x_n)$ of genus $g$ with
$2g-2+n>0$. We assign source vectors $P=(\pp_1,\ldots,\pp_n)$ in
$\R^N$ to the markings, subject to $\sum_i\pp_i=0$. The Green
potential $u_P$ is the solution, unique up to an additive constant,
of \eqref{eq:green},
\[
  \dd_C * \dd_C u_P=2\pi\sum_{i=1}^n\pp_i\,\delta_{x_i}.
\]
It is harmonic away from the markings and has singular part
$\pp_i\log|w_i|$ in a local coordinate $w_i$ at $x_i$, as in
\eqref{eq:greenregularpart}. As the marked curve varies, the
regularized Green energy determines a closed real $(1,1)$-form
$\Theta_g(P)$ on $\cM_{g,n}$ by \eqref{eq:theta}. Its dependence
on the sources can be seen directly from its periods. For a
locally constant symplectic basis $(A_\nu,B_\nu)_{\nu=1}^g$, the
period coordinates \eqref{eq:periodcoordinates} and the curvature
formula \eqref{eq:periodsintro} are
\[
  x_\nu^a=\frac{1}{2\pi}\oint_{B_\nu}*\dd_Cu_P^a,
  \qquad
  y_\nu^a=-\frac{1}{2\pi}\oint_{A_\nu}*\dd_Cu_P^a,
  \qquad
  \Theta_g(P)=\sum_{a=1}^N\sum_{\nu=1}^g
                    \dd x_\nu^a\wedge\dd y_\nu^a.
\]
Here $\dd$ differentiates on the moduli space with $P$ fixed.
The periods are linear in $P$, so the Green curvature is quadratic
in $P$.

When a curve develops several nodes, the limiting flux of the Green potential
through the necks depends on their relative lengths. The
logarithmic resolution $\Mhat_{g,n}$ of the Deligne--Mumford
compactification $\Mbar_{g,n}$ retains the plumbing angles and
these relative degeneration scales.
Proposition~\ref{prop:extension} proves that $\Theta_g(P)$ extends
smoothly to $\Mhat_{g,n}$. Thus the vertex integral
\eqref{eq:vertices} can be written as an integral over the
resolution:
\[
  V_{g;\mathbf k}(P)
    =\int_{\Mhat_{g,n}}
        \frac{\Theta_g(P)^{Ng}}{(Ng)!}
        \wedge\prod_{i=1}^n\psi_i^{k_i},
  \qquad
  Ng+\sum_{i=1}^n k_i=3g-3+n.
\]
Here $\psi_i$ represents the first Chern class of the cotangent
line at the $i$th marking, with the normalization
\eqref{eq:psicurvature}. The integral converges absolutely,
is independent of the chosen cotangent-line metrics, and defines
a homogeneous polynomial of degree $2Ng$ in the sources
(Propositions~\ref{prop:extension} and~\ref{prop:metricpsi}). $V_{g;\mathbf k}(P)$ is our B-model closed string vertex. 

We now turn this polynomial into an interaction on $\C^N$.
Give the $i$th input its own target coordinate $z_i$ and replace
each source component $p_i^a$ by the holomorphic derivative
$\partial/\partial z_i^a$ acting on that input. The quantum BCOV
interaction  is then
given by \eqref{eq:flatI},
\[
 \boxed{\displaystyle
 I^{\C^N}(\mu)
   =\sum_{\substack{g,n,\mathbf k\\2g-2+n>0}}
      \frac{\hbar^g}{n!}\,
      \Tr\!\left(
        \left.
          V_{g;\mathbf k}
             (\partial_{z_1},\ldots,\partial_{z_n})
          \prod_{i=1}^n\mu_{k_i}(z_i)
        \right|_{z_1=\cdots=z_n=z}
      \right).}
\]
After the derivatives have acted, we multiply the polyvectors at
the common point and integrate their top component using the
trace map \eqref{eq:trace}. The source conservation law has a direct
interpretation on the target. A factor $\sum_i p_i^a$ becomes a
total derivative after restriction to the diagonal, and its trace
vanishes on compactly supported inputs. Hence the polynomial on
the hyperplane $\sum_i\pp_i=0$ determines the local functional
unambiguously.

In genus zero the vertex reduces to the cotangent-line
intersection number \eqref{prop:genuszero},
\[
  V_{0;\mathbf k}=\frac{(n-3)!}{k_1!\cdots k_n!},
  \qquad \sum_i k_i=n-3.
\]
Substitution into \eqref{eq:flatI} recovers the classical
descendant interaction \eqref{eq:classical} of \cite{CL}, whose
restriction to primary fields is $\Tr(\mu_0^3)/6$ of \cite{BCOV}. At positive
genus, the same formula specifies how the $2Ng$ holomorphic
derivatives are distributed among the inputs.

\subsection{The quantum master equation}

Theorem~\ref{thm:flat} states that the interaction \eqref{eq:flatI}
defines an effective BV quantization. Let $P_{\eps,L}$ be the
BCOV propagator \eqref{eq:kernels} with heat times between $\eps$
and $L$, and let $W(P_{\eps,L},I)$ be the connected Feynman graph
expansion \eqref{eq:W}. For every $L>0$, the theorem gives the
coefficientwise ultraviolet limit
\[
  I^{\C^N}[L]
    =\lim_{\eps\downarrow0}W(P_{\eps,L},I^{\C^N}).
\]
These effective interactions obey the homotopy renormalization
group equation \eqref{eq:RGintro} and the quantum master equation
\eqref{eq:QMEintro},
\[
  QI^{\C^N}[L]
  +\frac12\br{I^{\C^N}[L]}{I^{\C^N}[L]}_L
  +\hbar\Delta_L I^{\C^N}[L]=0,
\]
where the scale-$L$ BV bracket and Laplacian are defined in
\eqref{eq:BVconvention}. The result holds for every genus and
all descendant insertions, including the vacuum coefficient.

The proof uses the holomorphic nature of BCOV theory. Its
vertices differentiate fields only in holomorphic directions,
so the ultraviolet finiteness theorem for holomorphic
Feynman graph integrals applies \cite{Wang}. The compactification
of the Schwinger parameters also gives a local formula for the
possible master-equation anomaly. When the heat times of a
connected subgraph tend to zero, its vertices collide in the
target. The local operator produced by this collision is computed
in \eqref{eq:heatsymbol} and integrated over the ratios of the
heat times in \eqref{eq:integratedsymbol}.

\begin{figure}[H]
\centering
\begin{tikzpicture}[x=.90cm,y=1cm,font=\small,>=Stealth,
 line join=round,line cap=round,
 curve/.style={draw=blue!45!black,thick,top color=blue!4,bottom color=blue!22}]
\colorlet{firstneck}{red!70!black}
\colorlet{secondneck}{teal!80!black}
\shade[curve,even odd rule]
 (-1.24,.92) -- (1.24,.92)
 .. controls (1.68,.92) and (1.69,1.14) .. (2.03,1.14)
 .. controls (2.94,1.14) and (2.94,-1.14) .. (2.03,-1.14)
 .. controls (1.69,-1.14) and (1.68,-.92) .. (1.24,-.92)
 -- (-1.24,-.92)
 .. controls (-1.68,-.92) and (-1.69,-1.14) .. (-2.03,-1.14)
 .. controls (-2.94,-1.14) and (-2.94,1.14) .. (-2.03,1.14)
 .. controls (-1.69,1.14) and (-1.68,.92) .. cycle
 (-1.24,.46) -- (1.24,.46)
 .. controls (1.61,.46) and (1.61,-.46) .. (1.24,-.46)
 -- (-1.24,-.46)
 .. controls (-1.61,-.46) and (-1.61,.46) .. cycle;
\foreach \s/\i/\col in {1/1/firstneck,-1/2/secondneck}{
 \begin{scope}[shift={(0,\s*.69)}]
  \shade[top color=\col!14,middle color=white,bottom color=\col!25]
    (-1.24,-.217) rectangle (1.24,.217);
  \foreach \x in {-1.24,0,1.24}{
   \draw[\col,thin,densely dashed] (\x,-.23)
     arc[start angle=-90,end angle=90,x radius=.10,y radius=.23];
   \draw[\col,semithick] (\x,-.23)
     arc[start angle=-90,end angle=-270,x radius=.10,y radius=.23];
  }
 \end{scope}
 \draw[<->,\col] (-1.24,\s*1.1) -- (1.24,\s*1.1);
 \node[\col] at (0,\s*1.36) {$\ell_{\i}$};
}
\foreach \s/\i in {-1/1,1/2}{
 \fill (\s*2.10,0) circle (1.5pt) node[above] {$x_{\i}$};
}
\draw[->,thick] (2.94,0) -- (4.72,0)
 node[midway,above] {$q_1,q_2\to0$};
\begin{scope}[shift={(6.65,0)}]
 \foreach \s/\i in {-1/1,1/2}{
  \begin{scope}[xscale=\s]
   \shade[curve] (0,.69)
    .. controls (.35,.75) and (.48,1.14) .. (.99,1.14)
    .. controls (1.94,1.14) and (1.94,-1.14) .. (.99,-1.14)
    .. controls (.48,-1.14) and (.35,-.75) .. (0,-.69)
    .. controls (.76,-.55) and (.76,.55) .. cycle;
   \fill (1.15,0) circle (1.5pt) node[above] {$x_{\i}$};
  \end{scope}
 }
 \fill[firstneck] (0,.69) circle (2pt) node[above=3pt] {$e_1$};
 \fill[secondneck] (0,-.69) circle (2pt) node[below=3pt] {$e_2$};
\end{scope}
\draw[->,thick] (8.59,0) -- (9.74,0);
\begin{scope}[shift={(11.75,0)}]
 \draw[firstneck,thick] (-1,0) .. controls (-.75,.97) and (.75,.97) ..
   (1,0) node[midway,above] {$t_1$};
 \draw[secondneck,thick] (-1,0) .. controls (-.75,-.97) and (.75,-.97) ..
   (1,0) node[midway,below] {$t_2$};
 \foreach \s/\i in {-1/1,1/2}{
   \draw[blue!50!black,densely dashed,thick] (\s,0) -- (\s*1.79,0);
   \node at (\s*1.61,.25) {$x_{\i}$};
   \fill[blue!45!black] (\s,0) circle (2.8pt);
 }
\end{scope}
\node at (0,-1.91) {Long necks};
\node at (6.65,-1.91) {Nodal curve};
\node at (11.75,-1.91) {Dual graph};
\end{tikzpicture}
\caption{A genus-one curve degenerates to two rational components
meeting at two nodes. }
\label{fig:long-necks}
\end{figure}
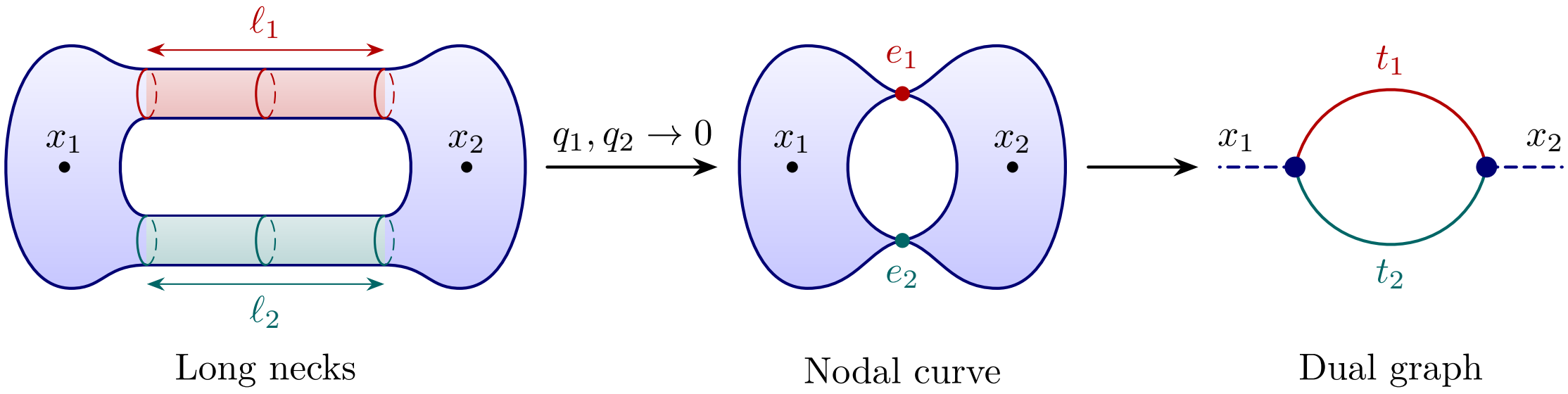

On the worldsheet, the same graph labels a degeneration of the
marked curve. The ratios of the long neck lengths on the curve
correspond to the ratios of the short heat times in the Feynman
integral. With these ratios fixed, the flux of the Green potential
and the Gaussian integral of the collapsing graph determine the
same Kirchhoff current \eqref{eq:kirchhoff-current}. Stokes' theorem on $\Mhat_{g,n}$ gives the master identity
\eqref{eq:curveMI} among the vertices. After integration
over the node angles and component moduli, the integrands
on its right-hand side agree graph by graph with the
reduced symbols in \eqref{eq:heatsymbol}. The two graph
sums have the same symmetry factors.
By \eqref{eq:flat-vertex-differential}, the left-hand side
is the negative of the reduced symbol of $QI^{\C^N}$.
This proves the local master equation \eqref{eq:flatMI}
and hence, by \eqref{eq:defectflat}, the effective quantum
master equation.

\subsection{The equivariant quantization}

The flat vertices are invariant under volume-preserving affine
changes of coordinates by \eqref{eq:SL} and translation
invariance. However, a transition between two holomorphic volume charts
on a Calabi--Yau manifold can be nonlinear. In that case the
derivatives in \eqref{eq:flatI} also differentiate the coordinate
change. To account for these terms, Section~\ref{sec:Cartan}
constructs an equivariant quantization for the Lie algebra
$\mathfrak s_N$ of formal holomorphic volume-preserving vector
fields, relative to its affine subalgebra
$\mathfrak a_N=\C^N\rtimes\mathfrak{sl}_N$ in \eqref{eq:lie}.

Let $B$ be the universal background field. It is the
Chevalley--Eilenberg one-cochain that assigns to each
$v\in\mathfrak s_N$ its underlying holomorphic vector field,
regarded as a primary BCOV field. Write
$I^{\C^N}=\sum_{g\geq0}\hbar^g I_g$. Remarkably, the same positive-genus functionals
$I_g$ determine all vertices with
background insertions. The equivariant local
interaction has the explicit formula \eqref{eq:JB}
\[
 \boxed{\displaystyle
   J_B(\mu)
     = I_0(\mu)
       +\sum_{g\geq1}\hbar^g
          I_g\!\left(
            B+\big[e^{-B/\zeta}\mu\big]_{\geq0}
          \right).}
\]
Here $[\,\cdot\,]_{\geq0}$ retains the nonnegative powers of  $\zeta$. Setting $B=0$ recovers $I^{\C^N}$.

This formula also has a worldsheet interpretation. A vertex with
$n$ ordinary inputs and $m$ background inputs has $n+m$ markings.
Let 
$$
f_m:\Mbar_{g,n+m}\to\Mbar_{g,n}
$$ 
forget the background
markings and stabilize the curve. The Green curvature uses the
sources at all $n+m$ markings, while the descendant classes are
pulled back from the curve with the $n$ ordinary markings.
More precisely, for $g\geq1$ and $n\geq1$, the corresponding
polynomial is the ancestor integral \eqref{eq:ancestorintro},
\[
  U^{(m)}_{g;n,\boldsymbol\ell}(P;Q')
    =\int_{\Mhat_{g,n+m}}
       \frac{\Theta_g(P,Q')^{Ng}}{(Ng)!}
       \wedge\prod_{i=1}^n(f_m^*\psi_i)^{\ell_i},
  \qquad
  Ng+\sum_{i=1}^n\ell_i=3g-3+n+m.
\]
Here $P$ and $Q'$ are the sources at the ordinary and background
markings, respectively, and their total sum is zero. After
substitution of derivatives for sources, this polynomial gives
the coefficient of $J_B$ as in \eqref{eq:shiftintegral}. The forgetful-map identity
\eqref{eq:forgetful} is what produces the shifted field in
\eqref{eq:JB}.

For the descent to Calabi--Yau manifolds, it is important
to impose the relative Chevalley--Eilenberg conditions
on Lagrangian densities before taking the quotient by
total derivatives, as in
Definition~\ref{def:equivariant-local-functional}. Theorem~\ref{thm:equivariant-local-QME} shows that $J_B$
admits a canonical lift $\widetilde J_B$ to a relative
equivariant local functional.
Moreover, this lift satisfies the equivariant local
quantum master equation \eqref{eq:relative-local-defect}
\[
 Q_{B,\rm rel}\widetilde J_B
 +\tfrac12\br{\widetilde J_B}{\widetilde J_B}_{0,\rm rel}
 +\cA_{B,\rm rel}(\widetilde J_B)=0.
\]

In the second paper \cite{LW-II}, we use this equivariant
interaction to descend the flat quantization to a compact
K\"ahler Calabi--Yau manifold $X$ of arbitrary dimension. A Ricci-flat
K\"ahler metric on $X$ is real analytic \cite{Yau,DK}, so the
convergence results of the second author and Yan for holomorphic Feynman graph integrals apply \cite{WY,WYRenorm}. Together with the
descended interaction, this gives an explicit formula for the
higher-genus generating functions on BCOV cohomology in terms of Feynman diagrams. In a holomorphic family of compact Calabi--Yau manifolds, the family
quantum master equation then gives the holomorphic anomaly equation for the resulting partition function in the Hodge polarization \cite{BCOV,Witten,LW-II}. 

\bigskip
\noindent\textbf{Acknowledgements.}
The authors would like to thank Kevin Costello, Zhengping Gui, Xun Lin, Nicolai Reshetikhin‌, Junrong Yan, and Shing-Tung Yau for helpful
discussions and valuable suggestions. S.~L. is supported by NSFC No.12571068. The authors are grateful to ChatGPT for valuable assistance with anomaly calculations and the refinement of several proofs. All calculations and arguments were carefully verified by the authors.

\section{Potential theory and moduli space of curves}\label{sec:green}
Motivated by worldsheet theory, the key geometric input to the B-model  is a two-form (the Green curvature \eqref{eq:theta}) on the moduli
space of pointed curves, constructed from Green potentials with
neutral sources. This will lead to the closed string vertex \eqref{eq:vertices}  at all genera.

We begin with potential theory on a smooth curve
and explain how the potential varies with the curve and its markings.
We then study degeneration by plumbing, and use the resulting boundary formulas to prove the
identities needed for quantization later. Throughout this section, $N$ is a fixed
positive integer specifying  $\R^N$, which is called the \emph{source space}.

\subsection{Potential theory on a compact Riemann surface}
\label{sec:greenpotential}

Let $C$ be a compact connected Riemann surface. The complex structure on $C$ determines a conformal class of metrics. Let $\star$ be the Hodge star on 1-forms. It is invariant under conformal changes of the metric, and so only depends on the complex structure. Let $z=x+iy$ be a local holomorphic coordinate on $C$. Then 
\[
 *\dd x=\dd y,\qquad *\dd y=-\dd x.
\]

Choose a smooth positive area form $\mu$ with $\int_C\mu=1$. The
normalized Green kernel is the real function $G_C(z,w)$ characterized by
\begin{equation}\label{eq:normalizedGreen}
 \dd_z*\dd_zG_C(z,w)=2\pi(\delta_w-\mu),\qquad
 \int_CG_C(z,w)\mu(z)=0.
\end{equation}
Here $d_z$ is the de Rham differential on the first variable $z$.  $G_C(z,w)$ is symmetric, smooth off the diagonal and has singularity $\log|z-w|$ in a
local coordinate.  See, for example, \cite{Fay,Lang}.

\begin{proposition} Let $P=(\pp_1,\ldots,\pp_n), \ \pp_i\in\R^N$, satisfy the neutrality condition 
$$
\sum_i \pp_i=0.
$$
Fix distinct marked points $z_1,\ldots,z_n\in C$.  There exists $\R^N$-valued function $u_P$ on $C$ satisfying 
\begin{equation}\label{eq:green}
 \dd_C*\dd_Cu_P=2\pi\sum_i \pp_i\delta_{z_i}.
\end{equation}
Here $\dd_C$ is the de Rham differential on $C$.  It is unique up to a constant vector in
$\R^N$. 
\end{proposition}
\begin{proof} For the existence, we can take
\begin{equation}\label{eqn:u-by-G}
 u_P(z)=\sum_i \pp_iG_C(z,z_i).
\end{equation}
Two solutions differ by a harmonic vector on $C$, hence a constant vector. 
\end{proof}

We will call $\pp_i$ the \emph{source vectors}, and  $u_P$ the \emph{Green potential} associated with the neutral sources \(P\).  It has log singularity around each marked point. Choose a coordinate $w_i$ centered at $z_i$. Near that point,
\begin{equation}\label{eq:greenregularpart}
 u_P=\pp_i\log|w_i|+u_i^{\rd}+O(|w_i|).
\end{equation}
The remainder after the logarithm is harmonic and smooth, and we write $u_i^{\rd}$
 its value at $z_i$.

One important quantity for us is the energy associated to the potential. Naively, it is 
$$
``\quad \frac1{4\pi}\int_{C}
       \dd_Cu_P\wedge*\dd_Cu_P\quad "
$$
However, this is divergent due to log singularities in $u_P$ and requires a regularization. We choose a regularization that depends on the choice of 
\begin{center}
a Hermitian norm $h$ on the cotangent lines $T^*_{z_i}C$
\end{center}
at the marked points.  This will allow us to describe an explicit coupling with $\psi$-classes on the curve moduli $\cM_{g,n}$, for example \eqref{eq:vertices}. 

Let $h$ be a chosen Hermitian form on the cotangent lines $T^*_{z_i}C$.  Choose a coordinate $w_i$ centered at $z_i$ as above. The 1-form $\dd_Cw_i|_{z_i}$ defines an element in $T^*_{z_i}C$ and let 
\begin{equation}\label{eq:hermitian-h-dependence}
 a_i=\|\dd_Cw_i|_{z_i}\|_h
\end{equation}
be its norm with respect to $h$. For sufficiently small \(\delta>0\), let \(C_\delta\) be the surface obtained by removing small coordinate disks around the marked points as below:
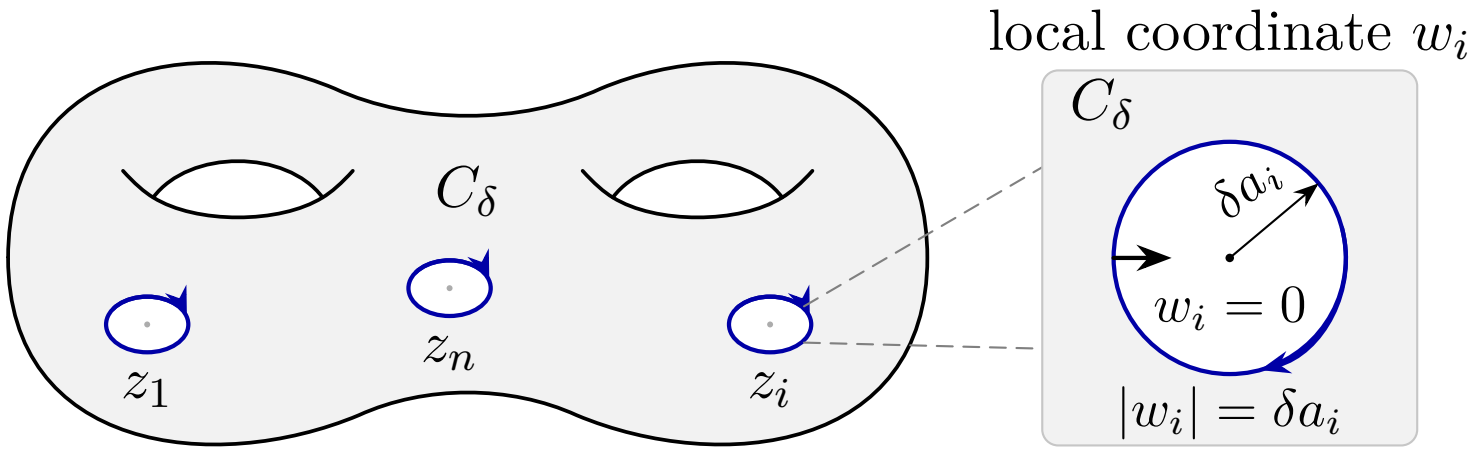
\[
 C_\delta=C\setminus\bigcup_i\{|w_i|<\delta a_i\}.
\]
\begin{center}
\begin{tikzpicture}[
  scale=.8,
  line cap=round,
  line join=round,
  >=Stealth,
  boundary/.style={draw=blue!65!black,thick},
  orientation/.style={boundary,-{Stealth[length=2mm]}}
]
  \path[draw,fill=gray!10,line width=.7pt]
    (-3.8,0)
    .. controls (-3.8,1.55) and (-2.3,1.9) .. (-1.1,1.4)
    .. controls (-.45,1.1) and (.45,1.1) .. (1.1,1.4)
    .. controls (2.3,1.9) and (3.8,1.55) .. (3.8,0)
    .. controls (3.8,-1.6) and (2.1,-1.8) .. (.9,-1.3)
    .. controls (.35,-1.05) and (-.35,-1.05) .. (-.9,-1.3)
    .. controls (-2.1,-1.8) and (-3.8,-1.6) .. cycle;

  \foreach \x in {-1.9,1.9}{
    \path[fill=white]
      (\x-.7,.5)
      .. controls (\x-.4,.9) and (\x+.4,.9) .. (\x+.7,.5)
      .. controls (\x+.35,.28) and (\x-.35,.28) .. cycle;
    \draw[line width=.7pt]
      (\x-.95,.72)
      .. controls (\x-.86,.62) and (\x-.77,.54) .. (\x-.7,.5)
      .. controls (\x-.35,.28) and (\x+.35,.28) .. (\x+.7,.5)
      .. controls (\x+.77,.54) and (\x+.86,.62) .. (\x+.95,.72);
    \draw[line width=.7pt]
      (\x-.7,.5)
      .. controls (\x-.4,.9) and (\x+.4,.9) .. (\x+.7,.5);
  }
  \node at (0,.55) {$C_\delta$};

  \foreach \x/\y/\name in {-2.65/-.55/1,-.15/-.25/n,2.5/-.55/i}{
    \path[boundary,fill=white] (\x,\y)
      ellipse[x radius=.34,y radius=.23];
    \fill[gray!65] (\x,\y) circle[radius=.7pt];
    \node[below] at (\x,\y-.23) {$z_{\name}$};
    \draw[orientation]
      (\x,\y) ++(145:.34 and .23)
      arc[start angle=145,end angle=15,x radius=.34,y radius=.23];
  }

  \draw[gray,densely dashed] (2.78,-.4) -- (4.75,.75);
  \draw[gray,densely dashed] (2.78,-.7) -- (4.75,-.75);
  \begin{scope}[shift={(6.3,0)}]
    \path[fill=gray!10,draw=gray!45,rounded corners=3pt]
      (-1.55,-1.55) rectangle (1.55,1.55);
    \path[boundary,fill=white] (0,0) circle[radius=.96];
    \node at (-1.05,1.27) {$C_\delta$};
    \node at (0,1.85) {local coordinate $w_i$};
    \node[font=\small] at (0,-1.28) {$|w_i|=\delta a_i$};

    \fill (0,0) circle[radius=1pt];
    \node[below,font=\small] at (0,-.08) {$w_i=0$};
    \draw[->] (0,0) -- (40:.96)
      node[midway,above,sloped,font=\small] {$\delta a_i$};

    \draw[orientation] (15:.96)
      arc[start angle=15,end angle=-75,radius=.96];

    \draw[->,thick] (-.96,0) -- (-.48,0);
  \end{scope}
\end{tikzpicture}
\end{center}

\begin{proposition}\label{prop:energy}
The following limit
\begin{equation}\label{eq:renenergy}
 F=\lim_{\delta\downarrow0}
 \left\{-\frac1{4\pi}\int_{C_\delta}
       \dd_Cu_P\wedge*\dd_Cu_P
          -\frac12\sum_i| \pp_i|^2\log\delta\right\}.
\end{equation}
defines a function $F$ that is independent of the coordinates $w_i$ and of the
additive constant in defining $u_P$. Here for $\R^N$-valued forms and $|\pp_i|^2$, the Euclidean inner product is used. Moreover, $F$ is quadratic in $P$. 
\end{proposition}
\begin{definition}
We call $F$ the \emph{regularized Green energy}. It depends on the chosen hermitian norm $h$ by \eqref{eq:hermitian-h-dependence}. 
Its negative $-F$ is the \emph{regularized Dirichlet energy}
of the Green potential $u_P$.
\end{definition}

\begin{proof}[Proof of Proposition \ref{prop:energy}] On $C_\delta$ the potential is harmonic, so
\[
 \dd_Cu_P\wedge*\dd_Cu_P
       =\dd_C(u_P\cdot*\dd_Cu_P).
\]
Write $w_i=r_ie^{i\theta_i}$. Applying Stokes' theorem, using $*\dd\log r_i=\dd\theta_i$ and \eqref{eq:greenregularpart}, gives
\begin{align*}
& -\frac1{4\pi}\int_{C_\delta}\dd_Cu_P\wedge*\dd_Cu_P\\
       =&-\frac1{4\pi}\int_{\partial C_\delta}
       u_P \cdot *\dd_Cu_P\\
       =&\frac1{4\pi}\sum_{i}\int_{|w_i|=\delta a_i}(\pp_i\log|w_i|+u_i^{\rd}+O(\delta))\cdot (\pp_i d\theta_i+ O(\delta))\\
       =&\frac{1}{2}\sum_i | \pp_i|^2\log(\delta a_i)+\frac{1}{2}\sum_i u_i^{\rd}\cdot \pp_i+ o(1). 
\end{align*}
This proves \eqref{eq:renenergy}. Furthermore, we have explicitly
\begin{equation}\label{eq:Ftheta}
 F
 =\frac12\sum_i \pp_i\cdot u_i^{\rd}
       +\frac12\sum_i| \pp_i|^2\log a_i.
\end{equation}

If $w_i'=c_iw_i+O(w_i^2)$ is another local coordinate, then
\[
 (u_i^{\rd})'=u_i^{\rd}-\pp_i\log|c_i|,
 \qquad a_i'=|c_i|a_i.
\]
Their contributions to \eqref{eq:Ftheta} cancel. Adding a constant $c$
to $u_P$ changes $F$ by
$\frac12c\cdot\sum_i \pp_i=0$.  Finally, $u_P$ and its regular
parts are linear in $P$, so $F$ is quadratic.

\end{proof}

Equation \eqref{eq:Ftheta} says that the regularized energy  includes both the interaction between distinct sources and the
regularized self-interaction. Indeed, let
\[
 G_i^{\rd}=\lim_{z\to z_i}\bigl(G_C(z,z_i)-\log|w_i(z)|\bigr).
\]
Then the symmetry of the Green kernel and  \eqref{eqn:u-by-G} give
\begin{equation}
 F=\sum_{i<j} \pp_i\cdot \pp_jG_C(z_i,z_j)
       +\frac12\sum_i|\pp_i|^2(G_i^{\rd}+\log a_i).
\end{equation}
See also \cite{ABBF} for a related regularization
in the context of Archimedean height pairings and string amplitudes.

\subsection{Green curvature on \texorpdfstring{$\cM_{g,n}$}{M(g,n)}}
\label{sec:greenperiods}

Assume $2g-2+n>0$. The moduli space $\cM_{g,n}$ is a complex orbifold that parametrizes smooth
connected genus-$g$ curves with $n$ distinct marked points.  Locally near a pointed curve, it has a presentation
$U/\Gamma$, where $U$ is a smooth versal deformation space of complex
dimension $3g-3+n$ and $\Gamma$ is a finite automorphism group. There
is a local universal family
\[
 \pi:\mathcal C_U\longrightarrow U,
 \qquad s_i:U\longrightarrow\mathcal C_U,
\]
with disjoint holomorphic sections $s_i$ that describe the marking. We will work with such a local chart $U$. All our
constructions are invariant under isomorphisms, and therefore descend
to the orbifold. We follow the usual moduli and cotangent-line conventions
of \cite{Knudsen,AC,HK}.

The cotangent line bundle at the $i$th marking is
$L_i=s_i^*\omega_\pi$, where $\omega_\pi$ is the relative holomorphic
cotangent bundle. A coordinate $w_i$ along the fibers gives the local
frame $\dd_Cw_i|_{s_i}$. Here $\dd_C$ is the de Rham differential along the fiber curve $C$.  For a smooth Hermitian metric $h$ on $L_i$, put
$a_i=\|\dd_Cw_i|_{s_i}\|_h$ which define the curvature form by
\begin{equation}\label{eq:psicurvature}
 \psi_i=-\dd\dc\log a_i.
\end{equation}
Thus $\psi_i$ represents $c_1(L_i)$.  Here $\dd$, $\dc$, $\partial$,
and $\bdel$ act on the parameter space $U$, where
\[
d^c=\frac{i}{2\pi}(\bar\partial-\partial),
\qquad
dd^c=\frac{i}{\pi}\partial\bar\partial.
\]
For the boundary arguments below,
we choose these metrics $h$ to extend smoothly over the Deligne--Mumford 
compactification $\Mbar_{g,n}$. 

The construction of Proposition \ref{prop:energy} extends naturally over the family $U$, and gives a smooth
function $F$ on $U$. If we change the metric from $h$ to $h'$, by \eqref{eq:Ftheta}, $F$ changes to
$$
F\to F'=F+\frac12\sum_i|\pp_i|^2\log(a_i'/a_i).
$$
Thus the following 2-form
\begin{equation}\label{eq:theta}
 \Theta_g(P)=\frac12\sum_i|\pp_i|^2\psi_i+\dd \dc F.
\end{equation}
is independent of the choice of metric $h$. 
\begin{definition}
$\Theta_g(P)$ will be called  the \emph{Green curvature}. 
\end{definition}


The Green curvature can be also  described by periods.  Shrink $U$ so that a symplectic basis
$A_1,\ldots,A_g,B_1,\ldots,B_g$ of the fiber homology can be transported
through the family, with representative loops avoiding the markings.

For simplicity, let us first assume scalar case $\pp_i\in \R$. The meromorphic differential
\begin{equation}\label{eq:thirdkind}
 \alpha=2\partial_Cu_P=\dd_Cu_P+i*\dd_Cu_P
\end{equation}
has at most simple poles at the markings, with residues \(p_i\). Its periods are purely imaginary,
since its real part is the differential of a single-valued function. Thus $\alpha$ is the unique meromorphic differential with at most simple poles at the marked points, residues \(p_i\), and purely imaginary periods. Indeed, the difference of two such differentials is holomorphic with purely
imaginary periods, and the Riemann bilinear relation forces its
$L^2$ norm to vanish.

Define real period coordinates
\begin{equation}\label{eq:periodcoordinates}
 x_\nu=\frac1{2\pi}\oint_{B_\nu}*\dd_Cu_P,
 \qquad y_\nu=-\frac1{2\pi}\oint_{A_\nu}*\dd_Cu_P.
\end{equation}
Then
\[
 \oint_{A_\nu}\alpha=-2\pi i y_\nu,
 \qquad \oint_{B_\nu}\alpha=2\pi i x_\nu.
\]
For $\pp_i$ in $\R^N$ these constructions are made
in each coordinate, giving $x_\nu^a,y_\nu^a$ for $1\leq a\leq N$.

\begin{proposition}\label{prop:rank}
The Green curvature is equal to the period form
\begin{equation}\label{eq:periodsintro}
 \Theta_g(P)=\sum_{a=1}^N\sum_{\nu=1}^g
                  \dd x_\nu^a\wedge\dd y_\nu^a.
\end{equation}
It is a globally defined closed real $(1,1)$-form on $\cM_{g,n}$,
quadratic in $P$, and
\begin{equation}\label{eq:rank}
 \dd\Theta_g(P)=0,\qquad \Theta_g(P)^{Ng+1}=0.
\end{equation}
If $\{\pp_i\}$ span a subspace of dimension $\rho$ in $\R^N$, then
\begin{equation}\label{eq:rank-general}
\Theta_g(P)^{\rho g+1}=0.
\end{equation}
In particular, $\Theta_0=0$.
\end{proposition}
\begin{proof}We first treat the scalar case $\pp_i=p_i\in \R$ . Recall the bilinear calculation. After shrinking $U$, choose a holomorphic section $q_0$
of the family disjoint from the marked sections, and choose
the local coordinates $w_i$ to vary holomorphically with
the parameters. Cut each fiber to a simply connected region,
with the cuts varying continuously
in the family.

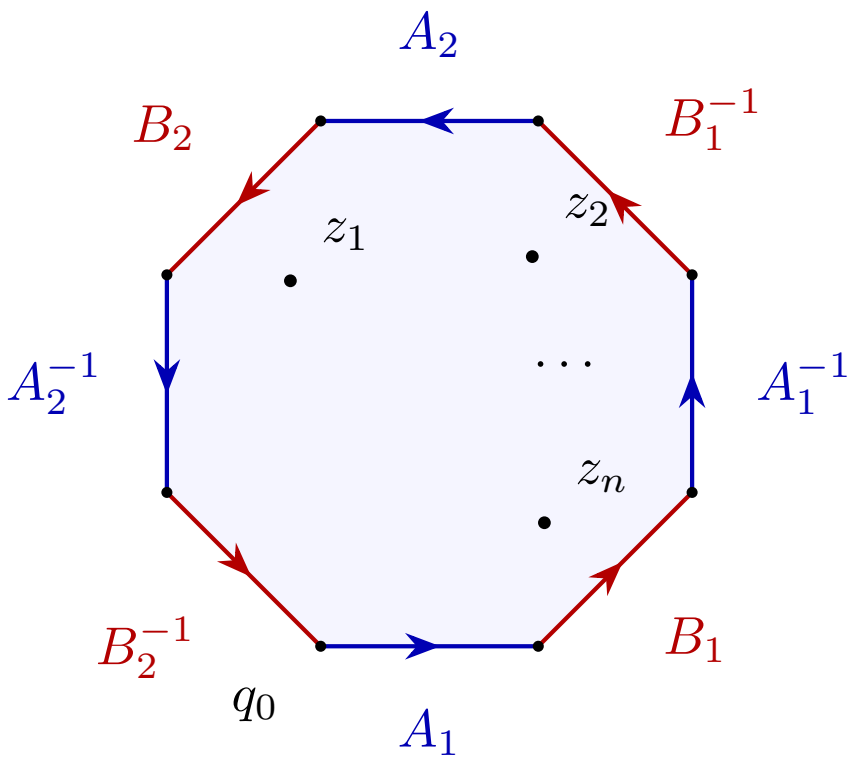
\begin{figure}[H]
\centering
\begin{tikzpicture}[
  scale=0.8,
  boundary/.style={
    thick,
    postaction={decorate},
    decoration={
      markings,
      mark=at position 0.55 with {\arrow{Stealth}}
    }
  },
  every node/.style={font=\small}
]
  \foreach \k in {0,...,7}{
    \coordinate (v\k) at ({-112.5+45*\k}:2.35);
  }

  \fill[blue!4]
    (v0)--(v1)--(v2)--(v3)--
    (v4)--(v5)--(v6)--(v7)--cycle;

  \draw[boundary,blue!70!black]
    (v0)--node[midway,below=8pt] {$A_1$} (v1);
  \draw[boundary,red!70!black]
    (v1)--node[midway,below right=5pt] {$B_1$} (v2);
  \draw[boundary,blue!70!black]
    (v2)--node[midway,right=8pt] {$A_1^{-1}$} (v3);
  \draw[boundary,red!70!black]
    (v3)--node[midway,above right=5pt] {$B_1^{-1}$} (v4);

  \draw[boundary,blue!70!black]
    (v4)--node[midway,above=8pt] {$A_2$} (v5);
  \draw[boundary,red!70!black]
    (v5)--node[midway,above left=5pt] {$B_2$} (v6);
  \draw[boundary,blue!70!black]
    (v6)--node[midway,left=8pt] {$A_2^{-1}$} (v7);
  \draw[boundary,red!70!black]
    (v7)--node[midway,below left=5pt] {$B_2^{-1}$} (v0);

  \foreach \k in {0,...,7}{
    \fill (v\k) circle (1.3pt);
  }


\node[below left=4pt] at (v0) {$q_0$};

\fill (-1.15, 0.85) circle (1.5pt)
  node[above right=2pt] {$z_1$};

\fill ( 0.85, 1.05) circle (1.5pt)
  node[above right=2pt] {$z_2$};

\node at (1.15,0.15) {$\cdots$};

\fill ( 0.95,-1.15) circle (1.5pt)
  node[above right=2pt] {$z_n$};

\end{tikzpicture}
\caption{Cut curve}
\label{fig:cut-surface}
\end{figure}

If $\eta$ is a holomorphic
one-form and $\Phi(q)=\int_{q_0}^q\eta$ on the cut curve, then
\begin{equation}\label{eq:bilinear}
 2\pi i\sum_i p_i\Phi(z_i)
 =\sum_{\nu=1}^g\left(
       \oint_{A_\nu}\eta\oint_{B_\nu}\alpha
       -\oint_{B_\nu}\eta\oint_{A_\nu}\alpha\right).
\end{equation}
To see this, $\dd_C(\Phi\alpha)=\eta\wedge\alpha=0$ away from the poles. Stokes' theorem expresses the sum of the residue contributions (using $\Res_{z_i}\alpha=p_i$) through
the paired polygon sides (their jumps are the periods of $\eta$). This gives  \eqref{eq:bilinear}. 

We normalize $u_P(q_0)=0$, and use the same paths to define
\[
 G(q)=\int_{q_0}^q\alpha, \qquad \operatorname{Re}(G(q))=u_P(q).
\]
At the $i$th marking $z_i$ write
\[
 G=p_i\log w_i+r_i+O(w_i).
\]
Then $\operatorname{Re}r_i=u_i^{\rd}$. Choices of logarithm branches
change the imaginary parts by locally constant terms and will not
affect the following computations.

For a local parameter $s$ on $U$, the relative form
$\partial_{\bar s}\alpha$ is holomorphic on the entire fiber. Indeed,
$\alpha$ is holomorphic away from the markings, and its singular part
$p_i\dd_Cw_i/w_i$ has holomorphic dependence on the parameter $s$. Differentiating the above path integral gives
\[
 \partial_{\bar s}r_i
       =\int_{q_0}^{z_i}\partial_{\bar s}\alpha.
\]
Let $ R=\sum_i p_i r_i$ and apply \eqref{eq:bilinear}
with $\eta=\partial_{\bar s}\alpha$, we obtain
\begin{equation}\label{eq:regularperiodvariation}
 \bdel R=-2\pi i\sum_{\nu=1}^g
                 (x_\nu\bdel y_\nu-y_\nu\bdel x_\nu).
\end{equation}
Its complex conjugate gives $\partial\overline R=2\pi i\sum_\nu
(x_\nu\partial y_\nu-y_\nu\partial x_\nu)$. Subtracting these
identities yields
\[
 \dc\operatorname{Re}R
       -\frac1{2\pi}\dd\operatorname{Im}R
       =\sum_\nu(x_\nu\dd y_\nu-y_\nu\dd x_\nu).
\]
Taking $\dd$ again gives
\begin{equation}\label{eq:regularcurvature}
 \dd\dc\left(\frac12\operatorname{Re}R\right)
       =\sum_\nu\dd x_\nu\wedge\dd y_\nu.
\end{equation}
By \eqref{eq:Ftheta},
$F=\frac12\operatorname{Re}R+\frac12\sum_i p_i^2\log a_i$. Therefore
\[
 \dd\dc F=\sum_\nu\dd x_\nu\wedge\dd y_\nu+\frac12\sum_i p_i^2  \dd\dc \log a_i=\sum_\nu\dd x_\nu\wedge\dd y_\nu-\frac12\sum_i p_i^2 \psi_i. 
\] 
This proves  \eqref{eq:periodsintro} in the scalar case. Summing the scalar
identities  proves the case $\pp_i\in \R^N$.

A change of the symplectic basis preserves the form on the
right of \eqref{eq:periodsintro}. Changing a representative loop by a
loop around a marking changes its period by a constant determined by
$P$, and therefore does not change its differential. Thus the period
formula descends globally. The curvature formula makes its reality and
type $(1,1)$ explicit. Each period is linear in $P$, so the form is quadratic. Finally, there are
only $2Ng$ real period differentials, which proves \eqref{eq:rank}.  If $\{\pp_i\}$ span a subspace of dimension $\rho$ in $\R^N$, then there are at most \(2\rho g\) linearly independent real period differentials. Similar argument gives $\Theta_g(P)^{\rho g+1}=0$.
\end{proof}

\begin{remark}[Relation with the Abel--Jacobi map]
For simplicity, assume  $p_i$ are scalar.
Choose normalized holomorphic differentials $\omega_1,\ldots,\omega_g$,
with
\[
  \oint_{A_\mu}\omega_\nu=\delta_{\mu\nu},
  \qquad
  \tau_{\nu\mu}=\oint_{B_\mu}\omega_\nu.
\]
On a cut surface, set
\begin{equation}\label{eq:AbelJacobi}
 Z_\nu=\sum_i p_i\int_{q_0}^{z_i}\omega_\nu.
\end{equation}
This is a local holomorphic lift, independent of $q_0$ by neutrality. Since $\alpha=2\partial u_P$ has residues $p_i$, the Riemann
bilinear relation gives
\[
  2\pi i Z_\nu
  =
  \oint_{B_\nu}\alpha
  -\sum_{\mu=1}^g\tau_{\nu\mu}\oint_{A_\mu}\alpha, \quad \Longrightarrow \quad   Z_\nu=x_\nu+\sum_{\mu=1}^g\tau_{\nu\mu}y_\mu.
\]
For integers $p_i\in \Z$, $Z$ modulo the period lattice is the usual
Abel--Jacobi class of the degree-zero divisor $\sum_i p_i z_i$. The Green curvature is therefore its pullback of the canonical polarization form  $\sum_{\mu=1}^g dx_\mu\wedge dy_\mu$ on the Jacobian.  For general $p_i\in \R$,  the same description holds locally. Changes of integration paths translate $x$ and $y$ by constants and hence leave $\Theta_g(P)$
unchanged.  For $g\geq2$ and integral scalar sources, the identification
of the Green curvature with the pullback of the canonical
Betti form on the universal Jacobian also follows from
\cite{dJvdL}.
\end{remark}

The Green curvature form will enter the local BCOV vertices through the following integrals
\begin{equation}\label{eq:vertices}
 V_{g;\mathbf k}(P)=
 \int_{\cM_{g,n}}\frac{\Theta_g(P)^{Ng}}{(Ng)!}
                       \prod_{i=1}^n\psi_i^{k_i},
 \qquad |\mathbf k|=(3-N)g+n-3.
\end{equation}
Here $\mathbf k=(k_1,\ldots,k_n)$ has nonnegative entries. The degree
condition is $Ng+|\mathbf k|=3g-3+n$, so the integrand has top
degree. Since $\cM_{g,n}$ is not compact, convergence requires an
analysis of degenerating curves. This is the purpose of the next two
subsections. The subtlety is that the Green curvature $\Theta_g(P)$ need not extend smoothly to the Deligne–Mumford compactification $\Mbar_{g,n}$, but instead extends smoothly to its logarithmic resolution (Proposition \ref{prop:extension}). The resulting integral does not depend on the choice of Hermitian metrics $h$ (Proposition \ref{prop:metricpsi})

\subsection{Nodal curves and energy under plumbing}\label{sec:plumbing}

We next describe the regularized Green energy when a smooth curve degenerates.

\subsubsection{Nodal curves and plumbing coordinates}

A nodal curve is a connected compact complex curve whose only
singularities are ordinary double points. Locally at such a point it
has the equation $w_+w_-=0$. Its normalization separates the two
branches at every node and is a disjoint union of smooth curves $C_v$.
The original markings lift to the normalization, and every node gives
two additional marked points, one on each branch. The two points may
lie on the same connected component. The curve is stable if
$2g_v-2+n_v>0$ for every component $C_v$, where $g_v$ is its genus and $n_v$
counts both original markings and node branches. Thus each rational
component has at least three special points, and each component of
genus one has at least one.

\begin{figure}[H]
\centering
\begin{tikzpicture}[
  x=1cm,y=1cm,
  >=Stealth,
  every node/.style={font=\small},
  surface/.style={
    draw=black!75,
    thick,
    top color=blue!5,
    bottom color=blue!22,
    shading angle=15
  },
  nodepoint/.style={
    circle,fill=blue!70!black,inner sep=2pt
  },
  marking/.style={
    circle,fill=black,inner sep=1.4pt
  }
]

\newcommand{\drawhandle}[2]{%
  \begin{scope}[shift={(#1,#2)}]
    \draw[thick,black!75]
      (-.52,.08)
      .. controls (-.26,-.24) and (.26,-.24) ..
      (.52,.08);
    \draw[thick,black!75]
      (-.312,-.0736)
      .. controls (-.15,.12) and (.15,.12) ..
      (.312,-.0736);
  \end{scope}
}

\shade[surface] (-4.25,0) ellipse (1.05 and .80);
\shade[surface] (-1.65,0) ellipse (1.05 and .80);

\drawhandle{-4.25}{.20}
\drawhandle{-1.65}{.20}

\node at (-4.25,-.43) {$C_1$};
\node at (-1.65,-.43) {$C_2$};

\node[nodepoint] at (-3.48,-.25) {};
\node[below=4pt] at (-3.48,-.25) {$q_+$};

\node[nodepoint] at (-2.42,-.25) {};
\node[below=4pt] at (-2.42,-.25) {$q_-$};

\node[marking] at (-4.85,.30) {};
\node[above left=2pt] at (-4.85,.30) {$z_1$};

\node[marking] at (-1.05,.30) {};
\node[above right=2pt] at (-1.05,.30) {$z_2$};

\node at (-2.95,-1.25)
  {$\widetilde C=C_1\sqcup C_2$};

\draw[->,thick] (-.20,0)--(.80,0)
  node[midway,above=5pt] {$\nu$};

\shade[surface]
  (3.3,0)
  .. controls (2.88,.10) and (2.90,.78) .. (2.10,.80)
  .. controls (.75,.85) and (.75,-.85) .. (2.10,-.80)
  .. controls (2.90,-.78) and (2.88,-.10) .. (3.3,0)
  -- cycle;

\shade[surface]
  (3.3,0)
  .. controls (3.72,.10) and (3.70,.78) .. (4.50,.80)
  .. controls (5.85,.85) and (5.85,-.85) .. (4.50,-.80)
  .. controls (3.70,-.78) and (3.72,-.10) .. (3.3,0)
  -- cycle;

\drawhandle{2.05}{.20}
\drawhandle{4.55}{.20}

\node at (2.05,-.43) {$C_1$};
\node at (4.55,-.43) {$C_2$};

\node[nodepoint] at (3.3,0) {};
\node[above=7pt] at (3.3,0) {$q$};

\node[marking] at (1.45,.30) {};
\node[above left=2pt] at (1.45,.30) {$z_1$};

\node[marking] at (5.15,.30) {};
\node[above right=2pt] at (5.15,.30) {$z_2$};

\node at (3.3,-1.25) {$C$};

\end{tikzpicture}
\caption{Normalization of a nodal curve.}
\label{fig:nodal-normalization}
\end{figure}
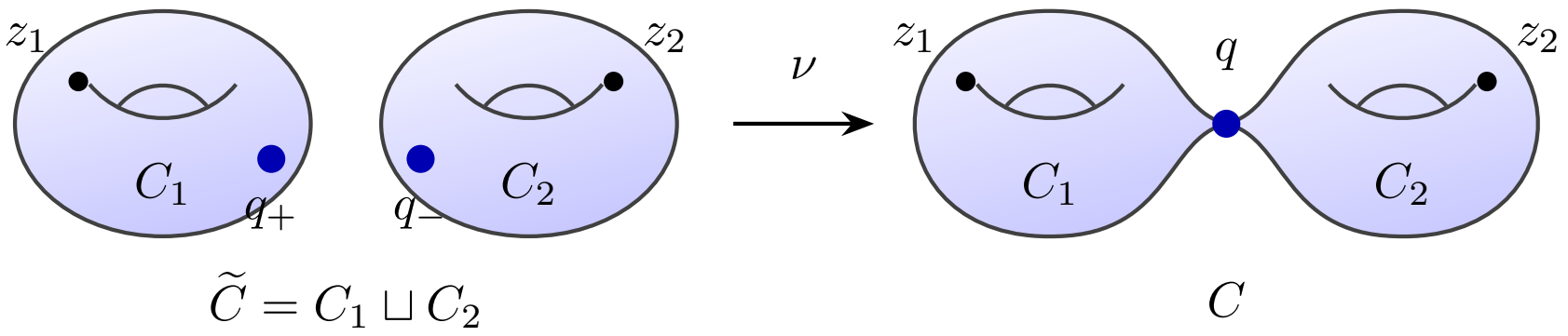

The Deligne--Mumford compactification $\Mbar_{g,n}$ parametrizes
these stable $n$-pointed nodal curves of arithmetic genus $g$.
It is compact, and its smooth-curve locus is $\cM_{g,n}$.
The markings remain distinct and avoid the nodes. The local
orbifold charts of this compactification are described by the
plumbing construction \cite{Knudsen,HK} that we review next.

\begin{figure}[H]
\centering
\begin{tikzpicture}[
  line cap=round,
  line join=round,
  every node/.style={font=\small},
  vertex/.style={
    circle,draw=black!80,thick,
    fill=blue!12,
    minimum size=11mm,
    inner sep=2pt
  },
  edge/.style={thick},
  leg/.style={thick}
]
  \node[vertex] (v1) at (0,0) {$v_1$};
  \node[vertex] (v2) at (4,0) {$v_2$};

  \draw[edge]
    (v1.east)--node[above=5pt] {$e_1$}(v2.west);

  \draw[edge]
    (v1.125)
    .. controls (-1.2,2.1) and (1.2,2.1) ..
    (v1.55);
  \node at (0,1.8) {$e_2$};

  \draw[leg] (v1.west)--(-1.7,0)
    node[left=3pt] {$z_1$};

  \draw[leg] (v1.235)--(-1.2,-1.3)
    node[below left=2pt] {$z_2$};

  \draw[leg] (v2.east)--(5.7,0)
    node[right=3pt] {$z_3$};

  \node[below right=4pt] at (v1.south)
    {$g_{v_1}$};
  \node[below=5pt] at (v2.south)
    {$g_{v_2}$};

  \node at (2,-1.9) {$H$};
\end{tikzpicture}
\caption{The dual graph $H$ of a nodal curve.}
\label{fig:dual-graph}
\end{figure}
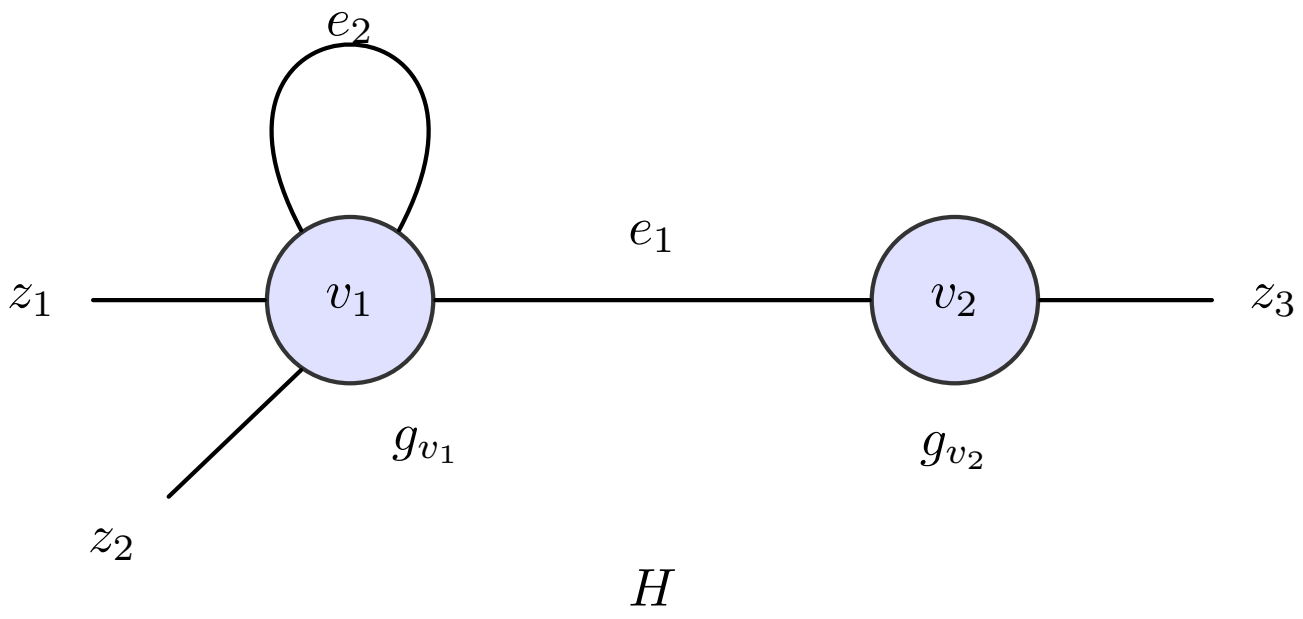

Let $(C_0;z_1,\ldots,z_n)$ be a stable nodal curve of genus $g$. Its normalization is a disjoint union
\[
  \widetilde C_0=\coprod_{v\in V}C_v.
\]
Recall the notion of its dual graph $H$, which has one vertex $v$ for each component $C_v$
and one edge $e$ for each node of $C_0$. The original markings
are recorded as labeled legs. A node on a single component gives
a loop edge. See Figure \ref{fig:dual-graph} for an illustration. 

Write $E$ for the set of edges and $g_v$ for the
genus of $C_v$. Since $C_0$ is connected,
\[
  g=\sum_{v\in V}g_v+b_1(H),
  \qquad \text{where}\quad 
  b_1(H)=|E|-|V|+1.
\]
The number $n_v$ of  special points (original markings and the
preimages of the nodes) satisfies 
\[
  2g_v-2+n_v>0
  \qquad\text{for every }v.
\]
In particular, each pointed component has only finitely many
automorphisms.

Choose an ordering of the two branches at every node $e$, and
denote their preimages in the normalization by
$q_{e,+}$ and $q_{e,-}$. These points may lie on the same
component. Choose holomorphic coordinates $w_{e,\pm}$ centered
at them:
\[
  w_{e,\pm}(q_{e,\pm})=0.
\]
We choose them pairwise disjoint and
disjoint from the original markings.

The local deformation of the nodal curve $C_0$ contains two directions. The first direction keeps the nodes and varies the complex structures of the components together
with all their special points. For each $v$, choose a local universal
deformation of the smooth pointed curve $C_v$, before taking
the quotient by its finite automorphism group. Its base has
complex dimension $3g_v-3+n_v$. Let $s$ denote collectively
the parameters of these component deformations, with $s=0$
corresponding to the original normalization. Their total dimension is
\[
  \sum_{v\in V}(3g_v-3+n_v)=3g-3+n-|E|.
\]
The special points extend as disjoint holomorphic sections of
these families. After shrinking the parameter neighborhood,
the coordinates $w_{e,\pm}$ can also be chosen holomorphically
along the node sections. Thus, on every nearby component
$C_v(s)$, they are local coordinates centered at the
corresponding special points.

Choose a fixed radius $0<r<1$ small enough that all disks
\[
  \{|w_{e,\pm}|<r\}
\]
are defined and pairwise disjoint throughout the family. We
choose the coordinates on slightly larger disks as well, so
that there is room for the gluing construction near
$|w_{e,\pm}|=r$. Removing these disks from $C_v(s)$ gives a
compact surface with boundary,
\[
  M_v(s)
  =
  C_v(s)\setminus
  \bigcup_{q_{e,\pm}\in C_v(s)}
  \{|w_{e,\pm}|<r\}.
\]
We call $M_v(s)$ the \emph{core} of the component. Each node
branch determines one boundary circle.

The second deformation direction  concerns the smoothing of nodes.
For every edge $e$, introduce a complex parameter $q_e$ with
$|q_e|<r^2$. The local smoothing of the node is the family
\[
  w_{e,+}w_{e,-}=q_e.
\]
When $q_e=0$, this is the union of the two coordinate axes,
meeting in an ordinary double point. It is
smooth when $q_e\ne0$. The part of the smoothing inside the two
coordinate disks is
\[
  \left\{
    (w_{e,+},w_{e,-}):
    w_{e,+}w_{e,-}=q_e,\quad
    |w_{e,+}|<r,\quad |w_{e,-}|<r
  \right\}.
\]
For $q_e\ne0$, projection to either coordinate identifies this
region with an annulus:
\[
  \frac{|q_e|}{r}<|w_{e,+}|<r,
  \qquad\text{or equivalently}\qquad
  \frac{|q_e|}{r}<|w_{e,-}|<r.
\]
These are two descriptions of the same annulus, related by
$w_{e,+}w_{e,-}=q_e$. This annulus is the
\emph{plumbing neck} associated with $e$.

\begin{figure}[H]
\centering
\begin{tikzpicture}[
  >=Stealth,
  every node/.style={font=\small},
  outer/.style={thick,blue!70!black},
  inner/.style={thick,orange!85!black},
  middle/.style={densely dashed,black!55}
]
  \def\R{1.4}
  \def\rho{.5}
  \def\midradius{.84}

  \foreach \x/\sgn in {-3/+,3/-}{
    \begin{scope}[shift={(\x,0)}]
      \fill[blue!10,even odd rule]
        (0,0) circle (\R)
        (0,0) circle (\rho);

      \draw[outer] (0,0) circle (\R);
      \draw[inner] (0,0) circle (\rho);
      \draw[middle] (0,0) circle (\midradius);

      \fill (0,0) circle (1.2pt);
      \node[below=2pt] at (0,0) {$0$};

      \draw[black!55] (0,0)--(135:\rho)
        node[pos=1, left=-2pt]
        {$\dfrac{|q_e|}{r}$};

      \draw[black!55] (0,0)--(25:\R)
        node[pos=.78,above right=5pt] {$r$};

      \node[above=7pt] at (0,\R)
        {$w_{e,\sgn}$-plane};

      \node[below=9pt] at (0,-\R)
        {$\displaystyle
          \frac{|q_e|}{r}<|w_{e,\sgn}|<r$};
    \end{scope}
  }

  \draw[<->,thick] (-1.35,0)--(1.35,0)
    node[midway,above=7pt]
      {$w_{e,-}=\dfrac{q_e}{w_{e,+}}$}
    node[midway,below=7pt]
      {same neck};

\end{tikzpicture}
\caption{Two coordinate descriptions of the plumbing neck
$w_{e,+}w_{e,-}=q_e$, where $0<|q_e|<r^2$.}
\label{fig:plumbing-annuli}
\end{figure}
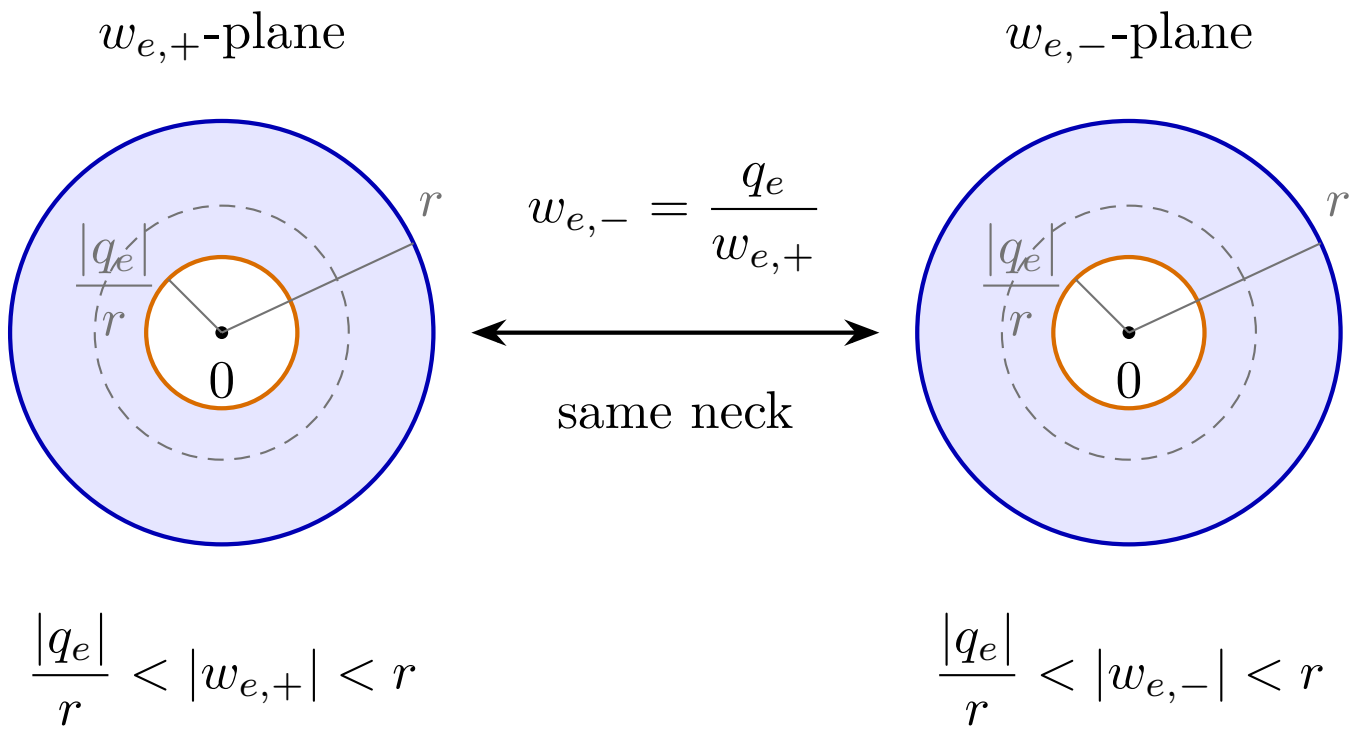

Performing this construction simultaneously at all nodes and
attaching the resulting necks to the cores produces a family
of stable curves, denoted by $C(q,s)$, where
$q=(q_e)_{e\in E}$. The original markings remain on the cores.
At $q=0$, the family retains all the original nodes while
allowing the normalized components to vary with $s$.
If every $q_e$ is nonzero, the resulting curve is smooth.
More generally, the nodes that remain are precisely those
with $q_e=0$.

After sufficiently shrinking, the
parameters $(q,s)$ form a local universal deformation chart
around the stable pointed curve $C_0$. The base is a complex
polydisk of dimension
\[
  |E|+\sum_{v\in V}(3g_v-3+n_v)=3g-3+n.
\]
On this chart, the boundary of the Deligne--Mumford
compactification is the normal-crossings divisor
\[
  \bigcup_{e\in E}\{q_e=0\}.
\]
Thus each $q_e$ is a coordinate transverse to the
boundary branch corresponding to the node $e$, whereas $s$
parametrizes deformations within the nodal stratum.

Strictly speaking, this polydisk is a chart for the moduli
stack. A neighborhood in the coarse moduli space is locally
its quotient by the finite automorphism group of the pointed
curve $C_0$. Such automorphisms may permute components, nodes,
and node branches.  The plumbing parameters depend on the chosen branch
coordinates. For example, rescaling
$w_{e,+}$ and $w_{e,-}$ by nonzero constants $a$ and $b$
replaces $q_e$ by $abq_e$. More generally, two local defining
functions for the same labeled boundary branch differ by a
nowhere-vanishing holomorphic factor. The locus
$q_e=0$ is therefore intrinsic, although the numerical value
of $q_e$ is not.

For $q_e\ne0$, write
\[
  w_{e,+}=r e^{-x+i\theta},
  \qquad
  0<x<\ell_e,
  \qquad
  \theta\in\mathbb R/2\pi\mathbb Z,
\]
where
\[
  \ell_e=\log\frac{r^2}{|q_e|}>0.
\]
The plumbing equation then gives
\[
  w_{e,-}
  =
  r e^{-(\ell_e-x)+i(\arg q_e-\theta)}.
\]
Consequently, the neck is conformally a cylinder of length
$\ell_e$ and circumference $2\pi$. Its end $x=0$ attaches
to the circle $|w_{e,+}|=r$, and its end $x=\ell_e$
attaches to $|w_{e,-}|=r$. The angular coordinates on the
two branches satisfy
\[
  \arg w_{e,-}=\arg q_e-\arg w_{e,+}
  \pmod{2\pi}.
\]
Thus $|q_e|$ controls the length of the neck, while
$\arg q_e$ specifies its relative angle twist.

\begin{figure}[H]
\centering
\begin{tikzpicture}[
  >=Stealth,
  line cap=round,
  every node/.style={font=\small}
]
  \def\L{6}
  \def\R{.9}
  \def\a{.32}

  \path[top color=blue!5,bottom color=blue!22]
    (0,\R)--(\L,\R)
    arc[start angle=90,end angle=-90,
        x radius=\a,y radius=\R]
    --(0,-\R)
    arc[start angle=270,end angle=90,
        x radius=\a,y radius=\R]
    --cycle;

  \draw[thick] (0,\R)--(\L,\R);
  \draw[thick] (0,-\R)--(\L,-\R);

  \foreach \s in {0,\L}{
    \draw[thick]
      (\s,\R)
      arc[start angle=90,end angle=270,
          x radius=\a,y radius=\R];
    \draw[thick,densely dashed,black!50]
      (\s,-\R)
      arc[start angle=270,end angle=450,
          x radius=\a,y radius=\R];
  }

  \draw[densely dashed,blue!60!black]
    (3,0) ellipse (\a cm and \R cm);

  \draw[->,thick] (1.1,-.15)--(4.9,-.15)
    node[midway,above=4pt] {$x$};

  \draw[->,thick,blue!70!black]
    ({1.45+\a*cos(110)},{\R*sin(110)})
    arc[start angle=110,end angle=245,
        x radius=\a,y radius=\R];
  \node[blue!70!black,left=4pt] at (1.12,.15)
    {$\theta$};

  \node[align=center,above=7pt] at (0,\R)
    {$w_{e,+}=r e^{-x+i\theta}$};
    
      \node[align=center,below] at (0,-\R)
    {$x=0$};

  \node[align=center,above=7pt] at (\L,\R)
    {$w_{e,-}
      =r e^{-(\ell_e-x)+i(\arg q_e-\theta)}$};
      
            \node[align=center,below] at (\L,-\R)
    {$x=\ell_e$};

  \draw[thin] (0,-1.55)--(0,-1.95);
  \draw[thin] (\L,-1.55)--(\L,-1.95);
  \draw[<->] (0,-1.8)--(\L,-1.8)
    node[midway,fill=white,inner sep=3pt]
    {$\displaystyle \ell_e=\log\frac{r^2}{|q_e|}$};

\end{tikzpicture}
\caption{Cylindrical coordinates on the plumbing neck.}
\label{fig:plumbing-cylinder}
\end{figure}
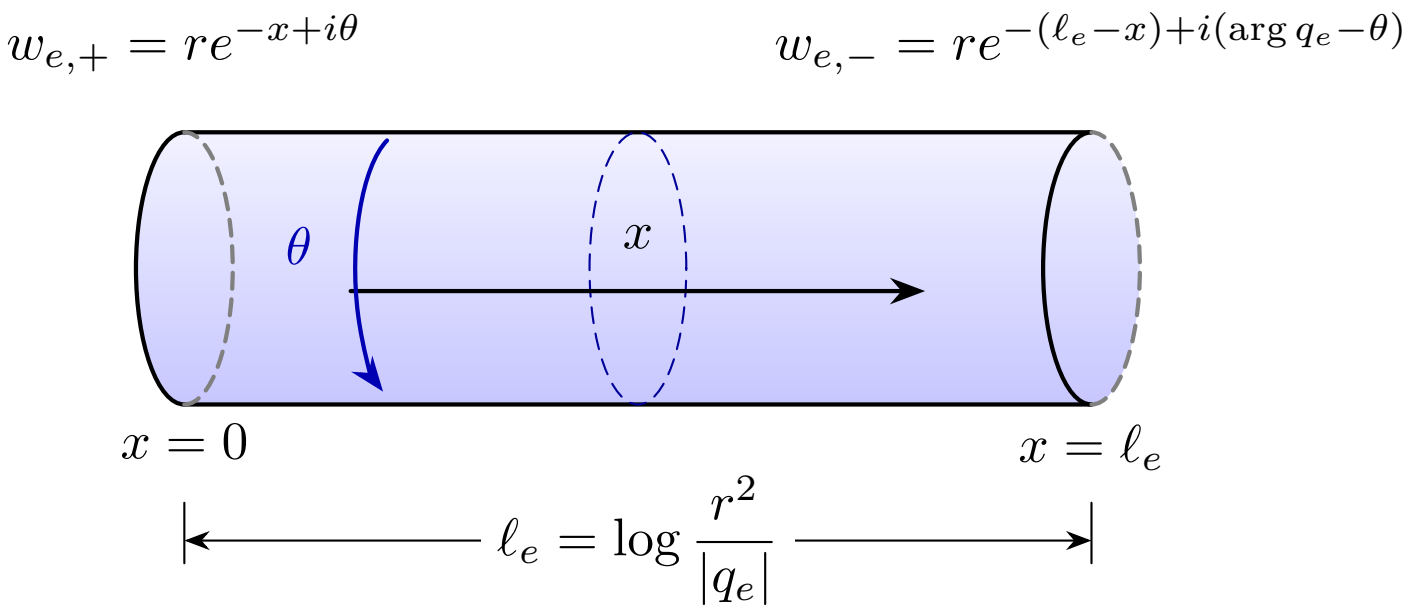

As $q_e\to0$, the cylinder becomes infinitely long. Its middle
circle is given by
\[
  x=\frac{\ell_e}{2},
  \qquad
  |w_{e,+}|=|w_{e,-}|=\sqrt{|q_e|}.
\]
Both coordinates $(w_{e,+},  w_{e,-})$ on the middle
circle tend uniformly to zero as $q_e\to0$,
so the entire circle collapses to the node $(0,0)$ of
the central fiber $w_{e,+}w_{e,-}=0$.

\begin{figure}[H]
\centering
\begin{tikzpicture}[
  scale=.9,
  >=Stealth,
  line cap=round,
  line join=round,
  every node/.style={font=\small}
]
  \path[
    draw=black!80,
    thick,
    top color=blue!5,
    bottom color=blue!22
  ]
    (-2,.42)
    .. controls (-2.65,.42) and (-2.65,1.30) .. (-4,1.30)
    .. controls (-6,1.30) and (-6,-1.30) .. (-4,-1.30)
    .. controls (-2.65,-1.30) and (-2.65,-.42) .. (-2,-.42)
    --(2,-.42)
    .. controls (2.65,-.42) and (2.65,-1.30) .. (4,-1.30)
    .. controls (6,-1.30) and (6,1.30) .. (4,1.30)
    .. controls (2.65,1.30) and (2.65,.42) .. (2,.42)
    --cycle;

  \foreach \x in {-4,4}{
    \begin{scope}[shift={(\x,.35)}]
      \draw[thick]
        (-.65,.10)
        .. controls (-.325,-.30) and (.325,-.30) ..
        (.65,.10);
      \draw[thick]
        (-.39,-.092)
        .. controls (-.19,.15) and (.19,.15) ..
        (.39,-.092);
    \end{scope}
  }

  \draw[densely dashed,blue!65!black,thick]
    (-2,0) ellipse (.16 and .42);
  \draw[densely dashed,blue!65!black,thick]
    (2,0) ellipse (.16 and .42);

  \draw[blue!45!black,thin]
    (0,.42)
    arc[start angle=90,end angle=270,
        x radius=.16,y radius=.42];
  \draw[blue!45!black,thin,densely dotted]
    (0,-.42)
    arc[start angle=270,end angle=450,
        x radius=.16,y radius=.42];

  \node at (-4,-.55) {$C_{v_+}$};
  \node at (4,-.55) {$C_{v_-}$};

  \fill (-4.85,.15) circle (1.6pt)
    node[above left=2pt] {$z_i$};
  \fill (4.85,.15) circle (1.6pt)
    node[above right=2pt] {$z_j$};

  \node[above=15pt] at (0,.42) {$w_{e,+}w_{e,-}=q_e$};
  \node[above] at (-2,.42)
    {$|w_{e,+}|=r$};
  \node[above] at (2,.42)
    {$|w_{e,-}|=r$};

  \draw[thin] (-2,-.58)--(-2,-1.05);
  \draw[thin] (2,-.58)--(2,-1.05);
  \draw[<->] (-2,-1.28)--(2,-1.28)
    node[midway,fill=white,inner sep=3pt]
    {$\ell_e=\log\frac{r^2}{|q_e|}$};

\end{tikzpicture}
\caption{A plumbing neck connecting two components of the
normalization.}
\label{fig:long-plumbing-neck}
\end{figure}
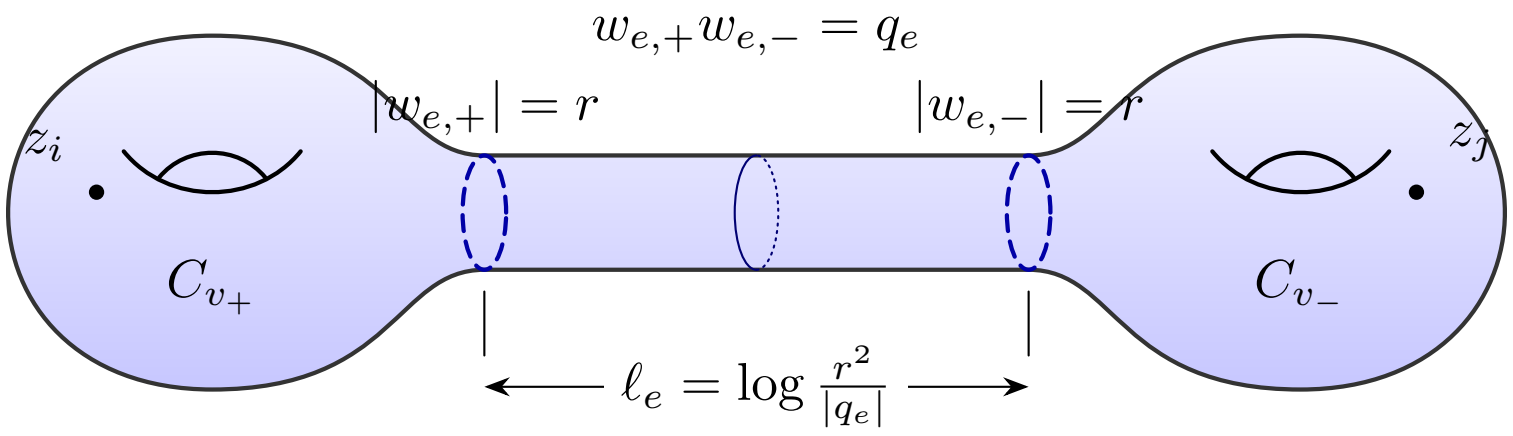

The cylindrical coordinates provide a convenient conformal
metric on each plumbing neck
\[
  \frac{|dw_{e,+}|^2}{|w_{e,+}|^2}
  =
  dx^2+d\theta^2
\]
which is the standard product metric on
$(0,\ell_e)\times\mathbb R/2\pi\mathbb Z$.
It is well-defined independently of which branch coordinate
we use:
\[
  \frac{dw_{e,-}}{w_{e,-}}
  =
  -\frac{dw_{e,+}}{w_{e,+}},
  \qquad
  \frac{|dw_{e,-}|^2}{|w_{e,-}|^2}
  =
  \frac{|dw_{e,+}|^2}{|w_{e,+}|^2}.
\]
As $q_e\to0$, the cylindrical length $\ell_e$ tends to
infinity. On the normalization of the nodal fiber, the metric
$|dw|^2/|w|^2$ describes an infinite cylindrical end near each
deleted node branch. 

In this metric, every circular cross-section $x=\mathrm{constant}$
has circumference $2\pi$, and the distance between the two
ends is $\ell_e$. The positive area measure is
\[
  dA=dx\,d\theta.
\]

For an $\mathbb R^N$-valued function $u$ on the neck,
\[
  |du|^2
  =
  |\partial_xu|^2+|\partial_\theta u|^2.
\]
Thus its Dirichlet energy, with our normalization, is
\[
  \frac{1}{4\pi}
  \int_0^{\ell_e}\int_0^{2\pi}
  \left(
    |\partial_xu|^2+|\partial_\theta u|^2
  \right)\,d\theta\,dx,
\]
and the harmonic equation takes the elementary form (there are no sources inside the neck)
\[
  \partial_x^2u+\partial_\theta^2u=0.
\]

The cylindrical metric also makes the boundary flux explicit.
Regarding the neck as a cylinder with boundary, its outward
unit normals are
\[
  \nu=-\partial_x\quad\text{at }x=0,
  \qquad
  \nu=\partial_x\quad\text{at }x=\ell_e.
\]
Since boundary arclength is $d\sigma=d\theta$, the outward flux densities are
\[
  -\partial_xu(0,\theta)\,d\theta,
  \qquad
  \partial_xu(\ell_e,\theta)\,d\theta.
\]
At each attaching circle, the outward normal of the adjacent
core points in the opposite direction. Hence the outward
fluxes of the core and the cylinder cancel for a potential
that is smooth across their common boundary.

\subsubsection{Edge currents}\label{sec:Edge-currents}

Fix source vectors $P=(\pp_1,\ldots,\pp_n), \pp_i \in\mathbb R^N$, at the
original markings, subject to the neutrality condition. For each vertex $v$ of the dual
graph $H$, let
\[
  P_v=\sum_{z_i\in C_v}\pp_i
\]
be the total original source on the component $C_v$, and
write $P_H=(P_v)_{v\in V}$. Although the sources are globally
neutral, the individual vectors $P_v$ need not vanish.

Choose an orientation of every edge $e\in E$, with tail
$v_+(e)$ and head $v_-(e)$. We label the corresponding node
branches so that
\[
  q_{e,+}\in C_{v_+(e)},
  \qquad
  q_{e,-}\in C_{v_-(e)}.
\]
For a loop edge, both branches lie on the same component. Define the incidence matrix
\[
  \mathsf B:\mathbb R^E\longrightarrow\mathbb R^V,
  \qquad
  \mathsf B_{ve}
  =\delta_{vv_+(e)}-\delta_{vv_-(e)}.
\]
Thus a non-loop column has $+1$ at the tail and $-1$ at
the head, while a loop column is zero. We use the same
notation for its componentwise action on
$(\mathbb R^N)^E$.

Assign to each oriented edge a vector $\jj_e\in\mathbb R^N$,
called its \emph{edge current}, and write
$\jj=(\jj_e)_{e\in E}$. We will insert the new source vector $\jj_e$ to the marked point $q_{e,-}$ in the head component $C_{v_-(e)}$, and insert $-\jj_e$ to the marked point $q_{e,+}$ in the tail component  $C_{v_+(e)}$.

\begin{figure}[H]
\centering
\begin{tikzpicture}[
  scale=.85,
  >=Stealth,
  line cap=round,
  line join=round,
  every node/.style={font=\small},
  surface/.style={
    draw=black!75,thick,
    top color=blue!5,bottom color=blue!20
  },
  source/.style={
    circle,fill=red!75!black,inner sep=2pt
  }
]
  \path[surface]
    (-1.5,.38)
    .. controls (-2.1,.38) and (-2,1.15) .. (-3.3,1.15)
    .. controls (-5,1.15) and (-5,-1.15) .. (-3.3,-1.15)
    .. controls (-2,-1.15) and (-2.1,-.38) .. (-1.5,-.38)
    --(1.5,-.38)
    .. controls (2.1,-.38) and (2,-1.15) .. (3.3,-1.15)
    .. controls (5,-1.15) and (5,1.15) .. (3.3,1.15)
    .. controls (2,1.15) and (2.1,.38) .. (1.5,.38)
    --cycle;

  \foreach \x in {-3.3,3.3}{
    \begin{scope}[shift={(\x,.35)}]
      \draw[thick]
        (-.5,.08)
        .. controls (-.25,-.24) and (.25,-.24) ..
        (.5,.08);
      \draw[thick]
        (-.3,-.0736)
        .. controls (-.15,.12) and (.15,.12) ..
        (.3,-.0736);
    \end{scope}
  }

  \node at (-3.3,-.40) {tail core};
  \node at (3.3,-.40) {head core};

  \draw[densely dashed,blue!65!black]
    (-1.5,0) ellipse (.14 and .38);
  \draw[densely dashed,blue!65!black]
    (1.5,0) ellipse (.14 and .38);

  \draw[->,very thick,red!75!black]
    (-1.15,0)--(1.15,0)
    node[midway,above=5pt] {$j_e$};

  \draw[->,thick] (0,-1.25)--(0,-2.15);

  \begin{scope}[shift={(0,-3.65)}]
    \shade[surface] (-3.1,0) ellipse (1.55 and 1.05);
    \shade[surface] (3.1,0) ellipse (1.55 and 1.05);

    \foreach \x in {-3.1,3.1}{
      \begin{scope}[shift={(\x,.35)}]
        \draw[thick]
          (-.5,.08)
          .. controls (-.25,-.24) and (.25,-.24) ..
          (.5,.08);
        \draw[thick]
          (-.3,-.0736)
          .. controls (-.15,.12) and (.15,.12) ..
          (.3,-.0736);
      \end{scope}
    }

    \node at (-3.25,-.48) {$C_{v_+(e)}$};
    \node at (3.25,-.48) {$C_{v_-(e)}$};

    \node[source] at (-2.15,-.05) {};
    \node[above=5pt,red!75!black] at (-2.15,-.05)
      {$-j_e$};
    \node[below=5pt] at (-2.15,-.05)
      {$q_{e,+}$};

    \node[source] at (2.15,-.05) {};
    \node[above=5pt,red!75!black] at (2.15,-.05)
      {$+j_e$};
    \node[below=5pt] at (2.15,-.05)
      {$q_{e,-}$};

    \fill (-4.1,.05) circle (1.5pt)
      node[above=4pt] {$p_i$};
    \fill (4.1,.05) circle (1.5pt)
      node[above=4pt] {$p_j$};

  \end{scope}
\end{tikzpicture}
\caption{An edge current and the induced sources on the
normalization.}
\label{fig:edge-current-sources}
\end{figure}
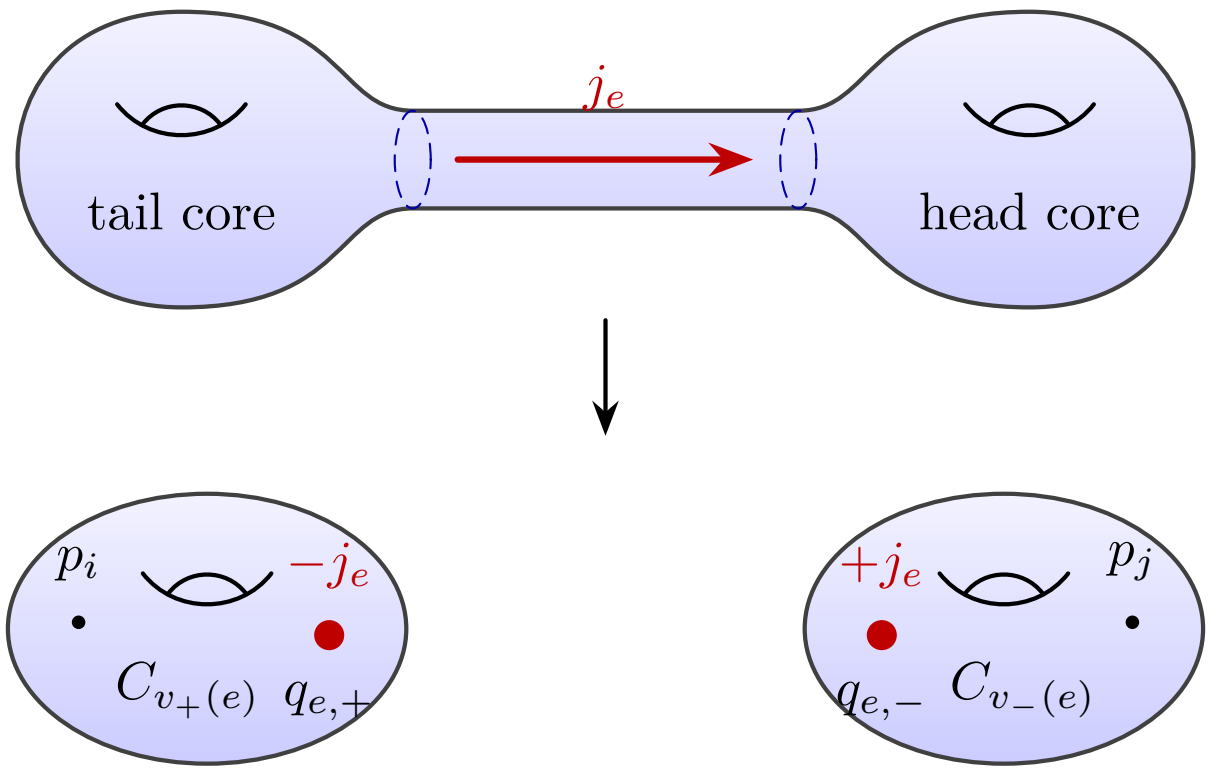

We require neutrality condition on each component $C_v$. Explicitly, 
\[
  \sum_{e:\,v_+(e)=v}\jj_e
  -
  \sum_{e:\,v_-(e)=v}\jj_e
  =P_v.
\]
This can be described in matrix form by 
\begin{equation}
  \mathsf B \jj=P_H,
\end{equation}
Such a choice of $\jj$ will be called an \emph{admissible current}.

Since $H$ is connected, the image of $\mathsf B$ consists
of vertex assignments whose sum is zero. Hence global
neutrality ensures the existence of admissible currents. The space of admissible current is affine, with translation space
\[
  \ker\mathsf B\otimes\mathbb R^N
\]
of dimension $N b_1(H)$. Here \(b_1(H)\) is the first Betti number, counting independent cycles.  These free parameters represent
circulating currents around the graph cycles. In particular, the conservation law determines the currents uniquely when
$H$ is a tree.

\subsubsection{Energy under plumbing}

For an admissible current $\jj$ as above, denote the resulting source data on $C_v$ by
\[
  P'_v(\jj)
  =
  \bigl\{(z_i,\pp_i):z_i\in C_v\bigr\}
  \,\cup\,
  \bigl\{(q_{e,+},-\jj_e):v_+(e)=v\bigr\}
  \,\cup\,
  \bigl\{(q_{e,-},\jj_e):v_-(e)=v\bigr\}.
\]
For a loop, both node sources occur on the same component.
The total source on $C_v$ is zero. So each
component has its own Green potential, determined
up to an additive constant.

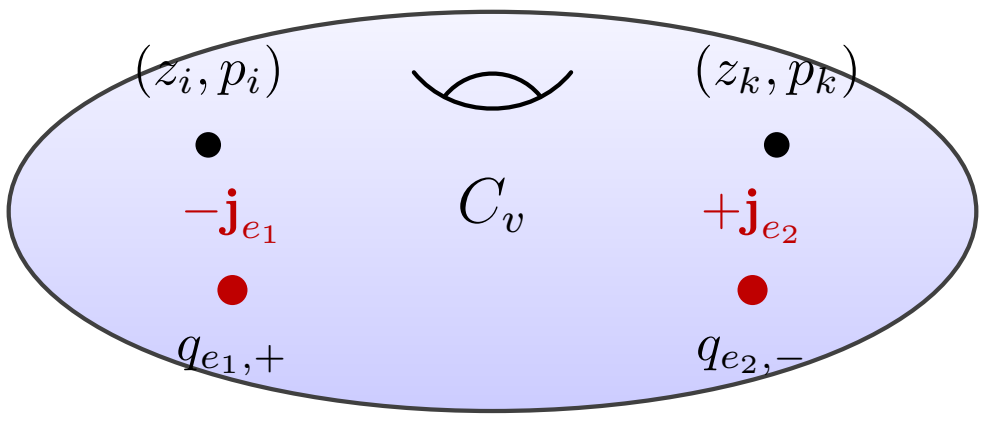
\begin{figure}[H]
\centering
\begin{tikzpicture}[
  line cap=round,
  line join=round,
  every node/.style={font=\small},
  original/.style={
    circle,fill=black,inner sep=1.7pt
  },
  added/.style={
    circle,fill=red!75!black,inner sep=2pt
  },scale=0.8
]
  \shade[
    draw=black!75,thick,
    top color=blue!4,bottom color=blue!20
  ]
    (0,0) ellipse (4 and 1.65);

  \begin{scope}[shift={(0,1.05)}]
    \draw[thick]
      (-.65,.10)
      .. controls (-.325,-.30) and (.325,-.30) ..
      (.65,.10);
    \draw[thick]
      (-.39,-.092)
      .. controls (-.19,.15) and (.19,.15) ..
      (.39,-.092);
  \end{scope}

  \node[font=\large] at (0,.05) {$C_v$};

  \node[original] at (-2.35,.55) {};
  \node[above=5pt] at (-2.35,.55) {$(z_i,p_i)$};

  \node[original] at (2.35,.55) {};
  \node[above=5pt] at (2.35,.55) {$(z_k,p_k)$};

  \node[added] at (-2.15,-.65) {};
  \node[above=5pt,red!75!black] at (-2.15,-.65)
    {$-\jj_{e_1}$};
  \node[below=5pt] at (-2.15,-.65)
    {$q_{e_1,+}$};

  \node[added] at (2.15,-.65) {};
  \node[above=5pt,red!75!black] at (2.15,-.65)
    {$+\jj_{e_2}$};
  \node[below=5pt] at (2.15,-.65)
    {$q_{e_2,-}$};

\end{tikzpicture}
\caption{Augmented source data $P'_v(\jj)$ on a normalized component.}
\label{fig:augmented-source-data}
\end{figure}

Let $F(q,s;P)$ be the regularized Green energy \eqref{eq:renenergy} on the smooth
plumbed curve $C(q,s)$ . Here we specify its dependence on the local plumbing coordinate $(q,s)$. For  smooth
plumbed curve, we have $q_e\neq 0$ for every $e$. For each normalized component $C_v(s)$, write
\[
  F_v(s;P'_v(\jj))
\]
for the same regularized energy with the augmented source
data $P'_v(\jj)$. At the original markings we use the prescribed
cotangent metrics. At each node branch we use the metric
for which the chosen coordinate cotangent vector has unit
norm:
\begin{equation}\label{eg:unit-cotangent-node}
  \bigl\|dw_{e,\pm}|_{q_{e,\pm}}\bigr\|=1.
\end{equation}
This convention fixes the finite part of the component
energy and is needed for the boundary identity below. Denote
\[
  T_e=-\log|q_e|,
  \qquad
  \ell_e=T_e+2\log r.
\]

\begin{proposition}\label{prop:plumbenergy}
There is a quadratic form $\mathscr A(q,s;P,\jj)$ in the sources and
edge currents, defined on $\sfB \jj=P_H$, such that, whenever all $q_e\ne0$,
\begin{equation}\label{eq:plumbenergy}
 -F(q,s;P)=\min_{\sfB \jj=P_H}
 \left\{\frac12\sum_e T_e|\jj_e|^2+\mathscr A(q,s;P,\jj)\right\}.
\end{equation}
The coefficients of $\mathscr A$ extend smoothly in $(q,s)$ across every $q_e=0$. With \eqref{eg:unit-cotangent-node}  at the node branches and the given
metrics at the original markings, its value on the nodal stratum is
\begin{equation}\label{eq:nodalA}
 \mathscr A(0,s;P,\jj)=-\sum_v F_v(s;P'_v(\jj)).
\end{equation}
\end{proposition}

Formula \eqref{eq:plumbenergy} replaces
the infinite-dimensional current minimization on the
surface by a finite-dimensional minimization over admissible edge
currents. Reversing the
orientation of an edge replaces $\jj_e$ by $-\jj_e$ and
interchanges its two branch labels, leaving the formula
unchanged. 

\begin{remark}Related asymptotic formulas for Archimedean height pairings
on degenerating Riemann surfaces have been obtained in
\cite{ABBF,AN}. For our purpose, we need the exact
variational formula \eqref{eq:plumbenergy}, together with
the smooth dependence of the quadratic remainder on the
plumbing parameters for every admissible current.

\end{remark}

The rest of this subsection is devoted to the proof of Proposition \ref{prop:plumbenergy}. The basic idea is to cut the surface into cores and cylindrical
necks and minimize the energy in stages. The total flux through
each neck is encoded by its edge current $\jj_e$. The proof consists of four steps.
\begin{enumerate}
  \item \emph{Variational description and core energies.}
  We show that the Green current minimizes the regularized
  Dirichlet energy among currents with the prescribed sources.
  On each core, the analogous problem with prescribed boundary
  flux is solved by the Neumann problem. Its minimum energy is
  a quadratic function of the sources and boundary fluxes,
  with coefficients depending smoothly on the core parameters.

  \item \emph{Cutting and the cylinder calculation.}
  Currents on adjacent pieces glue when their outward boundary
  fluxes cancel. This expresses the global minimum exactly in
  terms of the core and cylinder energies. On each cylinder,
  Fourier decomposition separates the constant angular mode,
  whose energy is $\frac12\ell_e|\jj_e|^2$, from the nonconstant
  modes. An explicit calculation shows that the latter give
  a uniformly coercive quadratic form whose coefficients
  extend smoothly to $q_e=0$.

  \item \emph{Eliminating the nonconstant modes.}
  For fixed admissible edge currents, we minimize the sum of
  the core and cylinder energies over the zero-average
  boundary fluxes. Uniform coercivity allows us to complete
  the square, and the resulting minimum depends smoothly on
  the plumbing parameters. Using
  $\ell_e=T_e+2\log r$, we obtain
  \[
    -F
    =
    \min_{\mathsf B \jj=P_H}
    \left\{
      \frac12\sum_e T_e|\jj_e|^2
      +\mathscr A(q,s;P,\jj)
    \right\}.
  \]

  \item \emph{Identifying the nodal value.}
  At $q=0$, the nonconstant response of each neck splits into
  two independent disk responses. Capping the cores with
  these disks, with sources $-\jj_e$ and $+\jj_e$ at the two node
  branches, recovers the compact normalized components.
  Their minimum energies give
  \[
    \mathscr A(0,s;P,\jj)
    =-\sum_v F_v(s;P'_v(\jj)).
  \]
\end{enumerate}
We now explain each step in details. 

\paragraph{Step 1. Variational description and core energies.}
We first study the energy on a single core with prescribed
sources and boundary flux. The essential point is that the
Green current minimizes the energy among all currents with
these data. The dependence of this minimum on the boundary
flux is described by the Neumann--Dirichlet operator.

\medskip

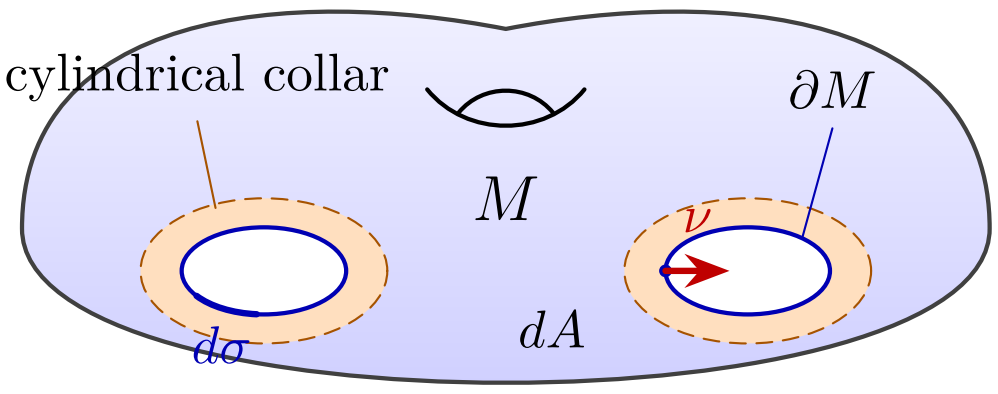
\begin{figure}[H]
\centering
\begin{tikzpicture}[
  >=Stealth,
  line cap=round,
  line join=round,
  every node/.style={font=\small},scale=0.8
]
  \path[
    draw=black!75,thick,
    top color=blue!5,bottom color=blue!20
  ]
    (-4,0)
    .. controls (-4,1.8) and (-1.8,2) .. (0,1.65)
    .. controls (1.8,2) and (4,1.8) .. (4,0)
    .. controls (4,-1.7) and (-4,-1.7) .. (-4,0)
    --cycle;

  \begin{scope}[shift={(0,1.05)}]
    \draw[thick]
      (-.65,.10)
      .. controls (-.325,-.30) and (.325,-.30) ..
      (.65,.10);
    \draw[thick]
      (-.39,-.092)
      .. controls (-.19,.15) and (.19,.15) ..
      (.39,-.092);
  \end{scope}

  \node[font=\large] at (0,.25) {$M$};

  \foreach \x in {-2,2}{
    \begin{scope}[shift={(\x,-.35)}]
      \fill[orange!25]
        (0,0) ellipse (1.02 and .60);
      \draw[orange!65!black,densely dashed]
        (0,0) ellipse (1.02 and .60);

      \fill[white] (0,0) ellipse (.68 and .36);
      \draw[thick,blue!70!black]
        (0,0) ellipse (.68 and .36);
    \end{scope}
  }

  \fill[blue!70!black] (1.32,-.35) circle (1.5pt);
  \draw[->,very thick,red!75!black]
    (1.32,-.35)--(1.85,-.35)
    node[midway,above=3pt] {$\nu$};

  \draw[very thick,blue!70!black]
    ({-2+.68*cos(215)},{-.35+.36*sin(215)})
    arc[start angle=215,end angle=265,
        x radius=.68,y radius=.36];
  \node[blue!70!black] at (-2.35,-.96) {$d\sigma$};

  \node (collar) at (-2.55,1.25) {cylindrical collar};
  \draw[thin,orange!65!black]
    (collar.south)--(-2.4,.17);

  \node (boundary) at (2.7,1.15) {$\partial M$};
  \draw[thin,blue!70!black]
    (boundary.south)--(2.45,-.08);

  \node[right=3pt] at (-.2,-.83) {$dA$};

\end{tikzpicture}
\caption{A core $M$ with boundary circles.}
\label{fig:core-boundary-metric}
\end{figure}

Let $M$ be a compact connected Riemann surface with smooth,
nonempty boundary. Choose a smooth conformal metric, agreeing
with the cylindrical metric $|dw|^2/|w|^2$ in a collar of every
boundary circle. Write $dA$ for its area form, $d\sigma$ for boundary
arclength, and $\nu$ for the outward unit normal.
Throughout this step, $d$ denotes differentiation along $M$.

We parametrize a collar in a neighborhood of a boundary circle by
\[
  (t,\theta)\in[0,\varepsilon)\times
  \mathbb R/2\pi\mathbb Z,
\]
where $t=0$ is the boundary and increasing $t$ moves into
the core $M$. We call $t$ the inward collar coordinate.
The metric on this neighborhood is $dt^2+d\theta^2$. For a core boundary given by $|w|=r$, with the core on
the side $|w|\ge r$, we take
\[
  t=\log\frac{|w|}{r},
  \qquad \theta=\arg w.
\]

For a potential function $u$, its current is the one-form
\[
  J=*du.
\]
With the induced boundary orientation, its boundary
restriction is the outward flux density:
\[
 g= J|_{\partial M}=\partial_\nu u\,d\sigma.
\]
Its pairing with a smooth boundary function $\varphi$ is
\[
  \langle g,\varphi\rangle
  =
  \int_{\partial M}
       \varphi\cdot\partial_\nu u\,d\sigma.
\]

We allow boundary values in $H^{1/2}(\partial M)$ and
boundary fluxes in its dual $H^{-1/2}(\partial M)$.
Here $H^1(M)$ consists of functions whose values and first
weak derivatives are square-integrable. On a boundary
circle, the fractional Sobolev norms can be described by
Fourier series:
\[
  f(\theta)=\sum_{n\in\mathbb Z}f_n e^{in\theta},
  \qquad
  \|f\|_{H^{\pm1/2}}^2
  =
  2\pi\sum_{n\in\mathbb Z}
       (1+n^2)^{\pm1/2}|f_n|^2.
\]
For several boundary circles, we sum the squared norms.

The trace map
\[
  \operatorname{Tr}:H^1(M)\longrightarrow H^{1/2}(\partial M)
\]
is bounded and has a bounded right inverse.  The trace estimate is standard and follows from
the corresponding one-dimensional estimate for each
Fourier coefficient. A bounded right inverse can
be seen in a product collar by extending a boundary Fourier
coefficient $f_n$ as
\[
  \chi(t)e^{-\sqrt{1+n^2}\,t}f_n,
\]
where $t\geq0$ is the inward collar coordinate and $\chi$
is a fixed cutoff equal to one near $t=0$. The squared
$H^1$ norm of this extension is bounded by
$C\sqrt{1+n^2}|f_n|^2$. 

Poincar\'e's inequality also gives
\[
  \|v\|_{H^1(M)}\leq C\|dv\|_{L^2(M)}
  \qquad\text{when }\int_M v\,dA=0.
\]

We will also need the boundary flux of a current that is
not necessarily the derivative of a potential. Let \(\Lambda^1\) denote the bundle of real differential \(1\)-forms. If $K\in L^2(M;\Lambda^1\otimes\mathbb R^N)$ and
$dK\in L^2$, its weak boundary trace is defined by
\begin{equation}\label{eg:weak-trace}
  \langle\operatorname{Tr}K,\varphi\rangle
  =
  \int_M d\Phi\wedge K+\int_M\Phi\cdot dK,
  \qquad
  \operatorname{Tr}\Phi=\varphi.
\end{equation}
This does not depend on the extension $\Phi$ since the
difference of two extensions belongs to $H^1_0(M)$,
and the distributional definition of $dK$ makes the
corresponding difference vanish. The bounded right
inverse of the trace map gives
\begin{equation}\label{eq:weak-tr-estimate}
  \|\operatorname{Tr}K\|_{H^{-1/2}(\partial M)}
  \leq
  C\bigl(\|K\|_{L^2(M)}+\|dK\|_{L^2(M)}\bigr).
\end{equation}

\medskip

Let $z_i$ be the original marked points lying in $M$, with
source vectors $\pp_i\in\mathbb R^N$, and prescribe an outward
boundary flux
\[
  g\in H^{-1/2}(\partial M;\mathbb R^N).
\]
We seek a potential satisfying
\begin{equation}\label{eq:Neumann-boundary-problem}
  d*du=2\pi\sum_i \pp_i\delta_{z_i},
  \qquad
  \operatorname{Tr}(*du)=g,
\end{equation}
where the boundary condition is understood in the weak
trace sense \eqref{eg:weak-trace}, after multiplying
$*du$ by a smooth cutoff equal to one near $\partial M$
and vanishing near the marked points. The necessary compatibility condition is
\begin{equation}\label{eq:core-flux-compatibility}
  \langle g,1\rangle=2\pi\sum_i \pp_i,
\end{equation}
with $\langle g,1\rangle$ interpreted componentwise as the
total boundary flux. 

To construct the solution, choose disjoint coordinate disks
around the marked points, with coordinates $w_i$ centered
at $z_i$. Choose radial cutoffs $\chi_i$ supported in these
disks and equal to one near their centers, and put
\begin{equation}
  U_P=\sum_i \pp_i\chi_i\log|w_i|.
\end{equation}
This function vanishes near $\partial M$ and satisfies
\[
  d*dU_P
  =
  2\pi\sum_i \pp_i\delta_{z_i}+f_P\,dA,
  \qquad
  \int_M f_P\,dA=-2\pi\sum_i \pp_i,
\]
where $f_P$ is smooth and supported away from the marked
points and the boundary. 

We seek $v\in H^1(M;\mathbb R^N)$ satisfying
$d*dv=-f_P\,dA$ with prescribed weak outward flux
$g\in H^{-1/2}(\partial M;\mathbb R^N)$.
By this we mean that
\begin{equation}\label{eq:core-weak-neumann}
  \int_M\langle dv,d\zeta\rangle\,dA
  =
  \langle g,\operatorname{Tr}\zeta\rangle
  +\int_M f_P\cdot\zeta\,dA,
  \qquad
  \zeta\in H^1(M;\mathbb R^N).
\end{equation}
The right-hand side annihilates constants precisely when
\eqref{eq:core-flux-compatibility} holds. To remove the additive ambiguity, we work on the closed
Hilbert subspace
\[
  \mathcal H
  =
  \left\{
    v\in H^1(M;\mathbb R^N):
    \int_M v\,dA=0
  \right\}.
\]
The right-hand side of \eqref{eq:core-weak-neumann} is a
bounded linear functional
\[
\begin{aligned}
  \left|
    \langle g,\operatorname{Tr}\zeta\rangle
    +\int_M f_P\cdot\zeta\,dA
  \right|
  &\leq
  \|g\|_{H^{-1/2}(\partial M)}
  \|\operatorname{Tr}\zeta\|_{H^{1/2}(\partial M)}
  +\|f_P\|_{L^2(M)}\|\zeta\|_{L^2(M)}
  \\
  &\leq
  C\left(
    \|g\|_{H^{-1/2}(\partial M)}
    +\|f_P\|_{L^2(M)}
  \right)\|\zeta\|_{H^1(M)}.
\end{aligned}
\]
The bilinear form on the left is bounded:
\[
  \left|\int_M\langle dv,d\zeta\rangle\,dA\right|
  \leq
  \|v\|_{H^1(M)}\|\zeta\|_{H^1(M)}.
\]
It is also coercive on $\mathcal H$ by Poincar\'e's inequality. The Lax--Milgram theorem now gives a unique $v\in\mathcal H$
satisfying \eqref{eq:core-weak-neumann}, with the estimate
\[
  \|v\|_{H^1(M)}
  \leq
  C\left(
    \|g\|_{H^{-1/2}(\partial M)}
    +\|f_P\|_{L^2(M)}
  \right).
\]
Thus $u=U_P+v$ solves the required Neumann problem \eqref{eq:Neumann-boundary-problem} and
is unique up to an additive constant among potentials
whose difference from $U_P$ belongs to $H^1(M;\mathbb R^N)$.

\begin{definition} The solution $u$, unique up to an additive constant,  will be called the \emph{Neumann potential} associated to the sources and boundary flux satisfying compatibility condition \eqref{eq:core-flux-compatibility}.

\end{definition}

Near each marked point, $v$ is harmonic and smooth, so
\[
  u=\pp_i\log|w_i|+\text{a smooth harmonic function}.
\]
The construction is linear in the compatible data $(P,g)$.

\begin{definition} For a boundary flux
$h\in H^{-1/2}(\partial M;\mathbb R^N)$ satisfying  $\langle h,1\rangle=0$, let $v_h\in H^1(M;\mathbb R^N)$ be the unique solution of
\[
  \int_M v_h\,dA=0,
  \qquad
  \int_M\langle dv_h,d\zeta\rangle\,dA
  =
  \langle h,\operatorname{Tr}\zeta\rangle
  \quad
  \text{for every }\zeta\in H^1(M;\mathbb R^N).
\]
This is the source-free case of \eqref{eq:core-weak-neumann} when all \(\pp_i=0\).  The \emph{Neumann--Dirichlet operator} is the bounded linear
map
\[
  N_M:
  \left\{
    h\in H^{-1/2}(\partial M;\mathbb R^N):
    \langle h,1\rangle=0
  \right\}
  \longrightarrow
  H^{1/2}(\partial M;\mathbb R^N)/\mathbb R^N
\]
defined by
\(
  N_Mh=[\operatorname{Tr}v_h].
\)
\end{definition}

$N_M$ assigns to a prescribed boundary flux the resulting
boundary potential modulo additive constants. The compatibility condition requires zero total flux over
the entire boundary, not separately on each boundary
component. Likewise, the quotient in the target is by the same constant vector on all boundary
components. 

Since $h$ annihilates constants, expressions
such as $\langle h,N_Mh\rangle$ are well-defined. For example,
\begin{equation}\label{eq:Nenergy}
  \langle h,N_Mk\rangle
  =
  \int_M\langle dv_h,dv_k\rangle\,dA
  =
  \langle k,N_Mh\rangle.
\end{equation}
In particular, $N_M$ is symmetric and positive. 
\begin{lemma}There are constants $c,C>0$ such that
\begin{equation}\label{eq:core-response-bounds}
  c\|h\|_{H^{-1/2}}^2
  \leq
  \langle h,N_Mh\rangle
  \leq
  C\|h\|_{H^{-1/2}}^2.
\end{equation}
\end{lemma}
\begin{proof}
For the upper bound,  the trace estimate and Poincar\'e inequalities give
\[
  \|dv_h\|_{L^2}^2=\langle h,\operatorname{Tr}v_h\rangle
  \leq
  \|h\|_{H^{-1/2}}
  \|\operatorname{Tr}v_h\|_{H^{1/2}}
  \leq
  C\|h\|_{H^{-1/2}}\|dv_h\|_{L^2}.
\]
For the lower bound, apply the weak trace estimate \eqref{eq:weak-tr-estimate} to the
closed current $*dv_h$:
\[
  \|h\|_{H^{-1/2}}
  \leq C'\|dv_h\|_{L^2}.
\]
\end{proof}

Let $\mathcal J_M(P,g)$ be the set of currents $J$ satisfying
\begin{equation}\label{eq:core-current-flux}
  dJ=2\pi\sum_i \pp_i\delta_{z_i},
  \qquad
  J-*dU_P\in L^2(M),
  \qquad
  \operatorname{Tr}J=g.
\end{equation}
The boundary trace is defined using $J-*dU_P$, since $U_P$
vanishes near the boundary. The exterior derivative $d(J-*dU_P)=-f_P\,dA$, so the weak trace construction above applies.
Changing the cutoffs in $U_P$ does not change this class
of boundary currents.

At each source, let
\begin{equation*}
  a_i=\|dw_i|_{z_i}\|
\end{equation*}
be the prescribed cotangent norm, and set
\[
  M_\delta
  =
  M\setminus\bigcup_i\{|w_i|<\delta a_i\}, \qquad \delta>0.
\]
For $J\in \mathcal J_M(P,g)$, define regularized energy on the core $M$
\[
  E_M(J)
  =
  \lim_{\delta\downarrow0}
  \left\{
    \frac{1}{4\pi}\int_{M_\delta}|J|^2\,dA
    +\frac12\sum_i|\pp_i|^2\log\delta
  \right\}.
\]
The proof of the following lemma shows that this
limit exists for every $J\in \mathcal J_M(P,g)$.

\begin{lemma}\label{lem:minimum}
Suppose that the sources and boundary flux satisfy
\eqref{eq:core-flux-compatibility}, and let $u$ be their
Neumann potential. Then $J_u=*du$ is the unique minimizer
of $E_M$ on $\mathcal J_M(P,g)$. Precisely,
\[
  E_M(J)
  =
  E_M(J_u)
  +\frac{1}{4\pi}\|J-J_u\|_{L^2(M)}^2
  \qquad
  \text{for every }J\in\mathcal J_M(P,g).
\]
Let $G_P$ be the potential with the same point sources
and zero Dirichlet boundary value, and let
$g_P=\operatorname{Tr}(*dG_P)$ be its outward flux.
Then the minimum regularized  core energy is
\begin{equation}\label{eq:coreenergy}
  E_M(*du)
  =
  E_M(*dG_P)
  +\frac{1}{4\pi}
       \langle g-g_P,N_M(g-g_P)\rangle.
\end{equation}
\end{lemma}

\begin{proof}
The Neumann current $*du$ belongs to $\mathcal J_M(P,g)$
since it has the prescribed sources and weak boundary flux,
with $*du-*dU_P=*dv\in L^2(M)$.
For any other $J\in\mathcal J_M(P,g)$, write
\[
  J=*du+K.
\]
Then $K\in L^2(M)$, $dK=0$ distributionally, and its weak
boundary trace vanishes.

Expanding the squared norm on $M_\delta$
gives
\begin{equation}\label{eq:core-energy-difference}
  \int_{M_\delta}|J|^2\,dA
  =
  \int_{M_\delta}|du|^2\,dA
  +2\int_{M_\delta}du\wedge K
  +\int_{M_\delta}|K|^2\,dA.
\end{equation}
We claim that the cross term tends to zero.

Indeed, write $u=U_P+v$ as above. For the regular part $v$,
the weak trace formula gives
\[
  \int_M dv\wedge K
  =
  \langle\operatorname{Tr}K,\operatorname{Tr}v\rangle
  -\int_M v\cdot dK
  =0.
\]
Since $dv$ and $K$ belong to $L^2$, the integrals over
$M_\delta$ converge to this integral.

For the logarithmic part $U_P$, consider a coordinate disk around
one source. Distributional closedness implies that
\[
  \int_{|w_i|=\rho}K
\]
is constant for almost every sufficiently small radius
$\rho$. This constant must be zero. Indeed, if its value were
$c\ne0$, the Cauchy--Schwarz inequality on circles would
give a lower bound
\[
  \int_{\delta<|w_i|<\rho_0}|K|^2\,dA
  \geq
  \frac{|c|^2}{2\pi}\log\frac{\rho_0}{\delta},
\]
contradicting $K\in L^2$. Because $\chi_i\log|w_i|$ is radial, polar integration
therefore gives
\[
  \int_{M_\delta}dU_P\wedge K=0.
\]
Consequently, we have established the claim identity
\[
  \lim_{\delta\downarrow0}
       \int_{M_\delta}du\wedge K=0.
\]

Adding $\frac12\sum_i|\pp_i|^2\log\delta$ with a similar computation as \eqref{eq:renenergy}, the limit $\delta\downarrow0$ of \eqref{eq:core-energy-difference} yields
\[
  E_M(J)-E_M(*du)
  =
  \frac{1}{4\pi}\|K\|_{L^2(M)}^2.
\]
This proves existence of the regularized core energy for every  $J\in \mathcal J_M(P,g)$, as well as the minimum and its uniqueness.

Let us next consider $G_P$.
Writing $G_P=U_P+v_D$, solve
\[
  \int_M\langle dv_D,d\zeta\rangle\,dA
  =
  \int_M f_P\cdot\zeta\,dA,
  \qquad \zeta\in H^1_0(M),
\]
with $v_D\in H^1_0(M)$. Coercivity on $H^1_0(M)$ gives a
unique solution. Since $U_P$ vanishes near the boundary, $G_P$ has zero
boundary value. Its flux satisfies 
\(
  \langle g_P,1\rangle=2\pi\sum_i \pp_i.
\)

The difference
\[
  h=u-G_P
\]
belongs to $H^1(M)$, is harmonic, and has boundary flux
$g-g_P$ with $ \langle g-g_P,1\rangle=0$. Hence
\[
  [\operatorname{Tr}h]=N_M(g-g_P), \qquad   \int_M|dh|^2\,dA
  =
  \langle g-g_P,N_M(g-g_P)\rangle.
\]

The cross term between $G_P$ and $h$ vanishes:
\[
  \lim_{\delta\downarrow0}
  \int_{M_\delta}\langle dG_P,dh\rangle\,dA=0.
\]
Indeed, integrate by parts with derivatives on $h$.
The interior term vanishes because $h$ is harmonic,
and the outer boundary term vanishes because $G_P=0$
on $\partial M$. At each source, $h$ is smooth, while
$G_P=O(1+|\log|w_i||)$, so the inner boundary term is
$O(\delta(1+|\log\delta|))$ and tends to zero. Expanding the energy of $u=G_P+h$ therefore gives
\[
  E_M(*du)
  =
  E_M(*dG_P)+\frac{1}{4\pi}\int_M|dh|^2\,dA=E_M(*dG_P)+\frac{1}{4\pi}
       \langle g-g_P,N_M(g-g_P)\rangle.
\]
\end{proof}

\begin{remark}\label{rmk:global-min-F}
The same minimum principle applies to a closed connected
surface, with no boundary flux and with neutral sources.
Using  \eqref{eq:renenergy}, it gives
\[
  -F(C;P)
  =
  \min_J E_C(J),
\]
where the minimum is taken over all currents with the
prescribed sources and logarithmic singularities. The
unique minimizing current is $*du_P$.
\end{remark}

\eqref{eq:coreenergy} describes the dependence of the
minimum core energy on all its data. The Dirichlet potential
$G_P$ and its boundary flux $g_P$ are linear in $P$, while
$N_M$ depends only on the core. Thus the minimum energy is
a homogeneous quadratic function of the compatible pair
$(P,g)$.

For completeness, the source term can be written explicitly.
Near each marked point, write
\[
  G_P=\pp_i\log|w_i|+G_{P,i}^{\mathrm{reg}}+O(|w_i|).
\]
Integration by parts, using the zero Dirichlet boundary
value, gives (similar to \eqref{eq:Ftheta})
\[
  E_M(*dG_P)
  =
  -\frac12\sum_i \pp_i\cdot G_{P,i}^{\mathrm{reg}}
  -\frac12\sum_i|\pp_i|^2\log a_i.
\]
This also displays its quadratic dependence on the sources.

The minimum core energy also depends smoothly on the
component parameters $s$. To see this, identify nearby
cores with a fixed reference surface and, for the Neumann
problem, choose a fixed complement to the constants.
The variational operators then act on fixed Sobolev spaces
and depend smoothly on $s$. Their coercivity persists
after shrinking the parameter neighborhood, so their
inverses depend smoothly on $s$ as well. Consequently, the Dirichlet solution operator, the
Neumann--Dirichlet operator $N_M$, and the Dirichlet
boundary flux $g_P$ vary smoothly. Interior elliptic
regularity gives smooth dependence of the regular parts
$G_{P,i}^{\mathrm{reg}}$ at the marked points.
Together with the prescribed smooth cotangent metrics,
the core energy formula \eqref{eq:coreenergy} therefore
shows that the minimum energy is a smoothly varying
quadratic form in the sources and boundary fluxes.

\paragraph{Step 2. Cutting and the cylinder calculation.}
We now cut the smooth plumbed curve into its cores and necks.
The variational principle from Step 1 will allow us to express its energy
as the minimum of the sum of the energies of these pieces,
subject to matching their boundary fluxes. We then compute
the cylinder contribution explicitly.

\medskip

Fix plumbing parameters with $q_e\ne0$ for every edge.
The curve $C(q,s)$ is obtained by attaching the cylinders
\[
  Z_e=[0,\ell_e]\times S^1,
  \qquad
  \ell_e=\log\frac{r^2}{|q_e|},
\]
to the cores $M_v(s)$. The end $x=0$ attaches to the tail
branch of $e$, and $x=\ell_e$ attaches to the head branch.
We use the product metric on each cylinder and compatible
metrics on the cores.

A current $J$ on $C(q,s)$ can be described by a current  $J_v$ on each core $M_v$ and a current $J_e$ on each cylinder $Z_e$ satisfying  the matching condition along the attaching
circles. Since the attaching circles do not contain the prescribed point sources, the matching condition is 
\begin{equation}\label{eq:matching-flux}
  g_{\mathrm{core}}+g_{\mathrm{cyl}}=0
\end{equation}
where 
\(
  g_{\mathrm{core}},\ g_{\mathrm{cyl}}
  \in H^{-1/2}(\Sigma;\mathbb R^N)
\)
are the weak outward flux densities of the core current and cylinder current on the attaching circle $\Sigma$. This is equivalent to $dJ=0$ across $\Sigma$. 

\begin{figure}[H]
\centering
\begin{tikzpicture}[
  scale=.88,
  >=Stealth,
  line cap=round,
  line join=round,
  every node/.style={font=\small}
]
  \path[
    draw=black!75,thick,
    top color=blue!5,bottom color=blue!20
  ]
    (-1.8,.45)
    .. controls (-2.5,.45) and (-2.55,1.35) ..
       (-4,1.35)
    .. controls (-5.85,1.35) and (-5.85,-1.35) ..
       (-4,-1.35)
    .. controls (-2.55,-1.35) and (-2.5,-.45) ..
       (-1.8,-.45)
    --(1.8,-.45)
    .. controls (2.5,-.45) and (2.55,-1.35) ..
       (4,-1.35)
    .. controls (5.85,-1.35) and (5.85,1.35) ..
       (4,1.35)
    .. controls (2.55,1.35) and (2.5,.45) ..
       (1.8,.45)
    --cycle;

  \fill[orange!18]
    (-1.8,-.45) rectangle (1.8,.45);
  \draw[thick,black!75] (-1.8,.45)--(1.8,.45);
  \draw[thick,black!75] (-1.8,-.45)--(1.8,-.45);

  \foreach \x in {-4,4}{
    \begin{scope}[shift={(\x,.60)}]
      \draw[thick]
        (-.65,.10)
        .. controls (-.325,-.30) and (.325,-.30) ..
        (.65,.10);
      \draw[thick]
        (-.39,-.092)
        .. controls (-.19,.15) and (.19,.15) ..
        (.39,-.092);
    \end{scope}
  }

  \draw[thick,black!75]
    (-1.8,.45)
    arc[start angle=90,end angle=270,
        x radius=.16,y radius=.45];
  \draw[densely dashed,black!55]
    (-1.8,-.45)
    arc[start angle=270,end angle=450,
        x radius=.16,y radius=.45];

  \draw[densely dashed,black!45]
    (1.8,0) ellipse (.16 and .45);

  \coordinate (p) at (-1.96,0);
  \fill (p) circle (1.6pt);

  \draw[->,very thick,red!75!black]
    (p)--(-.78,0)
    node[midway,above=5pt] {$\nu_{\mathrm{core}}$};

  \draw[->,very thick,blue!75!black]
    (p)--(-3.05,0)
    node[midway,below=5pt] {$\nu_{\mathrm{cyl}}$};

  \node at (-4,-.60) {$M_{v_+(e)}$};
  \node at (4,-.60) {$M_{v_-(e)}$};
  \node[above=7pt] at (.45,.45) {$Z_e$};

  \node (sigma) at (-1.8,1.18) {$\Sigma$};
  \draw[thin] (sigma.south)--(-1.8,.48);

  \node at (0,-1.95)
    {$g_{\mathrm{core}}+g_{\mathrm{cyl}}=0
      \quad\text{on }\Sigma$};

\end{tikzpicture}
\caption{Matching currents at an attaching circle $\Sigma$.}
\label{fig:matching-core-cylinder}
\end{figure}
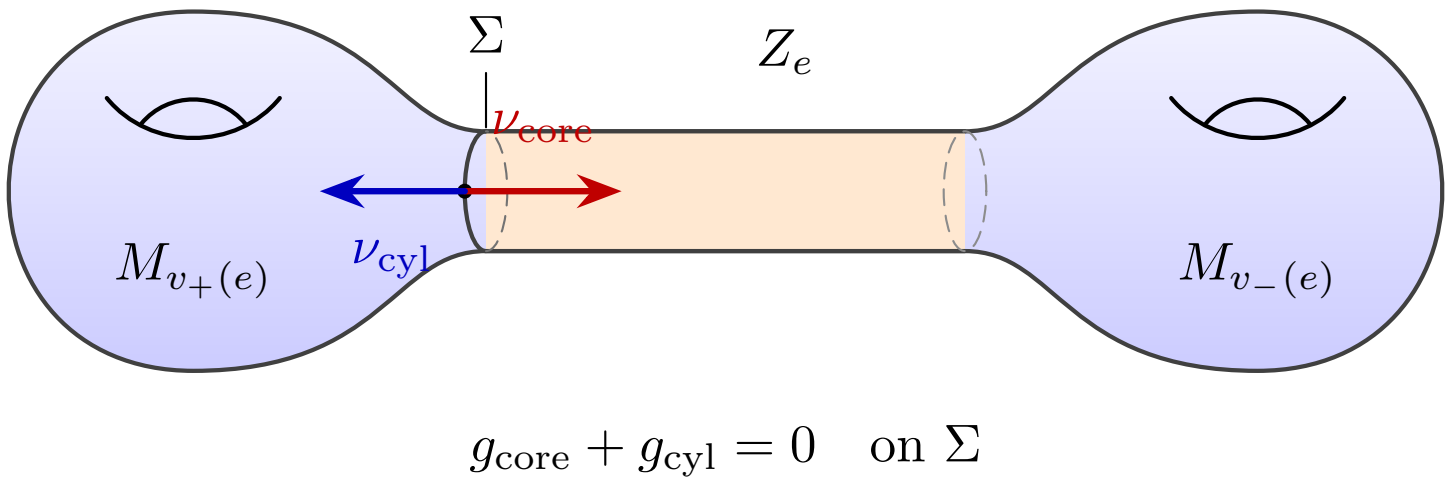

Let $J_e$ be the current on the cylinder
$Z_e=[0,\ell_e]\times S^1$. Denote by $g_{e,+}$ and
$g_{e,-}$ its weak outward flux densities at $x=0$
and $x=\ell_e$, respectively. We express them in the corresponding branch angles
\[
  \theta_{e,+}=\arg w_{e,+},
  \qquad
  \theta_{e,-}=\arg w_{e,-}.
\]
and regard them as
elements of $H^{-1/2}(S^1;\mathbb R^N)$.

Since $dJ_e=0$, the total outward fluxes sum to zero. Thus
\[
  \langle g_{e,+},1\rangle=-2\pi \jj_e,
  \qquad
  \langle g_{e,-},1\rangle=2\pi \jj_e.
\]
We therefore decompose them into their constant and
zero-average parts:
\[
  g_{e,+}
  =
  (-\jj_e+\xi_{e,+})\,d\theta_{e,+},
  \qquad
  g_{e,-}
  =
  (\jj_e+\xi_{e,-})\,d\theta_{e,-},
\]
where $d\theta_{e,\pm}$ denotes positive angular measure,
and the distributional coefficients satisfy
\[
  \xi_{e,\pm}\in H^{-1/2}(S^1;\mathbb R^N),
  \qquad
  \int_0^{2\pi}\xi_{e,\pm}\,d\theta_{e,\pm}=0.
\]

The matching outward core fluxes are
\[
  \bigl(\jj_e-\xi_{e,+}\bigr)\,d\theta_{e,+}
  \quad\text{at the tail branch},
  \qquad
  \bigl(-\jj_e-\xi_{e,-}\bigr)\,d\theta_{e,-}
  \quad\text{at the head branch}.
\]
Their total on the core $M_v$ is $2\pi(\mathsf B \jj)_v$.
The compatibility condition \eqref{eq:core-flux-compatibility} for the core Neumann problem
is therefore precisely
\[
  \mathsf B \jj=P_H.
\]

Collect all nonconstant boundary fluxes into the real
Hilbert space
\[
  \mathcal X_\partial
  =
  \bigoplus_{e\in E,\ \pm}
  \left\{
    \xi\in H^{-1/2}(S^1;\mathbb R^N):
    \int_0^{2\pi}\xi\,d\theta=0
  \right\}.
\]
Using the Fourier convention
\[
  \xi_{e,\pm}(\theta)
  =
  \sum_{n\ne0}\xi_{e,\pm,n}e^{in\theta},
  \qquad
  \xi_{e,\pm,-n}=\overline{\xi_{e,\pm,n}},
\]
we equip it with the equivalent Sobolev norm
\[
  \|\xi\|_{\mathcal X_\partial}^2
  =
  \sum_{e,\pm}\sum_{n\ne0}
       \frac{|\xi_{e,\pm,n}|^2}{|n|}.
\]
Here the Fourier coefficients lie in $\mathbb C^N$,
and we use the standard Hermitian norm.

\medskip
For edge currents $\jj$ satisfying $\mathsf B \jj=P_H$
and nonconstant boundary fluxes $\xi\in\mathcal X_\partial$, let
\[
  E_v(P,\jj,\xi)
\]
denote the minimum regularized core energy on $M_v$ with
the original point sources and the core boundary fluxes
specified above. By Lemma \ref{lem:minimum}, it is attained by the core
Neumann current. Similarly, let
\[
  E_e(\jj_e,\xi_{e,+},\xi_{e,-})
\]
be the minimum energy on $Z_e$ with the prescribed
cylinder fluxes. There are no point sources on $Z_e$,
so this is the ordinary Dirichlet energy
\[
  \frac{1}{4\pi}\int_{Z_e}|J|^2\,dA.
\]
Dependence on $(q,s)$ is suppressed in this notation.

We claim that for a smooth plumbed curve 
\begin{equation}\label{eq:piecewise}
  -F(q,s;P)
  =
  \min_{\mathsf B \jj=P_H}
  \inf_{\xi\in\mathcal X_\partial}
  \left\{
    \sum_v E_v(P,\jj,\xi)
    +
    \sum_e E_e(\jj_e,\xi_{e,+},\xi_{e,-})
  \right\}.
\end{equation}
To prove this, fix any  $(\jj,\xi)$ satisfying $\mathsf B \jj=P_H$ and take
the minimizing current on every piece. Their outward
fluxes cancel along the attaching circles, so they glue
to a global admissible current $J$. Since all point
sources lie in the cores, the regularized energy is
additive:
\[
  E_C(J)
  =
  \sum_v E_{M_v}(J|_{M_v})
  +
  \frac{1}{4\pi}\sum_e\int_{Z_e}|J|^2\,dA.
\]
The global minimum principle (Remark \ref{rmk:global-min-F}) gives
\[
  -F(q,s;P)
  \leq
  \sum_v E_v(P,\jj,\xi)
  +
  \sum_e E_e(\jj_e,\xi_{e,+},\xi_{e,-}).
\]

Conversely, restrict the global Green current $*du_P$
to the cores and cylinders. Its boundary fluxes determine
some  $(\jj,\xi)$ satisfying $\mathsf B \jj=P_H$. Each restriction is the Neumann
current for its sources and fluxes, and hence minimizes
the energy on that piece by Lemma \ref{lem:minimum}. The sum of these
minimum energies is therefore the global energy
$-F(q,s;P)$. This proves \eqref{eq:piecewise}.

\medskip

We now compute the cylinder energy, temporarily suppressing
the edge index. Write
\[
  Z=[0,\ell]\times S^1,
  \qquad
  \theta=\theta_+.
\]
The angular coordinate at the head is
\[
  \theta_-=\arg q-\theta\pmod{2\pi}.
\]
In the common cylinder coordinate $\theta$, the Neumann
conditions are therefore
\[
  -\partial_xu(0,\theta)
  =
  -\jj+\xi_+(\theta),
  \qquad
  \partial_xu(\ell,\theta)
  =
  \jj+\xi_-(\arg q-\theta).
\]

Fourier decompose the potential $  u(x,\theta)= \sum_{n\in \Z} u_{n}(x)e^{in\theta}$. The harmonic equation is
\[
  \partial_x^2u+\partial_\theta^2u=0.
\]
The zero Fourier mode satisfies $u_0''=0$, and its endpoint
fluxes give
\[
  u_0(x)=a+\jj x.
\]
Its Dirichlet energy is
\[
  E^{0}_{\mathrm{cyl}}
  =
  \frac{1}{4\pi}
  \int_0^\ell\int_0^{2\pi}|\jj|^2\,d\theta\,dx
  =
  \frac12\ell|\jj|^2.
\]
The nonzero Fourier modes are orthogonal to this mode
in the Dirichlet energy.

For $n\ne0$, put $k=|n|$. The Fourier coefficient $u_n(x)$ solves
\[
  u_n''-k^2u_n=0.
\]
If its endpoint values are $a_n=u_n(0)$ and
$b_n=u_n(\ell)$, then
\[
  u_n(x)
  =
  a_n\frac{\sinh(k(\ell-x))}{\sinh(k\ell)}
  +
  b_n\frac{\sinh(kx)}{\sinh(k\ell)}.
\]
Let
\[
  f_n=-u_n'(0),
  \qquad
  h_n=u_n'(\ell)
\]
be the corresponding outward flux coefficients. Differentiation gives
\[
  \begin{pmatrix}f_n\\ h_n\end{pmatrix}
  =
  k
  \begin{pmatrix}
    \coth(k\ell)&-\operatorname{csch}(k\ell)\\
    -\operatorname{csch}(k\ell)&\coth(k\ell)
  \end{pmatrix}
  \begin{pmatrix}a_n\\ b_n\end{pmatrix}.
\]
Using
$\coth^2(k\ell)-\operatorname{csch}^2(k\ell)=1$,
we obtain the Neumann--Dirichlet matrix
\begin{equation}\label{eq:cylinderN}
  \begin{pmatrix}a_n\\ b_n\end{pmatrix}
  =
  N_{\ell,n}
  \begin{pmatrix}f_n\\ h_n\end{pmatrix},
  \qquad
  N_{\ell,n}
  =
  \frac1k
  \begin{pmatrix}
    \coth(k\ell)&\operatorname{csch}(k\ell)\\
    \operatorname{csch}(k\ell)&\coth(k\ell)
  \end{pmatrix}.
\end{equation}
For vector-valued potentials this matrix acts componentwise.

Integration by parts in the mode equation gives
\[
  \int_0^\ell
       \bigl(|u_n'|^2+k^2|u_n|^2\bigr)\,dx
  =
  \operatorname{Re}
  \bigl(f_n\cdot\overline{a_n}
       +h_n\cdot\overline{b_n}\bigr).
\]
Combining this with Parseval's identity and
\eqref{eq:cylinderN}, the nonconstant cylinder energy is
\begin{equation}\label{eq:cylinder-mode-energy}
\begin{split}
  E_{\mathrm{cyl}}^{\ne0}
  =
  \frac12\sum_{n\ne0}\frac1{|n|}
  \Bigl[
    \coth(|n|\ell)
       \bigl(|f_n|^2+|h_n|^2\bigr)
    +
    2\operatorname{csch}(|n|\ell)
       \operatorname{Re}
       \bigl(f_n\cdot\overline{h_n}\bigr)
  \Bigr].
\end{split}
\end{equation}
The factor $1/2$ comes from the energy normalization
$1/(4\pi)$ and the angular integral $2\pi$.

The two eigenvalues of $N_{\ell,n}$ are
\[
  \frac1{|n|}\tanh\frac{|n|\ell}{2},
  \qquad
  \frac1{|n|}\coth\frac{|n|\ell}{2}.
\]
After shrinking the plumbing chart, all neck lengths
satisfy $\ell\geq\ell_*>0$. Since $|n|\geq1$, we have
\[
  \frac{\tanh(\ell_*/2)}{|n|}\,I
  \leq N_{\ell,n}
  \leq
  \frac{\coth(\ell_*/2)}{|n|}\,I.
\]
Changing from one branch angle to the other preserves
the Fourier Sobolev norm. Consequently,
\begin{equation}\label{eq:cylinder-coercivity}
\begin{split}
  \frac12\tanh(\ell_*/2)
  \sum_{n\ne0}\frac{ \bigl(|f_n|^2+|h_n|^2\bigr)}{|n|}
  \leq E_{\mathrm{cyl}}^{\ne0}
  \leq
  \frac12\coth(\ell_*/2)
  \sum_{n\ne0}\frac{ \bigl(|f_n|^2+|h_n|^2\bigr)}{|n|}.
\end{split}
\end{equation}
Thus the nonconstant energy is uniformly coercive on the
zero-average flux space, even as $\ell\to\infty$.
These bounds also extend to arbitrary $H^{-1/2}$ fluxes of zero mean.

Now we study the limit $q\to0$. The relation $\theta_-=\arg q-\theta$ gives
\[
  \xi_-(\arg q-\theta)
  =
  \sum_{n\ne0}
       e^{-in\arg q}\xi_{-,-n}e^{in\theta}.
\]
Hence the flux coefficients used above are
\[
  f_n=\xi_{+,n},
  \qquad
  h_n=e^{-in\arg q}\xi_{-,-n}
      =e^{-in\arg q}\overline{\xi_{-,n}}.
\]
In particular,
\[
  |h_n|=|\xi_{-,n}|,
  \qquad
  f_n\cdot\overline{h_n}
  =
  e^{in\arg q}\xi_{+,n}\cdot\xi_{-,n}.
\]
The dot in the last expression is the complex bilinear
extension of the Euclidean pairing.

Set
\[
  Q=\frac{q}{r^2}.
\]
Since $\ell=\log(r^2/|q|)$, we have $e^{-\ell}=|Q|$,
and therefore
\[
  \coth(n\ell)
  =
  \frac{1+|Q|^{2n}}{1-|Q|^{2n}},
  \qquad
  \operatorname{csch}(n\ell)
  =
  \frac{2|Q|^n}{1-|Q|^{2n}}.
\]
Combining the terms with indices $n$ and $-n$ in
\eqref{eq:cylinder-mode-energy} gives
\begin{equation}\label{eq:cylFourier}
  E_{\mathrm{cyl}}^{\ne0}(q;\xi_+,\xi_-)
  =
  \sum_{n=1}^{\infty}
  \frac{
    (1+|Q|^{2n})
       \bigl(|\xi_{+,n}|^2+|\xi_{-,n}|^2\bigr)
    +
    4\operatorname{Re}
       \bigl(Q^n\xi_{+,n}\cdot\xi_{-,n}\bigr)
  }{
    n(1-|Q|^{2n})
  }.
\end{equation}
This formula displays the cancellation of the apparent
singularity in $\arg q$. The angular factor $e^{in\arg q}$
combines with the decay factor $|Q|^n$ to give the
smooth monomial $Q^n$.

Each coefficient in \eqref{eq:cylFourier} is smooth in
$(\operatorname{Re}q,\operatorname{Im}q)$ at $q=0$.
We also need smoothness of the full quadratic form in
operator norm. To verify this, subtract its value at zero,
\begin{equation}\label{eq:nonzero-q=0}
  E_{\mathrm{cyl}}^{\ne0}(0;\xi_+,\xi_-)
  =
  \sum_{n=1}^{\infty}
  \frac{|\xi_{+,n}|^2+|\xi_{-,n}|^2}{n}.
\end{equation}
The remaining coefficient functions are
\[
  \frac{2|Q|^{2n}}{1-|Q|^{2n}},
  \qquad
  \frac{4Q^n}{1-|Q|^{2n}}.
\]
Fix $0<\rho_0<\rho_1<1$. On $|Q|\leq\rho_0$, their
derivatives of order $a$ in the real and imaginary parts
of $Q$ are bounded by
\(
  C_a n^a\rho_1^n.
\) Since the flux norm carries the same weight $1/|n|$
as the energy, the operator norm of the differentiated
tail with $n>m$ is bounded by
\[
  C_a\sup_{n>m}n^a\rho_1^n,
\]
which tends to zero as $m\to\infty$. The finite Fourier truncations of
$E_{\mathrm{cyl}}^{\ne0}(q;\cdot)
-E_{\mathrm{cyl}}^{\ne0}(0;\cdot)$
and all their derivatives therefore converge in operator norm. This proves that
$E_{\mathrm{cyl}}^{\ne0}$ extends smoothly to $q=0$
as a bounded quadratic form on the fixed flux space.
By polarization, the same statement holds for its
associated bilinear form.

Restoring the edge index, the complete cylinder energy is
\[
  E_e(\jj_e,\xi_{e,+},\xi_{e,-})
  =
  \frac12\ell_e|\jj_e|^2
  +
  E_{\mathrm{cyl}}^{\ne0}
       (q_e;\xi_{e,+},\xi_{e,-}).
\]
The first term contains the logarithmic growth of the
neck energy. The second is uniformly coercive and
smooth across $q_e=0$. At $q_e=0$, its mixed term
vanishes and the two ends contribute independently by \eqref{eq:nonzero-q=0}.

\paragraph{Step 3. Eliminating the nonconstant modes.}
We now fix the sources $P$ and edge currents $\jj$ satisfying
$\mathsf B \jj=P_H$, and minimize over the nonconstant
boundary fluxes $\xi\in\mathcal X_\partial$. The estimates
from Step~2 show that this is a uniformly coercive
quadratic minimization problem, including at the nodal
boundary.

\medskip

By the cylinder calculation in Step~2,
\[
  E_e(\jj_e,\xi_{e,+},\xi_{e,-})
  =
  \frac12\ell_e|\jj_e|^2
  +
  E_{\mathrm{cyl}}^{\ne0}
       (q_e;\xi_{e,+},\xi_{e,-}).
\]
Define
\[
  \mathcal Q(q,s;P,\jj,\xi)
  =
  \sum_v E_v(P,\jj,\xi)
  +
  \sum_e
  E_{\mathrm{cyl}}^{\ne0}
       (q_e;\xi_{e,+},\xi_{e,-}).
\]
Thus $\mathcal Q$ contains the core energies and the
nonconstant cylinder energies. \eqref{eq:piecewise} becomes
\[
  -F(q,s;P)
  =
  \min_{\mathsf B \jj=P_H}
  \left\{
    \frac12\sum_e\ell_e|\jj_e|^2
    +
    \inf_{\xi\in\mathcal X_\partial}
       \mathcal Q(q,s;P,\jj,\xi)
  \right\}.
\]
Each core energy is a quadratic function of its sources
and boundary fluxes, and these fluxes depend linearly
on $(\jj,\xi)$. Consequently, $\mathcal Q$ is homogeneous
quadratic in $(P,\jj,\xi)$. By Steps~1 and~2, its
coefficients depend smoothly on $(q,s)$, including
when some $q_e=0$.

We use the fixed real Hilbert structure on
$\mathcal X_\partial$:
\[
  \langle\xi,\eta\rangle_\partial
  =
  \sum_{e,\pm}\sum_{n\ne0}
  \frac{
    \operatorname{Re}
    \bigl(\xi_{e,\pm,n}\cdot
          \overline{\eta_{e,\pm,n}}\bigr)
  }{|n|}.
\]
Its associated norm is the boundary-flux norm introduced
in Step~2. 

We write the dependence on $\xi$ as
\begin{equation}\label{eq:Schur}
  \mathcal Q(q,s;P,\jj,\xi)
  =
  \frac12
       \langle\xi,\mathcal L(q,s)\xi\rangle_\partial
  +
  \langle\gamma(q,s;P,\jj),\xi\rangle_\partial
  +
  c(q,s;P,\jj).
\end{equation}
Here the first term is quadratic in $\xi$, the second term is linear in $\xi$, and the third term does not depend on $\xi$.  The Riesz
representation theorem determines the bounded
self-adjoint operator
\[
  \mathcal L(q,s):
  \mathcal X_\partial\longrightarrow\mathcal X_\partial
\]
and the vector $\gamma(q,s;P,\jj)\in\mathcal X_\partial$.  Since $\mathcal Q$ is homogeneous quadratic in $(P,\jj,\xi)$, $\mathcal L$ is independent of $(P,\jj)$,
$\gamma$ is linear in $(P,\jj)$, and $c$ is quadratic
in $(P,\jj)$. Moreover, $\mathcal L$ depends smoothly
on $(q,s)$ in operator norm, and $\gamma$ and $c$
have the corresponding smooth dependence.

The uniform lower bound for the nonconstant cylinder energies in \eqref{eq:cylinder-coercivity} gives
\[
\begin{aligned}
  \frac12
  \langle\xi,\mathcal L(q,s)\xi\rangle_\partial
  &=
  \mathcal Q(q,s;0,0,\xi)\\
  &\geq
  \sum_e
  E_{\mathrm{cyl}}^{\ne0}
       (q_e;\xi_{e,+},\xi_{e,-})\\
  &\geq
  c_0\|\xi\|_\partial^2
\end{aligned}
\]
for some $c_0>0$ independent of $(q,s)$ in a sufficiently
small plumbing chart. The same estimate holds on the
boundary by continuity. Thus, for a fixed $c_*>0$,
\[
  \langle\xi,\mathcal L(q,s)\xi\rangle_\partial
  \geq c_*\|\xi\|_\partial^2.
\]

Applying the Lax--Milgram theorem on $\mathcal X_\partial$,
we conclude that $\mathcal L(q,s)$ is invertible and
\[
  \|\mathcal L(q,s)^{-1}\|_{\mathrm{op}}
  \leq c_*^{-1}.
\]
In particular, the inverse remains bounded as the
plumbing parameters tend to zero. Since $\mathcal L$
varies smoothly in operator norm, its inverse does
also. 

For fixed $(q,s;P,\jj)$, abbreviate
$\mathcal L=\mathcal L(q,s)$ and
$\gamma=\gamma(q,s;P,\jj)$. Self-adjointness gives
\[
\begin{aligned}
  \mathcal Q(q,s;P,\jj,\xi)
  =
  \frac12
  \left\langle
    \xi+\mathcal L^{-1}\gamma,\,
    \mathcal L(\xi+\mathcal L^{-1}\gamma)
  \right\rangle_\partial
  +c(q,s;P,\jj)
  -\frac12\langle\gamma,\mathcal L^{-1}\gamma\rangle_\partial.
\end{aligned}
\]
The first term is nonnegative and vanishes exactly when
\[
  \xi=\xi_{\min}(q,s;P,\jj)
  :=
  -\mathcal L(q,s)^{-1}\gamma(q,s;P,\jj).
\]
Thus the infimum over the nonconstant boundary fluxes
is attained uniquely, and
\[
  \min_{\xi\in\mathcal X_\partial}
  \mathcal Q(q,s;P,\jj,\xi)
  =
  c(q,s;P,\jj)
  -
  \frac12
  \left\langle
    \gamma(q,s;P,\jj),\,
    \mathcal L(q,s)^{-1}\gamma(q,s;P,\jj)
  \right\rangle_\partial.
\]
Moreover, 
\[
  \mathcal Q(q,s;P,\jj,\xi)
  -
  \mathcal Q(q,s;P,\jj,\xi_{\min})
  \geq
  \frac{c_*}{2}\|\xi-\xi_{\min}\|_\partial^2.
\]
The minimizing flux is linear in $(P,\jj)$ and depends
smoothly on $(q,s)$, with
\[
  \|\xi_{\min}\|_\partial
  \leq c_*^{-1}\|\gamma(q,s;P,\jj)\|_\partial.
\]
The minimum value is therefore a quadratic form in
$(P,\jj)$ with coefficients smooth across the nodal
boundary.

Recall the notation
\[
  \ell_e=T_e+2\log r,
  \qquad T_e=-\log|q_e|.
\]
We define the smooth remainder by
\begin{equation}\label{eq:remainder-A}
\begin{aligned}
  \mathscr A(q,s;P,\jj)
  :=
  (\log r)\sum_e|\jj_e|^2+c(q,s;P,\jj)
  -\frac12
  \left\langle
    \gamma(q,s;P,\jj),\,
    \mathcal L(q,s)^{-1}\gamma(q,s;P,\jj)
  \right\rangle_\partial.
\end{aligned}
\end{equation}
Substituting the minimum over $\xi$ into \eqref{eq:piecewise} yields
\[
  -F(q,s;P)
  =
  \min_{\mathsf B \jj=P_H}
  \left\{
    \frac12\sum_e T_e|\jj_e|^2
    +\mathscr A(q,s;P,\jj)
  \right\}.
\]

This proves formula \eqref{eq:plumbenergy} and the smooth extension
of its quadratic remainder. The construction of
$\mathscr A$ remains valid when some or all $q_e=0$,
because the nonconstant boundary problem stays uniformly
coercive there. 

\paragraph{Step 4. Identifying the nodal value.}
It remains to identify the smooth remainder on the
stratum where all plumbing parameters vanish. Fix $s$
and edge currents $\jj$ satisfying $\mathsf B \jj=P_H$.
\[
  \mathscr A(0,s;P,\jj)
  =
  (\log r)\sum_e|\jj_e|^2
  +
  \min_{\xi\in\mathcal X_\partial}
       \mathcal Q(0,s;P,\jj,\xi).
\]
Recall \eqref{eq:nonzero-q=0}
\[
  E_{\mathrm{cyl}}^{\ne0}(0;\xi_+,\xi_-)
  =
  \frac12\sum_{n\ne0}
  \frac{|\xi_{+,n}|^2+|\xi_{-,n}|^2}{|n|}.
\]
The mixed term between the two ends vanishes.
Thus the limiting nonconstant energy is the sum of two
independent contributions, one for each node branch. We now show that each contribution is the energy of a
harmonic function on a disk with the prescribed
zero-average boundary flux. Including a point source
at the center will also give the term $(\log r)\sum_e|\jj_e|^2$.

Consider the closed coordinate disk
\[
  D=\{|w|\leq r\},
  \qquad
  w=\rho e^{i\theta}.
\]
Place a source $\pp\in\mathbb R^N$ at its center and prescribe
the outward boundary flux
\[
  (\pp+\xi(\theta))\,d\theta,
  \qquad
  \xi\in H^{-1/2}(S^1;\mathbb R^N),
  \qquad
  \int_0^{2\pi}\xi\,d\theta=0.
\]
The total flux is $2\pi \pp$, so the Neumann compatibility
condition holds.

Let $E_D(\pp,\xi)$ denote the minimum regularized energy
with these data. At the center, we use the cotangent norm
for which $\|dw|_0\|=1$. Write
\[
  \xi(\theta)=\sum_{n\ne0}\xi_n e^{in\theta}.
\]
Up to an additive constant, the Neumann potential is
\begin{equation}\label{eq:N-potential-disk}
  u_D(\rho,\theta)
  =
  \pp\log\rho
  +
  \sum_{n\ne0}
  \frac{\xi_n}{|n|}
  \left(\frac{\rho}{r}\right)^{|n|}
  e^{in\theta}.
\end{equation}
Indeed, the nonconstant terms are harmonic and smooth
at the center, while $\pp\log\rho$ produces the source
$2\pi \pp\delta_0$. The outward flux
density at $\rho=r$ is precisely
\[
  r\,\partial_\rho u_D(r,\theta)\,d\theta
  =
  (\pp+\xi(\theta))\,d\theta.
\]

We apply \eqref{eq:coreenergy} to compute $E_D(\pp,\xi)$. The Dirichlet potential is $G_{\pp}=  \pp\log\frac{\rho}{r}$, with the outward flux $g_P=\pp\,d\theta$. Since $\|dw|_0\|=1$, the source contribution is
\[
  E_D(*dG_\pp)
  =
  \lim_{\delta\downarrow0}
  \left\{
    \frac12|\pp|^2\log\frac r\delta
    +\frac12|\pp|^2\log\delta
  \right\}
  =
  \frac12|\pp|^2\log r.
\]
By \eqref{eq:N-potential-disk},  $N_D(\xi)=\sum_{n\ne0}\frac{\xi_n}{|n|}e^{in\theta}$. Thus the boundary contribution is 
\[
  \frac{1}{4\pi}
  \left\langle
    \xi,N_D(\xi)
  \right\rangle=    \frac12\sum_{n\ne0}\frac{|\xi_n|^2}{|n|}.
\]
Consequently, 
\begin{equation}\label{eq:disk-source-energy}
  E_D(\pp,\xi)
  =
  \frac12|\pp|^2\log r
  +
  \frac12\sum_{n\ne0}\frac{|\xi_n|^2}{|n|}.
\end{equation}

Now we can replace each neck by two disks. For each edge $e$, let
\[
  D_{e,+}=\{|w_{e,+}|\leq r\},
  \qquad
  D_{e,-}=\{|w_{e,-}|\leq r\}
\]
be the disks that fill the corresponding holes in the
normalized components. Assign source $-\jj_e$ to the center
$q_{e,+}$ of the tail disk, and source $+\jj_e$ to the
center $q_{e,-}$ of the head disk. Prescribe their
outward boundary fluxes to be
\[
  (-\jj_e+\xi_{e,+})\,d\theta_{e,+},
  \qquad
  (\jj_e+\xi_{e,-})\,d\theta_{e,-},
\]
respectively. Applying \eqref{eq:disk-source-energy} at the two branches
gives
\[
\begin{aligned}
  &E_{D_{e,+}}(-\jj_e,\xi_{e,+})
   +E_{D_{e,-}}(\jj_e,\xi_{e,-})\\
  &\qquad
  =
  |\jj_e|^2\log r
  +
  \frac12\sum_{n\ne0}
  \frac{|\xi_{e,+,n}|^2+|\xi_{e,-,n}|^2}{|n|}\\
  &\qquad
  =
  |\jj_e|^2\log r
  +
  E_{\mathrm{cyl}}^{\ne0}
       (0;\xi_{e,+},\xi_{e,-}).
\end{aligned}
\]
Thus the two disk energies reproduce both the limiting
nonconstant cylinder energy and the finite correction
$|\jj_e|^2\log r$. Substituting this identity into the formula for
$\mathscr A(0,s;P,\jj)$ gives
\begin{equation}\label{eq:nodal-capped-energy}
\begin{split}
  \mathscr A(0,s;P,\jj)
  =
  \min_{\xi\in\mathcal X_\partial}
  \Bigl\{
    \sum_v E_v(P,\jj,\xi)+\sum_e
      \bigl(
        E_{D_{e,+}}(-\jj_e,\xi_{e,+})
        +E_{D_{e,-}}(\jj_e,\xi_{e,-})
      \bigr)
  \Bigr\}.
\end{split}
\end{equation}

Filling every boundary circle of $M_v(s)$ with its
corresponding disk reconstructs the compact normalized
component $C_v(s)$. We now apply the same cutting-and-gluing argument used
to prove \eqref{eq:piecewise}, with the cylinders replaced
by the filling disks. Their prescribed outward fluxes
cancel those of the cores. Gluing reconstructs each
normalized component $C_v(s)$ with augmented source data
$P'_v(\jj)$, which are neutral because
$\mathsf B\jj=P_H$. The minimum over the matching nonconstant boundary fluxes
is therefore the sum of the minimum regularized energies
on these compact components. By Remark \ref{rmk:global-min-F}, this gives
\[
  \mathscr A(0,s;P,\jj)
  =
  -\sum_v F_v(s;P'_v(\jj)).
\]

The cotangent norms at the original markings are the
prescribed ones, while the coordinate cotangent vectors
$dw_{e,\pm}$ at the added node sources have unit norm.
This agrees with the disk renormalization used above
and completes the proof of Proposition \ref{prop:plumbenergy}.

\subsection{Logarithmic resolution and boundary values}\label{sec:extension}
The plumbing formula \eqref{eq:plumbenergy} reduces the singular behavior of the regularized Green energy
to a finite-dimensional minimization problem.  When several necks become long, the minimizing current depends on their
relative lengths.  The stable curve alone does not record these ratios.
We therefore enlarge its boundary by retaining the angles and the relative
degeneration scales.  

\subsubsection{The logarithmic resolution \texorpdfstring{ $\Mhat_{g,n}$}{}}

For one node, the plumbing parameter is a complex coordinate $q$ with
$q=0$ at the nodal curve.  The real oriented blowup of $q=0$ replaces
this point in the normal disk by its circle of approach directions.
Thus its local coordinates are a radius and an angle, with the angle
retained when the radius vanishes.

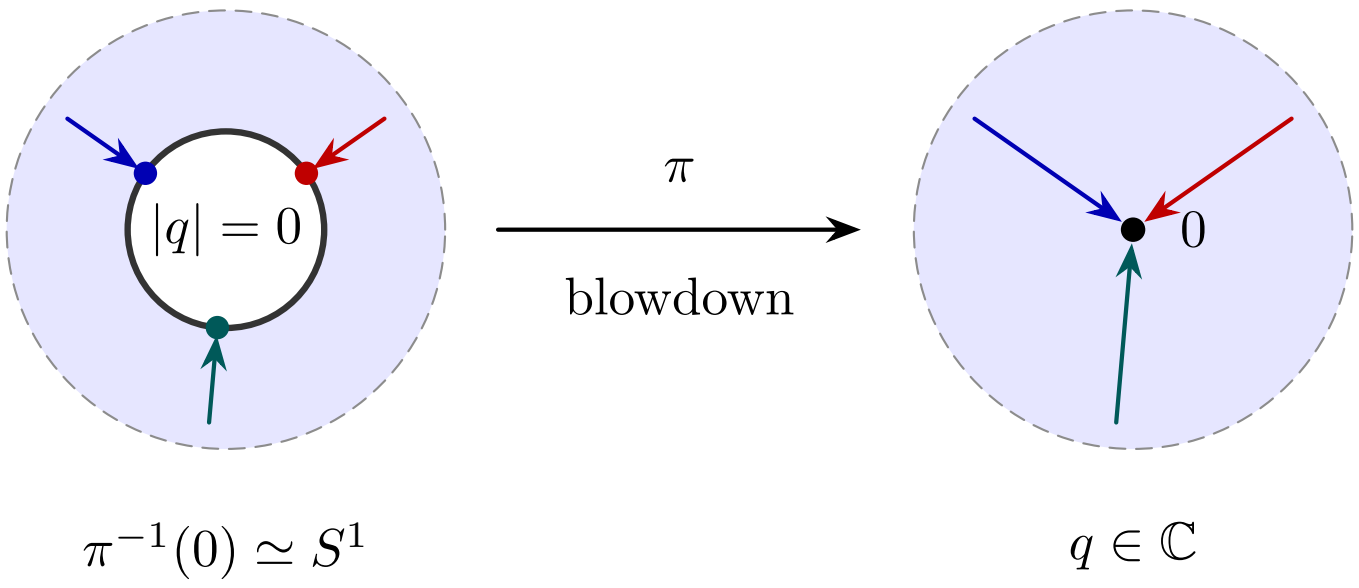
\begin{figure}[H]
\centering
\begin{tikzpicture}[
  >=Stealth,
  line cap=round,
  every node/.style={font=\small}
]
  \begin{scope}[shift={(-3,0)}]
    \fill[blue!10,even odd rule]
      (0,0) circle (1.45)
      (0,0) circle (.65);

    \draw[black!45,densely dashed]
      (0,0) circle (1.45);
    \draw[very thick,black!80]
      (0,0) circle (.65);

    \foreach \a/\col in {35/red!75!black,145/blue!70!black,265/teal!70!black}{
      \draw[thick,draw=\col,->]
        (\a:1.28)--(\a:.70);
      \fill[fill=\col]
        (\a:.65) circle (2.2pt);
    }

    \node at (0,0) {$|q|=0$};
    \node[below=10pt] at (0,-1.45)
      {$\pi^{-1}(0)\simeq S^1$};
  \end{scope}

  \draw[->,thick] (-1.2,0)--(1.2,0)
    node[midway,above=5pt] {$\pi$}
    node[midway,below=5pt] {blowdown};

  \begin{scope}[shift={(3,0)}]
    \fill[blue!10] (0,0) circle (1.45);
    \draw[black!45,densely dashed]
      (0,0) circle (1.45);

    \foreach \a/\col in {35/red!75!black,145/blue!70!black,265/teal!70!black}{
      \draw[thick,draw=\col,->]
        (\a:1.28)--(\a:.09);
    }

    \fill (0,0) circle (2.3pt);
    \node[right=5pt] at (0,0) {$0$};

    \node[below=10pt] at (0,-1.45)
      {$q\in\mathbb C$};
  \end{scope}

\end{tikzpicture}
\caption{The real oriented blowup of the plumbing disk
at $q=0$. }
\end{figure}

Recall the notation $T_e=-\log |q_e|$ used in Proposition \ref{prop:plumbenergy}.  Let us write 
$$
q_e=e^{-T_e-2\pi i\vartheta_e} \qquad \text{so that}\qquad   d^cT_e=d\vartheta_e.
$$
$T_e$ becomes large when $q_e$ approaches $0$. To describe the smooth behavior near $q_e=0$, introduce 
\begin{equation}\label{eq:ratios}
 \rho_e=T_e^{-1}=\frac1{-\log|q_e|}.
\end{equation}
We work with the new smooth structure which declares $(\rho_e,\vartheta_e)$ to be smooth
coordinates up to $\rho_e=0$.  It differs from the ordinary polar smooth
structure $(|q_e|, \vartheta_e)$. For example, 
\[
  \frac{d\rho_e}{d|q_e|}
  =
  \frac{1}{|q_e|(\log|q_e|)^2}
  \longrightarrow+\infty.
\]
Thus using $\rho_e$ as the boundary coordinate changes
the smooth structure, but not the underlying topology. The map to the original plumbing disk sends the entire boundary circle
to $q_e=0$.

 After the change of smooth structure in \eqref{eq:ratios}, the further blowups
below are ordinary real blowups of corners in the sense of \cite{HassellMazzeoMelrose1995}. With $m$ nodes, the local boundary variables form the orthant
$[0,\eps)^m_\rho$, together with $m$ angle variables and the moduli
parameters $s$ of the normalized components.  At a corner such as
$\rho_1=\rho_2=0$, a real corner blowup retains the positive ray
$[\rho_1:\rho_2]$.  Its new boundary therefore records the relative
rate at which the two inverse neck lengths vanish.  Blowing up all
coordinate faces of codimension at least two, in decreasing order of
codimension, also records ratios within any group whose first ratios
vanish.  Centers of the same codimension have disjoint lifts after
the preceding blowups, so their order is immaterial. This construction is an example of real wonderful compactification, see \cite{Gaiffi2003}.

\begin{figure}[H]
\centering
\begin{tikzpicture}[
  >=Stealth,
  line cap=round,
  line join=round,
  every node/.style={font=\small}
]
  \begin{scope}
    \fill[blue!8]
      (.8,0)--(3,0)--(3,3)--(0,3)--(0,.8)--cycle;

    \draw[thick] (.8,0)--(3,0);
    \draw[thick] (0,.8)--(0,3);

    \draw[densely dashed,black!40]
      (0,3)--(3,3)--(3,0);

    \draw[very thick,orange!85!black]
      (.8,0)--(0,.8);

    \foreach \blowupRatio/\raycolor in {0.2/blue!75!black,0.5/red!75!black,0.8/teal!70!black}{
      \draw[thick,draw=\raycolor,->]
        ({2.8*(1-\blowupRatio)},{2.8*\blowupRatio})
        --
        ({.87*(1-\blowupRatio)},{.87*\blowupRatio});

      \fill[fill=\raycolor]
        ({.8*(1-\blowupRatio)},{.8*\blowupRatio})
        circle (1.8pt);
    }

    \fill[orange!85!black] (.8,0) circle (1.6pt);
    \fill[orange!85!black] (0,.8) circle (1.6pt);

    \node[below=5pt] at (.8,0) {$[1:0]$};
    \node[left=5pt] at (0,.8) {$[0:1]$};

    \node[above=7pt] at (1.5,3) {Blown-up corner};
  \end{scope}

  \draw[->,thick]
    (3.65,1.5)--(5.15,1.5)
    node[midway,above=5pt] {$\pi$};

  \begin{scope}[shift={(6,0)}]
    \fill[blue!8] (0,0) rectangle (3,3);

    \draw[densely dashed,black!40]
      (0,3)--(3,3)--(3,0);

    \draw[->,thick]
      (0,0)--(3.25,0)
      node[right] {$\rho_1$};

    \draw[->,thick]
      (0,0)--(0,3.25)
      node[above] {$\rho_2$};

    \foreach \blowupRatio/\raycolor in {0.2/blue!75!black,0.5/red!75!black,0.8/teal!70!black}{
      \draw[thick,draw=\raycolor,->]
        ({2.8*(1-\blowupRatio)},{2.8*\blowupRatio})
        --
        ({.1*(1-\blowupRatio)},{.1*\blowupRatio});
    }

    \fill (0,0) circle (2pt);
    \node[below left=3pt] at (0,0) {$0$};

    \node[above=7pt] at (1.7,3) {Original corner};
  \end{scope}

\end{tikzpicture}
\caption{Real blowup of a two-dimensional corner.}
\label{fig:corner-blowup}
\end{figure}
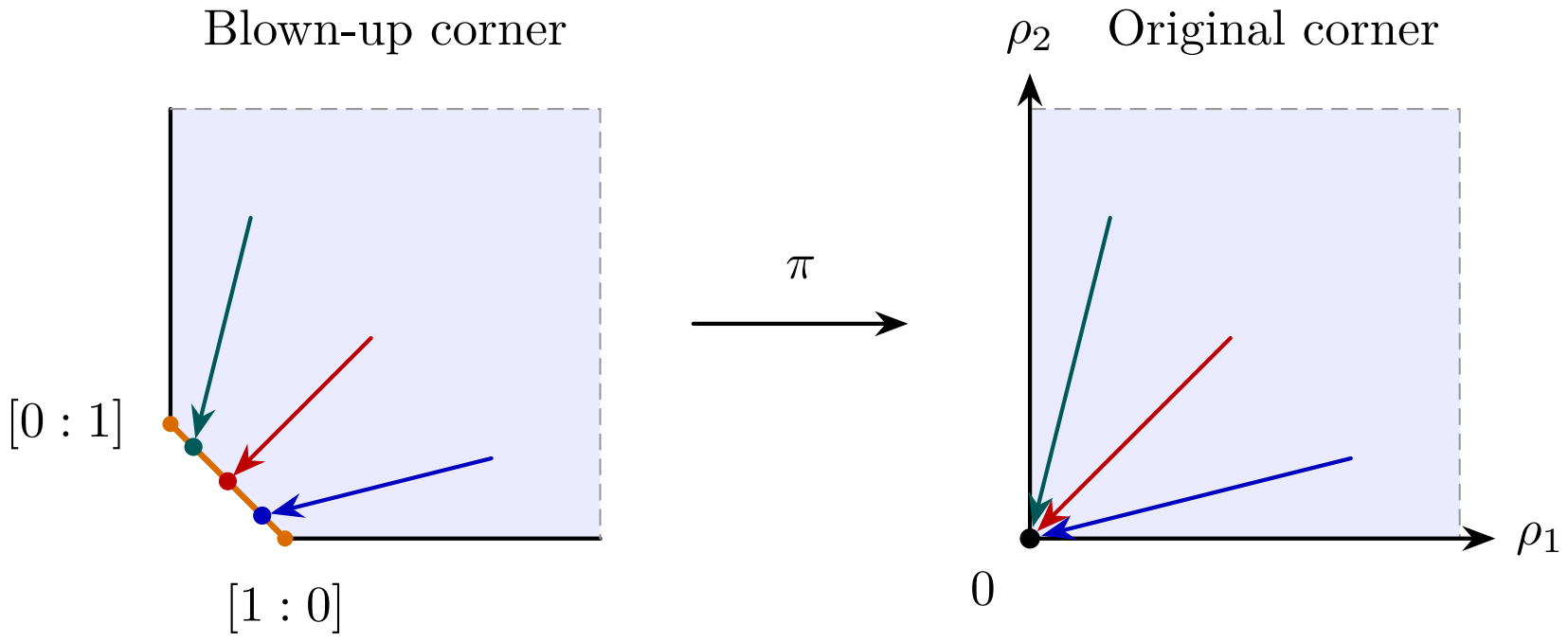

An explicit description of a local chart after blowup is obtained by ordering the inverse lengths, see \cite{Schultka}. 
On the sector $\rho_{e_1}\geq\cdots\geq\rho_{e_m}$, use
\begin{equation}\label{eq:sector}
 \rho_{e_1}=u_0,\quad \rho_{e_2}=u_0u_1,\quad\ldots,\quad
 \rho_{e_m}=u_0\cdots u_{m-1},\qquad 0\leq u_i\leq1\ (i>0).
\end{equation}
On the blown-up space, the $u_i$ extend as independent
smooth coordinates. Together with
the angular variables and the component parameters, they
give local coordinates
\begin{equation}\label{eq:boundary-coordinate}
  (u_0,\ldots,u_{m-1},
   \vartheta_{e_1},\ldots,\vartheta_{e_m},s)
\end{equation}
on the logarithmic resolution. The blowdown map on the radial variables is the monomial
map \eqref{eq:sector}. For example, when $m=2$, it is
\[
  (u_0,u_1)\longmapsto
  (\rho_{e_1},\rho_{e_2})=(u_0,u_0u_1).
\]
The face $u_0=0$ maps to the original corner, while $u_1$
retains the approach ratio.

The inequalities $u_i\leq1$ for $i>0$ specify the chosen
ordering sector. Near a point with $u_i=1$, a genuine
local chart allows that positive ratio to vary on both
sides of $1$. Thus these equal-order walls are not
boundary faces. The boundary hypersurfaces in the chart
are precisely the loci $u_i=0$. Simultaneous vanishing
of several $u_i$ describes their intersections.

The boundary faces of this resolution have a direct interpretation
in terms of dual graphs. Fix a nodal curve with dual graph $H$.
Its vertices correspond to the components of the normalization,
and its edges correspond to the nodes. Each edge $e\in E(H)$
labels a plumbing parameter $q_e$. Locally, the
stratum with dual graph $H$ is therefore defined by
\[
  q_e=0 \qquad \text{for all }e\in E(H).
\]
After the real oriented blowup, this stratum corresponds to the corner
\[
  \rho_e=0 \qquad \text{for all }e\in E(H),
\]
with the angular variables $\vartheta_e$ retained. If $H$ has
$m\geq2$ edges, blowing up this codimension-$m$ corner creates a
boundary hypersurface whose open part records the positive
projective ratios
\[
  [\rho_e]_{e\in E(H)},
  \qquad \rho_e>0.
\]
Since $T_e=\rho_e^{-1}$, they determine the relative neck
lengths through
\[
  \frac{T_e}{T_f}=\frac{\rho_f}{\rho_e}.
\]
Consequently, this open face describes simultaneous degeneration
of all nodes of $H$ with finite, positive ratios of neck lengths. The boundary of this new hypersurface records further separation
of scales. For example, $\rho_f/\rho_e\to0$ means that
$T_f/T_e\to\infty$. If several projective
coordinates vanish, their mutual ratios are not determined by
the first blowup. The subsequent blowups retain these ratios
as well. Thus the resolved boundary records both the dual graph
and, at its corners, a hierarchy of degeneration scales among
its edges. 

\begin{figure}[H]
\centering
\resizebox{\linewidth}{!}{%
\begin{tikzpicture}[
  font=\small,
  >=Latex,
  line cap=round,
  line join=round
]
  \definecolor{neckone}{RGB}{47,112,164}
  \definecolor{necktwo}{RGB}{132,88,165}
  \definecolor{frontface}{RGB}{204,119,45}

  \node at (4.15,4.1) {Two plumbing necks};
  \node at (12.3,4.1) {Blown-up corner};

  \begin{scope}[yshift=2.35cm]
    \def\surfaceoutline{%
      (-.8,0)
      .. controls (-.8,.95) and (.9,.95) .. (1.1,.22)
      -- (2.7,.22)
      .. controls (2.8,.95) and (4.2,.95) .. (4.3,.22)
      -- (7.5,.22)
      .. controls (7.6,.95) and (9.3,.95) .. (9.3,0)
      .. controls (9.3,-.95) and (7.6,-.95) .. (7.5,-.22)
      -- (4.3,-.22)
      .. controls (4.2,-.95) and (2.8,-.95) .. (2.7,-.22)
      -- (1.1,-.22)
      .. controls (.9,-.95) and (-.8,-.95) .. (-.8,0)
      -- cycle
    }

    \fill[blue!5] \surfaceoutline;
    \fill[neckone!22] (1.1,-.22) rectangle (2.7,.22);
    \fill[necktwo!22] (4.3,-.22) rectangle (7.5,.22);
    \draw[thick] \surfaceoutline;

    \foreach \xx in {1.1,2.7,4.3,7.5}{
      \draw[gray,densely dashed] (\xx,.22)
        arc[
          start angle=90,end angle=270,
          x radius=.09,y radius=.22
        ];
      \draw[gray] (\xx,-.22)
        arc[
          start angle=-90,end angle=90,
          x radius=.09,y radius=.22
        ];
    }

    \foreach \xx/\vv in {.1/1,3.5/2,8.4/3}{
      \begin{scope}[shift={(\xx,.22)}]
        \draw (-.45,.12)
          .. controls (-.25,-.20) and (.25,-.20)
          .. (.45,.12);
        \draw (-.2988,-.0336)
          .. controls (-.18,.17) and (.18,.17)
          .. (.2988,-.0336);
      \end{scope}
      \node at (\xx,-.36) {$C_{v_{\vv}}$};
    }

    \draw[<->,neckone] (1.13,.65) -- (2.67,.65)
      node[midway,above] {$T_1=L$};
    \draw[<->,necktwo] (4.33,.65) -- (7.47,.65)
      node[midway,above] {$T_2=2L$};

    \node[neckone,below] at (1.9,-.28)
      {$q_1=e^{-L}$};
    \node[necktwo,below] at (5.9,-.28)
      {$q_2=e^{-2L}$};
  \end{scope}

  \draw[thick,neckone] (.1,.45) -- (3.5,.45)
    node[midway,above] {$e_1$};
  \draw[thick,necktwo] (3.5,.45) -- (8.4,.45)
    node[midway,above] {$e_2$};

  \foreach \xx/\vv in {.1/1,3.5/2,8.4/3}{
    \filldraw[fill=white,thick] (\xx,.45) circle (2pt);
    \node[below=4pt] at (\xx,.45) {$v_{\vv}$};
  }
  \node[left] at (-.35,.45) {$H:$};

  \begin{scope}[shift={(10.8,.55)}]
    \fill[gray!7]
      (1.2,0) -- (3,0) -- (3,2.8)
      -- (0,2.8) -- (0,1.2) -- cycle;

    \draw[->] (1.2,0) -- (3.2,0)
      node[right] {$\rho_1$};
    \draw[->] (0,1.2) -- (0,3.05)
      node[above] {$\rho_2$};

    \draw[very thick,frontface] (0,1.2) -- (1.2,0);

    \filldraw[draw=frontface,fill=white]
      (0,1.2) circle (2pt);
    \filldraw[draw=frontface,fill=white]
      (1.2,0) circle (2pt);

    \node[left] at (0,1.2) {$[0:1]$};
    \node[below] at (1.2,0) {$[1:0]$};

    \draw[->,thick,neckone] (2.8,1.4) -- (.88,.44);
    \node[neckone] at (1.9,1.9)
      {$\rho_1/\rho_2=2$};

    \fill[frontface] (.8,.4) circle (3pt);
    \node[left=8pt,inner sep=1pt] at (.8,.4)
      {$[2:1]$};

  \end{scope}
\end{tikzpicture}%
}
\caption{Simultaneous degeneration at comparable scales.}
\label{fig:comparable-plumbing-scales}
\end{figure}
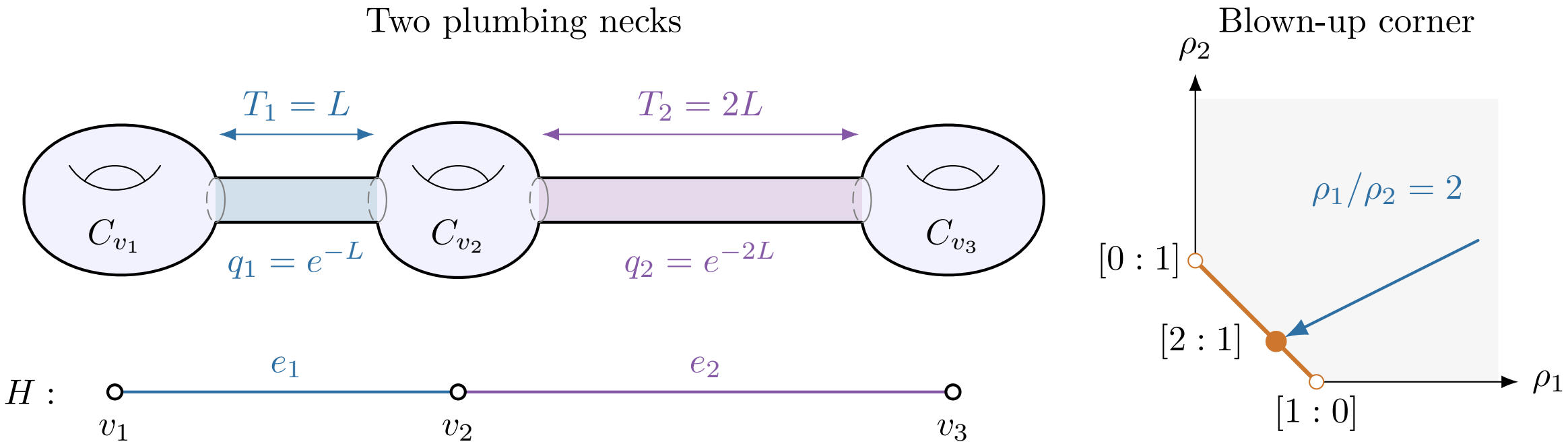

Let $\overline{\mathcal M}_{g,n}$ denote the Deligne--Mumford
compactification of $\mathcal M_{g,n}$, parametrizing connected
stable $n$-pointed nodal curves of arithmetic genus $g$.

\begin{definition}[Logarithmic resolution]
We denote by $\Mhat_{g,n}$ the space obtained from
$\overline{\mathcal M}_{g,n}$ by the following construction (see \cite{HassellMazzeoMelrose1995,MelroseZhu2019,Gaiffi2003}). First take the real oriented blowup of the nodal boundary,
then introduce the logarithmic smooth structure defined locally
by $\rho_e=(-\log|q_e|)^{-1}$, and finally blow up all boundary
faces of codimension at least two, in decreasing order of
codimension. We call $\Mhat_{g,n}$ the
\emph{logarithmic resolution} of
$\overline{\mathcal M}_{g,n}$.
\end{definition}

The above constructions in local plumbing charts
are compatible with coordinate changes and the finite
automorphism groups of stable curves. Indeed, after relabeling the nodes, a change of plumbing
coordinates has the form $q'_e=a_e(q,s)q_e$, where $a_e$
is holomorphic and nowhere vanishing. Hence
\[
  \rho'_e=\frac{\rho_e}{1-\rho_e\log|a_e|},
  \qquad
  \vartheta'_e=\vartheta_e-\frac{1}{2\pi}\arg a_e
  \pmod{1}.
\]
Since $q_e=e^{-1/\rho_e-2\pi i\vartheta_e}$ extends
smoothly and vanishes to infinite order at $\rho_e=0$,
each $\rho'_e$ is a positive smooth multiple of $\rho_e$.
These coordinate changes therefore lift smoothly through
the successive corner blowups. They therefore define
a compact orbifold with corners, equipped with a natural
blowdown map
\[
  \Mhat_{g,n}\longrightarrow\overline{\mathcal M}_{g,n}
\]
that identifies its interior with $\mathcal M_{g,n}$.
Its boundary retains the plumbing angles and the projective
scale data described above.

\subsubsection{The Kirchhoff current and the plumbing correction}\label{sec:Kirchhoff-current}

 Proposition \ref{prop:plumbenergy} reduces the computation of Green energy near degenerating curves to a finite-dimensional minimization problem
\[
 -F(q,s;P)=\min_{\sfB \jj=P_H}
 \left\{\frac12\sum_e T_e|\jj_e|^2+\mathscr A(q,s;P,\jj)\right\}.
\]

The leading neck energy $\frac12\sum_e T_e|\jj_e|^2$ has a natural interpretation in
electrical network theory. Regard the dual graph $H$ as a
network whose edge $e$ has resistance $T_e=-\log|q_e|>0$.
The source \(
  P_v=\sum_{z_i\in C_v}\pp_i
\) at a vertex $v$ is the total original source
on the corresponding component. An edge current $\jj$ satisfies conservation at every vertex
precisely when $\mathsf B\jj=P_H$. The \emph{Kirchhoff current} is the unique minimizer
\begin{equation}\label{eq:kirchhoff-current}
  \jj^0
  =
  \underset{\mathsf B\jj=P_H}{\operatorname{argmin}}
  \frac12\sum_{e\in E(H)}T_e|\jj_e|^2.
\end{equation}

\begin{figure}[H]
\centering
\begin{tikzpicture}[
  scale=.9,
  font=\small,
  >=latex,
  line cap=round
]

\begin{scope}[rotate=37.65]
  \draw[thick]
    (0,0) -- (1.65,0)
    -- (1.72,.09) -- (1.86,-.09)
    -- (2,.09) -- (2.14,-.09)
    -- (2.28,.09) -- (2.42,-.09)
    -- (2.56,.09) -- (2.70,-.09)
    -- (2.77,0) -- (4.4204,0);
\end{scope}

\begin{scope}[shift={(3.5,2.7)},rotate=-37.65]
  \draw[thick]
    (0,0) -- (1.65,0)
    -- (1.72,.09) -- (1.86,-.09)
    -- (2,.09) -- (2.14,-.09)
    -- (2.28,.09) -- (2.42,-.09)
    -- (2.56,.09) -- (2.70,-.09)
    -- (2.77,0) -- (4.4204,0);
\end{scope}

\draw[thick]
  (0,0) -- (2.8,0)
  -- (2.9,.09) -- (3.1,-.09)
  -- (3.3,.09) -- (3.5,-.09)
  -- (3.7,.09) -- (3.9,-.09)
  -- (4.1,.09) -- (4.2,0) -- (7,0);

\node[rotate=37.65] at (2.1,1.05)
  {$e_1:\ T_1$};
\node[rotate=-37.65] at (4.9,1.05)
  {$e_2:\ T_2$};
\node at (3.5,.35)
  {$e_3:\ T_3$};

\draw[->,thick,blue!70!black]
  (1.05,1.25) -- (2.25,2.18);
\node[rotate=37.65,blue!70!black] at (1.45,1.90)
  {$\mathbf j_1$};

\draw[->,thick,blue!70!black]
  (4.75,2.18) -- (5.95,1.25);
\node[rotate=-37.65,blue!70!black] at (5.55,1.90)
  {$\mathbf j_2$};

\draw[->,thick,blue!70!black]
  (2.5,-.5) -- (4.5,-.5);
\node[blue!70!black] at (3.5,-.8)
  {$\mathbf j_3$};

\draw[->,thick,orange!80!black]
  (-1.5,0) -- (-.12,0);
\node[orange!80!black] at (-.85,.3)
  {$P_{v_1}$};

\draw[->,thick,orange!80!black]
  (3.5,3.9) -- (3.5,2.82);
\node[right,orange!80!black] at (3.5,3.4)
  {$P_{v_2}$};

\draw[->,thick,orange!80!black]
  (8.5,0) -- (7.12,0);
\node[orange!80!black] at (7.85,.3)
  {$P_{v_3}$};

\fill (0,0) circle (2.5pt);
\fill (3.5,2.7) circle (2.5pt);
\fill (7,0) circle (2.5pt);

\node[below left] at (0,0) {$v_1$};
\node[below] at (3.5,2.6) {$v_2$};
\node[below right] at (7,0) {$v_3$};

\node at (3.5,-1.4) {$
  P_{v_1}=\mathbf j_1+\mathbf j_3,\quad
  P_{v_2}=\mathbf j_2-\mathbf j_1,\quad
  P_{v_3}=-\mathbf j_2-\mathbf j_3
$};


\end{tikzpicture}
\caption{The dual graph as an electrical network.}
\label{fig:kirchhoff-network}
\end{figure}
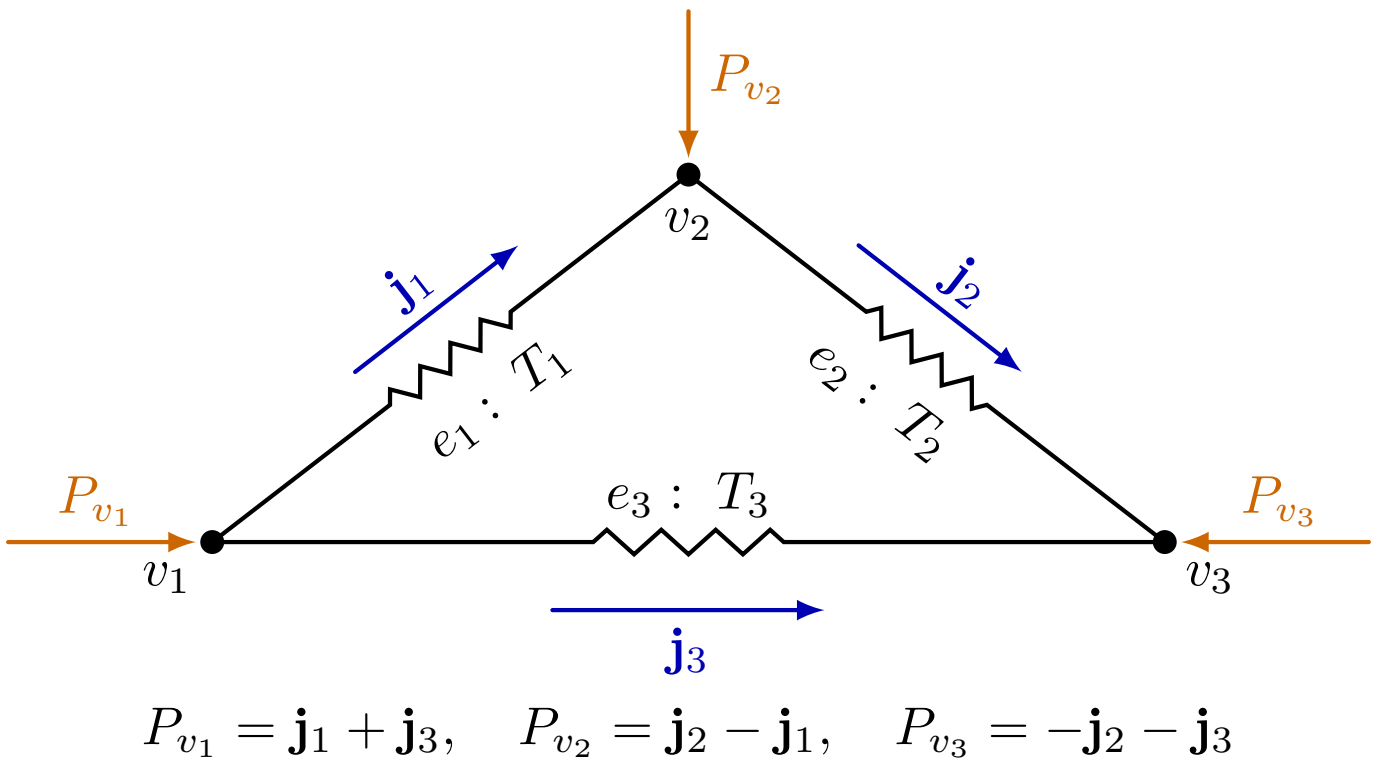

In our plumbing problem, $\jj^0$ is thus the current
determined by the leading neck energy. The full minimizing current $\jj^{\mathscr A}$
also incorporates the contribution
$\mathscr A(q,s;P,\jj)$ from the remaining energy. Multiplying all $T_e$ by the same positive
constant leaves $\jj^0$ unchanged. Its dependence on
degeneration scales is therefore through their projective
ratios. The multiscale limits of Kirchhoff currents on an
iterated blowup of projective resistance parameters
were studied in \cite{GKN}. Smooth extension
of the corresponding current matrix in Schwinger
parameters was established in \cite{Wang}.
We give a direct proof adapted to the coordinates
\eqref{eq:sector}, which also allows us to control the
plumbing correction. We show that both currents extend
smoothly in the resolved coordinates and that
$\jj^{\mathscr A}-\jj^0$ is $u_0$ times a smooth function.
In particular, their restrictions agree on the face
$u_0=0$, where all the necks in the plumbing chart
degenerate.

To get some idea about the general result, consider a simple example of two parallel edges
carrying a total source $\pp$.  The minimum of
$\frac{1}{2}T_1|\jj_1|^2+\frac{1}{2}T_2|\jj_2|^2$, subject to $\jj_1+\jj_2=\pp$, is attained at
\[
 \jj_1=\frac{\rho_1}{\rho_1+\rho_2}\pp,\qquad
 \jj_2=\frac{\rho_2}{\rho_1+\rho_2}\pp.
\]
On the resolved sector
$\rho_1=u_0$, $\rho_2=u_0u_1$, the currents are
$\pp/(1+u_1)$ and $u_1\pp/(1+u_1)$, which are smooth up to both
$u_0=0$ and $u_1=0$.  The following argument gives this conclusion
for every connected graph $H$.

Choose a spanning tree of $H$. An edge not belonging to
the tree is called a \emph{chord}. For each chord $e$,
there is a unique path in the tree joining its endpoints.
Traversing $e$ in its chosen orientation and returning
along this tree path gives an oriented cycle, called
the \emph{fundamental cycle associated with $e$}. Represent this cycle by an edge vector: its coefficient
is $+1$ on an edge traversed in its chosen orientation,
$-1$ on an edge traversed in the opposite orientation,
and $0$ on every other edge. In particular, its coefficient
on $e$ is $+1$, and its coefficients on all other chords
are zero. If $e$ is a loop, its fundamental cycle consists
of $e$ alone.

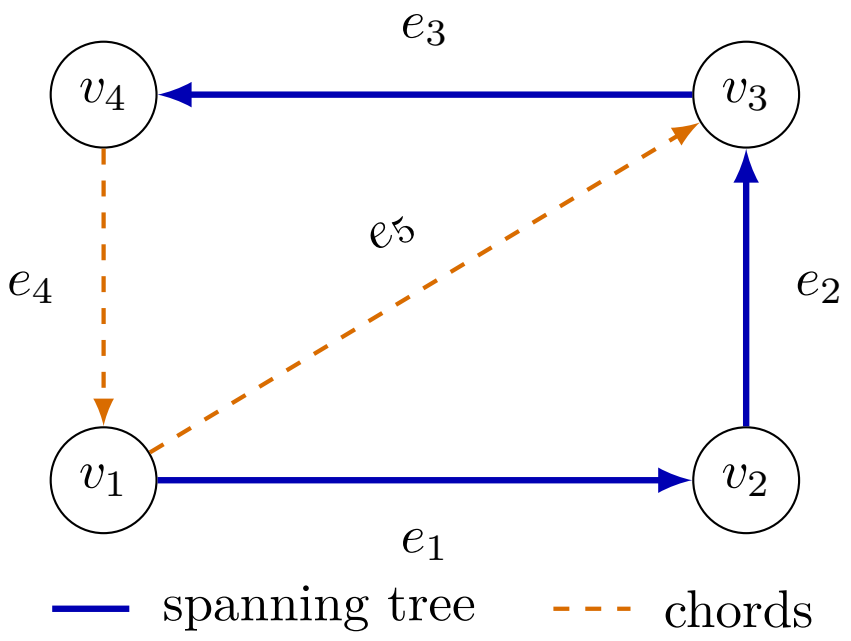
\begin{figure}[H]
\centering

\begin{minipage}[t]{0.57\textwidth}
\vspace{0pt}
\centering
\begin{tikzpicture}[
  scale=0.85,
  >=latex,
  vertex/.style={
    circle, draw=black, fill=white,
    minimum size=7mm, inner sep=0pt
  },
  tree/.style={
    draw=blue!70!black, very thick, ->
  },
  chord/.style={
    draw=orange!85!black, thick, dashed, ->
  },
  every node/.style={font=\small}
]
\node[vertex] (v1) at (0,0) {$v_1$};
\node[vertex] (v2) at (5,0) {$v_2$};
\node[vertex] (v3) at (5,3) {$v_3$};
\node[vertex] (v4) at (0,3) {$v_4$};

\draw[tree] (v1) -- node[below=5pt] {$e_1$} (v2);
\draw[tree] (v2) -- node[right=5pt] {$e_2$} (v3);
\draw[tree] (v3) -- node[above=5pt] {$e_3$} (v4);

\draw[chord] (v4) -- node[left=5pt] {$e_4$} (v1);
\draw[chord] (v1) --
  node[midway, above=5pt, sloped] {$e_5$} (v3);

\draw[blue!70!black, very thick]
  (-0.4,-1) -- (0.2,-1);
\node[anchor=west] at (0.3,-1) {spanning tree};

\draw[orange!85!black, thick, dashed]
  (3.5,-1) -- (4.1,-1);
\node[anchor=west] at (4.2,-1) {chords};
\end{tikzpicture}
\end{minipage}
\hfill
\begin{minipage}[t]{0.40\textwidth}
\vspace{0pt}
\centering
\[
  \mathsf C=
  \begin{pmatrix}
    1 & -1\\
    1 & -1\\
    1 &  0\\
    {\color{red}1} &  {\color{red}0}\\
    {\color{red}0} &  {\color{red}1}
  \end{pmatrix},
  \qquad
  a=
  \begin{pmatrix}
    a_1\\ a_2\\ a_3\\ 0\\ 0
  \end{pmatrix}.
\]
\[
  j=a+\mathsf C
  \begin{pmatrix}
    z_1\\ z_2
  \end{pmatrix}.
\]
\end{minipage}

\caption{A spanning tree and its fundamental cycles.}
\label{fig:tree-fundamental-cycles}
\end{figure}

Let $\sfC$ be the matrix whose columns are these fundamental
cycle vectors, with the columns ordered in the same way
as the chords. Its rows are indexed by the edges of $H$.
Thus the submatrix formed by the chord rows is the identity
matrix (red block in Figure \ref{fig:tree-fundamental-cycles}), and
\[
  \sfB\sfC=0.
\]
The fundamental cycles form a basis of the cycle space
$\ker\sfB$, which has dimension
\[
  b_1(H)=|E(H)|-|V(H)|+1.
\]

Let $a(P)$ be the unique current supported on the tree
satisfying $\sfB a=P_H$. Every compatible current
$\jj$, meaning $\sfB\jj=P_H$, therefore has a unique
representation
\[
  \jj=a+\sfC z,
  \qquad
  z\in(\mathbb R^N)^{b_1(H)}.
\]
The entries of $z$ are precisely the currents on the
chords. Here the matrices act on the edge index,
separately in each of the $N$ source coordinates.

$\frac12\sum_e T_e|\jj_e|^2$ is quadratic in $z$, whose variation determines  the Kirchhoff current $\jj^0$ by 
\[
\sfC^tT\jj^0=0. 
\]
Here $T=\operatorname{diag}(T_e)$ and $\sfC^t$ is the transpose of $\sfC$. This is solved by 
\[
z=-(\sfC^t T \sfC)^{-1} \sfC^t T a \quad \Longrightarrow \quad \jj^0=a-\sfC(\sfC^t T \sfC)^{-1} \sfC^t T a.
\]
Set 
$$
K=\sfC(\sfC^t T \sfC)^{-1} \sfC^t \quad \text{so}\quad  \jj^0=a-K Ta. 
$$
\begin{lemma}\label{lem:Kirchhoff-smooth} The Kirchhoff current  $\jj^0$ extends smoothly to every sector \eqref{eq:sector}.  Moreover
$K=u_0\widetilde K$ with $\widetilde K$ smooth.
\end{lemma}
\begin{proof}
Fix an ordering sector.  Construct its spanning tree by processing
edges in decreasing order of $\rho_e$, accepting an edge unless it
creates a cycle.  When an edge $e$ is rejected, all the tree edges
$f$ in its fundamental cycle have already been accepted.  Therefore
$\rho_e/\rho_f$ is a product of the ratio coordinates in
\eqref{eq:sector}, and is smooth even when some of those ratios
vanish.

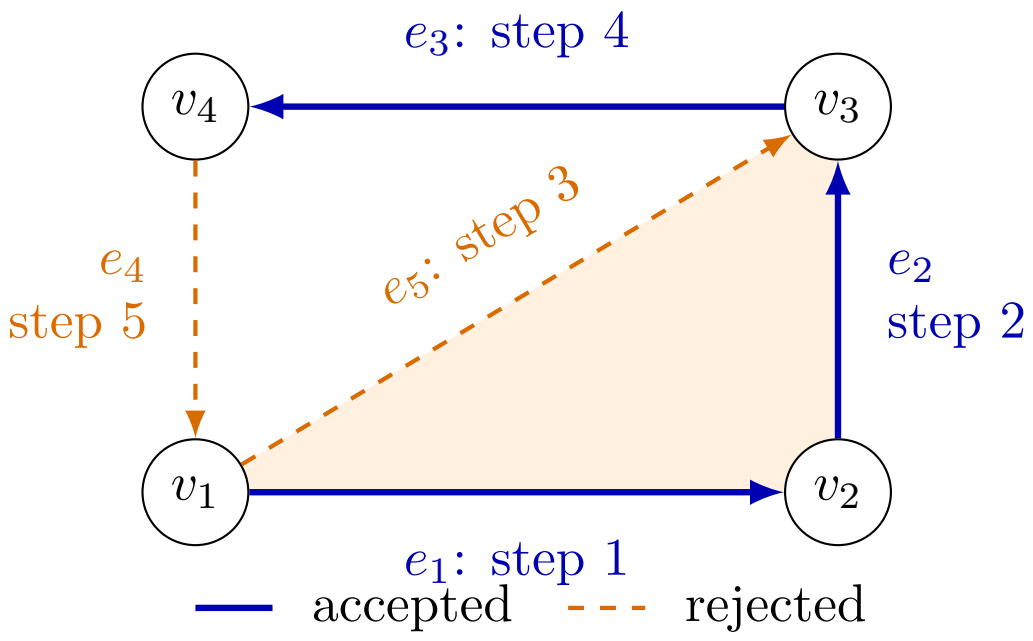
\begin{figure}[H]
\centering
\begin{minipage}[t]{0.53\textwidth}
\vspace{0pt}
\centering
\begin{tikzpicture}[
  x=0.85cm, y=0.85cm,
  >=latex,
  vertex/.style={
    circle, draw=black, fill=white,
    minimum size=7mm, inner sep=0pt
  },
  tree/.style={blue!70!black, very thick, ->},
  chord/.style={orange!85!black, thick, dashed, ->},
  every node/.style={font=\small}
]

\fill[orange!12] (0,0) -- (5,0) -- (5,3) -- cycle;

\node[vertex] (v1) at (0,0) {$v_1$};
\node[vertex] (v2) at (5,0) {$v_2$};
\node[vertex] (v3) at (5,3) {$v_3$};
\node[vertex] (v4) at (0,3) {$v_4$};

\draw[tree] (v1) --
  node[below=5pt] {$e_1$: step 1} (v2);
\draw[tree] (v2) --
  node[right=5pt, align=left] {$e_2$\\step 2} (v3);
\draw[tree] (v3) --
  node[above=5pt] {$e_3$: step 4} (v4);

\draw[chord] (v4) --
  node[left=5pt, align=right] {$e_4$\\step 5} (v1);
\draw[chord] (v1) --
  node[midway, above=5pt, sloped]
    {$e_5$: step 3} (v3);

\draw[blue!70!black, very thick]
  (0,-0.9) -- (0.6,-0.9);
\node[anchor=west] at (0.75,-0.9) {accepted};

\draw[orange!85!black, thick, dashed]
  (2.9,-0.9) -- (3.5,-0.9);
\node[anchor=west] at (3.65,-0.9) {rejected};

\end{tikzpicture}
\end{minipage}
\hfill
\begin{minipage}[t]{0.44\textwidth}
\vspace{0pt}
\small
Choose the ordering sector
\[
  \rho_{e_1}\ge\rho_{e_2}\ge\rho_{e_5}
  \ge\rho_{e_3}\ge\rho_{e_4}.
\]
\begin{tabular}{cll}
  Step & Edge & Decision\\ \hline
  1 & $e_1$ & Accept\\
  2 & $e_2$ & Accept\\
  3 & $e_5$ & Reject: creates a cycle\\
  4 & $e_3$ & Accept: connects $v_4$\\
  5 & $e_4$ & Reject: creates a cycle
\end{tabular}

\end{minipage}

\caption{With
\(
  u_1=\frac{\rho_{e_2}}{\rho_{e_1}},\ \ 
  u_2=\frac{\rho_{e_5}}{\rho_{e_2}},
\)
we obtain
\(
  \frac{\rho_{e_5}}{\rho_{e_1}}=u_1u_2,\ \ 
  \frac{\rho_{e_5}}{\rho_{e_2}}=u_2
\)
which are smooth.}
\label{fig:ordered-spanning-tree}
\end{figure}
 Denote the matrices \(
 M_c=\sfC^tT\sfC, \ \  D_c=\operatorname{diag}(\rho_e:e\text{ a chord}) 
\).  We have
\[
 (D_cM_c)_{ee'}=\delta_{ee'}+
       \sum_{f\text{ in tree}}\frac{\rho_e}{\rho_f}\sfC_{fe}\sfC_{fe'}.
\]
Every entry $ (D_cM_c)_{ee'}$ thus extends smoothly.  On the interior this matrix is
similar to 
\[
D_c^{1/2}M_c D_c^{1/2}\geq I. 
\]
So $\det(D_cM_c)\geq 1$ and remains so by continuity at the boundary.  Its inverse $(D_cM_c)^{-1}$ is therefore smooth there. Also $D_c\sfC^tT$ is smooth by the same ratio calculation. It follows that
\[
\jj^0=a-\sfC M_c^{-1} \sfC^t T a=a-\sfC(D_cM_c)^{-1}D_c \sfC^t T a
\]
is smooth. Since every diagonal entry of $D_c$ contains a factor $u_0$,
\[
K= \sfC M_c^{-1}\sfC^t=\sfC(D_cM_c)^{-1}D_c\sfC^t
\]
is divisible by $u_0$, proving the assertion for $K$.
\end{proof}

\begin{lemma}\label{lem:network}
The full minimizer $\jj^{\mathscr A}$ in \eqref{eq:plumbenergy}
extends smoothly to every sector \eqref{eq:sector}.  Moreover $\jj^{\mathscr A}-\jj^0$ is
divisible by $u_0$.
\end{lemma}
\begin{proof} By composing with a fixed linear projection onto the
subspace $\sfB\jj=P_H$, we extend $\mathscr A$ to a
quadratic form in the independent variables $(P,\jj)$.
Write
\[
 \mathscr A=\tfrac12\jj^tA\jj+b^t\jj+c,
 \qquad A=A^t.
\]
The coefficients of $A$ are independent of the sources, $b$ is
linear in them, and $c$ is quadratic.  They are smooth in $(q,s)$
by Proposition~\ref{prop:plumbenergy}.  The minimizer $\jj^{\mathscr A}$ is the stationary point of 
$$
\tfrac12\jj^t T \jj+\tfrac12\jj^tA\jj+b^t\jj+c
$$
under the variation of $z$, where $\jj=a+\sfC z$.  Thus 
$$
\sfC^t T\jj^{\mathscr A}+\sfC^t(A\jj^{\mathscr A}+ b)=0. 
$$
Subtracting $\sfC^tT\jj^0=0$ gives $\jj^{\mathscr A}-\jj^0=-K(A\jj^{\mathscr A}+b)$. Hence
\begin{equation}\label{eq:fullmin}
 \jj^{\mathscr A}=(I+KA)^{-1}(\jj^0-Kb),\qquad
 \jj^{\mathscr A}-\jj^0=-(I+KA)^{-1}K(A\jj^0+b).
\end{equation}
Since $K=u_0\widetilde K$ by Lemma \ref{lem:Kirchhoff-smooth}, the inverse $(I+KA)^{-1}$ exists for small $u_0$.  Formula \eqref{eq:fullmin} proves both smoothness and the claimed
vanishing of $\jj^{\mathscr A}-\jj^0$.  
\end{proof}

\begin{remark}
The choice of a spanning tree is only a device for proving the lemma.
Different choices give the same current, hence the same smooth extensions.  At an
equal-order wall, the ratios used in the fixed-tree formula remain
smooth and bounded when continued a little beyond $1$.  Its
determinant remains nonzero there.  Thus the formula is smooth across
the wall.
\end{remark}

\subsubsection{The stationary energy and the boundary forms}\label{sec:stat-energy-boundary}

In this subsection, we write $\jj=\jj^{\mathscr A}$
for the minimizing edge current and $-F(q,s;P)$ for
the minimum energy in \eqref{eq:plumbenergy}. We next analyze the boundary behavior of the Green curvature \eqref{eq:theta}
\[
 \Theta_g(P)=\frac12\sum_i|\pp_i|^2\psi_i+\dd \dc F.
\]

Introduce \(\beta= \dc F\). Since $d^cT_e=d\vartheta_e$ with the convention \eqref{eq:ratios}, we have
\begin{equation}\label{eq:betastationary}
 \beta=-\tfrac12\sum_e|\jj_e|^2\dd\vartheta_e
         -(\dc_{q,s}\mathscr A)(q,s;P,\jj).
\end{equation}
Here $\dc_{q,s}$ differentiates the coefficients while holding $P$
and $\jj$ fixed.  The derivative of $\jj$ does not occur by the stationary condition. 

The regularized Green energy $F$ generally diverges as
the necks grow. However, $\beta$ extends smoothly to the logarithmic resolution. To see this, recall
\[
q_e=\exp\!\left(	-\frac{1}{\rho_e}-2\pi i\vartheta_e\right),
\qquad \rho_e>0.
\]
Thus the plumbing parameter \(q_e\), and the coefficients of \(dq_e\), vanish to infinite order at the logarithmic boundary. Consequently the terms of $\dc_{q,s}\mathscr A$ containing $\dd q_e$ or $\dd\bar q_e$ restrict to zero when that node forms. Proposition~\ref{prop:plumbenergy} and Lemma~\ref{lem:network}
therefore extend $\beta$ smoothly. Since
$ \Theta_g(P)=\frac12\sum_i|\pp_i|^2\psi_i+\dd \beta$, we find that the Green curvature $\Theta_g$ is also smoothly extended to the logarithmic resolution.

We next evaluate their boundary values that will be used for Stokes' calculations. Consider the boundary hypersurface associated with a dual graph $H$.  In local coordinate \eqref{eq:boundary-coordinate} of the logarithmic resolution, the hypersurface is $u_0=0$, so all its node parameters $\rho_e$ vanish  and $\jj=\jj^0$ by Lemma \ref{lem:network}.  On the hypersurface $H$, we are left with the resolved ratio variables $(u_1,\cdots,u_{m-1})$, the angle variables $(\vartheta_{e_1},\ldots,\vartheta_{e_m})$, and the component-moduli variable $(s)$. Put
\[
 f_e=\tfrac12|\jj_e^0|^2,\qquad
 b_H=\left.\sum_v\dc_sF_v(s;P'_v(\jj))\right|_{\jj=\jj^0}.
\]
In the definition of $b_H$, the component energy $F_v$ is differentiated
at fixed node sources before the limiting current $\jj^0$ is substituted.
The nodal identity \eqref{eq:nodalA} gives
\begin{equation}\label{eq:boundaryforms}
 \beta|_H=b_H-\sum_e f_e\dd\vartheta_e,\qquad
 \Theta_g|_H=\Theta_H^0-\sum_e\dd f_e\wedge\dd\vartheta_e,
 \qquad \Theta_H^0=\frac12\sum_i|\pp_i|^2\psi_i|_H+\dd b_H.
\end{equation}
In the chosen plumbing chart, the forms $b_H$ and
$\Theta_H^0$ contain no angular differentials and their
coefficients are independent of the angles. The
notation $|_H$ includes the resolved ratio variables. At fixed ratios $\jj^0$ is fixed, so restriction to component-moduli
directions gives
\begin{equation}\label{eq:componenttheta}
 \Theta_H^0|_{(u_1,\cdots,u_{m-1})\ \text{fixed}}=
                  \sum_v\Theta_{g_v}(P'_v(\jj^0)).
\end{equation}
In contrast, the full form
\eqref{eq:boundaryforms} retains the mixed terms involving a ratio
differential and a component differential. 

Source differentiation is compatible with the extension. Indeed, for
$\eta=(\eta_1,\ldots,\eta_n)$ with $\sum_i\eta_i=0$, set
\begin{equation}\label{eq:source-differentiation}
 \Deta f(P)=\left.\frac{\dd}{\dd\varepsilon}
                          f(P+\varepsilon\eta)\right|_{\varepsilon=0}.
\end{equation}
Differentiating
\eqref{eq:fullmin} and \eqref{eq:betastationary} gives
\begin{align}
 \Deta \jj&=(I+KA)^{-1}(\Deta \jj^0-K\Deta b),\label{eq:sourcej}\\
 \Deta\beta&=-\sum_e \jj_e\cdot\Deta \jj_e\,\dd\vartheta_e
 -\Deta^{\rm explicit}\dc_{q,s}\mathscr A
 -(\partial_{\jj}\dc_{q,s}\mathscr A)\cdot \Deta \jj.\label{eq:sourcebeta}
\end{align}
The $\Deta^{\rm explicit}$ in the second line holds $\jj$ fixed.
All coefficients on the right extend smoothly.  Higher source
derivatives do as well. In fact $\jj$ is linear and $\beta,\Theta_g$
are quadratic in the sources.

\begin{proposition}\label{prop:extension}
The forms $\beta,\Theta_g, \psi_i$, and all source derivatives extend smoothly to the logarithmic resolution  $\Mhat_{g,n}$ .  Their
boundary values are \eqref{eq:boundaryforms}--\eqref{eq:componenttheta}.
The integrals \eqref{eq:vertices} converge absolutely and are
homogeneous polynomials of degree $2Ng$.
\end{proposition}
\begin{proof} We have shown the smooth extension above. The integrand in \eqref{eq:vertices} is now a smooth top-degree
form on a compact orbifold with corners, which proves absolute
convergence on its interior.  Moreover $\Theta_g$ is quadratic
in $P$, with smooth coefficient forms on this same compact space.
Its $Ng$th divided power is consequently a homogeneous
polynomial of degree $2Ng$.  
\end{proof}

\subsection{Stokes' theorem on the logarithmic resolution}\label{sec:curveStokes}

For a compact oriented manifold with corners, Stokes' theorem has
the usual form
\[
 \int_M\dd\omega=\int_{\partial M}\omega,
 \qquad \deg\omega=\dim M-1.
\]
The right side is the sum over boundary hypersurfaces, each oriented
by placing the outward normal first. Their intersections have
codimension at least two and give no additional terms. The formula
follows from integration by parts in local quadrant charts and a
partition of unity. On an orbifold chart the integrals are divided
by the order of the finite automorphism group, so the same formula
holds for our compact logarithmic resolution.

In this section, we apply Stokes' theorem to the logarithmic resolution  $\Mhat_{g,n}$ and derive several identities that will be used to quantize BCOV theory. 

\subsubsection{Metric independence}

The integrals \eqref{eq:vertices} are absolutely convergent by Proposition~\ref{prop:extension}. The forms $\psi_i$ depend on the chosen Hermitian metrics by \eqref{eq:psicurvature}.  We now prove that integrals \eqref{eq:vertices} do not depend on the chosen Hermitian metrics,  and then
compare the integrals under forgetful maps.

For stable retained data $(g,n)$, let 
 $$
 f_m:\Mbar_{g,n+m}\to\Mbar_{g,n}
 $$ 
 forget the last $m$ markings and stabilize the curve. Give these markings sources
$Q'=(\qq_1,\ldots,\qq_m)$, with
$\sum_i \pp_i+\sum_a\qq_a=0$, and put
\begin{equation}\label{eq:ancestorintro}
 U^{(m)}_{g;n,\boldsymbol\ell}(P;Q')=
 \int_{\cM_{g,n+m}}
       \frac{\Theta_g(P,Q')^{Ng}}{(Ng)!}
       \prod_{i=1}^n(f_m^*\psi_i)^{\ell_i},
 \qquad |\boldsymbol\ell|=(3-N)g+n+m-3.
\end{equation}
These are called the \emph{ancestor coefficients}.
Their convergence and polynomiality follow similarly by Proposition \ref{prop:extension}, because
the pulled-back $f_m^*\psi_i$ are smooth on the compactification.

\begin{definition}
On a face with $m$ nodes, we call a form \emph{angle-basic} if it is
pulled back from the component and ratio variables, without the
node angles $\vartheta_e$.
\end{definition}

\begin{lemma}\label{lem:angular}
For an angle-basic form $K$, the integral over all node angles of
$\Theta_g^aK$ on a boundary face is zero.
\end{lemma}
\begin{proof}
By \eqref{eq:boundaryforms}, every angle must come from a factor
$-\dd f_e\wedge\dd\vartheta_e$, where $f_e=|\jj_e^0|^2/2$.
For fixed sources, the limiting current $\jj^0$ depends only on the
resolved ratio variables. Thus the coefficient of all $m$
angles contains $\bigwedge_e\dd f_e$ on a ratio space of dimension
$m-1$, and is zero.
\end{proof}

\begin{proposition}\label{prop:metricpsi}
The integrals  \eqref{eq:vertices} and \eqref{eq:ancestorintro}
are independent of the smooth Hermitian metrics on the cotangent
lines over the compactification. At fixed node sources, cotangent
metrics on different normalization factors may be chosen independently.
\end{proposition}
\begin{proof}
The Green curvature itself is metric independent. If $a_i,a'_i$ are the
norms of the same local cotangent frame, then
$\psi'_i-\psi_i=-\dd\dc\log(a'_i/a_i)$.
Telescoping a product of cotangent curvatures therefore writes its
change as $\dd K$, with $K$ smooth on the ordinary compactification.
The restriction of its pullback to each resolved boundary face is
angle-basic since differentials of the plumbing parameters vanish there.
Since $\Theta_g$ is closed, Stokes' theorem and
Lemma~\ref{lem:angular} show that the integral of this change is zero.
The same argument applies to pullbacks under $f_m$.
On a product of normalization spaces, each boundary hypersurface
belongs to one factor, so the argument applies to that factor while
the others are held fixed.
\end{proof}

\subsubsection{Forgetful identities}

The forgetting morphism $\pi_b:\Mbar_{g,n+1}\to\Mbar_{g,n}$ removes the marking $b$
and contracts any rational component that becomes unstable
\cite{Knudsen}. Let $D_{i,b}$ denote the boundary divisor
whose rational tail carries exactly the markings $i,b$
and the attaching node. This tail is contracted after $b$
is forgotten. The natural comparison map
\[
  \kappa_i:\pi_b^*L_i\longrightarrow L_i
\]
is an isomorphism away from $D_{i,b}$ and has a simple zero
along it. Consequently,
\begin{equation}\label{eq:cotangent-comparison}
  L_i\simeq\pi_b^*L_i\otimes\mathcal O(D_{i,b}),
  \qquad
  [\psi_i]=\pi_b^*[\psi_i]+[D_{i,b}],
\end{equation}
See also \cite{AC}.
This boundary correction underlies Witten's derivation of
the string equation \cite{Witten1991}. It is the geometric origin of the correction in the following
identity.

\begin{figure}[H]
\centering
\begin{tikzpicture}[
  x=0.9cm, y=0.9cm,
  >=latex,
  every node/.style={font=\small},
  surface/.style={
    draw=blue!65!black, thick, fill=blue!4
  },
  tail/.style={
    draw=orange!85!black, thick, fill=orange!10
  },
  point/.style={
    circle, fill=black, inner sep=1.5pt
  }
]


\path[surface]
  (0,0)
  .. controls (0.45,1.15) and (1.55,1.35) .. (2.45,1.05)
  .. controls (3.65,1.45) and (4.5,0.75) .. (4.5,0)
  .. controls (4.5,-0.9) and (3.45,-1.2) .. (2.45,-1.05)
  .. controls (1.35,-1.35) and (0.4,-0.85) .. (0,0)
  -- cycle;

\draw[blue!65!black, thick]
  (1.8,0.35)
  .. controls (2.15,-0.05) and (2.85,-0.05) .. (3.2,0.35);
\draw[blue!65!black, thick]
  (2.02,0.17)
  .. controls (2.35,0.42) and (2.7,0.42) .. (2.98,0.17);
\node at (3.55,0.3) {$\cdots$};


\path[tail]
  (-0.95,0) ellipse (0.95 and 0.8);

\node[point] at (0,0) {};

\node[point] at (-1.2,0.3) {};
\node[above=3pt] at (-1.2,0.3) {$z_i,\ \pp_i$};

\node[point] at (-0.8,-0.3) {};
\node[below=3pt] at (-0.8,-0.3) {$b,\ \qq$};


\node[point] at (1.1,-0.4) {};

\node[point] at (3.4,-0.55) {};
\node[below=3pt] at (3.4,-0.55) {$Q'$};

\node[align=center] at (1.3,-1.7)
  {Boundary divisor $D_{i,b}$};


\draw[->, very thick]
  (4.85,0) -- (6.45,0);



\path[surface]
  (6.8,0)
  .. controls (7.25,1.15) and (8.35,1.35) .. (9.25,1.05)
  .. controls (10.45,1.45) and (11.3,0.75) .. (11.3,0)
  .. controls (11.3,-0.9) and (10.25,-1.2) .. (9.25,-1.05)
  .. controls (8.15,-1.35) and (7.2,-0.85) .. (6.8,0)
  -- cycle;

\draw[blue!65!black, thick]
  (8.6,0.35)
  .. controls (8.95,-0.05) and (9.65,-0.05) .. (10,0.35);
\draw[blue!65!black, thick]
  (8.82,0.17)
  .. controls (9.15,0.42) and (9.5,0.42) .. (9.78,0.17);
\node at (10.35,0.3) {$\cdots$};


\node[point, fill=orange!85!black] at (6.8,0) {};
\node[above=4pt, orange!85!black] at (6.8,0)
  {$z_i,\ \pp_i+\qq$};

\node[point] at (7.9,-0.4) {};

\node[point] at (10.2,-0.55) {};
\node[below=3pt] at (10.2,-0.55) {$Q'$};

\node[align=center] at (9.05,-1.7)
  {$P\longmapsto P[i:q]\quad \boldsymbol\ell\longmapsto\boldsymbol\ell-e_i$};


\end{tikzpicture}

\caption{The boundary contribution indexed by $i$ in the
forgetful identity.}
\label{fig:forgetful-identity}
\end{figure}
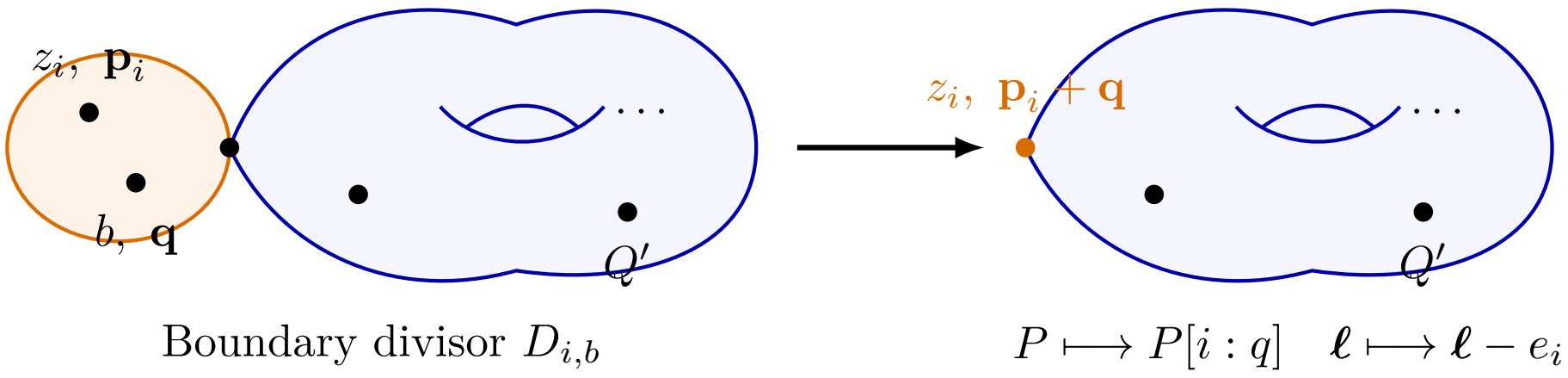

 If $q$ is the source at one further marking, we write $P[i:\qq]$ for the source list
obtained by replacing $\pp_i$ with $\pp_i+\qq$.

\begin{proposition}\label{prop:forgetful}
Let $g,m\geq0$, $n\geq1$, and $2g-2+n>0$.
Assume that $\sum_i\pp_i+\sum_{a=1}^m\qq_a+\qq=0$
and that $\boldsymbol\ell\in\mathbb Z_{\geq0}^n$
satisfies $|\boldsymbol\ell|=(3-N)g+n+m-2$.
Then
\begin{equation}\label{eq:forgetful}
 \begin{split}
 U^{(m+1)}_{g;n,\boldsymbol\ell}(P;Q',\qq)
 =U^{(m)}_{g;n+1,(\boldsymbol\ell,0)}(P,\qq;Q')-\sum_{i:\ell_i>0}
      U^{(m)}_{g;n,\boldsymbol\ell-e_i}(P[i:\qq];Q').
 \end{split}
\end{equation}
Here $e_i\in\mathbb Z^n$ for the $i$th standard basis
vector. Thus \(
  \boldsymbol\ell-e_i
  =
  (\ell_1,\ldots,\ell_{i-1},\ell_i-1,\ell_{i+1},\ldots,\ell_n).
\)
\end{proposition}

\begin{proof}
Let $b$ denote the new marking. First forget the old $m$ markings,
using $h:\Mbar_{g,n+m+1}\to\Mbar_{g,n+1}$, and then forget $b$,
using $\pi_b:\Mbar_{g,n+1}\to\Mbar_{g,n}$.
Write $\alpha_i=h^*\psi_i$ and $\beta_i=f_{m+1}^*\psi_i$.
\begin{equation}\label{eq:U-forget-comparison}
U^{(m)}_{g;n+1,(\boldsymbol\ell,0)}(P,\qq;Q')- U^{(m+1)}_{g;n,\boldsymbol\ell}(P;Q',\qq)=  \int_{\cM_{g,n+m+1}} \frac{\Theta_g(P,Q',\qq)^{Ng}}{(Ng)!}
      \left( \prod_i\alpha_i^{\ell_i}-\prod_i\beta_i^{\ell_i}\right).
\end{equation}

The cotangent-line morphism
$\kappa_i:\pi_b^*L_i\to L_i$ vanishes on the rational-tail divisor $D_{i,b}$
 carrying $i,b$ and the attaching node. Set $\eta_i=-\dc\log\|h^*\kappa_i\|$ on the smooth locus.
Then 
\[
\alpha_i-\beta_i=\dd\eta_i,\qquad \text{and} \qquad \prod_i\alpha_i^{\ell_i}-\prod_i\beta_i^{\ell_i}
       =\dd T_{\boldsymbol\ell},
\]
where
\begin{equation}\label{eq:forgetprimitive}
 T_{\boldsymbol\ell}=
 \sum_{i:\ell_i>0}\eta_i
 \left(\sum_{a=0}^{\ell_i-1}\alpha_i^a\beta_i^{\ell_i-1-a}\right)
 \prod_{j<i}\alpha_j^{\ell_j}\prod_{j>i}\beta_j^{\ell_j}.
\end{equation}

An edge $e$ of a connected graph $H$ is called a
\emph{bridge} if deleting $e$, while retaining its endpoints,
disconnects the graph into two connected components. For the dual graph of a nodal curve, bridges correspond
exactly to {separating nodes}. The only angular terms of $\eta_i$ come from bridges of the dual
graph. Indeed, the pullback of the rational-tail divisor is a union
of separating boundary divisors. In a plumbing chart,  \(h^*\kappa_i
  =  u\prod_e q_e^{m_{ie}}\,\varepsilon_i\), where $\varepsilon_i$ is a local holomorphic frame, $u$ is nonvanishing
and $m_{ie}=0$ for nonbridges. Taking norms gives
\[
  \log\|h^*\kappa_i\|
  =
  \sum_e m_{ie}\log|q_e|+R_i,
  \qquad
  R_i=\log|u|+\log\|\varepsilon_i\|.
\]
The function $R_i$ is smooth across the boundary.
Using $-\dc\log|q_e|=\dd\vartheta_e$, we obtain
\[
  \eta_i
  =
  \sum_{e\text{ bridge}}m_{ie}\dd\vartheta_e-\dc R_i.
\]

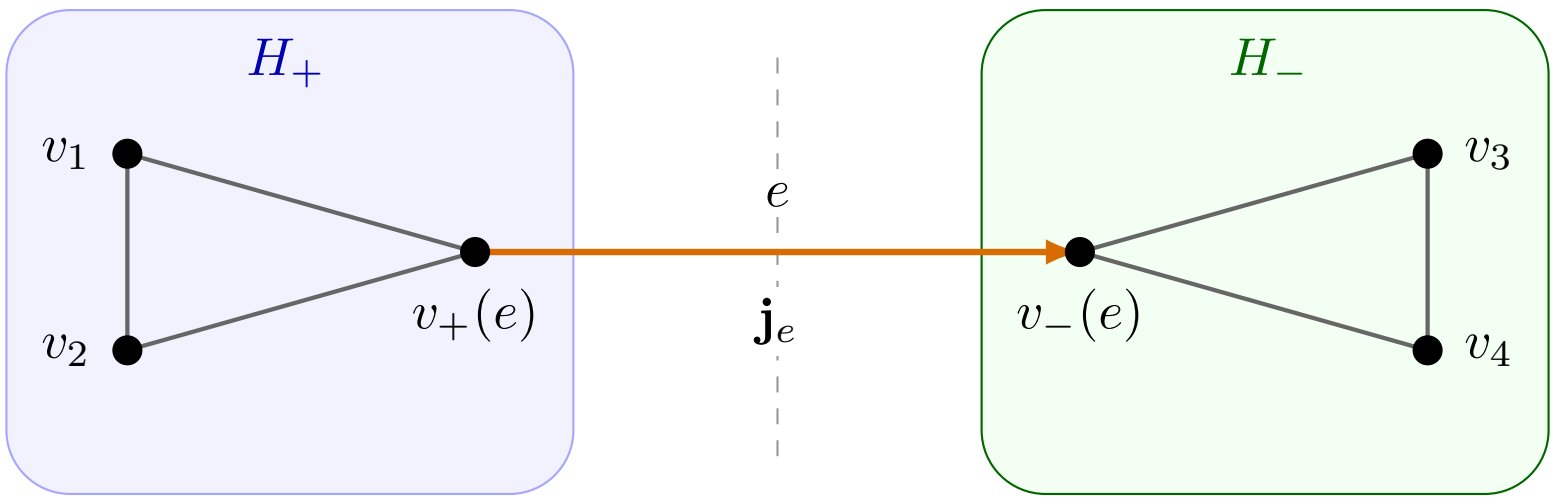
\begin{figure}[H]
\centering
\begin{tikzpicture}[
  >=latex,
  every node/.style={font=\small},
  vertex/.style={
    circle, fill=black, inner sep=2pt
  },
  internal/.style={
    draw=black!60, thick
  },
  bridge/.style={
    draw=orange!85!black, very thick, ->
  }
]

\draw[
  rounded corners=12pt,
  draw=blue!35, fill=blue!5
]
  (-4.1,-1.6) rectangle (-0.35,1.6);

\draw[
  rounded corners=12pt,
  draw=green!40!black, fill=green!5
]
  (2.35,-1.6) rectangle (6.1,1.6);

\node[blue!70!black] at (-2.25,1.25) {$H_+$};
\node[green!40!black] at (4.25,1.25) {$H_-$};

\coordinate (a)  at (-3.3,0.65);
\coordinate (b)  at (-3.3,-0.65);
\coordinate (vp) at (-1,0);

\coordinate (vm) at (3,0);
\coordinate (c)  at (5.3,0.65);
\coordinate (d)  at (5.3,-0.65);

\draw[internal] (a) -- (b) -- (vp) -- cycle;
\draw[internal] (vm) -- (c) -- (d) -- cycle;

\draw[dashed, black!40]
  (1,-1.35) -- (1,1.35);

\draw[bridge] (vp) --
  node[above=6pt, fill=white, inner sep=2pt] {$e$}
  node[below=6pt, fill=white, inner sep=2pt]
    {$\mathbf j_e$}
  (vm);

\node[vertex, label=left:$v_1$] at (a) {};
\node[vertex, label=left:$v_2$] at (b) {};
\node[vertex, label=below:$v_+(e)$] at (vp) {};

\node[vertex, label=below:$v_-(e)$] at (vm) {};
\node[vertex, label=right:$v_3$] at (c) {};
\node[vertex, label=right:$v_4$] at (d) {};

\end{tikzpicture}

\caption{A bridge and its current.
Deleting $e$ disconnects $H$ into $H_+$ and $H_-$.}
\label{fig:bridge-current}
\end{figure}

On the boundary face associated with $H$, the terms
in $\dc R_i$ containing $\dd q_e$ vanish. Hence
\[
  \eta_i|_H
  =
  \sum_{e\text{ bridge}}m_{ie}\dd\vartheta_e
  -\dc_s R_i(0,s)=\sum_{e\text{ bridge}}m_{ie}\dd\vartheta_e
                  +\text{an angle-basic form}.
\]
In particular $\eta_i$ extends to the logarithmic resolution. 

We can apply Stokes' theorem to compute \eqref{eq:U-forget-comparison}. We show that a boundary contribution can occur only when
the dual graph has a single edge, which must be a bridge.
Work on the open part of a boundary face associated with
a graph $H$. It suffices to consider each term
\[
  \Theta_g^{Ng}\wedge\eta_i\wedge K
\]
arising from \eqref{eq:forgetprimitive}, where $K$ is a
product of pulled-back cotangent curvature forms and
is therefore angle-basic. The angle-basic part of $\eta_i$ contributes zero by
Lemma~\ref{lem:angular}. Every remaining term of $\eta_i$
is a multiple of $\dd\vartheta_e$ for some bridge $e$.
For such a term to survive integration over all node
angles, the factors of $\Theta_g$ must supply
$\dd\vartheta_f$ for every other edge $f\ne e$.
By \eqref{eq:boundaryforms}, these angles can only come
from the factors
\(
  -\dd f_f\wedge\dd\vartheta_f,
\) where \(
  f_f=\frac12|\jj_f^0|^2.
\)
Thus the coefficient of the full angular volume form
contains
\[
  \bigwedge_{f\ne e}\dd f_f.
\]

We will show that this wedge vanishes whenever $H$ has
more than one edge. Recall that $T_f=-\log|q_f|$. By smoothness, it is enough to show the vanishing on the open part of the
boundary face associated with $H$, where the normalized ratios
\(
  \frac{T_f}{\sum_{e\in E(H)}T_e}
\)
have finite, strictly positive limits denoted by $\lambda_f$. The Kirchhoff critical-point equation gives
\begin{equation}\label{eq:weighteddf}
  \sum_{f\in E(H)}
  \lambda_f\,\dd f_f=0.
\end{equation}
Because $e$ is a bridge, conservation determines
$\jj_e^0$ entirely from the sources on either side.
It is therefore constant on the face, so $\dd f_e=0$.
Equation~\eqref{eq:weighteddf} consequently becomes
\[
  \sum_{f\ne e}\lambda_f\dd f_f=0.
\]
This linear relation implies \(
  \bigwedge_{f\ne e}\dd f_f=0,
\) and so the angular integral vanishes.

Thus only a face whose graph has exactly one edge,
necessarily a bridge, can contribute. The remaining face has a rational tail carrying $i,b$ and a subset
$S'$ of the old forgotten markings. Its normalization is
\[
 \Mbar_{g,n+m-|S'|}\times\Mbar_{0,|S'|+3}.
\]

The rational tail contributes no Green curvature, since
it has genus zero and hence no handle periods. If $S'\ne\varnothing$,
the tail factor $\overline{\mathcal M}_{0,|S'|+3}$ has
positive dimension, but the integrand contains no forms
in its directions, so this boundary contribution vanishes.

It remains to consider $S'=\varnothing$, i.e., the divisor whose rational tail carries
exactly the markings $i,b$ and the attaching node. Choose a coordinate $\xi$ on the tail placing $i,b$, and
the node at $0,1,\infty$, respectively. If $x$ is a coordinate
on the other branch, the plumbing equation is
\[
  x\xi^{-1}=q_e,
  \qquad\text{hence}\qquad x=q_e\xi.
\]
Differentiating along the curve with the base parameters fixed
gives, at the $i$th marking,
\[
  (h^*\kappa_i)(\dd_Cx)=q_e\,\dd_C\xi.
\]
Thus the comparison map vanishes to order one along this
divisor. Since
\[
  \eta_i=-\dc\log\|h^*\kappa_i\|,
  \qquad
  -\dc\log|q_e|=\dd\vartheta_e,
\]
the boundary restriction of $\eta_i$ has angular part
$\dd\vartheta_e$. Stokes' boundary orientation is clockwise
in the $q_e$-plane. Because
$\arg q_e=-2\pi\vartheta_e$, this corresponds to increasing
$\vartheta_e$, and therefore
\[
  \int_{\text{node angle}}\dd\vartheta_e=1.
\]

By metric independence, we may choose the cotangent metrics
so that, on this divisor,
\[
  \alpha_i=0,
  \qquad
  \alpha_j=\beta_j\quad(j\ne i).
\]
In the $i$th summand of \eqref{eq:forgetprimitive}, only
$a=0$ therefore survives. After integration over the node
angle, its descendant factor is
\[
  \beta_i^{\ell_i-1}\prod_{j\ne i}\beta_j^{\ell_j}.
\]
Conservation of sources assigns the attaching point on the
remaining component the source $\pp_i+\qq$. After contraction
of the tail, this point becomes the $i$th marking.
Hence this divisor contributes exactly
\[
  U^{(m)}_{g;n,\boldsymbol\ell-e_i}(P[i:\qq];Q'),
\]
with coefficient one. Summing these contributions and applying Stokes' theorem gives
\[
  U^{(m)}_{g;n+1,(\boldsymbol\ell,0)}(P,\qq;Q')
  -
  U^{(m+1)}_{g;n,\boldsymbol\ell}(P;Q',\qq)
  =
  \sum_{i:\ell_i>0}
  U^{(m)}_{g;n,\boldsymbol\ell-e_i}(P[i:\qq];Q').
\]
\end{proof}

In genus zero,  \eqref{eq:forgetful} leads to the standard intersection numbers \cite{Witten1991}
\begin{equation}\label{prop:genuszero}
 V_{0;\mathbf k}=\frac{(n-3)!}{k_1!\cdots k_n!}, \qquad n\geq3, \quad |\mathbf k|=n-3
\end{equation}

\subsubsection{Master identity}\label{sec:master-identity}
We apply Stokes' theorem to compute the variation of \eqref{eq:vertices} with respect to the source. Fix a conserved variation
$\eta=(\eta_1,\ldots,\eta_n)$, with $\sum_i\eta_i=0$.
The source derivative $\Deta$ \eqref{eq:source-differentiation} commutes with differentiation on
moduli. Differentiate the Green curvature \eqref{eq:theta}, we obtain
\begin{equation}\label{eq:sourcetheta}
 \Deta\Theta_g=\Lambda_\eta+\dd(\Deta\beta),
 \qquad \Lambda_\eta=\sum_i(\pp_i\cdot\eta_i)\psi_i.
\end{equation}
Here $\beta=\dc F$ as introduced in Section \ref{sec:stat-energy-boundary}.  

The key property is \eqref{eq:rank}. Differentiating $\Theta_g^{Ng+1}=0$ gives
$(\Deta\Theta_g)\Theta_g^{Ng}=0$. Hence
\begin{equation}\label{eq:curvetransgression}
 \dd\left((\Deta\beta)\frac{\Theta_g^{Ng}}{(Ng)!}
                         \prod_i\psi_i^{k_i}\right)
 =-\Lambda_\eta\frac{\Theta_g^{Ng}}{(Ng)!}
                         \prod_i\psi_i^{k_i}.
\end{equation}
We compute its boundary integral next.

We follow the notations in Section \ref{sec:plumbing}.  Let $H$ be a connected stable graph, with $m$ ordered edges
$0,\ldots,m-1$ and cycle number $h=b_1(H)$.
Write $P_H$ for the sums of the external sources at its vertices,
and use the same incidence and node-source conventions as in the
plumbing construction. For positive weights $T_e$, the Kirchhoff current \eqref{eq:kirchhoff-current} 
\begin{equation}\label{eq:currentdef}
 \jj^0(T;P_H)=\mathop{\rm argmin}_{\sfB \jj=P_H}
                        \frac12\sum_e T_e|\jj_e|^2
\end{equation}
is characterized by
\begin{equation}\label{eq:currentcrit}
 \sfB \jj^0=P_H,\qquad
 \sum_e T_e\ \jj^0_e\cdot k_e=0\quad(k\in\ker\sfB).
\end{equation}
$\jj^0$ is linear in $P_H$ and unchanged by a common rescaling of $T_e$'s. 

Denote the open simplex
\[
  \Delta_H^\circ
  =
  \left\{
    (\lambda_e)_{e\in E(H)}:
    \lambda_e>0,\quad \sum_e\lambda_e=1
  \right\},
  \qquad
  \lambda_e=\frac{T_e}{\sum_fT_f}.
\]
Let $\Delta_H$ be its closure, obtained by allowing
$\lambda_e\geq0$. Let $\Delta_H^{\res}$ denote the \emph{resolved ratio simplex} obtained from $\Delta_H$ by real blowup of all its boundary
faces of codimension at least two, in decreasing order
of codimension. Thus $\Delta_H^{\res}$ is a compact manifold with corners
of dimension $m-1$, with interior $\Delta_H^\circ$.
Its boundary records successive separations of scales
among the neck lengths. $\Delta_H^{\res}$ is precisely the ratio
factor of the boundary hypersurface in the logarithmic
resolution. In an ordered sector \eqref{eq:sector}, this hypersurface
is given by $u_0=0$. On
the interior,
\[
  u_j
  =
  \frac{\rho_{e_{j+1}}}{\rho_{e_j}}
  =
  \frac{T_{e_j}}{T_{e_{j+1}}},
  \qquad 1\leq j\leq m-1.
\]
Allowing $0\leq u_j\leq1$ gives the closure of this
ordering sector in $\Delta_H^{\res}$. 

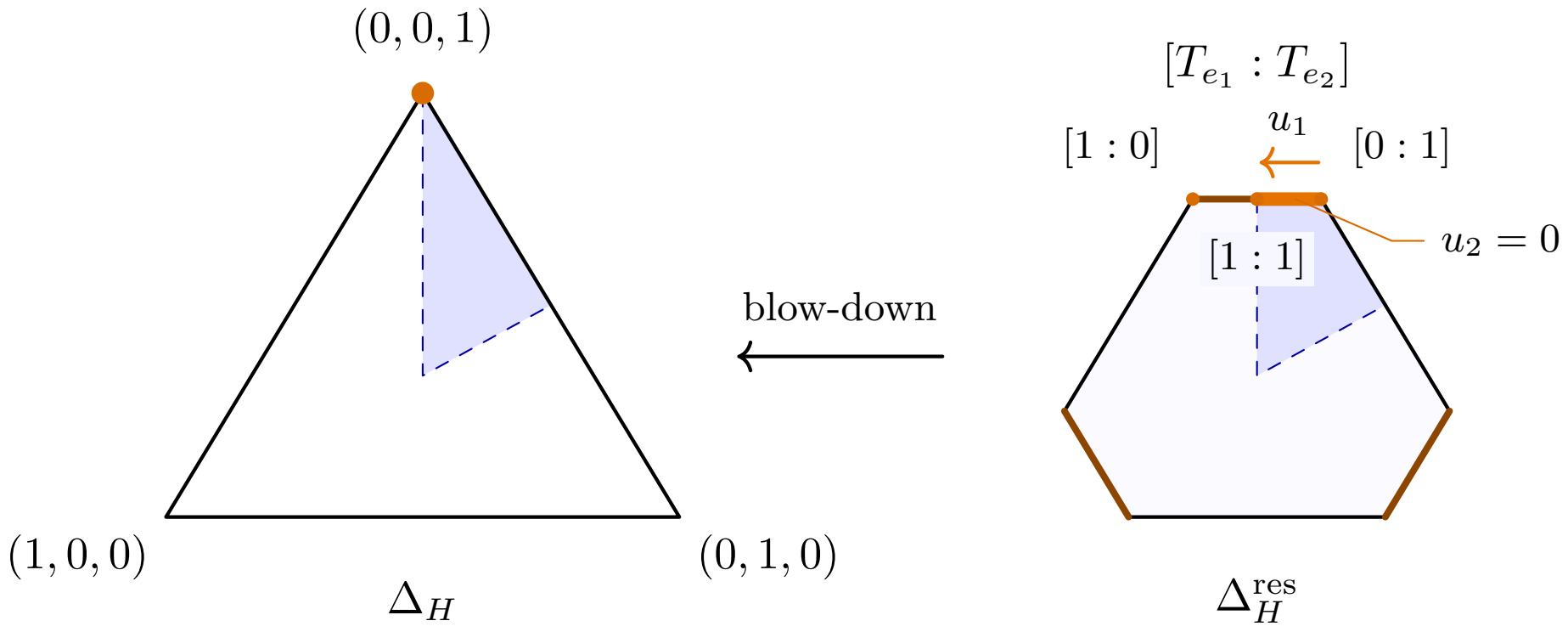
\begin{figure}[H]
\centering
\begin{tikzpicture}[
  x=1cm,y=1cm,
  font=\small,
  line cap=round,
  line join=round
]

\begin{scope}[xshift=-3.25cm]
  \coordinate (LA) at (-2,0);
  \coordinate (LB) at (2,0);
  \coordinate (LC) at (0,3.3);
  \coordinate (LO) at (0,1.1);
  \coordinate (LM) at (1,1.65);

  \fill[blue!12] (LC)--(LM)--(LO)--cycle;

  \draw[thick] (LA)--(LB)--(LC)--cycle;
  \draw[blue!65!black,dashed] (LC)--(LO)--(LM);

  \fill[orange!85!black] (LC) circle (2.5pt);

  \node[below left] at (LA) {$(1,0,0)$};
  \node[below right] at (LB) {$(0,1,0)$};
  \node[above=5pt] at (LC) {$(0,0,1)$};

  \node at (0,-0.65) {$\Delta_H$};
\end{scope}

\draw[->,thick] (0.8,1.25)--(-0.8,1.25)
  node[midway,above=4pt,font=\footnotesize]
  {blow-down};

\begin{scope}[xshift=3.25cm]
  \coordinate (RA) at (-1,0);
  \coordinate (RB) at (1,0);
  \coordinate (RC) at (1.5,0.825);
  \coordinate (RD) at (0.5,2.475);
  \coordinate (RE) at (-0.5,2.475);
  \coordinate (RF) at (-1.5,0.825);

  \coordinate (RO) at (0,1.1);
  \coordinate (RM) at (1,1.65);
  \coordinate (RN) at (0,2.475);

  \fill[blue!2]
    (RA)--(RB)--(RC)--(RD)--(RE)--(RF)--cycle;

  \fill[blue!12]
    (RO)--(RM)--(RD)--(RN)--cycle;

  \draw[thick]
    (RA)--(RB)--(RC)--(RD)--(RE)--(RF)--cycle;

  \draw[blue!65!black,dashed] (RN)--(RO)--(RM);

  \draw[orange!55!black,line width=1.5pt] (RF)--(RA);
  \draw[orange!55!black,line width=1.5pt] (RB)--(RC);
  \draw[orange!55!black,line width=1.5pt] (RE)--(RD);

  \draw[orange!90!black,line width=3pt] (RN)--(RD);

  \fill[orange!85!black] (RE) circle (1.5pt);
  \fill[orange!85!black] (RN) circle (1.5pt);
  \fill[orange!85!black] (RD) circle (1.5pt);

  \node[above left=3pt,font=\footnotesize]
    at (RE) {$[1:0]$};
  \node[above right=3pt,font=\footnotesize]
    at (RD) {$[0:1]$};
  \node[
    below=7pt,
    font=\footnotesize,
    fill=blue!3,
    inner sep=1.5pt
  ] at (RN) {$[1:1]$};

  \node at (0,3.52) {$[T_{e_1}:T_{e_2}]$};

  \draw[->,orange!90!black,thick]
    (0.48,2.76)--(0.02,2.76);
  \node[above,font=\footnotesize]
    at (0.25,2.84) {$u_1$};

  \draw[orange!85!black,thin]
    (0.30,2.475)--(1.05,2.15)--(1.30,2.15);
  \node[right,font=\footnotesize]
    at (1.30,2.15) {$u_2=0$};

  \node at (0,-0.65) {$\Delta_H^{\mathrm{res}}$};
\end{scope}

\end{tikzpicture}
\caption{The resolved ratio simplex for three edges.}
\label{fig:resolved-ratio-simplex}
\end{figure}

For the edge ordering $0,\ldots,m-1$, we orient
$\Delta_H^{\res}$  whose restriction
to its interior is
\[
  \dd\lambda_1\wedge\cdots\wedge\dd\lambda_{m-1},
  \qquad
  \lambda_0=1-\sum_{e=1}^{m-1}\lambda_e.
\]
We will need to integrate over the node angles with the length ratios and
the normalized components held fixed. We use the
orientation compatible with the outward-normal-first
boundary orientation and the above orientation of the ratio simplex. Write
\[
  \omega
  =
  A(\vartheta)\wedge
  \dd\vartheta_0\wedge\cdots\wedge\dd\vartheta_{m-1}
  +\text{terms missing at least one node-angle differential},
\]
where $A(\vartheta)$ is a differential form in the length
ratios and component parameters. Denote
\[
  \int_{\mathrm{angles}}\omega
  :=
  (-1)^{m(m-1)/2}
  \int 
     A(\vartheta)\,
     \dd\vartheta_0\cdots\dd\vartheta_{m-1}.
\]
The sign is for the orientation required by Stokes'
theorem.

Define the ratio form
\begin{equation}\label{eq:flux}
 \Phi_H(P_H,\eta_H)=(-1)^{m-1}\sum_{a=0}^{m-1}(-1)^a
  (\Deta f_a)\,\dd f_0\wedge\cdots\wedge
       \widehat{\dd f_a}\wedge\cdots\wedge\dd f_{m-1},
 \qquad f_e=\frac12|\jj^0_e|^2.
\end{equation}
Here $\dd$ acts on the ratios, and $\eta_H$ is obtained by summing
the external variations at each vertex. Linearity gives
$\Deta \jj^0=\jj^0(\lambda;\eta_H)$. 

\begin{proposition}\label{prop:flux}
Let $H$ be a connected stable graph with $m\geq1$
ordered edges, vertex genera $g_v$, and
\(
  h=b_1(H), 
  g=h+\sum_v g_v.
\)
Let $\mathbf k=(k_1,\ldots,k_n)$ have nonnegative
integer entries satisfying
\(
  |\mathbf k|=(3-N)g+n-4.
\)
Consider the restriction of
\[
  (\Deta\beta)\wedge
  \frac{\Theta_g^{Ng}}{(Ng)!}
  \wedge\prod_i\psi_i^{k_i}
\]
to the boundary face associated with $H$.
Its integral over the node angles vanishes unless
\[
  m-1=Nh.
\]
When this holds, the resulting differential
form in the length ratios and component moduli is
\begin{equation}\label{eq:geomboundary}
 \int_{\mathrm{angles}}
 \left[
   (\Deta\beta)\wedge
   \frac{\Theta_g^{Ng}}{(Ng)!}
   \wedge\prod_i\psi_i^{k_i}
 \right]\Bigg|_H
 =
 -\Phi_H(P_H,\eta_H)\wedge
 \prod_v
   \frac{\Theta_{g_v}(P'_v(\jj^0))^{Ng_v}}{(Ng_v)!}
 \wedge\prod_i\psi_i^{k_i}.
\end{equation}
Here $\Phi_H$ is the ratio form defined in
\eqref{eq:flux}, and $\jj^0=\jj^0(\lambda;P_H)$ is the
Kirchhoff current. The identity holds on the open part of the boundary
face and extends smoothly to its corners.
\end{proposition}

\begin{proof}
By Lemma \ref{lem:angular}, the $m$ angles cannot all come from $\Theta_g$.
Exactly one must come from the term
$-\sum_e(\Deta f_e)\dd\vartheta_e$ in $\Deta\beta$, and the other
$m-1$ come from $-\dd f_e\wedge\dd\vartheta_e$ in $\Theta_g$.  If $m-1>Ng$, there are too few factors of $\Theta_g$
to supply these angles, so the angular integral vanishes.
We may therefore assume that $m-1\leq Ng$. Moving these angles to
the ordered last position and using \eqref{eq:boundaryforms} gives

\begin{align*}
 \left[
   (\Deta\beta)\wedge
   \frac{\Theta_g^{Ng}}{(Ng)!}
   \wedge\prod_i\psi_i^{k_i}
 \right]\Bigg|_H
 &=
 (-1)^{1+m(m-1)/2}\Phi_H
 \wedge
 \frac{(\Theta_H^0)^{Ng-m+1}}{(Ng-m+1)!}
 \wedge\prod_i\psi_i^{k_i}
 \wedge\bigwedge_{e=0}^{m-1}\dd\vartheta_e
 \\
 &\quad+
 \text{terms missing at least one node-angle differential}.
\end{align*}

At fixed sources, current variations lie in
$\ker\sfB\otimes\R^N$, of dimension $Nh$.
If $m-1>Nh$, the wedge of $m-1$ current differentials from $\Phi_H$  is therefore
zero. Otherwise the extracted ratio form already has degree $m-1$,
the full ratio dimension, and it kills all remaining mixed ratio terms
in $\Theta_H^0$. On the component directions,
\eqref{eq:componenttheta} gives $\Theta_H^0=\sum_v\Theta_{g_v}$.
If $m-1<Nh$, its required power is greater than
$N\sum_vg_v$, hence vanishes by \eqref{eq:rank}. Only $m-1=Nh$ remains. In that case the divided power factors as
the product in \eqref{eq:geomboundary}.

For the orientation sign, recall $q_e=e^{-T_e-2\pi i\vartheta_e}$ and write $T_e=R\lambda_e$.
The complex orientation in each normal coordinate agrees with
$\dd T_e\wedge\dd\vartheta_e$, and
\[
 \bigwedge_{e=0}^{m-1}(\dd T_e\wedge\dd\vartheta_e)
 =(-1)^{m(m-1)/2}R^{m-1}\dd R
   \wedge\dd\lambda_1\wedge\cdots\wedge\dd\lambda_{m-1}
   \wedge\bigwedge_{e=0}^{m-1}\dd\vartheta_e.
\]
The outward direction corresponds to increasing $R$. The boundary orientation therefore differs from the ordered ratios
and angles by $(-1)^{m(m-1)/2}$. Combining this with the wedge sign
above gives \eqref{eq:geomboundary}.
\end{proof}

\begin{proposition}[Master identity]\label{prop:curveMI}
Fix source vectors
$P=(\pp_1,\ldots,\pp_n)$ and a source variation
$\eta=(\eta_1,\ldots,\eta_n)$, satisfying 
\(
  \sum_{i=1}^n \pp_i=0,
  \sum_{i=1}^n \eta_i=0.
\)
 For $|\mathbf k|=(3-N)g+n-4$,
\begin{equation}\label{eq:curveMI}
 \begin{split}
 \sum_i(\pp_i\cdot\eta_i)V_{g;\mathbf k+e_i}(P)
 &=\sum_{\substack{[H,(g_v)]\\|E(H)|=Nb_1(H)+1}}
       \frac1{|\Aut(H,(g_v))|}\\[-2pt]
 &\quad\times\int_{\Delta_H^{\res}}
       \Phi_H(P_H,\eta_H)
       \prod_v V_{g_v;(\mathbf k_v,0_{\rm int})}(P'_v(\jj^0)).
 \end{split}
\end{equation}
Here $e_i\in\mathbb Z^n$ is the
$i$th standard basis vector, so \(
  \mathbf k+e_i
  =(k_1,\ldots,k_i+1,\ldots,k_n).
\)
The sum is over connected stable graphs with labeled external
markings and $g=b_1(H)+\sum_vg_v$.
Here $\mathbf k_v$ lists the descendants of the external markings
on component $v$, and $0_{\rm int}$ assigns descendant degree zero
to every branch of a node. We set $V_{g_v;(\mathbf k_v,0_{\rm int})}=0$ unless
\[
 Ng_v+|\mathbf k_v|=3g_v-3+n_v,
\]
where $n_v$ counts all markings and node branches at $v$. The group $\Aut(H,(g_v))$ consists of graph automorphisms
preserving all external labels and vertex genera.
\end{proposition}
\begin{proof}
Integrate \eqref{eq:curvetransgression} over $\Mhat_{g,n}$ and apply
Stokes' theorem. Proposition~\ref{prop:flux} computes the boundary
terms. Because $\Phi_H$ has top ratio degree, the remaining component
integrals are taken with the node sources held fixed.
Proposition~\ref{prop:metricpsi} allows the cotangent metrics on
those components to be chosen independently, so the component
integrals are exactly the displayed coefficients $V$. The componentwise calculation retains the labeling of
the components and node branches by the vertices and
half-edges of $H$. The actual boundary stratum forgets
this identification. Relabeling by
$\Aut(H,(g_v))$ preserves the glued curve, and the
boundary stratum is obtained by taking the corresponding
finite orbifold quotient. The logarithmic resolution is
compatible with this action, so the same quotient
description applies to the resolved boundary data. Integration over a finite orbifold quotient divides
the integral on the labeled parametrization by the
order of the group. This gives the factor
\[
  \frac{1}{|\Aut(H,(g_v))|}.
\]
The automorphism weights of the individual pointed
components are already included in the coefficients
$V_{g_v;(\mathbf k_v,0_{\mathrm{int}})}$. 
\end{proof}

\begin{remark}
As we will see in Proposition \ref{prop:cancellation}, the master identity \eqref{eq:curveMI} is essentially equivalent to the quantum master equation in BCOV theory. 
\end{remark}

\section{Quantization on flat space}\label{sec:flat}

In this section, we present a canonical quantization of BCOV theory on the flat space $\C^N$ in the framework of Costello-Li \cite{CL}. The quantum local interaction (Definition \ref{defn:interaction-flat})  is explicitly constructed from the integrals \eqref{eq:vertices} over the moduli space of curves. Its classical limit gives the classical descendant BCOV interaction in \cite{CL}. Under the homotopy renormalization group flow starting from the quantum local interaction, we obtain an effective BV quantization (Theorem \ref{thm:flat}) in the sense of Costello \cite{Costello}. The proof is based on computing the local anomaly (Proposition \ref{thm:heatsymbol}) from the compactification of the Schwinger parameters \cite{Wang}, and identifying it, graph by graph, with the boundary integral in \eqref{eq:curveMI}.

Throughout this section, $X=\C^N$ with $z^1,\ldots,z^N$  the linear holomorphic coordinates. The holomorphic volume form $\Omega$ and its complex conjugate $\bar \Omega$ are fixed by 
$$
\Omega=\dd z^1\wedge\cdots\wedge\dd z^N, \qquad \bar \Omega=\dd \bar z^1\wedge\cdots\wedge\dd \bar z^N.
$$ 
Tensor products of spaces of smooth
fields are understood to be completed projective tensor products.

\subsection{BCOV fields, propagators, and the quantum interaction}
\label{sec:flat-setup}

\subsubsection{Polyvector fields and descendants}
We start with the space of
polyvector fields on $X=\C^N$
\[
  \PV^{p,q}(X)=\Omega^{0,q}\!\left(X,\bigwedge^p T^{1,0}X\right),
  \qquad \PV(X)=\bigoplus_{p,q=0}^N\PV^{p,q}(X).
\]
We write an element $\mu$ of $\PV^{p,q}$ as
$$
\mu=\sum \mu_{\bar a_1\cdots \bar a_q}^{b_1\cdots b_p} \theta_{b_1}\cdots \theta_{b_p}\dd\bar z^{a_1}\cdots \dd\bar z^{a_q}
$$
where we use the odd variable $\theta_a$ to represent the vector $\partial/\partial z^a$. The coefficients $\mu_{\bar a_1\cdots \bar a_q}^{b_1\cdots b_p}$ are smooth functions on $\C^N$. Thus $\PV(X)$ is an exterior algebra in the odd variables $\{\theta_a, d\bar z^a\}$ with smooth coefficients in
$z,\bar z$. The degree of an element of $\PV^{p,q}$ is $p+q$.

On $\PV(X)$, let $\dbar$ be the Dolbeault differential, and $\Div$ be the divergence operator with respect to the holomorphic volume form $\Omega$. In coordinates, 
\begin{equation}
   \dbar=\sum_{a=1}^Nd\bar z^a \frac{\partial}{\partial {\bar z^a}}, 
   \qquad
   \Div=\sum_{a=1}^N \frac{\partial}{\partial {z^a}}\frac{\partial}{\partial {\theta_a}}.
\end{equation}
The space of BCOV fields is the chain complex
\begin{equation}\label{eq:fields}
   \cE(X)=\PV(X)[[\zeta]][2],\qquad Q=\dbar-\zeta \Div
\end{equation}
where $\zeta$ is a formal variable of degree $2$.  The shift means that a field in $\zeta^k\PV^{p,q}(X)$ has degree
$p+q+2k-2$. If $\mu=\sum_{k\geq0}\zeta^k \mu_k$, we call $\mu_0$ its
\emph{primary} component and $\mu_k$ its component of descendant index $k$.

We can integrate polyvector fields with the help of $\Omega$. Write
\begin{equation}
\Theta=\theta_1\cdots\theta_N.
\end{equation}
For a compactly supported polyvector field $\alpha$, we define its trace map by
\begin{equation}\label{eq:trace}
 \Tr \alpha=c_N\int_{\C^N}
     [\Theta \bar\Omega]\alpha\,\dd^{2N}z,
 \qquad c_N=(-1)^{N(N-1)/2}\pi^{-N}.
\end{equation}
Here $[\Theta\bar \Omega]\alpha$ extracts the coefficient of
the indicated ordered monomial and $\dd^{2N}z$ is Lebesgue measure.
This is the trace given by contracting with $\Omega$ and then wedging
with $\Omega$, with the displayed normalization. For example,
$\Tr(\alpha \beta)$ pairs $\alpha\in \PV^{p,q}$ with $\beta\in \PV^{N-p,N-q}$.  The factor \(\pi^{-N}\) in \(\operatorname{Tr}\) is a normalization choice. We chose it so that the flat Schwinger propagator has no overall power of \(\pi\). Equivalently,
$$
  \Tr(\alpha)
  =\frac{1}{(2\pi i)^N}
     \int_{\C^N}(\alpha \mathbin{\lrcorner}\Omega)\wedge\Omega.
$$

\subsubsection{The BCOV propagator and the Schwinger propagator}

We use the standard flat Hermitian metric on $\C^N$. Our gauge-fixing operator is the formal
adjoint $\dbar^*$ of $\dbar$ for the induced $L^2$ inner product on polyvectors. In coordinates, 
\begin{equation}
\dbar^*=-\sum_{a=1}^N \iota_{\partial_{\bar z^a}}\partial_{z^a}
\end{equation}
where $\iota_{\partial_{\bar z^a}}$ contracts the 1-form $d \bar z^a$.  The corresponding Laplacian
$H$ is 
\begin{equation}\label{eq:gauge}
H=[Q,\dbar^*]=-\sum_{a=1}^N\partial_{z^a}\partial_{\bar z^a}.
\end{equation}
Here the bracket is the graded commutator. Let 
\begin{equation}
E_t(z,\theta)=c_N^{-1}h_t(z)\,\Theta\bar\Omega=c_N^{-1}h_t(z)\,\theta_1\cdots\theta_N \dd\bar z^1\cdots \dd\bar z^N. 
\end{equation}
where
\[
 h_t(z)=(\pi t)^{-N}\exp(-|z|^2/t),\qquad t>0
\]
is the scalar heat kernel on $\C^N$.  Then the kernel of $e^{-tH}$ for the trace pairing is 
\[
 E_t(z-z', \theta-\theta')\in \PV(X)\otimes \PV(X). 
\]
Explicitly, for a compactly
supported polyvector field $\alpha$,
\[
 (e^{-tH}\alpha)(z,\theta)
 =\Tr_{z'}\!\left(
    E_t(z-z',\theta-\theta')\,\alpha(z',\theta')\right).
\]
Here $(z,\theta)$ and $(z',\theta')$ represent coordinates in the first and second component of $\PV(X)$ respectively.  $\Tr_{z'}$ takes the trace in the second factor. This kernel  depends only on the coordinate differences  by translation invariance.

\begin{definition}For $t>0$ and $0<\eps<L$, denote 
\begin{equation}\label{eq:kernels}
\begin{aligned}
 K_t(z,\theta;z',\theta')&=-\Div_z E_t(z-z', \theta-\theta')\\
 R_t(z,\theta;z',\theta')&=\dbar^*_z K_t(z,\theta;z',\theta')=\Div_z \dbar^*_z E_t(z-z', \theta-\theta')\\
P_{\eps,L}&=\int_{\eps}^L R_t\,\dd t .
 \end{aligned}
\end{equation}
Here $\Div_z, \dbar^*_z$ act on the first component variables.  In the Costello–Li framework \cite{CL}, the kernel $K_t$ is the regularized \emph{BV kernel} at the scale $t$, and the kernel $P_{\eps,L}$ is the regularized \emph{BCOV propagator} between the scales
$\eps$ and $L$. 
\end{definition}

\begin{definition}Following \cite{CostelloTCFT,BGKWY,Wang}, we introduce the \emph{Schwinger propagator} 
\begin{equation}\label{eq:Schwingerintro}
  \mathcal P_t=K_t-\dd t\,R_t.
\end{equation}
Its time integral $  -\int_{[\eps,L]}\mathcal P_t=P_{\eps,L}$ gives the BCOV propagator. 
\end{definition}

The Schwinger propagator has a convenient presentation as follows. Introduce
\begin{equation}\label{eq:introduce-y}
  y^a=\bar z^a/t,\qquad
  \dd y^a=(\dbar+\dd_t)y^a=\frac{\dd\bar z^a}{t}
                     -\frac{\bar z^a}{t^2}\,\dd t.
\end{equation}
Here $\dd_t$ denotes differential in $t$. 

\begin{proposition}\label{prop:Schwinger}
Let $\hat z=z-z', \,\hat \theta=\theta-\theta', \,\hat y=y-y'$. The Schwinger propagator is
\begin{equation}\label{eq:superSchwinger}
  \mathcal P_t(z,\theta;z',\theta')=
  \left[(\hat y\cdot\dd \hat y)\exp(-\hat z\cdot \hat y+\hat \theta\cdot\dd \hat y)\right]_N.
\end{equation}
Here $[\ ]_N$ selects the part of degree $N$ in the $\dd \hat y^i$. It satisfies
\begin{equation}\label{eq:Schwingerclosed}
  (\dbar_z+\dbar_{z'}+\dd_t)\mathcal P_t=0,\qquad (\Div_z+\Div_{z'}) \mathcal P_t=0.
\end{equation}
\end{proposition}

\begin{proof} We set $z'=\theta'=0$ for simplicity since all kernels are translation invariant.  Let $\iota_y^\theta=\sum_i y^i\partial_{\theta_i}$ and
$\iota_y^{\bar z}=\sum_a y^a\iota_{\partial_{\bar z^a}}$. Since $\partial_{z^a}h_t=-y^ah_t$, differentiating \eqref{eq:kernels} gives
\begin{align*}
  K_t=c_N^{-1}h_t
       (\iota_y^\theta\Theta)\bar\Omega,\qquad
  R_t=(-1)^{N+1}c_N^{-1}h_t
       (\iota_y^\theta\Theta)
       (\iota_y^{\bar z}\bar \Omega).
\end{align*}

To compare with \eqref{eq:superSchwinger}, expand the top exterior
part of the exponential,
\[
  [e^{-z\cdot y+\theta\cdot\dd y}]_N
    =(-1)^{N(N-1)/2} e^{-z\cdot y}\Theta\,
        \dd y^1\cdots\dd y^N.
\]
Acting by $-\Div$ gives the right hand side of
\eqref{eq:superSchwinger}. On the other hand,
\[
 \dd y^1\wedge\cdots\wedge\dd y^N
    =t^{-N}\bigl(\bar \Omega
                   -\dd t\,\iota_y^{\bar z}\bar \Omega\bigr).
\]
Since $(-1)^{N(N-1)/2} t^{-N}e^{-|z|^2/t}=c_N^{-1}h_t$, the part without
$\dd t$ gives $K_t$. Bringing $\dd t$ to the front in the other
part gives $-\dd t\,R_t$. This proves \eqref{eq:superSchwinger}.

The differential $\dbar_z+\dd_t$ of the right hand side of \eqref{eq:superSchwinger} contains
$N+1$ factors among $\dd y^1,\ldots,\dd y^N$ and hence vanishes.
The second identity follows from $\Div^2=0$.
\end{proof}

\subsubsection{Effective BV quantization formalism}

We use the effective BV quantization formalism \cite{Costello} and its BCOV formulation
 \cite{CL}. We briefly review the set-up, and refer to \cite{Costello,CL} for further details. 

\begin{definition}
Write $\cE_c(X)\subset \cE(X)$ for the space of compactly supported BCOV test fields, and  $\cE_c(X)^\vee$ for the continuous dual. We work with the  space of formal functionals on $\cE(X)$
\begin{equation}
\mathcal O(\cE(X)):= \left(\prod_{n\geq 0}
   \widehat{\operatorname{Sym}}^{\,n}\bigl(\cE_c(X)^\vee\bigr)
 \right)[[\hbar]].
\end{equation}
Here $\hbar$ is the formal parameter which counts genus, of degree
$6-2N$ \cite{CL}. 
\end{definition}
A functional $\Psi \in \mathcal O(\cE(X))$ can be expanded as
\begin{equation}
 \Psi(\mu)=\sum_{g\geq 0}\hbar^g
      \sum_{n\geq 0}\frac{1}{n!}\,\Psi_{g,n}(\mu,\ldots,\mu), \qquad \mu\in \cE_c(X). 
\end{equation}
Here $n$ is the \emph{arity}, namely the number of field inputs, and
$g$ is the \emph{genus}, recorded by the power of $\hbar$. Both sums
are formal. For $n\geq 1$, the coefficient $\Psi_{g,n}$ is a graded-symmetric
distributional kernel on $X^n$. Its value on test fields $\mu^{(1)},\ldots,\mu^{(n)}$ is the pairing
\[
 \Psi_{g,n}(\mu^{(1)},\ldots,\mu^{(n)})
   =\big\langle \Psi_{g,n},\mu^{(1)}\boxtimes\cdots\boxtimes \mu^{(n)}\big\rangle , \qquad \mu^{(i)} \in \cE_c(X). 
\]

\begin{definition}
A functional $\Psi$ is \emph{local} if each coefficient of positive
arity is the trace of a Lagrangian density of the form
\[
 \Psi_{g,n}(\mu^{(1)},\ldots,\mu^{(n)})
   =\Tr\!\left(\mathcal L_{g,n}(\mu^{(1)},\ldots,\mu^{(n)})\right),\qquad \mu^{(i)} \in \cE_c(X)
\]
where $\Tr$ is the flat trace \eqref{eq:trace}. At a point $z$,
the expression $\mathcal L_{g,n}(\mu^{(1)},\ldots,\mu^{(n)})(z)$ depends
multilinearly on the values of the fields and finitely many of their
derivatives at that same point, with smooth coefficients in $z$.
We call $\Psi_{g,n}$ the \emph{genus-$g$, $n$-point vertex} of $\Psi$.
Densities differing by a total derivative give the same vertex on
compactly supported fields.
\end{definition}

We shall sometimes evaluate a functional on fields with auxiliary
graded coefficients. By this we mean the following. Let $R$ be a
graded-commutative $\C$-algebra with zero differential. Thus, for
homogeneous $r,s\in R$,
\(
   rs=(-1)^{|r||s|}sr,
\)
where $|r|$ denotes the degree of $r$. An $R$-valued field is an
element of $R\otimes_\C\cE(X)$. We write $r\mu$ for $r\otimes \mu$,
placing the auxiliary coefficient on the left. Its total degree is
$|r|+|\mu|$, and its total parity is this degree modulo two.

We use the \emph{Koszul sign rule}: interchanging two homogeneous
factors of degrees $p$ and $q$ contributes the sign $(-1)^{pq}$. For example, to multiply polyvectors with graded coefficients,
we first move the second coefficient past the first polyvector:
\[
   (r\mu_1)(s\mu_2)=(-1)^{|\mu_1||s|}\,rs\,(\mu_1\mu_2).
\]
The same rule applies to operators. If $D$ is a homogeneous linear
operator of degree $d$, its extension to $R$-valued fields is
\[
   D(rA)=(-1)^{d|r|}r\,D(A).
\]
In particular, $Q(rA)=(-1)^{|r|}r\,QA$ because $Q$ has degree one.

\begin{remark}\label{rmk:graded-coeff}
Graded coefficients allow us to recover all multilinear Taylor coefficients by evaluating on a single even
field. In fact, given homogeneous test fields $\mu^{(1)},\ldots,\mu^{(n)}$, introduce
independent graded-commuting parameters $u_i$ of degree $-|\mu^{(i)}|$. Then
\[
   \mu=u_1\mu^{(1)}+\cdots+u_n\mu^{(n)}
\]
has total degree zero. The coefficient of $u_1\cdots u_n$ in $\Psi(\mu)$
selects the term in which each $\mu^{(i)}$ occurs once. Its sign is
determined by moving the parameters to the left in the indicated
order. For example, if $B$ is an even graded-symmetric bilinear
functional and $a,b$ are odd fields, take independent odd parameters
$\xi,\eta$. Then
\(
  \frac12 B(\xi a+\eta b,\,\xi a+\eta b)
     =-\xi\eta\,B(a,b).
\)
\end{remark}

We need several operators defined on functionals of the fields. The differential $Q$ on fields $\cE(X)$ defines an odd action on functionals via duality. To specify its sign, let $\mu$ have even total parity after adjoining graded coefficients as in Remark \ref{rmk:graded-coeff}, and introduce an odd scalar
$\tau$ of square zero. Our convention follows the Koszul sign 
\begin{equation}\label{eq:dualdifferential}
   (QF)(\mu)=[\tau]F(\mu+\tau Q\mu).
\end{equation}
Here $[\tau]$ selects the coefficient after moving $\tau$ to the
left.

For a smooth graded symmetric two-point kernel $T\in \PV(X)\otimes \PV(X)$, we define the contraction
operator $\partial_T$ on functionals \cite[Chapter~2]{Costello}. For a homogeneous functional $\Psi$, 
\begin{equation}\label{eq:kernel-contraction}
 \begin{aligned}
  (\partial_T\Psi)_{g,n}(\mu_1,\ldots,\mu_n)
   =\frac{(-1)^{|T||\Psi|}}{2}\,
      \big\langle \Psi_{g,n+2},\,
        T\boxtimes \mu_1\boxtimes\cdots\boxtimes \mu_n\big\rangle ,
      \qquad n\geq 0 .
 \end{aligned}
\end{equation}
The pairing inserts the two entries of $T$ into the first two slots
of $\Psi_{g,n+2}$. For example, if $T=\sum_j u_j\otimes v_j$ is a
finite sum of tensors of test fields, the pairing on the right is
\[
  \sum_j \Psi_{g,n+2}(u_j,v_j,\mu^{(1)},\ldots,\mu^{(n)}).
\]
For kernels without compact support we use the formula whenever this pairing exists.
\begin{definition}
At scale $L>0$,  the regularized BV Laplacian and its
BV bracket are
\begin{equation}\label{eq:BVconvention}
 \begin{aligned}
   \Delta_L&=-\partial_{K_L}, \qquad    \br{F}{G}_L&=\Delta_L(FG)-(\Delta_LF)G
                             -(-1)^{|F|}F\Delta_LG.
 \end{aligned}
\end{equation}
We have 
$$
\Delta_L^2=0, \qquad [Q, \Delta_L]=Q \Delta_L+\Delta_LQ=0
$$ 
and the BV bracket is graded symmetric. 
\end{definition}

There is a compatibility between these operators at different scales.
Let 
$$
Q^{(2)}=(Q\otimes 1+ 1\otimes Q): \quad \cE(X)\otimes \cE(X) \to \cE(X)\otimes \cE(X) 
$$ 
be the induced differential on 2-tensors of fields, with the tensor product sign. \eqref{eq:Schwingerclosed} says
\begin{equation}\label{eq:closeness-Pt}
 Q^{(2)}K_t=0,\qquad Q^{(2)}R_t=-\partial_t K_t.
\end{equation}
In particular, integration in heat time gives
\begin{equation}\label{eq:heattrans}
 [Q,\partial_{P_{\eps,L}}]
    =\int_\eps^L\partial_{\partial_t K_t}\,\dd t
    =\Delta_\eps-\Delta_L.
\end{equation}
This leads to the compatibility between effective BV operators at different scales \cite{Costello} 
\begin{equation}\label{eq:intertwine}
 (Q+\hbar\Delta_L)e^{\hbar\partial_{P_{\eps,L}}}
   =e^{\hbar\partial_{P_{\eps,L}}}(Q+\hbar\Delta_\eps).
\end{equation}

\begin{definition}
Let $J$ be an even functional whose term of order $\hbar^0$
starts at arity three. Whenever the corresponding Feynman
graph integrals exist, define
\begin{equation}\label{eq:W}
 W(P_{\eps,L},J)
   =\hbar\log\!\left(
      e^{\hbar\partial_{P_{\eps,L}}}e^{J/\hbar}
     \right)
   \in \mathcal O(\cE(X)).
\end{equation}
\end{definition}

As explained in
\cite{Costello},
\eqref{eq:W} is expressed in terms of connected Feynman
diagrams, with propagator $P_{\eps,L}$ and vertex $J$.
For the BCOV interaction \eqref{eq:flatI}, the convergence
of these graph integrals on $\C^N$ is established in
Proposition~\ref{prop:heatinput}.

\begin{definition}[\cite{Costello}]
We call a family of even functionals
$I[L]\in\mathcal O(\cE(X))$, whose classical parts
start at arity three, an \emph{effective interaction}
if its values at different scales obey
the homotopy renormalization group equation
\begin{equation}\label{eq:RGintro}
 I[L_2]=W(P_{L_1,L_2},I[L_1]),\qquad 0<L_1<L_2.
\end{equation}
At each scale $L$ the effective quantum master equation is
\begin{equation}\label{eq:QMEintro}
    Q I[L]+\tfrac12\br{I[L]}{I[L]}_L+\hbar\Delta_L I[L]=0.
\end{equation}
\end{definition}

The second-order product rule for $\Delta_L$ makes \eqref{eq:QMEintro} formally equivalent to
$(Q+\hbar\Delta_L)e^{I[L]/\hbar}=0$. Formula
\eqref{eq:intertwine} then explains why the homotopy renormalization group
flow carries a solution at one positive scale to a solution at every
larger scale. 

\subsubsection{The local quantum BCOV interaction}

We now specify the local interaction from which we build up the effective interaction.
Recall from \eqref{eq:vertices} that for $2g-2+n>0$ and nonnegative
descendant indices $\mathbf k=(k_1,\ldots,k_n)$,
\begin{equation}\label{eq:BCOV-flat-vertex}
 V_{g;\mathbf k}(P)=\begin{cases}
 \int_{\cM_{g,n}}\frac{\Theta_g(P)^{Ng}}{(Ng)!}
           \prod\limits_{i=1}^n\psi_i^{k_i} & \quad \text{if}\quad 
 |\mathbf k|=(3-N)g+n-3 \\
 0 & \quad \text{otherwise}
 \end{cases}
\end{equation}
By Propositions~\ref{prop:extension} and~\ref{prop:metricpsi}, it is
a homogeneous polynomial of degree $2Ng$ on the space of neutral
sources $P=(\pp_1,\ldots,\pp_n)$ and is independent of the
cotangent metrics. We extend this polynomial to complex sources
by complex linearity in each coordinate of its polarized form.

To turn this number into a differential operator, give the $i$th
input its own position $z_i$. Replace each momentum coordinate
$$
p_i^a \to \partial_{z_i^a},
$$
apply these derivatives, and then
set all the positions equal. For example a factor $p_i^a p_j^b$
differentiates the $i$th input in direction $z^a$ and the $j$th
input in direction $z^b$. 

\begin{definition}\label{defn:interaction-flat}
We define the \emph{local quantum BCOV interaction on $\C^N$} by
\begin{equation}\label{eq:flatI}
 I^{\C^N}(\mu)=\sum_{g,n,\mathbf k}\frac{\hbar^g}{n!}\,
  \Tr \!\left(
    \left.
      V_{g;\mathbf k}(\partial_{z_1},\ldots,\partial_{z_n})
        \prod_{i=1}^n \mu_{k_i}(z_i)
    \right|_{z_1=\cdots=z_n=z}
  \right).
\end{equation}
Here $\mu=\sum_{k\geq0}\zeta^k \mu_k\in \cE_c(X)$. 
In the product the polyvectors are multiplied at the common point
after differentiation. The sum is formal in genus, arity and descendant indices.
\end{definition}

There is a choice of polynomial
representative, since $V_{g;\mathbf k}$ was defined on
$\sum_i\pp_i=0$. Two representatives differ by a sum of multiples
of $\sum_i p_i^a$. Upon setting $z_i=z$, the corresponding
$\sum_i\partial_{z_i^a}$ is the total derivative $\partial_{z^a}$.
It integrates to zero under the trace. The resulting local
functional is therefore unambiguous. 

The power of $\hbar$ is compatible with the field grading. Indeed,
a nonzero trace requires $\sum_i(a_i+b_i)=2N$ for inputs of
bidegrees $(a_i,b_i)$. Their total shifted degree is therefore
$2N+2|\mathbf k|-2n=(6-2N)(g-1)$. It follows that $I^{\C^N}/\hbar$ has
degree zero at every genus.

For $g=0$, \eqref{prop:genuszero} gives
\begin{equation}\label{eq:classical}
 I^{\C^N}_0(\mu)=\sum_{n\geq3}\frac1{n!}
     \sum_{k_1+\cdots+k_n=n-3}
     \frac{(n-3)!}{k_1!\cdots k_n!}\,
     \Tr(\mu_{k_1}\cdots \,\mu_{k_n}).
\end{equation}
This is the classical descendant interaction introduced in \cite{CL}. On primary fields it
reduces to $\Tr(\mu_0^3)/6$, extending the cubic
Kodaira--Spencer interaction of \cite{BCOV}.

Two properties of these higher-genus coefficients follow directly
from the period formula \eqref{eq:periodsintro}. First, identity \eqref{eq:rank-general} gives, for $g>0$,
\begin{equation}\label{eq:rankvanish}
  V_{g;\mathbf k}(P)=0
   \quad\text{if}\quad \dim\Span\{\pp_1,\ldots,\pp_n\}<N .
\end{equation}
Second, each of the $g$ pairs of vector-valued periods transforms
linearly when the sources are transformed by a matrix $A$. In the
top divided power every one of the $N$ coordinates of each period
occurs exactly once. Its transformation law is therefore
\begin{equation}\label{eq:SL}
 V_{g;\mathbf k}(AP)=(\det A)^{2g}V_{g;\mathbf k}(P).
\end{equation}
In particular the vertex
symbols are invariant under volume-preserving linear transformations.

The main theorem in this section is the following. 

\begin{theorem}\label{thm:flat}
For the local interaction $I^{\C^N}$ of \eqref{eq:flatI} and every $L>0$,
the limit
\[
 I^{\C^N}[L]=\lim_{\eps\downarrow0}W(P_{\eps,L},I^{\C^N})
\]
exists as an element of $\mathcal O(\cE(X))$. The resulting effective interaction $ I^{\C^N}[L]$ satisfies the homotopy renormalization group equation
\eqref{eq:RGintro}, the quantum master
equation \eqref{eq:QMEintro}, and tends to $I^{\C^N}$ as $L\downarrow0$. These
statements hold for every genus and all descendant indices, including
the coefficient with no external fields.
\end{theorem}

Section \ref{sec:flatSchwinger} and \ref{sec:flat-proof} are devoted to proving Theorem \ref{thm:flat}. The basic idea is to reduce the failure of quantum master
equation to boundary terms that occur
when the Schwinger times of a connected group of edges go to zero.
The Schwinger compactification method \cite{Wang} makes these terms local operations on the
remaining fields. The master identity \eqref{eq:curveMI} will precisely give
their sum for the vertices \eqref{eq:flatI}, leading to the quantum master equation. 

\subsection{Feynman graphs and the Schwinger compactification}
\label{sec:flatSchwinger}

Two questions arise when the ultraviolet cutoff $\eps$ tends to zero.
Does each graph integral have a limit? If it does, what happens when
we apply the field differential to this limit? We use the result \cite{Wang}
on holomorphic theories on $\C^N$ to answer both questions. The first answer gives the effective interaction at
every scale $L>0$. The second gives a local expression for the
possible failure of the quantum master equation.

The BCOV propagator $ P_{\eps,L}= -\int_{[\eps,L]}\mathcal P_t$ is an integration over the time $t\in [\epsilon, L]$, which is called the Schwinger parameter. The basic idea of \cite{Wang}
is to factorize the Feynman graph weight in defining \eqref{eq:W} into an intermediate integration on the Schwinger parameter space. 

\subsubsection{Graph forms on the Schwinger space}

Throughout this subsection, we consider even local
interactions $J$ whose vertices are of the form
\eqref{eq:symbol-local-vertex}, with constant-coefficient
differential operators in $\partial_z$ and $\partial_\theta$.
In particular, the Dolbeault form factors are multiplied
by exterior product. To place a local interaction $J$ at a vertex, we first write its
inputs separately. 
\begin{definition}
Recall its Taylor expansion
\[
  J(\mu)=\sum_{g,n\geq0}\frac{\hbar^g}{n!}\,
             J_{g,n}(\mu,\ldots,\mu).
\]
We call the graded-symmetric $n$-linear functional $J_{g,n}$ the
\emph{polarization} of the genus-$g$, arity-$n$ term of $J$. 
\end{definition}

Fix a connected graph $\Gamma$. At a vertex $v$ of genus $g_v$,
let $n_v$ be the number of incident half-edges, counting an external
leg once and each end of an internal edge once. Place the multilinear
functional $J_{g_v,n_v}$ at $v$, with one input slot for each of
these half-edges. An external leg supplies a test field to its slot.
An internal edge contracts the two slots at its endpoints. These
slots are primary because the propagator has descendant index zero
at both endpoints. In particular, a self-loop contracts two distinct
slots of the same multilinear functional.

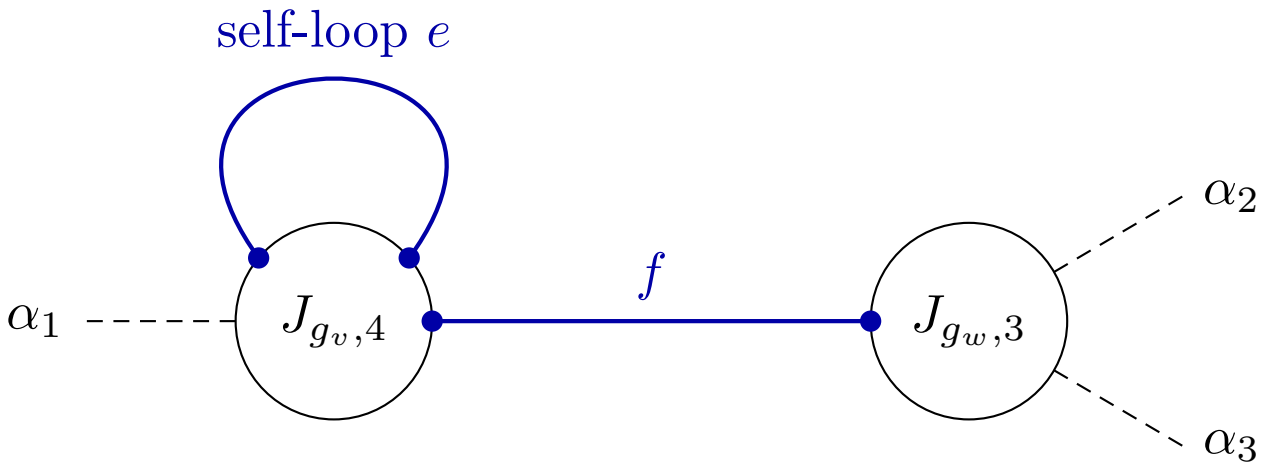
\begin{figure}[htbp]
\centering
\begin{tikzpicture}[
  vertex/.style={circle,draw,fill=white,minimum size=13mm,
                 inner sep=1pt,outer sep=0pt},
  internal/.style={thick,blue!65!black},
  external/.style={densely dashed},
  every node/.style={font=\small}
]
  \node[vertex] (v) at (0,0)   {$J_{g_v,4}$};
  \node[vertex] (w) at (4.2,0) {$J_{g_w,3}$};

  \draw[internal] (v.140)
    .. controls (-1.65,2.0) and (1.65,2.0) ..
    node[midway,above] {self-loop $e$} (v.40);

  \draw[internal] (v.east) -- node[above] {$f$} (w.west);

  \draw[external] (v.west) -- ++(-1,0) node[left] {$\alpha_1$};
  \draw[external] (w.30)   -- ++( .85,.50) node[right] {$\alpha_2$};
  \draw[external] (w.330)  -- ++( .85,-.50) node[right] {$\alpha_3$};

  \foreach \port in {v.140,v.40,v.east,w.west}
    \fill[blue!65!black] (\port) circle (2pt);
\end{tikzpicture}
\caption{Blue edges are internal
propagating edges. $\alpha_i$ are external test fields.}
\label{fig:flat-vertex-slots}
\end{figure}

For the interaction \eqref{eq:flatI},
each vertex satisfies $2g_v-2+n_v>0$, where $n_v$ is its number of
slots. The genus of the whole graph is
\[
  g=b_1(\Gamma)+\sum_v g_v,\qquad
  b_1(\Gamma)=|E(\Gamma)|-|V(\Gamma)|+1.
\]
The factor $\hbar^{b_1(\Gamma)}$ in the connected expansion comes
from one $\hbar$ for each edge, one $\hbar^{-1}$ for each vertex,
and the prefactor $\hbar$ in \eqref{eq:W}. The remaining powers of
$\hbar$ come from the vertex genera. There are finitely many graphs
at fixed $(g,n)$, since summing $2g_v-2+n_v$ gives $2g-2+n$.

Let $m=|E(\Gamma)|>0$. For the calculation, order the internal edges
as $0,\ldots,m-1$ and assign to each edge $e$ a time $t_e\in(0,L]$.
At each vertex $v$, write $J_v=\int_{\C^N} i_v$ where $i_v$ is the local density.
Place the form 
$$
\mathcal P_{t_e}=K_{t_e}-\dd t_e R_{t_e} \quad \text{on each
edge $e$.}
$$
Apply the differential operators at the vertices to their
incident fields and kernels, multiply at each vertex, and take its
trace. The result, after spatial integration, is a form in the times,
\begin{equation}\label{eq:graphform}
 \omega_\Gamma((J_v)_v)
  =\int_{(\C^N)^{V(\Gamma)}}
    \Cont_\Gamma\!\left(\bigotimes_v i_v,
                       \bigotimes_{e=0}^{m-1}\mathcal P_{t_e}\right).
\end{equation}
Here $\Cont_\Gamma$ denotes precisely these contractions, with
external slots evaluated on the chosen test fields. We put all time
differentials on the left and use the order of the edges for their
orientation. Since $P_{\eps,L}= -\int_{[\eps,L]}\mathcal P_t$, the usual graph amplitude with propagator $P_{\eps,L}$ is
\begin{equation}\label{eq:graphamplitudeintro}
 W_{\Gamma,\eps,L}
     =(-1)^m\int_{[\eps,L]^m}[\omega_\Gamma]_{m}.
\end{equation}
The subscript denotes the differential-form degree in the edge times.
In degree $m$ every edge supplies $-\dd t_e R_{t_e}$, accounting
for the sign. 

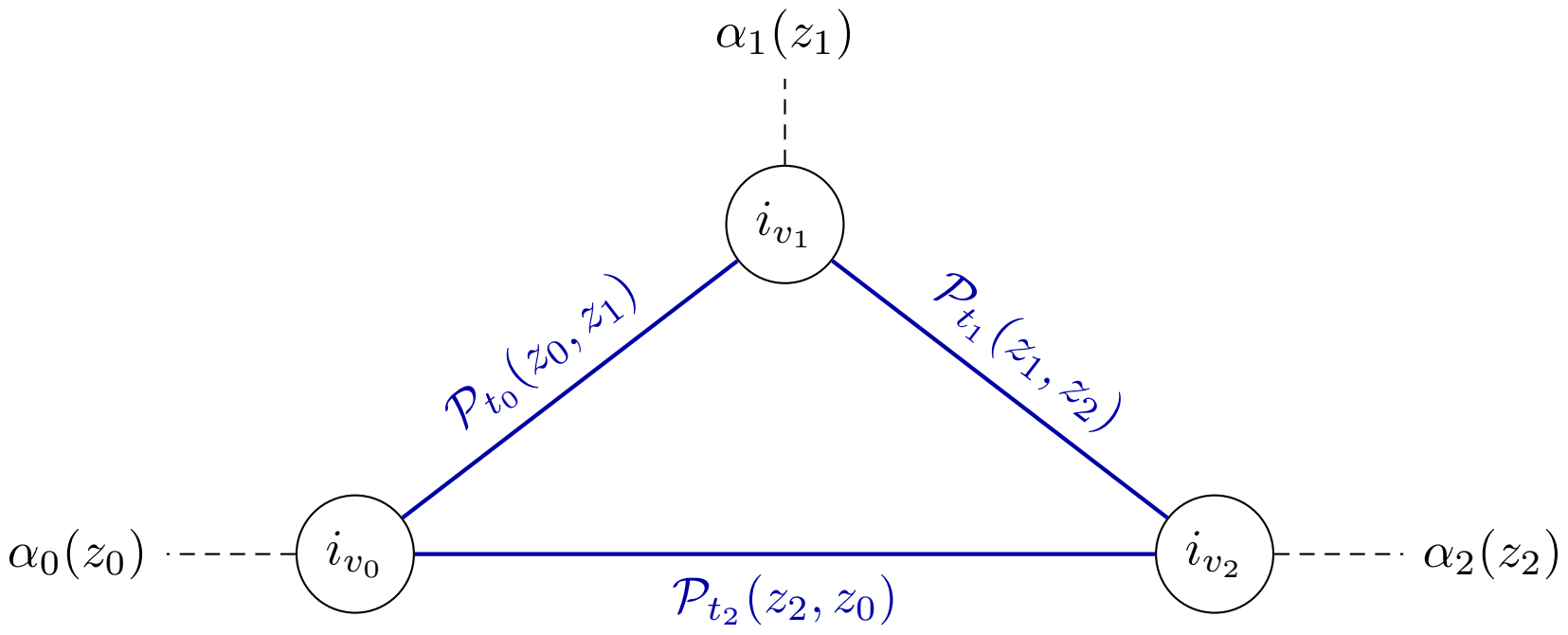
\begin{figure}[H]
\centering
\begin{tikzpicture}[
  vertex/.style={circle,draw,fill=white,inner sep=3pt},
  internal/.style={thick,blue!65!black},
  external/.style={densely dashed},
  every node/.style={font=\small}
]
  \node[vertex] (v0) at (0,0)   {$i_{v_0}$};
  \node[vertex] (v1) at (3,2.3) {$i_{v_1}$};
  \node[vertex] (v2) at (6,0)   {$i_{v_2}$};

  \draw[internal] (v0) --
    node[midway,above,sloped] {$\mathcal P_{t_0}(z_0,z_1)$} (v1);
  \draw[internal] (v1) --
    node[midway,above,sloped] {$\mathcal P_{t_1}(z_1,z_2)$} (v2);
  \draw[internal] (v2) --
    node[midway,below] {$\mathcal P_{t_2}(z_2,z_0)$} (v0);

  \draw[external] (v0.west)  -- ++(-0.9,0) node[left]  {$\alpha_0(z_0)$};
  \draw[external] (v1.north) -- ++(0,0.6)  node[above] {$\alpha_1(z_1)$};
  \draw[external] (v2.east)  -- ++(0.9,0)  node[right] {$\alpha_2(z_2)$};
\end{tikzpicture}
\caption{The graph form \eqref{eq:graphform} for a one-loop graph
with three vertices.}
\label{fig:flat-one-loop-graph-form}
\end{figure}

\begin{remark}\label{rmk:hol-graphs}
We explain how the analytic result \cite{Wang} for holomorphic graphs applies
here. Write $z_e$ for the difference of the two endpoint coordinates
and $y_e=\bar z_e/t_e$ as in \eqref{eq:introduce-y}. In \eqref{eq:superSchwinger} each edge has
degree $N$ in $\dd y_e$. Expanding in the odd polyvector variables
therefore gives a finite sum of constant exterior tensors times
\[
   e^{-z_e\cdot y_e}\,y_e^\alpha\,
           \dd y_e^1\wedge\cdots\wedge\dd y_e^N ,
\]
where $y_e^\alpha=\prod_a(y_e^a)^{\alpha_a}$ for a multi-index
$\alpha$ of nonnegative integers. A further holomorphic endpoint
derivative acting on the exponential multiplies it by $-y_e^a$ at
the tail or $+y_e^a$ at the head. Thus the BCOV contractions give
exactly the holomorphic polynomial decorations described in \cite{Wang}. On a
self-loop both endpoints coincide, and the factor
$y_e\cdot\dd y_e$ in \eqref{eq:superSchwinger} vanishes. We can omit such graphs.

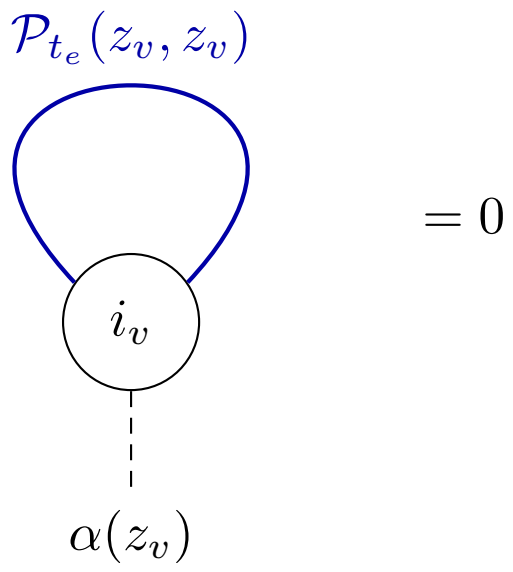
\begin{figure}[H]
\centering
\begin{tikzpicture}[
  vertex/.style={circle,draw,fill=white,minimum size=9mm,inner sep=1pt},
  every node/.style={font=\small}
]
  \node[vertex] (v) at (0,0) {$i_v$};

  \draw[thick,blue!65!black]
    (v.35) .. controls (2,2) and (-2,2) ..
    node[midway,above] {$\mathcal P_{t_e}(z_v,z_v)$} (v.145);

  \draw[densely dashed] (v.south) -- ++(0,-0.65)
    node[below] {$\alpha(z_v)$};

  \node at (2.2,0.7) {$=0$};
\end{tikzpicture}
\caption{The self-loop contributes zero to the graph form.}
\label{fig:flat-self-loop}
\end{figure}
\end{remark}

\subsubsection{The Schwinger compactification and ultraviolet finiteness}
To illustrate the idea of Schwinger compactification, suppose two times $t_0$ and $t_1$ tend to zero. At the corner of the
closed square we can no longer distinguish $t_0=t_1$ from
$t_0=2t_1$. The heat kernels distinguish these limits. We replace
the corner by an interval using the coordinates
\[
   \rho=t_0+t_1,\qquad x=\frac{t_1}{t_0+t_1},\qquad
   (t_0,t_1)=(\rho(1-x),\rho x).
\]
At $\rho=0$, the interval $0\leq x\leq1$ records their relative
rates. This is the corner blowup illustrated in
Figure~\ref{fig:corner-blowup}, here applied to the heat times.

For a graph $\Gamma$ with $m$ internal edges, the Schwinger times
$(t_e)_{e\in E(\Gamma)}$ range over $(0,L]^m$. To resolve the limits
in which several times tend to zero, we start with the closed cube
$[0,L]^m$. For each subset $S\subseteq E(\Gamma)$ with $|S|\geq2$,
we blow up the coordinate face on which $t_e=0$ for every $e\in S$.
The blowups are taken in decreasing order of codimension, using the
proper transform of each face after the preceding blowups. We denote the resulting compact manifold
with corners by $\overline{\mathscr S}_\Gamma(L)$, which is called the \emph{Schwinger compactification} \cite{Wang}. 

Fix one such subset $S$ and consider the new boundary face indexed
by $S$. On approaching its interior, all the times with $e\in S$
tend to zero, while the remaining times stay in $(0,L)$. Near an
interior point of this face, write
\[
  t_e=\rho\lambda_e \quad(e\in S),\qquad
  \rho=\sum_{e\in S}t_e,\qquad
  \sum_{e\in S}\lambda_e=1.
\]
Here $\rho=0$ defines the face. The ratios $\lambda_e=t_e/\rho$,
initially defined for $\rho>0$, extend to positive functions on
its interior and record the relative rates at which the times vanish.
Any $|S|-1$ of these ratios, together with the times $t_f$ for
$f\notin S$, give coordinates along the face.

At intersections of
faces we also keep the ratios inside a subset whose first ratios
vanish. In particular, when all edges of a connected graph $H$
collapse, the closed face is the resolved ratio simplex
$\Delta_H^{\res}$ of Section~\ref{sec:master-identity}. On its interior
the identification simply matches the normalized times
$t_e/\sum_f t_f$ with the normalized neck lengths $T_e/\sum_f T_f$.
The neck lengths grow in a plumbing degeneration. The heat times
decrease to zero at a Schwinger face. Their projective
ratios give coordinates on the same simplex.

\begin{proposition}\label{prop:heatinput}
Fix $0<L<\infty$. With compactly supported smooth external fields,
the spatially integrated form \eqref{eq:graphform} extends smoothly
to $\overline{\mathscr S}_\Gamma(L)$. The resulting graph amplitude
has the finite limit
\begin{equation}\label{eq:graphlimitintro}
  W_{\Gamma,0,L}
  =\lim_{\eps\downarrow0}W_{\Gamma,\eps,L}
  =(-1)^m\int_{\overline{\mathscr S}_\Gamma(L)}
              [\omega_\Gamma]_m .
\end{equation}
In particular, the limit defining $I^{\C^N}[L]$ in Theorem \ref{thm:flat} exists. 
\end{proposition}

\begin{proof}
We may assume that $\Gamma$ has no self-loops, since a self-loop
gives zero. As explained in Remark \ref{rmk:hol-graphs}, expanding the BCOV kernels in the odd
variables expresses the graph form as a finite sum of holomorphically
decorated graph forms of the type considered in \cite{Wang}.

For a test form compactly supported on $(\C^N)^{V(\Gamma)}$, smooth extension
after integration over all vertex positions follows from
\cite[Corollary~3]{Wang}, and the finite ultraviolet limit follows
from \cite[Corollary~4]{Wang}.

We explain how to apply this result when only the external fields
are compactly supported. Suppose first that $\Gamma$ has at least
one external leg. In each term of the expansion, collect the
external field coefficients and their derivatives at vertex $v$
into a single factor $f_v(z_v)$. This factor is smooth and
compactly supported if $v$ carries an external leg. At a vertex
with no external leg, $f_v=1$.

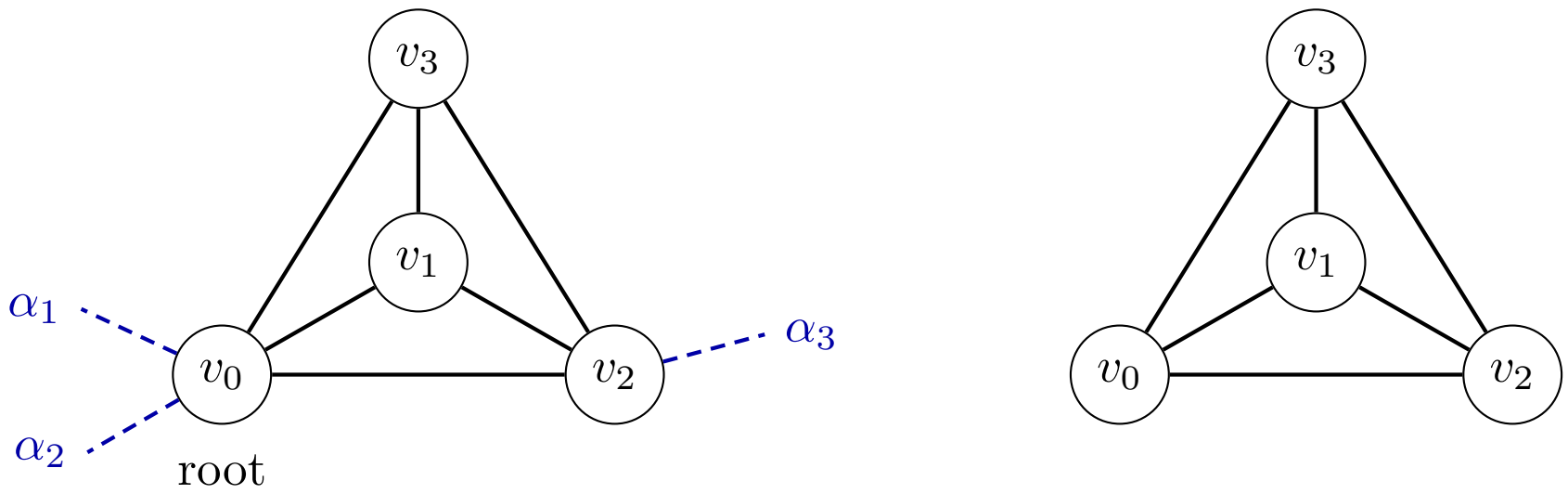
\begin{figure}[H]
\centering
\begin{tikzpicture}[
  vertex/.style={circle,draw,fill=white,minimum size=7mm,inner sep=1pt},
  external/.style={densely dashed,thick,blue!65!black},
  every node/.style={font=\small}
]
  \foreach \panel/\offset in {L/0,R/6.4}{
    \begin{scope}[xshift=\offset cm]
      \node[vertex] (\panel-0) at (-1.4,-.8) {$v_0$};
      \node[vertex] (\panel-1) at (0,0)      {$v_1$};
      \node[vertex] (\panel-2) at (1.4,-.8)  {$v_2$};
      \node[vertex] (\panel-3) at (0,1.45)   {$v_3$};

      \draw[thick] (\panel-0)--(\panel-2)--(\panel-3)--(\panel-0);
      \foreach \j in {0,2,3}
        \draw[thick] (\panel-1)--(\panel-\j);
    \end{scope}
  }

  \draw[external] (L-0.155) -- ++(155:.75) node[left]  {$\alpha_1$};
  \draw[external] (L-0.210) -- ++(210:.75) node[left]  {$\alpha_2$};
  \draw[external] (L-2.15)  -- ++(15:.75)  node[right] {$\alpha_3$};
  \node[below=2pt] at (L-0.south) {root};

  \node at (0,-1.95)   {(a) Graph with external legs};
  \node at (6.4,-1.95) {(b) Vacuum graph};
\end{tikzpicture}
\caption{Solid edges carry propagators and dashed legs carry external
fields.}
\label{fig:flat-external-and-vacuum}
\end{figure}

Choose a vertex $v_0$ carrying an external leg and keep its factor
$f_{v_0}(x)$ fixed, where $x=z_{v_0}$. Fourier-expand the factors
at the other vertices carrying external legs. A Fourier mode of
momentum $k_v$ at $v$ is a mode of the same momentum in the
relative coordinate $z_v-x$, multiplied by a phase depending
on $x$. At a vertex with $f_v=1$, we simply take $k_v=0$.
Let $\omega_\Gamma(k)$ denote the integral over the relative
vertex positions for one such choice of modes and one fixed
decoration. By \cite[Lemma~5]{Wang}, this form extends smoothly
to the resolved cube. More precisely, if the decoration has a
total of $s$ holomorphic edge derivatives and $\Gamma$ has $m$
internal edges, estimate~(3.4) of \cite{Wang} gives
\[
  \bigl|D\omega_\Gamma(k)\bigr|
  \leq C_D
  \left(1+\sum_{v\ne v_0}|k_v|\right)^{s+m+2r}
\]
for every differential operator $D$ of order $r$ in the resolved
time variables. The bound is uniform up to the boundary. Each
momentum that is integrated against carries a rapidly decreasing
factor $\widehat f_v(k_v)$. The bound therefore allows us to
differentiate under the Fourier integrals to every order. The
remaining integration in $x$ is over the compact support of
$f_{v_0}$. This proves the smooth extension of $\omega_\Gamma$.

If $\Gamma$ has no external legs, every antiholomorphic one-form
supplied by an edge is a difference
$\dd\bar z_v-\dd\bar z_w$. In coordinates relative to a root,
these differences contain no differential of the root position.
The spatial integrand therefore has zero top-degree component
and $\omega_\Gamma=0$.

Finally, the top time-degree component $[\omega_\Gamma]_m$ is a
smooth top form on the compact manifold with corners
$\overline{\mathscr S}_\Gamma(L)$, hence is absolutely integrable.
As $\eps\downarrow0$, the positive-cutoff domains exhaust the
resolved cube up to its short-time boundary, which has measure
zero. Taking the limit in \eqref{eq:graphamplitudeintro} gives
\eqref{eq:graphlimitintro}.

This proves ultraviolet finiteness at every loop order, separately
for each BCOV graph. In particular, the limit defining $I^{\C^N}[L]$
requires no ultraviolet counterterms. This proves the existence part of Theorem \ref{thm:flat}. 
\end{proof}

\begin{remark}
The absolute integral in
\eqref{eq:graphlimitintro} is over the edge times \emph{after} the
vertex positions have been integrated. The spatial integration first is
essential to the smooth extension.
\end{remark}

\subsubsection{The local operation on a collapse face}

Our next goal is to analyze the effective quantum master equation using the relation \eqref{eq:closeness-Pt}
$$
(Q^{(2)}+ \dd_t)\mathcal P_t=0
$$ 
and apply Stokes' theorem on the Schwinger space. 

To apply Stokes' theorem to \eqref{eq:graphform}, we need its
component of time degree $m-1$. In this degree one edge supplies
$K_{t_a}$ and every other edge supplies $-\dd t_e R_{t_e}$.

\begin{figure}[H]
\centering
\begin{tikzpicture}[
  internal/.style={thick},
  marked/.style={very thick,blue!70!black},
  external/.style={densely dashed},
  every node/.style={font=\small}
]
  \foreach \a/\offset in {0/0,1/4.3,2/8.6}{
    \begin{scope}[xshift=\offset cm]
      \coordinate (A) at (-1.15,0);
      \coordinate (B) at ( 1.15,0);
      \coordinate (C) at (0,1.6);

      \draw[external] (A) -- ++(-.50,-.48) node[below] {$\alpha_1$};
      \draw[external] (B) -- ++( .50,-.48) node[below] {$\alpha_2$};
      \draw[external] (C) -- ++(0,.58)     node[above] {$\alpha_3$};

      \foreach \e/\startpt/\endpt/\side in
        {0/A/B/below,1/A/C/above,2/C/B/above}{
        \ifnum\e=\a\relax
          \draw[marked] (\startpt) --
            node[midway,sloped,\side] {$K_{t_{\e}}$} (\endpt);
        \else
          \draw[internal] (\startpt) --
            node[midway,sloped,\side]
              {$-\dd t_{\e}\,R_{t_{\e}}$} (\endpt);
        \fi
      }

      \foreach \v in {A,B,C}
        \fill (\v) circle (1.8pt);
    \end{scope}
  }
  \node at (2.15,.65) {$+$};
  \node at (6.45,.65) {$+$};
\end{tikzpicture}
\caption{The three terms of $[\omega_H]_2$ for a triangle with
external fields  on the dashed legs.}
\label{fig:flat-one-marked-edge}
\end{figure}
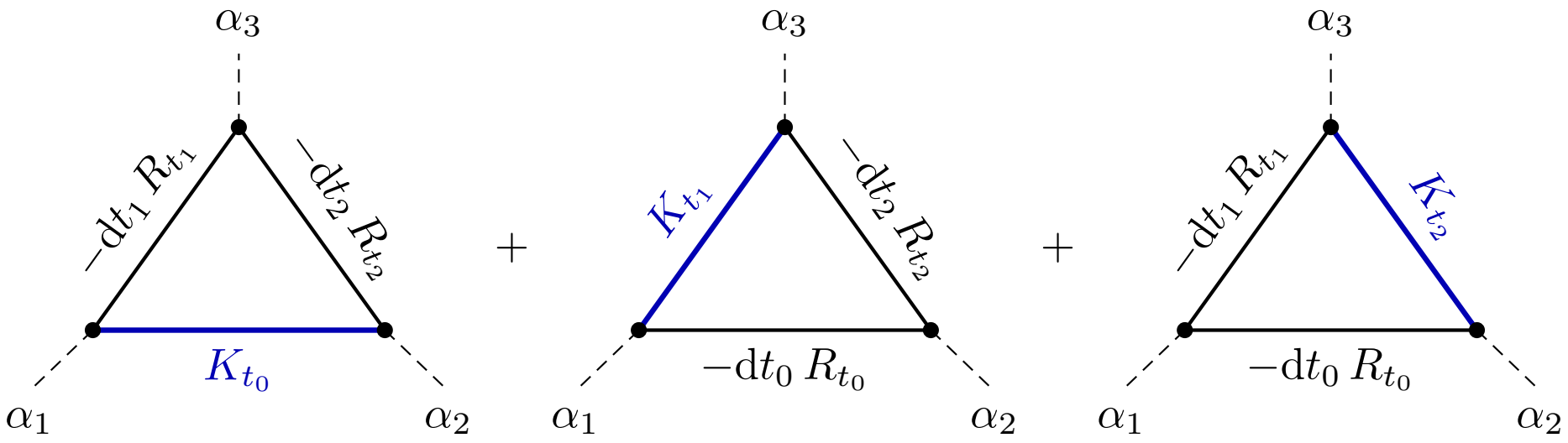

Let $H$ be a connected graph with $m\geq1$ internal edges, ordered
as $0,\ldots,m-1$. We call the boundary face of
$\overline{\mathscr S}_H(L)$ lying over the origin
$t_0=\cdots=t_{m-1}=0$ the \emph{total-collapse face} of $H$.
Near the interior of this face, write
\[
  \rho=\sum_{e=0}^{m-1}t_e,\qquad
  t_e=\rho\lambda_e,\qquad
  \sum_{e=0}^{m-1}\lambda_e=1.
\]
The face is given by $\rho=0$. Its interior is the open simplex
of positive ratios $\lambda_e$, and its closure is the resolved
ratio simplex $\Delta_H^{\res}$ described above. For $m=1$, this
face is the single endpoint $t_0=0$. Denote its inclusion by
\[
  \iota_H:\Delta_H^{\res}\hookrightarrow\overline{\mathscr S}_H(L).
\]
\begin{definition}
Define the boundary density and its integral of the local interaction $J$ by
\begin{equation}\label{eq:UVop}
   \mathcal U_H((J_v)_v)=-\iota_H^*[\omega_H((J_v)_v)]_{m-1},
   \qquad
   \mathcal O_H((J_v)_v)=\int_{\Delta_H^{\res}}\mathcal U_H((J_v)_v).
\end{equation}
$\mathcal O_H$ is called the \emph{local operation} on the graph $H$. 
\end{definition}
We orient the simplex by
$\dd\lambda_1\wedge\cdots\wedge\dd\lambda_{m-1}$ as in
Section~\ref{sec:master-identity}. For one edge it is an oriented point.
The minus sign gives the short-time BV contraction for that edge,
since $\Delta_t=-\partial_{K_t}$.

Consider the integral $\mathcal O_H$ over $\Delta_H^{\res}$ in \eqref{eq:UVop}. We first determine which graphs can contribute. This is related to the following Laman condition
\cite{BGKWY}.

\begin{definition} A connected graph
$H$ without self-loops is called \emph{Laman in complex dimension
$N$} if every connected subgraph $H'\subseteq H$ with at least one
edge satisfies
\[
   (N-1)|E(H')|+1 \leq N\bigl(|V(H')|-1\bigr),
\]
with equality for $H'=H$.
\end{definition}
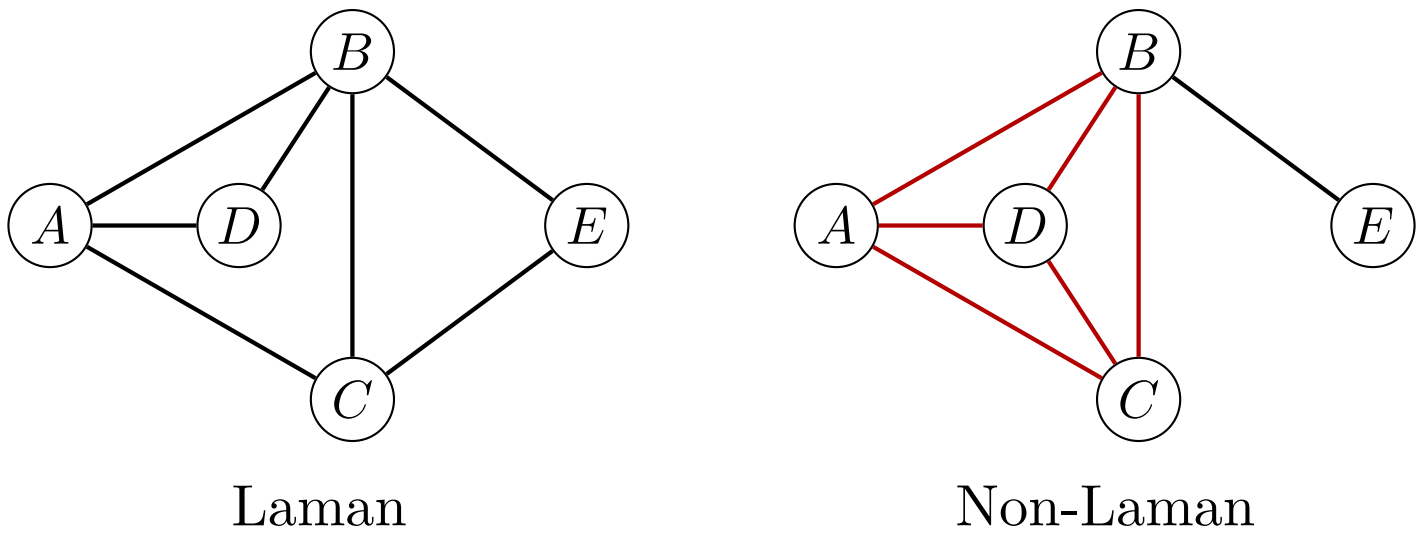
\begin{figure}[H]
\centering
\begin{tikzpicture}[
  vertex/.style={circle,draw,fill=white,minimum size=5.5mm,
                 inner sep=1pt,font=\small},
  edge/.style={thick},
  excess/.style={thick,red!70!black}
]
  \foreach \p/\offset in {L/0,R/5.2}{
    \begin{scope}[xshift=\offset cm]
      \node[vertex] (\p-A) at (0,0)      {$A$};
      \node[vertex] (\p-B) at (2,1.15)   {$B$};
      \node[vertex] (\p-C) at (2,-1.15)  {$C$};
      \node[vertex] (\p-D) at (1.25,0)   {$D$};
      \node[vertex] (\p-E) at (3.55,0)   {$E$};
    \end{scope}
  }

  \draw[edge] (L-A)--(L-B)--(L-C)--(L-A);
  \draw[edge] (L-A)--(L-D)--(L-B);
  \draw[edge] (L-B)--(L-E)--(L-C);

  \draw[excess] (R-A)--(R-B)--(R-C)--(R-A);
  \draw[excess] (R-A)--(R-D)--(R-B);
  \draw[excess] (R-D)--(R-C);
  \draw[edge]   (R-B)--(R-E);

  \node at (1.78,-1.85) {Laman};
  \node at (6.98,-1.85) {Non-Laman};
\end{tikzpicture}
\caption{The Laman condition in complex dimension $N=2$. In the right graph, the four vertices
$A,B,C,D$ span the six red edges, exceeding the bound
$2\cdot4-3=5$.}
\label{fig:laman-and-nonlaman}
\end{figure}
We have the following specialization of
\cite[Theorem~6 and Proposition~11]{Wang}
to BCOV theory.

\begin{proposition}
\label{prop:UV-factorization}
Let $H$ be a connected graph without self-loops,
with $m\geq 1$ internal edges and vertex decorations
$(J_v)_v$ as in \eqref{eq:graphform}.
Assume that the vertex densities have constant
coefficients and involve only holomorphic spatial
derivatives. The following statements hold.

\begin{enumerate}[label=\textup{(\roman*)}]

\item The operation $\mathcal O_H$ defined in
\eqref{eq:UVop} is a local functional involving
only holomorphic derivatives.
Moreover, $\mathcal O_H$ vanishes unless $H$
is Laman in complex dimension $N$.

\item For every proper connected subgraph
$H'\subsetneq H$ with at least one internal edge,
the integral of $[\omega_H]_{m-1}$ over the
boundary face corresponding to the collapse of
$H'$, with the induced boundary orientation,
is the Feynman graph integral $W_{H/H',0,L}$
with $\mathcal O_{H'}$ inserted at the contracted
vertex.

\item The boundary integral vanishes if the
collapsing edges form a disconnected subgraph.

\end{enumerate}
\end{proposition}
\begin{proof}
For graphs with external legs, apply the cited results
of Wang after inserting compactly supported cutoffs
$\chi(z_v/R)$ at vertices without external legs,
where $\chi$ equals one near the origin.
The same Fourier estimate as in the proof of
Proposition~\ref{prop:heatinput} allows us to remove
these cutoffs as $R\to\infty$, both before and after
contraction of a subgraph. Terms involving derivatives
of the cutoffs vanish in the limit.
Vacuum graphs vanish as before.
\end{proof}

\begin{figure}[H]
\centering
\begin{tikzpicture}[
  line cap=round, line join=round, >=Stealth,
  vertex/.style={circle,fill=black,inner sep=1.8pt},
  leg/.style={densely dashed,thin},
  collapse/.style={blue!65!black,thick}
]
  \coordinate (A) at (0,.87);
  \coordinate (B) at (0,-.87);
  \coordinate (C) at (1.51,0);
  \coordinate (D) at (3.21,0);

  \draw[collapse] (A) -- node[left] {$t_0$} (B)
                      -- node[below right=0pt] {$t_2$} (C)
                      -- node[above right=0pt] {$t_1$} cycle;
  \node[blue!65!black] at (.5,0) {$H'$};
  \draw (C) -- node[above] {$t_3$} (D);
  \draw[leg] (A) -- ++(-.66,.38) (B) -- ++(-.66,-.38)
             (D) -- ++(.66,.38)  (D) -- ++(.66,-.38);
  \foreach \v in {A,B,C,D} \node[vertex] at (\v) {};

  \draw[->] (4.15,0) -- node[above] {$t_0,t_1,t_2\to0$} (6.85,0);

  \coordinate (X) at (7.80,0);
  \coordinate (Y) at (9.50,0);
  \draw (X) -- node[above] {$t_3$} (Y);
  \draw[leg] (X) -- ++(-.66,.38) (X) -- ++(-.66,-.38)
             (Y) -- ++(.66,.38)  (Y) -- ++(.66,-.38);
  \node[vertex,fill=blue!65!black,inner sep=2.8pt] at (X) {};
  \node[below=9pt] at (X) {$\mathcal O_{H'}$};
  \node[vertex] at (Y) {};
\end{tikzpicture}
\caption{In complex dimension two, the blue
triangle $H'$ is Laman.
Integrating $\mathcal U_{H'}$ over
$\Delta_{H'}^{\res}$ gives the local operation
$\mathcal O_{H'}$ at the contracted vertex
of $H/H'$.}
\label{fig:flat-subgraph-collapse}
\end{figure}
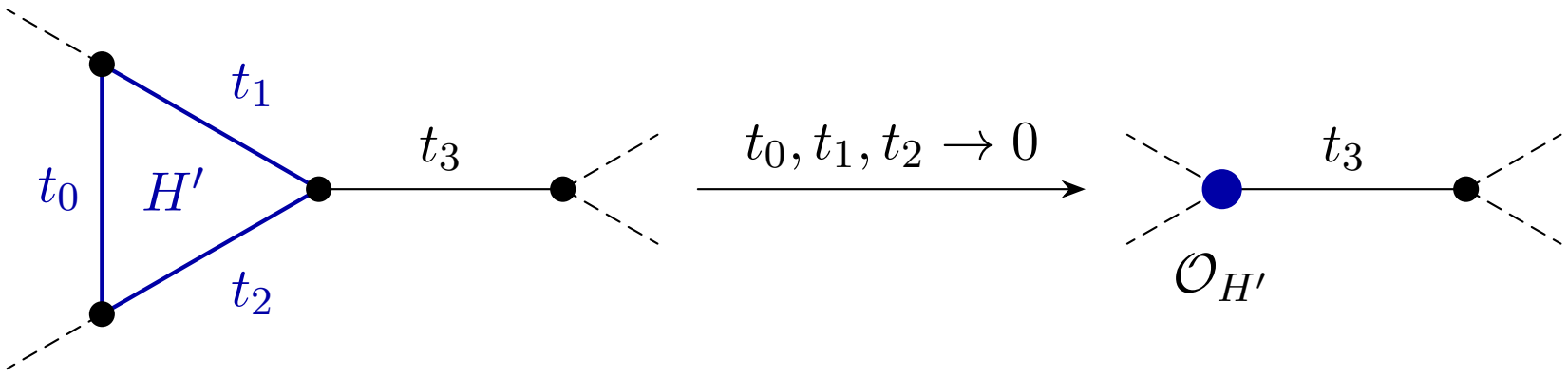

The Laman condition admits a useful reformulation
in terms of the first Betti number. Since
$b_1(H')=|E(H')|-|V(H')|+1$, the subgraph inequality is equivalent to
\[
   |E(H')|\geq N b_1(H')+1.
\]
For the whole graph, writing $h=b_1(H)$, we obtain
\begin{equation}\label{eq:flat-critical-edges}
   m=Nh+1.
\end{equation}
Thus a tree can contribute only if it consists of a single edge.
If $h=1$, then $H$ has $N+1$ edges. Its unique cycle is itself a
subgraph with first Betti number one, so it already contains at
least $N+1$ edges. Hence $H$ is precisely this cycle. Conversely,
a cycle of length $N+1$ is Laman. This gives a triangle in complex
dimension two and a quadrilateral in complex dimension three.

\subsubsection{The local quantum master equation}

For an interaction $J$ with holomorphically decorated vertices
of the above type, let 
$$
J[L]=W(P_{0,L},J):=\lim_{\eps\downarrow0}W(P_{\eps,L},J)
$$ 
denote the coefficientwise
limit in \eqref{eq:graphlimitintro} of \eqref{eq:W}. Let $\cU(J)$ be the weighted sum of the local operations 	$\mathcal O_H((J_v)_v)$ over
connected graphs $H$ with at least one edge. In arity $n$ this gives
\begin{equation}\label{eq:UVtotal}
 (\cU(J))_n
    =\sum_{[H]}
       \frac{\hbar^{b_1(H)}}{|\Aut H|}
       \mathcal O_H\bigl((J_{n_v})_v\bigr).
\end{equation}
Here the external legs are labeled $1,\ldots,n$, and $J_{n_v}$ is
the polarized $n_v$-linear vertex, including its genus expansion.
For unexpanded vertices $\Aut H$ preserves the external labels.
Equivalently one may expand in the vertex genera and sum over
genus-decorated graphs, using the automorphisms that preserve the
assigned genera as well.

The one-edge tree term is $\tfrac12\br{J}{J}_0$,
where the subscript $0$ denotes the local contraction obtained
in the one-edge limit. The factor $1/2$ accounts for interchanging
the two copies of $J$ in the unpolarized bracket. Write $\cA_0(J)$
for the terms with $b_1(H)>0$. 

\begin{definition}
Define the \emph{local master anomaly} by
\begin{equation}\label{eq:local-defect-definition}
    \mathcal M_0(J)=QJ+\cU(J)
       =QJ+\tfrac12\br{J}{J}_0+\cA_0(J).
\end{equation}
In particular, $\cA_0(J)$ is a sum of local operators on collapse
faces. We say $J$ satisfies the \emph{local quantum master equation} if   $\mathcal M_0(J)=0$.
\end{definition}

\begin{figure}[H]
\centering
\begin{tikzpicture}[
  vertex/.style={circle,draw,fill=white,inner sep=2pt,
                 minimum size=6mm,font=\small},
  external/.style={densely dashed},
  internal/.style={thick},
  every node/.style={font=\small}
]

\begin{scope}
  \node[vertex] (q) at (0,0) {$QJ$};
  \foreach \a in {40,140,220,320}
    \draw[external] (q.\a) -- ++(\a:.65);
  \node at (0,-1.5) {$QJ$};
\end{scope}

\node at (1.45,0) {$+$};

\begin{scope}[xshift=3.55cm]
  \node[vertex] (a) at (-.75,0) {$J$};
  \node[vertex] (b) at ( .75,0) {$J$};
  \draw[thick,blue!65!black] (a) --
    node[midway,above] {$-K_t$} (b);
  \foreach \ang in {145,215}
    \draw[external] (a.\ang) -- ++(\ang:.65);
  \foreach \ang in {35,325}
    \draw[external] (b.\ang) -- ++(\ang:.65);
  \node at (0,-1.5) {$\tfrac12\br{J}{J}_0$};
\end{scope}

\node at (5.7,0) {$+$};

\begin{scope}[xshift=7.85cm]
  \node[vertex] (u) at (-.8,-.4) {$J$};
  \node[vertex] (v) at ( .8,-.4) {$J$};
  \node[vertex] (w) at (0,.7)    {$J$};
  \draw[internal] (u)--(v)--(w)--(u);
  \draw[external] (u.205) -- ++(205:.6);
  \draw[external] (v.335) -- ++(335:.6);
  \draw[external] (w.55)  -- ++(55:.55);
  \draw[external] (w.125) -- ++(125:.55);
  \node at (0,-1.5) {$\cA_0(J)$};
\end{scope}

\end{tikzpicture}
\caption{The three contributions to the local master anomaly
$\mathcal M_0(J)$.}
\label{fig:flat-local-master-defect}
\end{figure}
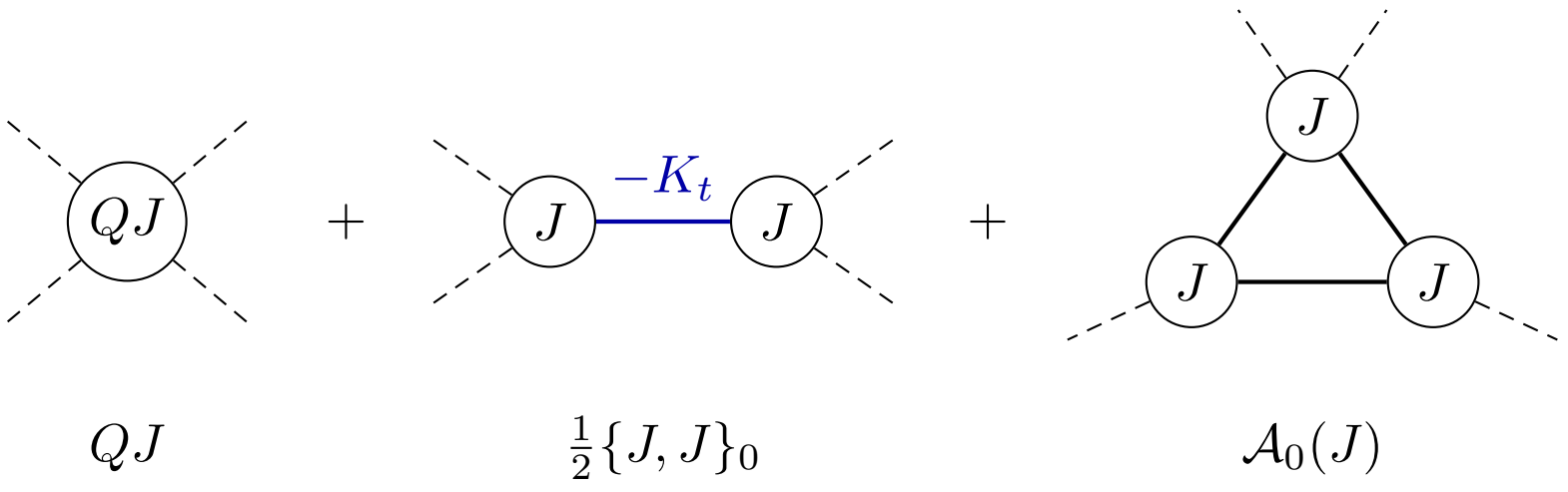

For a local functional $\Psi$, denote by $D_JW(P,J)[\Psi]$ the Taylor
coefficient linear in $u$ in $W(P,J+u\Psi)$, with $u^2=0$ and $u\Psi$
of the degree of $J$. It sums connected graphs with one distinguished
vertex carrying $\Psi$, including the graph consisting of that vertex
alone.

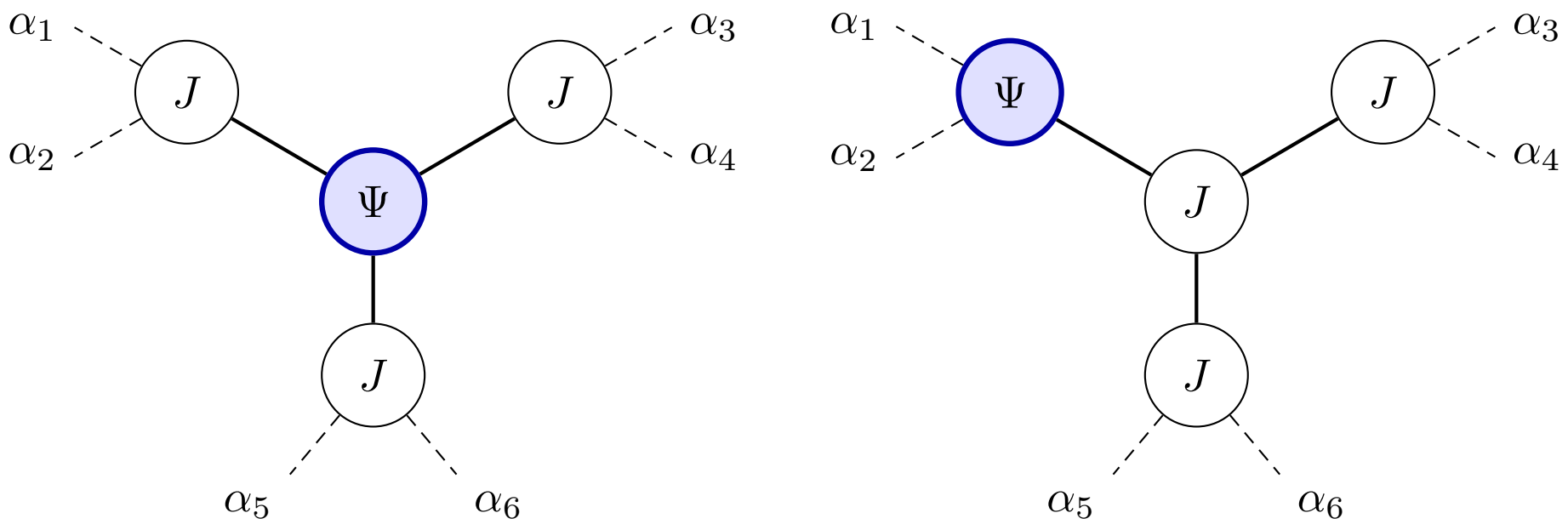
\begin{figure}[H]
\centering
\begin{tikzpicture}[
  vertex/.style={circle,draw,fill=white,minimum size=8mm,inner sep=1pt},
  marked/.style={vertex,very thick,draw=blue!65!black,fill=blue!12},
  external/.style={densely dashed},
  every node/.style={font=\small}
]
  \foreach \offset/\centerlabel/\centerstyle/\leftlabel/\leftstyle in
    {0/\Psi/marked/J/vertex,6.4/J/vertex/\Psi/marked}{
    \begin{scope}[xshift=\offset cm]
      \node[\centerstyle] (o) at (0,0)        {$\centerlabel$};
      \node[\leftstyle]   (a) at (-1.45,.85)  {$\leftlabel$};
      \node[vertex]       (b) at ( 1.45,.85)  {$J$};
      \node[vertex]       (c) at (0,-1.35)    {$J$};

      \draw[thick] (a)--(o)--(b);
      \draw[thick] (o)--(c);

      \draw[external] (a.150) -- ++(150:.6) node[left]        {$\alpha_1$};
      \draw[external] (a.210) -- ++(210:.6) node[left]        {$\alpha_2$};
      \draw[external] (b.30)  -- ++(30:.6)  node[right]       {$\alpha_3$};
      \draw[external] (b.330) -- ++(330:.6) node[right]       {$\alpha_4$};
      \draw[external] (c.230) -- ++(230:.6) node[below left]  {$\alpha_5$};
      \draw[external] (c.310) -- ++(310:.6) node[below right] {$\alpha_6$};
    \end{scope}
  }
\end{tikzpicture}
\caption{Two contributions from the same graph to $D_JW(P,J)[\Psi]$.}
\label{fig:flat-distinguished-vertex}
\end{figure}

\begin{proposition}\label{prop:defectflat} Let $J$ be a local interaction of the above type, and 
\(
  J[L]=\lim_{\eps\downarrow0}W(P_{\eps,L},J)
\)
be the  effective interaction at scale $L$. 
At every $L>0$, the failure of the effective quantum master equation for $J[L]$
is the insertion of the local master anomaly \eqref{eq:local-defect-definition}. Precisely, 
\begin{equation}\label{eq:defectflat}
 QJ[L]+\tfrac12\br{J[L]}{J[L]}_L+\hbar\Delta_LJ[L]
       =D_JW(P_{0,L},J)[\mathcal M_0(J)].
\end{equation}
In particular, if $J$ satisfies the local quantum master equation, then $J[L]$ satisfies the effective quantum master equation at every scale $L>0$. 
\end{proposition}

\begin{proof}
Consider a connected graph $\Gamma$ with $m\geq 1$
internal edges. Recall that the Schwinger propagator
satisfies
\[
  (Q^{(2)}+\dd_t)\mathcal P_t=0.
\]
By the graded Leibniz rule, we therefore have
\begin{equation}\label{eq:Q-action-exact-local}
  Q\omega_\Gamma((J_v)_v)
  =
  \sum_{v\in V(\Gamma)}
  \omega_\Gamma(J,\ldots,\underset{v}{QJ},\ldots,J)
  +\dd_t\omega_\Gamma((J_v)_v).
\end{equation}
Here $J_v$ denotes the polarization of $J$
corresponding to the genus and valency of $v$.
The notation on the right-hand side means that
the vertex decoration at $v$ is replaced by the
corresponding polarization of $QJ$.
Indeed, the action of $Q$ on the external legs gives
$Q\omega_\Gamma$, while its action on the two ends
of each internal edge gives
$Q^{(2)}\mathcal P_{t_e}
=-\dd_{t_e}\mathcal P_{t_e}$.

By Proposition~\ref{prop:heatinput}, the graph form
extends smoothly to $\overline{\mathscr S}_\Gamma(L)$.
Taking the component of time degree $m$ and applying
Stokes' theorem, we obtain
\[
\begin{aligned}
  &QW_{\Gamma,0,L}(J)
  -\sum_{v\in V(\Gamma)}
   W_{\Gamma,0,L}(J,\ldots,\underset{v}{QJ},\ldots,J)
  \\
  &\qquad =
  \int_{\partial\overline{\mathscr S}_\Gamma(L)}
    [\omega_\Gamma]_{m-1}.
\end{aligned}
\]
Here the Koszul sign from moving $Q$ past the $m$
time differentials cancels the sign $(-1)^m$
in \eqref{eq:graphlimitintro}. 

There are two types of boundary arising from the two
ends of the heat-time interval. At an upper face,
one edge time reaches $L$. At a lower face, one or
more edge times tend to zero together.

On the upper face $t_a=L$, the pullback of the
Schwinger propagator $\mathcal P_{t_a}$ is $K_L$.
Moving all remaining time differentials to the left
gives the sign $(-1)^{m-1}(-1)^{m-1-a}=(-1)^a$,
which cancels the boundary orientation sign.
Since $\Delta_L=-\partial_{K_L}$, cutting a separating
edge and summing over graphs gives
$-\tfrac12\br{J[L]}{J[L]}_L$.
Cutting a nonseparating edge leaves a connected graph
with two distinguished slots and lowers $b_1$ by one,
giving $-\hbar\Delta_LJ[L]$.
Moving these terms to the left gives the corresponding
terms in \eqref{eq:defectflat}.

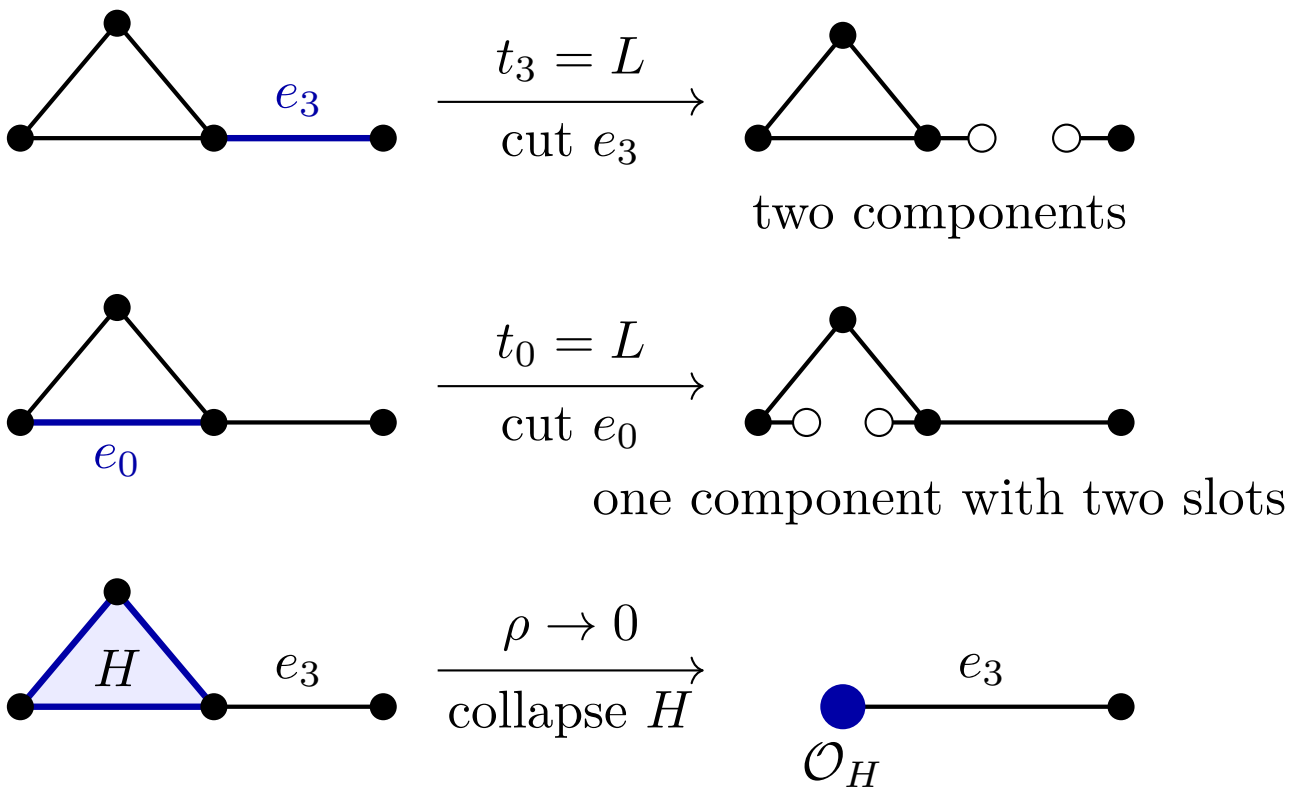
\begin{figure}[H]
\centering
\begin{tikzpicture}[
  vertex/.style={circle,fill=black,inner sep=1.8pt},
  slot/.style={circle,draw,fill=white,inner sep=1.8pt},
  marked/.style={very thick,blue!65!black},
  every node/.style={font=\small},scale=0.8
]

\foreach \row/\height in {1/0,2/-2.35,3/-4.70}{
  \begin{scope}[yshift=\height cm]
    \coordinate (A) at (0,0);
    \coordinate (B) at (1.6,0);
    \coordinate (C) at (.8,.95);
    \coordinate (D) at (3.0,0);

    \draw[thick] (A)--(B)--(C)--cycle;
    \draw[thick] (B)--(D);

    \ifnum\row=1\relax
      \draw[marked] (B)--node[above] {$e_3$} (D);
    \fi
    \ifnum\row=2\relax
      \draw[marked] (A)--node[below] {$e_0$} (B);
    \fi
    \ifnum\row=3\relax
      \filldraw[fill=blue!8,draw=blue!65!black,very thick]
        (A)--(B)--(C)--cycle;
      \node at (.8,.32) {$H$};
      \node[above] at (2.3,0) {$e_3$};
    \fi

    \foreach \v in {A,B,C,D} \node[vertex] at (\v) {};
  \end{scope}
}

\begin{scope}
  \draw[->] (3.45,.3) -- node[above] {$t_3=L$}
                            node[below] {cut $e_3$} (5.65,.3);

  \draw[thick] (6.1,0)--(7.5,0)--(6.8,.85)--cycle;
  \draw[thick] (7.5,0)--(7.95,0);
  \draw[thick] (8.65,0)--(9.1,0);
  \foreach \x/\y in {6.1/0,7.5/0,6.8/.85,9.1/0}
    \node[vertex] at (\x,\y) {};
  \node[slot] at (7.95,0) {};
  \node[slot] at (8.65,0) {};
  \node at (7.6,-.65) {two components};
\end{scope}

\begin{scope}[yshift=-2.35cm]
  \draw[->] (3.45,.3) -- node[above] {$t_0=L$}
                            node[below] {cut $e_0$} (5.65,.3);

  \draw[thick] (6.1,0)--(6.8,.85)--(7.5,0)--(9.1,0);
  \draw[thick] (6.1,0)--(6.5,0);
  \draw[thick] (7.1,0)--(7.5,0);
  \foreach \x/\y in {6.1/0,6.8/.85,7.5/0,9.1/0}
    \node[vertex] at (\x,\y) {};
  \node[slot] at (6.5,0) {};
  \node[slot] at (7.1,0) {};
  \node at (7.6,-.65) {one component with two slots};
\end{scope}

\begin{scope}[yshift=-4.70cm]
  \draw[->] (3.45,.3) -- node[above] {$\rho\to0$}
                            node[below] {collapse $H$} (5.65,.3);

  \draw[thick] (6.8,0)--node[above] {$e_3$}(9.1,0);
  \node[circle,fill=blue!65!black,inner sep=3pt] at (6.8,0) {};
  \node[vertex] at (9.1,0) {};
  \node[below=3pt] at (6.8,0) {$\mathcal O_H$};
\end{scope}

\end{tikzpicture}
\caption{Upper and lower faces of the Schwinger parameter space. The first row contributes the BV bracket, second contributes the BV Laplacian, and the third for the local vertex $\mathcal O_H$.}
\label{fig:flat-upper-lower-faces}
\end{figure}

Consider a lower face corresponding to a collapsing subgraph $H$ with $k=|E(H)|$ internal edges.
We may order the edges of $H$ first, since reordering
the edges changes the orientation of the Schwinger
parameter space and the ordered product of the
Schwinger propagators by the same sign.

Write $t_e=\rho\lambda_e$ for $e\in E(H)$, where
$\rho=\sum_{e\in E(H)}t_e$. Then
\[
  \dd t_0\wedge\cdots\wedge\dd t_{k-1}
  =\rho^{k-1}\dd\rho\wedge
   \dd\lambda_1\wedge\cdots\wedge\dd\lambda_{k-1}.
\]
Since the outward normal points towards decreasing
$\rho$, the induced boundary orientation accounts
precisely for the minus sign in \eqref{eq:UVop}.

By Proposition~\ref{prop:UV-factorization},
the integral over this face is the Feynman graph
integral of $\Gamma/H$ with $\mathcal O_H$ inserted
at the contracted vertex.

Finally the weight of a graph together with a chosen collapse
subgraph is the reciprocal of the order of the subgroup of
automorphisms preserving that choice. This follows by summing
over the orbit of the chosen subgraph. The same weight is obtained
by inserting the corresponding local operation at a distinguished
vertex of the contracted graph, summing over the attachments of
its half-edges. Thus the sum of all lower faces is
$D_JW(P_{0,L},J)[\cU(J)]$. Adding the vertex terms proves
\eqref{eq:defectflat}.
\end{proof}

\begin{remark}Proposition \ref{prop:defectflat} gives a local version of the effective quantum master equation \cite{Costello} because our theory here is UV finite. It is a special case of a general result on quantum anomalies in ultraviolet-finite field theories obtained in \cite{WX}. The proof given above is essentially a specialization of the argument developed there.
\end{remark}

\subsection{The quantum master equation on flat space}
\label{sec:flat-proof}

We now specialize to the quantum interaction \eqref{eq:flatI}. It remains
to compute the local master anomaly and compare it with the boundary
calculation on the moduli space of curves.

Two different degenerations occur in the proof. On the curve side, we
stretch each neck of a nodal curve, so its logarithmic length $T_e$
tends to infinity. On the heat-kernel side, the Schwinger times $t_e$
of a connected graph tend to zero, so its vertices in $\C^N$ come
together. The common variables are the ratios. In the interiors of the
two boundary faces we identify
\[
       \lambda_e=\frac{T_e}{\sum_fT_f}
                 =\frac{t_e}{\sum_ft_f}.
\]
In particular we use the lengths themselves on the curve side.
Recall that the Kirchhoff current \eqref{eq:kirchhoff-current} is the minimizer of
$\tfrac12\sum_e\lambda_e|\jj_e|^2$ subject to conservation at the
vertices. Our first task is to see how this same current enters the
Gaussian integral of a collapsing graph. We then compare the two
boundary forms and apply the master identity \eqref{eq:curveMI}.

\subsubsection{The BCOV local operation}
\label{sec:Gaussian}

We now compute the BCOV local operation on the face where all the edges of a
connected graph $H$ collapse. The assertion to be proved is an equality
of forms on the ratio simplex $\Delta_H^{\res}$, before integration over it.
This will identify the contribution of each graph separately.

Let $J_{g,n}$ be the polarized $n$-linear vertex in the coefficient
of $\hbar^g$ of a local interaction $J$. Assume for every list of descendant
indices $\mathbf k=(k_1,\ldots,k_n)$ and test field $\mu^{(i)}=\sum_{k\geq0}\zeta^k \mu^{(i)}_k$, $J_{g,n}$ takes the form
\begin{equation}\label{eq:symbol-local-vertex}
  J_{g,n}\bigl(\zeta^{k_1}\mu^{(1)}_{k_1},\ldots,
               \zeta^{k_n}\mu^{(n)}_{k_n}\bigr)
  =
  \Tr \!\left(
    \left.
      D_{g;\mathbf k}
      \prod_{i=1}^n \mu^{(i)}_{k_i}(z_i,\theta_i)
    \right|_{\mathrm{diag}}
  \right).
\end{equation}
Here $D_{g;\mathbf k}=D_{g;\mathbf k}(\partial_{z_i^a},\partial_{\theta_{i,a}})$ is a constant-coefficient differential
operator in $(z,\theta)$ acting on the indicated polyvector coefficients. After
differentiation we identify the variables of all inputs, multiply together and take
the trace. The powers of $\zeta$ specify which operator
$D_{g;\mathbf k}$ occurs.

\begin{definition}
The symbol $\sigma(D)$ of a constant-coefficient differential
operator $D(\partial_{z_i^a},\partial_{\theta_{i,a}})$ is the polynomial 
$$
\sigma(D)(P, \eta)=  D(p^a_i,\eta_{i,a}), \qquad P=(\pp_1,\ldots,\pp_n), \ \eta=(\eta_{1},\ldots,\eta_{n})
$$
obtained by replacing each
$\partial_{z_i^a}$ in $D$ by an even variable $p_i^a$
and each left derivative $\partial_{\theta_{i,a}}$ by an odd variable
$\eta_{i,a}$, keeping the odd factors in their original order.
\end{definition}

Equivalently, in slot $i$ we use the test field of descendant index
$k_i$ given by
\begin{equation}\label{eq:symboltest}
  \zeta^{k_i}\mu^{(i)}_{k_i}(z_i,\theta_i)
  =
  \zeta^{k_i}e^{z_i\cdot\pp_i+\theta_i\cdot\eta_i}
     b_i.
\end{equation}
Here $b_i$ is a compactly supported Dolbeault form with constant
coefficients near the point where we evaluate the symbol. We
choose the graded coefficients so that the input is even.
At that point, $\partial_{z_i^a}$ and $\partial_{\theta_{i,a}}$
act on the exponential by multiplication by $p_i^a$ and
$\eta_{i,a}$, respectively. Thus $\sigma(D)(P,\eta)$ is the
multiplier obtained by applying $D$ to the product of these inputs.

For example,  applying the divergence $\Div=\sum_a\partial_{z^a}\partial_{\theta_a}$ to the $i$th input gives the symbol
\[
  \sum_{a=1}^N p_i^a\eta_{i,a}
       =\pp_i\cdot \eta_i.
\]

\begin{definition}
The \emph{reduced symbol} $\sigma_{\rd}(J)_{g,\mathbf k}$ is the
class of  the polynomial $\sigma(D_{g;\mathbf k})$ obtained from \eqref{eq:symbol-local-vertex}, modulo the components of
$\sum_i\pp_i$ and $\sum_i \eta_i$. These relations express
integration by parts under the output trace since a total derivative in $z$ or in $\theta$ has vanishing trace. 
\end{definition}

For the local quantum BCOV interaction \eqref{eq:flatI}, the
operator on inputs of type $\mathbf k$ is
\[
  D_{g;\mathbf k}
    =V_{g;\mathbf k}(\partial_{z_1},\ldots,\partial_{z_n}).
\]
Evaluating on \eqref{eq:symboltest} therefore gives precisely the vertex of \eqref{eq:vertices}:
\[
  \sigma_{\rd}(I^{\C^N})_{g,\mathbf k}(P,\eta)
    =V_{g;\mathbf k}(P),
  \qquad P=(\pp_1,\ldots,\pp_n),\qquad \sum_i\pp_i=0 .
\]
This reduced symbol is independent of $\eta$.

Now we apply this notion to a connected graph H in BCOV theory.  Order the $m\geq1$ internal edges of $H$ as $0,\ldots,m-1$, and orient them as in Section~\ref{sec:Edge-currents}. Keep the
external legs and the internal half-edges labeled, so the automorphism
factor enters only when we sum over graphs. At a vertex $v$
of genus $g_v$, let $I_v$ be the polarized vertex of the BCOV
interaction \eqref{eq:flatI} with input $\zeta^{k_i}\mu^{(i)}_{k_i}$
on each external leg $i$ at $v$. Each incident internal half-edge
has descendant index zero, since the propagator contracts primary
inputs. Write $(\mathbf k_v,0_{\rm int})$ for this list of indices,
with one zero for each internal half-edge. For a list $P'_v$ of
momenta in these slots with sum zero, the reduced symbol of $I_v$ is
\[
  V_{g_v;(\mathbf k_v,0_{\rm int})}(P'_v).
\]

\begin{figure}[htbp]
\centering
\begin{tikzpicture}[font=\small, line cap=round,
  propagator/.style={thick, blue!55!black}]

  \shade[draw=black!75, thick, top color=blue!3, bottom color=blue!17]
    (0,0) ellipse (2.35 and 1.24);
  \filldraw[fill=white, draw=black!70]
    (-.90,.32) .. controls (-.50,.62) and (.50,.62) .. (.90,.32)
               .. controls (.45,.01) and (-.45,.01) .. cycle;
  \draw[black!70]
    (-1.12,.54) .. controls (-1.04,.43) and (-.98,.37) .. (-.90,.32)
    (.90,.32) .. controls (.98,.37) and (1.04,.43) .. (1.12,.54);
  \node at (0,-.62) {$C_v$};

  \foreach \leg/\y in {1/.60,2/-.52}{
    \draw (-3.05,\y) node[left] {$\zeta^{k_{\leg}}\mu^{(\leg)}_{k_{\leg}}$}
          -- (-1.70,\y);
    \fill (-1.70,\y) circle (1.8pt) node[right] {$k_{\leg}$};

    \draw[propagator] (1.70,\y) --
      node[pos=.70,above] {$P_{\varepsilon,L}$} (3.65,\y);
    \draw[propagator,densely dotted] (3.65,\y) -- (4.05,\y);
    \fill[blue!55!black] (1.70,\y) circle (2pt) node[left] {$0$};
  }
\end{tikzpicture}
\caption{At the vertex represented by $C_v$. The descendant indices
are $(\mathbf k_v,0_{\rm int})=(k_1,k_2,0,0)$.}
\label{fig:bcov-vertex-descendant-indices}
\end{figure}
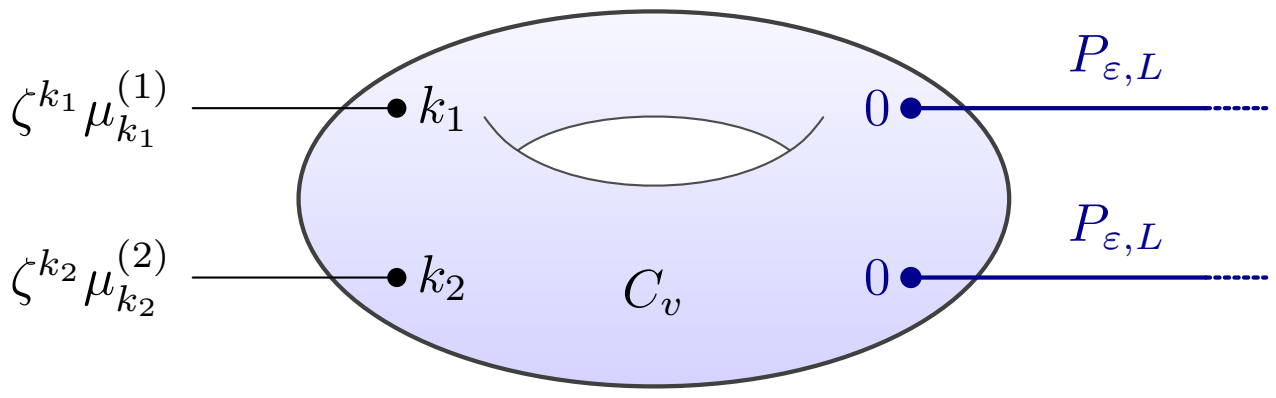

For each vertex $v$ of $H$, let $(P_H)_v$ be the sum of the momenta
$\pp_i$ at the original markings on $C_v$. Thus
\[
  (P_H)_v=\sum_{i\text{ at }v}\pp_i,\qquad
  \sum_v(P_H)_v=0 .
\]
On the open ratio simplex $\Delta_H^\circ$ put $\lambda_e=t_e/\sum_f t_f$. Recall from
\eqref{eq:currentcrit} that the Kirchhoff current
$\jj^0=\jj^0(\lambda;P_H)$ is the unique edge current satisfying
\[
  \sfB\jj^0=P_H,\qquad
  \sum_{e=0}^{m-1}\lambda_e c_e\jj_e^0=0
  \quad\text{for every }c\in\ker\sfB .
\]
Here $\sfB$ is the incidence matrix, with sign $+1$ at the tail and
$-1$ at the head. For real sources this current minimizes the energy
in \eqref{eq:currentdef}. The equations extend complex linearly to
the momenta used here. We use the momentum list $P'_v(\jj^0)$ for the vertex on $C_v$ which consists of the original momenta at $v$, together
with $-\jj_e^0$ at each tail and $+\jj_e^0$ at each head incident
at $v$. The conservation equation says that this list has sum zero.

Let $\eta_{i,\mu}$ be the odd variables in the reduced symbol of the
external BCOV fields. Define
\[
  \Deta=\sum_{i=1}^n\sum_{\mu=1}^N
              \eta_{i,\mu}\frac{\partial}{\partial p_i^\mu}.
\]
This derivation preserves the momentum relations, since
$\Deta(\sum_i p_i^\mu)=\sum_i\eta_{i,\mu}$. Write
$\eta_H=\Deta P_H$ for the induced variation of the component
momenta, so $(\eta_H)_v=\sum_{i\text{ at }v}\eta_i$. Since $\jj^0(\lambda;P_H)$ is linear in $P_H$, the odd variation of the Kirchhoff current is
\[
  \Deta\jj^0(\lambda;P_H)=\jj^0(\lambda;\eta_H).
\]
Indeed, at fixed $\lambda$ the Kirchhoff equations are linear in
$P_H$. Applying $\Deta$ gives the same cycle equations and the
conservation equation $\sfB(\Deta\jj^0)=\eta_H$. Thus the right-hand
side means applying the same linear map coefficientwise to
$\Deta P_H$.

For each edge $e$, put $f_e=\tfrac12\jj_e^0\cdot\jj_e^0$, using
the complex bilinear extension of the Euclidean pairing.
Differentiating gives
\[
  \dd_\lambda f_e=\jj_e^0\cdot\dd_\lambda\jj_e^0,\qquad
  \Deta f_e=\jj_e^0\cdot\jj_e^0(\lambda;\eta_H).
\]
For the edge order $0,\ldots,m-1$, define the ratio form
\begin{equation}\label{eq:flat-odd-flux}
  \Phi_H(P_H,\eta_H)
    =\sum_{a=0}^{m-1}(-1)^{m-1-a}
      \bigl(\dd_\lambda f_0\wedge\cdots\wedge
        \widehat{\dd_\lambda f_a}\wedge\cdots\wedge
        \dd_\lambda f_{m-1}\bigr)\,\Deta f_a .
\end{equation}
This is a top form on the ratio simplex, linear in the odd
variation. It extends smoothly to $\Delta_H^{\res}$ by
Lemma~\ref{lem:Kirchhoff-smooth}. We use the orientation
$\dd\lambda_1\wedge\cdots\wedge\dd\lambda_{m-1}$. 

The ratio form \eqref{eq:flat-odd-flux} is basically the same as \eqref{eq:flux}, but requires the linear variation $\eta_H$ as odd variables.  In the summand indexed by $a$, replace the $a$th differential in
the ordered wedge product by $\Deta f_a$. Moving this odd factor
to the right past the $m-1-a$ subsequent one-forms gives the sign
$(-1)^{m-1-a}$. Thus  the coefficient
of each independent $\eta_{i,\mu}$ in this order agrees with the
coefficient of the corresponding ordinary variation in \eqref{eq:flux}.

In the proposition below, write
$\mathcal U_H=\mathcal U_H((I_v)_v)$ for the boundary density
of \eqref{eq:UVop} evaluated on these BCOV vertices. Its coefficients
are local functionals of the external fields. For example, on the
open ratio simplex write
$\mathcal U_H=(\dd\lambda_1\wedge\cdots\wedge\dd\lambda_{m-1})J_\lambda$.
Its reduced symbol is defined coefficientwise by
\[
  \sigma_{\rd}(\mathcal U_H)(P,\eta)
    =(\dd\lambda_1\wedge\cdots\wedge\dd\lambda_{m-1})\,
       \sigma_{\rd}(J_\lambda)(P,\eta).
\]
The same rule applies in local coordinates at a corner. The coefficients
of this form lie in the polynomial algebra in the $p_i^\mu$ tensored
with the exterior algebra on the $\eta_{i,\mu}$, modulo the relations
$\sum_i p_i^\mu=0$ and $\sum_i\eta_{i,\mu}=0$ for each $\mu$.
The proposition identifies this form before integration. Its integral
over $\Delta_H^{\res}$ is the reduced symbol of
$\mathcal O_H((I_v)_v)$.

\begin{proposition}\label{thm:heatsymbol} Let $H$ be a connected graph. Write $h=b_1(H)$, $m=|E(H)|$, and set $\lambda_e=t_e/\sum_f t_f$ in the interior
of the ratio simplex $\Delta_H$. The boundary density $\mathcal U_H$ of
\eqref{eq:UVop} vanishes unless $m-1=Nh$. In this degree its reduced
symbol is
\begin{equation}\label{eq:heatsymbol}
 \sigma_{\rd}(\mathcal U_H)(P,\eta)
   =\Phi_H(P_H,\eta_H)
     \prod_{v\in V(H)}
       V_{g_v;(\mathbf k_v,0_{\rm int})}
         \bigl(P'_v(\jj^0)\bigr).
\end{equation}
Here $\jj^0=\jj^0(\lambda;P_H)$ is the Kirchhoff current. 
\end{proposition}

\begin{proof}
We work at fixed positive ratios $\lambda_e$, with
$t_e=\rho\lambda_e$. The two integrations below produce the
Kirchhoff current and its odd variation, respectively.

\paragraph{Step 1. Integration over the relative positions.}

Graphs without external legs vanish as in
Proposition~\ref{prop:heatinput}. Choose a root $v_0$
carrying an external leg.
Put $b=|V(H)|-1$, $q=Nb$, and $z_v=x_v-x_{v_0}$.
Let $B$ be obtained from $\sfB$ by deleting the root row.
In reduced coordinates we omit the root component of each source.
With $z=(z_v)_{v\ne v_0}$, put
\[
 z_e=(B^t z)_e,\qquad y_e=\frac{\bar z_e}{t_e},\qquad
 w=By=M\bar z,\qquad M=B\operatorname{diag}(t_e^{-1})B^t.
\]
Since $H$ is connected, $B$ has full row rank
\cite[\S~5, p.~507]{Kirchhoff1847}, so the reduced weighted
Laplacian $M$ is positive definite. The product of the edge Gaussians is $e^{-z\cdot w}$.
As $By=w$ and $(t_e y_e)_e=B^t\bar z$, the Kirchhoff
equations \eqref{eq:currentcrit} give
\begin{equation}\label{eq:ycurrent}
 y=\jj^0(\lambda;w)
   =\operatorname{diag}(t_e^{-1})B^tM^{-1}w.
\end{equation}

For a polynomial $G$ and a smooth function $F$ with bounded
derivatives, we have
\begin{equation}\label{eq:moment}
\begin{aligned}
 &\frac{(\det M)^N}{\pi^q}
   \int_{\C^q}e^{-z\cdot w}G(w)F(z)\,\dd^{2q}z\\
 &\quad=\frac{(\det M)^N}{\pi^q}
   \int_{\C^q}e^{-z\cdot w}G(\partial_z)F(z)\,\dd^{2q}z
 \ \longrightarrow\ \bigl(G(\partial_z)F\bigr)(0)
\end{aligned}
\end{equation}
as $\rho\to 0$. Indeed, $\partial_z w=0$ and
$w_\nu e^{-z\cdot w}=-\partial_{z^\nu}e^{-z\cdot w}$,
so the equality follows by integration by parts.
The normalized Gaussian tends to the delta distribution at
the origin since $\rho M$ is fixed and positive definite.

Each edge contributes degree $N$ in $\dd y_e$ by
\eqref{eq:superSchwinger}. On a slice of fixed $\rho$,
\[
 \dd y_e=\frac{\dd\bar z_e}{\rho\lambda_e}
          -y_e\frac{\dd\lambda_e}{\lambda_e}.
\]
Thus the component of ratio degree $m-1$ has degree
$k=Nm-(m-1)$ in the relative differentials $\dd\bar z$.
It vanishes if $k>q$. For $k\le q$, each term in the
relative integral has the form
\[
 \rho^{-k}\int_{\C^q}
   e^{-z\cdot w}G_\lambda(w)F(z)\,\dd^{2q}z,
\]
where $F$ collects the external field coefficients and their
derivatives. Indeed, each holomorphic derivative on an edge
kernel contributes $\pm y_e$, and \eqref{eq:ycurrent} expresses
$y$ linearly in $w$ with coefficients independent of $\rho$.
Thus $G_\lambda$ is a polynomial independent of $\rho$.
Since $(\det M)^{-N}=\rho^q(\det(\rho M))^{-N}$,
\eqref{eq:moment} bounds the expression by $O(\rho^{q-k})$.
The estimate is uniform on the compact support
of the root input. Since $h=m-b$, we have $q-k=m-1-Nh$.
This proves the vanishing unless $m-1=Nh$.

In the critical case the kernels supply all $q$ relative
antiholomorphic differentials, so the external forms restrict
to the diagonal. By \eqref{eq:moment} only holomorphic jets
enter. On the test exponentials \eqref{eq:symboltest} the
relative holomorphic factor is $e^{z\cdot P_H}$, understood
as a generating function for jets. Thus taking
the symbol replaces $w$ by $P_H$ and $y$ by $\jj^0(\lambda;P_H)$.
Before this substitution, the vertex operator at $v$ is
evaluated on $P'_v(y)$, with $-y_e$ at the tail and $+y_e$
at the head. After substitution the list $P'_v(\jj^0)$
has sum zero by current conservation, so only the reduced
vertex symbol enters.

\paragraph{Step 2. Integration over the relative polyvector generators.}

Put $\hat\theta_v=\theta_v-\theta_{v_0}$ for $v\ne v_0$.
Since $\theta_e=(B^t\hat\theta)_e$ and $w=By$, we have
\[
 \sum_e\theta_e\cdot\dd y_e
 =\hat\theta\cdot\dd w.
\]
Keeping the root variables in the output trace and suppressing
the vertex multipliers, we multiply the kernels
\eqref{eq:superSchwinger} by the test exponentials to obtain
\begin{equation}\label{eq:edgeproduct}
 \left[
 e^{-z\cdot(w-P_H)+\hat\theta\cdot(\dd w+\eta_H)}
 \prod_{e=0}^{m-1}(y_e\cdot\dd y_e)
 \right]_{(q,m-1)} .
\end{equation}
Here the two degrees refer to $\dd\bar z$ and $\dd\lambda$.
Each edge has degree at most $N$ in $\dd y_e$, so the total
degree $q+m-1=Nm$ forces every edge to contribute degree $N$.

Differentiating \eqref{eq:ycurrent} before evaluating
$w$ at $P_H$ gives
\[
 \dd y=\jj^0(\lambda;\dd w)+\dd_\lambda\jj^0(\lambda;w),
\]
where $\dd_\lambda$ holds $w$ fixed. Since
\[
 \dd w=M\,\dd\bar z+(\dd_\lambda M)\bar z,
\]
relative degree $q$ requires all $q$ components of $\dd w$,
each contributing its $M\,\dd\bar z$ term.
Their ordered product gives the factor $(\det M)^N$,
which together with $\pi^{-q}$ from the relative traces
gives the normalization in \eqref{eq:moment}.

Write $\chi$ for the odd generators representing $\dd w$,
with the root component determined by conservation.
Let $\hat\theta_{\rm top}$ and $\chi_{\rm top}$ denote the
products of their $q$ independent components in the same order.
Grouping all $\hat\theta$'s before the $\chi$'s in the relative
traces \eqref{eq:trace} gives the sign
\[
 (-1)^{b\binom N2+N^2\binom b2}=(-1)^{\binom q2}.
\]
For any polynomial $G$ in $\chi$ we have
\begin{equation}\label{eq:oddintegral}
 (-1)^{\binom q2}
 [\hat\theta_{\rm top}\chi_{\rm top}]\,
 e^{\hat\theta\cdot(\chi+\eta_H)}G(\chi)
 =G(-\eta_H).
\end{equation}
Indeed, translation by $\eta_H$ preserves the top coefficient,
and the term of full $\hat\theta$-degree in the exponential is
$(-1)^{\binom q2}\hat\theta_{\rm top}(\chi+\eta_H)_{\rm top}$.

Combining \eqref{eq:moment} and \eqref{eq:oddintegral} gives
\[
 y_e\cdot\dd y_e\ \longmapsto\
 \jj_e^0\cdot\bigl(\dd_\lambda\jj_e^0-\jj_e^0(\lambda;\eta_H)\bigr)
 =\dd_\lambda f_e-\Deta f_e .
\]
Including the minus sign in \eqref{eq:UVop}, we obtain
\[
 -\left[\prod_{e=0}^{m-1}
   (\dd_\lambda f_e-\Deta f_e)\right]_{m-1}
 =\Phi_H(P_H,\eta_H).
\]
Indeed, exactly one factor contributes $-\Deta f_a$.
Moving it to the right gives the sign $(-1)^{m-1-a}$
in \eqref{eq:flat-odd-flux}.

Restoring the vertex symbols proves \eqref{eq:heatsymbol}
on the open simplex. Both sides extend smoothly to
$\Delta_H^{\res}$ by Proposition~\ref{prop:heatinput} and
Lemma~\ref{lem:Kirchhoff-smooth}, so the identity holds
on the entire resolved simplex. Integrating gives
\begin{equation}\label{eq:integratedsymbol}
 \sigma_{\rd}(\mathcal O_H)(P,\eta)
 =\int_{\Delta_H^{\res}}\Phi_H(P_H,\eta_H)
   \prod_{v\in V(H)}
   V_{g_v;(\mathbf k_v,0_{\rm int})}
   \bigl(P'_v(\jj^0)\bigr).
\end{equation}
\end{proof}

\begin{figure}[H]
\centering
\begin{tikzpicture}[x=1cm,y=1cm,>=Stealth, every node/.style={font=\small},
 component/.style={draw=blue!60!black,fill=blue!4,thick},
 graph/.style={draw=black!75,thick}]
  \draw[component] (-4.55,0) ellipse (.50 and .73);
  \draw[component] (-2.25,0) ellipse (.50 and .73);
  \node at (-4.55,.04) {$C_v$};
  \node at (-2.25,.04) {$C_w$};
  \foreach \y in {-.41,.41}{
    \draw[densely dashed,blue!65!black] (-4.20,\y)--(-2.60,\y);
    \fill[blue!75!black] (-4.20,\y) circle (1.5pt);
    \fill[blue!75!black] (-2.60,\y) circle (1.5pt);
  }
  \node[above] at (-3.40,.41) {$e_0$};
  \node[below] at (-3.40,-.41) {$e_1$};
  \fill (-4.90,0) circle (1.5pt);
  \fill (-1.90,0) circle (1.5pt);
  \node[left] at (-5.04,0) {$1$};
  \node[right] at (-1.76,0) {$2$};
  \draw[->] (-1.24,0)--(-.45,0);
  \draw[graph] (-.20,0)--(.33,0);
  \draw[graph] (1.87,0)--(2.40,0);
  \draw[graph] (.33,0) .. controls (.66,.77) and (1.55,.77) .. (1.87,0);
  \draw[graph] (.33,0) .. controls (.66,-.77) and (1.55,-.77) .. (1.87,0);
  \fill (.33,0) circle (2pt);
  \fill (1.87,0) circle (2pt);
  \node[below left] at (.33,0) {$v$};
  \node[below right] at (1.87,0) {$w$};
  \node[above] at (1.10,.57) {$t_0$};
  \node[below] at (1.10,-.57) {$t_1$};
  \draw[->] (2.62,0)--(3.13,0);
  \draw[graph] (3.66,0)--(5.05,0);
  \fill (4.35,0) circle (2.8pt);
  \node[left] at (3.66,0) {$1$};
  \node[right] at (5.05,0) {$2$};
  \node[below=3pt] at (4.35,0) {$g_v+g_w+1$};
\end{tikzpicture}
\caption{The dashed lines pair the two branches of each node on the
normalization. }
\label{fig:flat-curve-heat}
\end{figure}
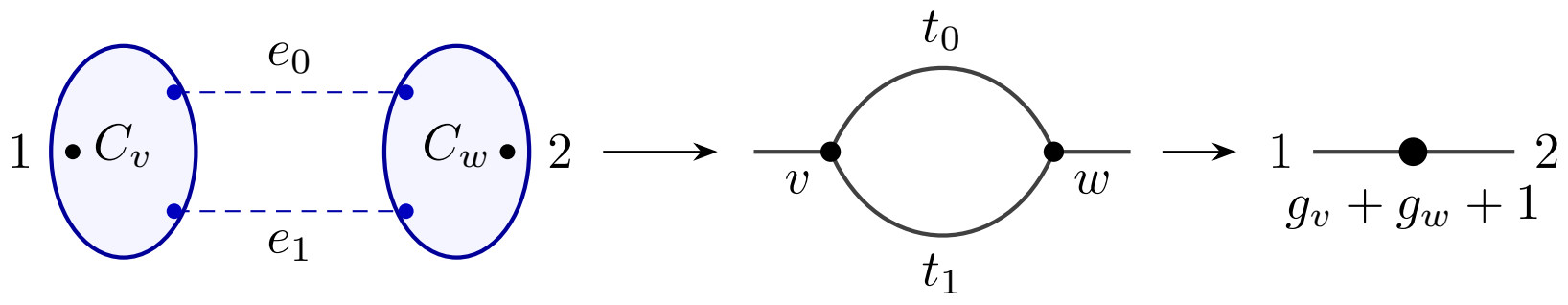

 A first example with a ratio occurs
for $N=1$ on the two-edge graph of Figure~\ref{fig:flat-curve-heat},
with its edges oriented in opposite directions.
Take $\lambda_0=1-x$, $\lambda_1=x$ and orient edge $0$ from the
vertex carrying source $p$. Conservation and stationarity give
$j_0=xp$, $j_1=-(1-x)p$. Substitution in the preceding formula gives
\[
  \Phi_H=x(1-x)p^3\,\dd x\,\eta,
  \qquad \int_0^1\Phi_H=\frac16p^3\eta .
\]
This is the labeled heat contribution before multiplication by the
vertex factors and division by the graph automorphism group.

\subsubsection{Master identity and anomaly cancellation}

We now take the symbol at each vertex to be the polynomial
$V_{g_v;(\mathbf k_v,0_{\rm int})}$ in \eqref{eq:flatI}.
Here $\mathbf k_v$ consists of the indices of the external legs at
$v$, and each half-edge of an internal edge has index zero because
the propagator contracts primary fields. We will compare the two
terms of the local equation with the two sides of \eqref{eq:curveMI}.

\begin{proposition}\label{prop:cancellation}
The local quantum BCOV interaction \eqref{eq:flatI} satisfies the local quantum master equation
\begin{equation}\label{eq:flatMI}
  Q I^{\C^N}+\cU(I^{\C^N})=0 .
\end{equation}
In particular, if $\cA_0(I^{\C^N})$ denotes the positive-loop part of the
local collapse operation, then
$$
Q I^{\C^N}+\tfrac12\br{I^{\C^N}}{I^{\C^N}}_0+\cA_0(I^{\C^N})=0.
$$
\end{proposition}

\begin{proof}
Fix the genus $g$ and the descendant indices
$\mathbf k=(k_1,\ldots,k_n)$, with $n>0$. We first compute the
reduced symbol of $QI^{\C^N}$. The $\dbar$ terms sum to the integral of
a total Dolbeault derivative, which vanishes by compact support.
In slot $i$, the term $-\zeta\Div$ raises the descendant index
from $k_i$ to $k_i+1$. On the test field \eqref{eq:symboltest},
$\Div$ acts by multiplication by $\pp_i\cdot\eta_i$. Thus, with
the sign convention of \eqref{eq:dualdifferential},
\begin{equation}\label{eq:flat-vertex-differential}
  \sigma_{\rd}(QI^{\C^N})_{g,\mathbf k}(P,\eta)
  =-\sum_{i=1}^n(\pp_i\cdot\eta_i)\,
                   V_{g;\mathbf k+e_i}(P),
\end{equation}
where $e_i$ is the $i$th standard basis vector of $\Z^n$.

We now take the reduced symbol of the graph sum \eqref{eq:UVtotal}
defining $\cU(I^{\C^N})$. By Proposition~\ref{thm:heatsymbol}, only graphs
with $m=Nh+1$ can contribute, where $m=|E(H)|$ and $h=b_1(H)$.
For each such graph, substituting the BCOV vertex symbols
$V_{g_v;(\mathbf k_v,0_{\rm int})}$ in
\eqref{eq:integratedsymbol} gives exactly the integral indexed by
$H$ on the right-hand side of \eqref{eq:curveMI}. Its coefficient
in \eqref{eq:UVtotal} is the same factor $1/|\Aut(H,(g_v))|$.

Both symbols can be nonzero only for $|\mathbf k|=(3-N)g+n-4$.
For $QI^{\C^N}$ this follows from the raised index in
\eqref{eq:flat-vertex-differential}. For $\cU(I^{\C^N})$, summing the
vertex degree conditions and using $m=Nh+1$ gives
\[
  |\mathbf k|
  =\sum_v\bigl((3-N)g_v+n_v-3\bigr)
  =(3-N)g+n-3+Nh-m
  =(3-N)g+n-4.
\]
In this degree, \eqref{eq:curveMI} identifies the reduced symbol
of $\cU(I^{\C^N})$ with the negative of \eqref{eq:flat-vertex-differential}.
The identity applies coefficientwise to the odd variables $\eta_i$
because it is linear in the source variation. Hence $QI^{\C^N}+\cU(I^{\C^N})$
has zero reduced symbol and vanishes as an integrated local
functional. In arity zero, $Q$ annihilates constants and the
vacuum graph integrands vanish as in the proof of
Proposition~\ref{prop:heatinput}.

Thus for every $g$
and every $\mathbf k=(k_1,\ldots,k_n)$ with $n>0$ we have
\[
  \sigma_{\rd}\bigl(QI^{\C^N}+\cU(I^{\C^N})\bigr)_{g,\mathbf k}(P,\eta)=0 .
\]
\end{proof}

For example, take four labeled primary inputs in genus zero. In
\eqref{eq:flat-vertex-differential} each of the four vertices with
one index raised has coefficient one. On the graph side only the
three splittings into two pairs occur. For the splitting with
$1,j$ on one side, the one-edge calculation gives
$(\pp_1+\pp_j)\cdot(\eta_1+\eta_j)$. Summing over $j=2,3,4$ and
using $\sum_i\pp_i=\sum_i\eta_i=0$ gives
$\sum_i\pp_i\cdot\eta_i$. This verifies the relative sign between
the differential of the quartic descendant interaction and the
bracket of the two cubic vertices.

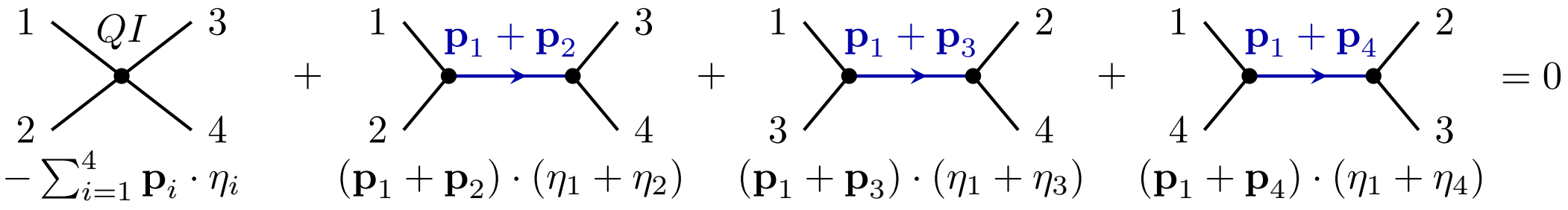
\begin{figure}[htbp]
\centering
\begin{tikzpicture}[x=1cm,y=1cm,font=\small,
  leg/.style={thick},
  current/.style={draw=blue!65!black,thick,->,>=stealth}]

  \foreach \x/\y/\i/\side in {
    -.62/.48/1/left, -.62/-.48/2/left,
     .62/.48/3/right, .62/-.48/4/right}{
    \draw[leg] (0,0) -- (\x,\y) node[\side] {$\i$};
  }
  \fill (0,0) circle (2pt);
  \node[above] at (0,.10) {$QI$};
  \node[anchor=base] at (0,-1.00)
    {$-\sum_{i=1}^4 \pp_i\cdot\eta_i$};

  \foreach \x/\j/\k/\l in {3.45/2/3/4,7.00/3/2/4,10.55/4/2/3}{
    \begin{scope}[shift={(\x,0)}]
      \draw[leg] (-.55,0) -- (-.95,.48)  node[left]  {$1$};
      \draw[leg] (-.55,0) -- (-.95,-.48) node[left]  {$\j$};
      \draw[leg] ( .55,0) -- ( .95,.48)  node[right] {$\k$};
      \draw[leg] ( .55,0) -- ( .95,-.48) node[right] {$\l$};

      \draw[thick,blue!65!black] (-.55,0) -- (.55,0);
      \draw[current] (-.55,0) -- (.14,0);
      \node[above,text=blue!65!black] at (0,.04) {$\pp_1+\pp_{\j}$};
      \fill (-.55,0) circle (2pt);
      \fill ( .55,0) circle (2pt);

      \node[anchor=base] at (0,-1.00)
        {$(\pp_1+\pp_{\j})\cdot(\eta_1+\eta_{\j})$};
    \end{scope}
  }
  \foreach \x in {1.65,5.23,8.78}
    \node at (\x,0) {$+$};
  \node at (12.50,0) {$=0$};
\end{tikzpicture}
\caption{Anomaly cancellation for four labeled primary inputs in
genus zero. }
\label{fig:flat-four-primary-cancellation}
\end{figure}

\subsubsection{Proof of Theorem~\ref{thm:flat}}

\begin{proof} At fixed genus and arity, stability gives a finite sum of graphs.
By Proposition~\ref{prop:heatinput}, each graph weight has a limit
as $\eps\downarrow0$ on compactly supported test fields. Thus
$I^{\C^N}[L]$ exists coefficient by coefficient. As $L\downarrow0$, the
weight of every graph with an internal edge tends to zero since its
integrable Schwinger form is integrated over the region where
all $t_e\leq L$, which shrinks to a boundary set of measure zero.
The single-vertex graph contributes $I^{\C^N}$, so $I^{\C^N}[L]\to I^{\C^N}$.

By Proposition~\ref{prop:cancellation}, $QI^{\C^N}+\cU(I^{\C^N})=0$.
Then formula \eqref{eq:defectflat} gives
the effective quantum master equation \eqref{eq:QMEintro}. Finally, Costello's composition law for the renormalization group
flow \cite[Chapter~2, \S3.4, p.~39]{Costello} gives, for
$0<\eps<L_1<L_2$,
\[
  W(P_{\eps,L_2},I^{\C^N})
  =W\bigl(P_{L_1,L_2},W(P_{\eps,L_1},I^{\C^N})\bigr).
\]
Taking $\eps\downarrow0$ graph by graph using
Proposition~\ref{prop:heatinput} gives \eqref{eq:RGintro}.
\end{proof}

\subsection{Local operations in the presence of a background field}
\label{sec:background-operations}

Our next goal is to extend the quantization of BCOV theory on
$\C^N$ to the equivariant setting. This is motivated by the
passage from flat space to Calabi--Yau manifolds in \cite{LW-II}.

Recall that the flat quantum BCOV interaction $I^{\C^N}$ is
invariant under translations and linear changes of coordinates
preserving the standard holomorphic volume form. On a
Calabi--Yau manifold, however, the transition maps between
local holomorphic volume coordinates need not be affine.
We are thus led to consider the equivariant quantization of
BCOV theory with respect to the Lie algebra of formal
holomorphic volume-preserving vector fields, relative to its
affine subalgebra.

As a first step, we extend the local operations of
Section~\ref{sec:flatSchwinger} to the presence of a background
field. In this subsection we allow the background field to be
an arbitrary smooth compactly supported polyvector field on
$\C^N$. In Section~\ref{sec:Cartan}, we will apply the resulting
local operations to the universal background field and establish
the equivariant local quantum master equation.

\subsubsection{The Schwinger propagator in a background field}
\label{sec:equivariant-Schwinger}

Let $X=\C^N$ and put
\[
 \mathcal B_c=\PV_c(X)[2]\subset\cE_c(X).
\]
The background inputs are smooth and compactly supported, of arbitrary
polyvector and Dolbeault degrees. We use graded coefficients as in Remark~\ref{rmk:graded-coeff}.
Thus for $C_a\in\PV_c^{p_a,q_a}(X)$ we may take
$C=\sum_a u_a C_a$ with $|u_a|=2-p_a-q_a$, so that $C$ has total
degree zero in $\mathcal B_c$.

We call $\mu\in\cE_c(X)$ the \emph{ordinary BCOV field}, or simply the
\emph{ordinary field}, and $C\in \mathcal B_c$ the \emph{background field}.
We refer to the corresponding inputs as \emph{ordinary inputs}
and \emph{background inputs}, respectively. Their numbers are
the \emph{ordinary arity} and the \emph{background arity}.

For $C\in\mathcal B_c$, let $M_C$ denote multiplication by $C$.
We define the heat operator $H_C$ in the background $C$ by
\begin{equation}\label{eq:perturbed-heat}
 V_C=\bigl[[\Div,M_C],\dbar^*\bigr],\qquad
 H_C=H+V_C=[Q+[\Div,M_C],\dbar^*].
\end{equation}
We identify operators with their kernels by the trace pairing
\eqref{eq:trace}. In particular $H_C$ acts in the first variable.

\begin{lemma}\label{lem:background-heat}
The heat equation
\[
 (\partial_t+H_C)E_t^C=0\quad(t>0),\qquad E_0^C=\id
\]
has a canonical solution as a formal function of $C$,
\[
 E_t^C=\sum_{n\geq0}\frac1{n!}E_{t,n}(C,\ldots,C),\qquad
 E_{t,n}\in\operatorname{Hom}_{\rm cont}
    \bigl(\Sym^n(\mathcal B_c),\PV(X\times X)\bigr)\quad(t>0).
\]
Here $E_{t,0}=E_t$ is the flat heat kernel. For $n\geq1$ the term
of background arity $n$ is
\begin{equation}\label{eq:heat-arity}
 \frac1{n!}E_{t,n}(C,\ldots,C)
 =(-1)^n\int_{\substack{s_0+\cdots+s_n=t\\s_j>0}}
  E_{s_0} V_C E_{s_1}\cdots V_C E_{s_n}\,
       \dd s_1\cdots\dd s_n .
\end{equation}
Products denote composition and $s_0=t-s_1-\cdots-s_n$.
This solution satisfies Duhamel's identity
\begin{equation}\label{eq:background-Duhamel}
 E_t^C=E_t-\int_0^t E_s V_C E_{t-s}^C\,\dd s .
\end{equation}
\end{lemma}
\begin{proof}
This is a variant of the standard Duhamel expansion. The smoothness of the kernels in \eqref{eq:heat-arity}
and the initial condition follow by the same argument as in
\cite[Chapter~9, Lemma~9.47 and the proof of
Theorem~9.48]{BGV}.

Fixing $s_0$ in \eqref{eq:heat-arity} gives Duhamel's
identity \eqref{eq:background-Duhamel}. After a change of
variables, it reads
\[
 E_t^C=E_t-\int_0^t E_{t-s}V_C E_s^C\,\dd s.
\]
Since $(\partial_t+H)E_t=0$ and $E_0=\id$, we obtain
\[
\begin{aligned}
 (\partial_t+H)E_t^C
 =-V_C E_t^C
   -\int_0^t
     \bigl((\partial_t+H)E_{t-s}\bigr)V_C E_s^C\,\dd s=-V_C E_t^C.
\end{aligned}
\]
Hence $(\partial_t+H_C)E_t^C=0$ by
\eqref{eq:perturbed-heat}.
\end{proof}

\begin{definition}
The \emph{Schwinger propagator $ \mathcal P_t^C$ in the background $C\in\mathcal B_c$} is
\begin{equation}\label{eq:backgroundheat}
 \mathcal P_t^C=K_t^C-\dd t\,R_t^C,\qquad
 K_t^C=-\Div_z E_t^C,\qquad R_t^C=\Div_z\dbar_z^* E_t^C .
\end{equation}
\end{definition}

We write $\mathcal P_{t,n}$ for the polarized coefficient of
$\mathcal P_t^C$ of background arity $n$, with the same
factor $1/n!$ as for $E_{t,n}$. Let
$
\pi_n(s_0,\ldots,s_n)=s_0+\cdots+s_n.
$
For integration along the fibers of $\pi_n$ in the Lemma below, we substitute
$s_0=t-\sum_{j=1}^n s_j$, move $\dd s_1\wedge\cdots\wedge\dd s_n$
to the left and integrate its coefficient, retaining $\dd t$.

\begin{lemma}\label{lem:background-subdivision}
For $n\geq0$ we have
\begin{equation}\label{eq:Schwinger-subdivision}
 \frac1{n!}\mathcal P_{t,n}(C,\ldots,C)
  =(\pi_n)_*\bigl(\mathcal P_{s_0}M_C\mathcal P_{s_1}
                   \cdots M_C\mathcal P_{s_n}\bigr).
\end{equation}
\end{lemma}
\begin{proof}
Both $\Div$ and $\dbar^*$ commute with $E_s$. Their squares and
graded commutator vanish, so
\[
 \Div\dbar^* V_C=-\Div\dbar^*M_C\Div\dbar^*,\qquad
 \Div V_C=-\Div M_C\Div\dbar^*-\Div\dbar^* M_C\Div .
\]
Applying $\Div\dbar^*$ and $-\Div$ to \eqref{eq:background-Duhamel}
gives
\begin{align}
 R_t^C&=R_t+\int_0^t R_s M_C R_{t-s}^C\,\dd s, \label{eq:subdivideR}\\
 K_t^C&=K_t+\int_0^t
    \bigl(K_s M_C R_{t-s}^C+R_s M_C K_{t-s}^C\bigr)\,\dd s .
    \label{eq:subdivideK}
\end{align}
The term with $n$ insertions has $n+1$ segments of total time $t$.
For $R_t^C$ every segment carries $R$. For $K_t^C$ exactly one segment carries $K$,
and we sum over its position. 

To combine the two formulas, expand the product in
\eqref{eq:Schwinger-subdivision}. With $R$ on every segment,
\[
 (-1)^{n+1}\dd s_0\wedge\cdots\wedge\dd s_n
   =-\dd s_1\wedge\cdots\wedge\dd s_n\wedge\dd t .
\]
With $K$ on segment $a$, the $n$ minus signs and the passage of
$K$ across $n-a$ time differentials give $(-1)^a$. The wedge
omitting $\dd s_a$ gives the same sign. Terms with two or more
$K$'s have insufficient degree along the fiber. This gives
$K_t^C-\dd t\,R_t^C$ with the stated convention.

\end{proof}

\begin{figure}[H]
\centering
\begin{tikzpicture}[
  font=\small, line cap=round,
  ordinary/.style={semithick},
  marked/.style={very thick,blue!65!black},
  insertion/.style={circle,draw,fill=white,inner sep=0pt,minimum size=4pt}
]
  \foreach \y/\kernel/\stylekey/\kind in
    {0/R/ordinary/ordinary,-1.65/K/marked/marked}{
    \draw[\stylekey] (0,\y) --
      node[above=2pt] {$\kernel_t^C$} (1.15,\y);
    \node[below=2pt] at (.575,\y) {\kind};
    \fill (0,\y) circle (1.6pt) (1.15,\y) circle (1.6pt);
    \draw[->] (1.41,\y) -- node[above] {$n=2$} (2.26,\y);
  }

  \foreach \x/\y/\markedsegment in
    {2.55/0/-1, 2.55/-1.65/0, 5.91/-1.65/1, 9.27/-1.65/2}{
    \begin{scope}[shift={(\x,\y)},x=.84cm]
      \foreach \j in {0,1,2}{
        \ifnum\j=\markedsegment\relax
          \draw[marked] (\j,0) --
            node[below=2pt] {$K_{s_{\j}}$} ({\j+1},0);
        \else
          \draw[ordinary] (\j,0) --
            node[below=2pt] {$R_{s_{\j}}$} ({\j+1},0);
        \fi
      }
      \foreach \j in {1,2}{
        \draw[densely dashed] (\j,0) -- ++(0,.42) node[above] {$C$};
        \node[insertion] at (\j,0) {};
      }
      \fill (0,0) circle (1.6pt) (3,0) circle (1.6pt);
    \end{scope}
  }
  \node at (5.49,-1.65) {$+$};
  \node at (8.85,-1.65) {$+$};
\end{tikzpicture}
\caption{The terms quadratic in $C$ in \eqref{eq:subdivideR} and
\eqref{eq:subdivideK}. Each open circle denotes multiplication
by $C$, and $s_0+s_1+s_2=t$.}
\label{fig:ordinary-marked-edge-subdivision}
\end{figure}
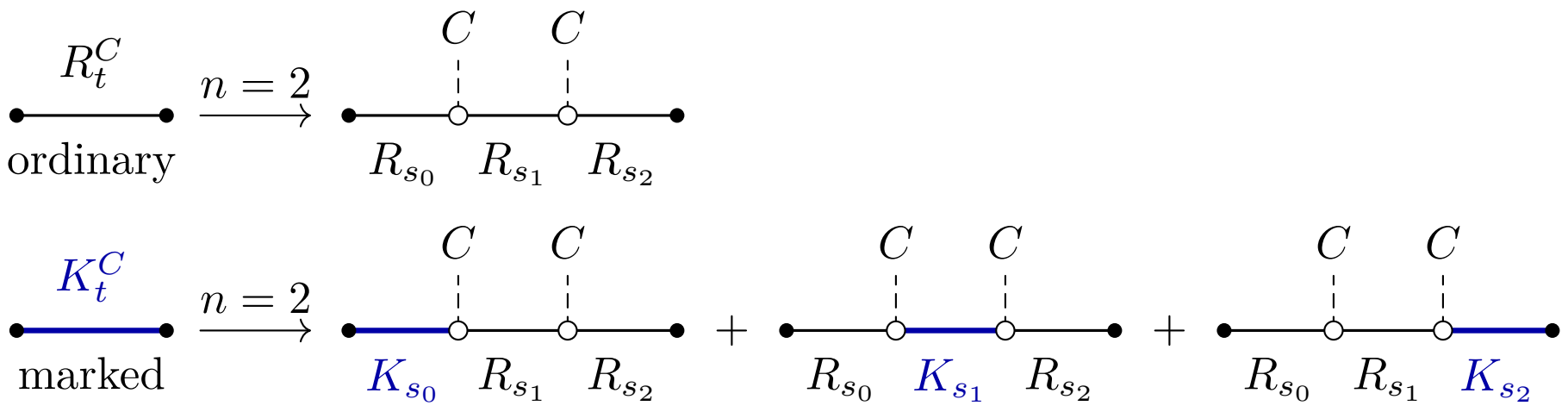

\subsubsection{Local operations and subdivision of graphs}
\label{sec:background-subdivision}

Let $H$ be a connected graph with $m\geq1$ internal edges, ordered
from $0$ to $m-1$. At each vertex $v$ choose a Lagrangian density
$\mathcal L_v$ as in \eqref{eq:symbol-local-vertex} and put
$J_v=\Tr\mathcal L_v$. We also allow multiplication by monomials
in the output variables $\theta_i$. Some of the inputs may be
background fields. All background inputs are external, and only
ordinary primary inputs are contracted. As before, the external
fields are smooth and compactly supported.

We begin the construction of the local operation by considering
the Feynman graph integral. For later use, we carry out the
construction at the level of Lagrangian densities. To this end,
choose a vertex $v_0\in V(H)$ and leave its position $x=z_{v_0}$
unintegrated. The vertex $v_0$ need not carry an external leg. For $0<t_e\leq L$, put
\begin{equation}\label{eq:equivariant-graphform}
\begin{aligned}
 \omega_{H,v_0}^C((\mathcal L_v)_v)(x)
  &=\int_{X^{V(H)\setminus\{v_0\}}}\!
    \Cont_{H,v_0}\!\left(\bigotimes_{v\in V(H)}\mathcal L_v,\,
                       \bigotimes_{e=0}^{m-1}\mathcal P_{t_e}^C\right),\\
 \omega_H^C((J_v)_v)
  &=\Tr\!\left(\omega_{H,v_0}^C((\mathcal L_v)_v)\right).
\end{aligned}
\end{equation}
The contractions are those of \eqref{eq:graphform}, except that
at $v_0$ we replace the trace by the projection
$\alpha\mapsto\Theta[\Theta]\alpha$ to the top polyvector component, retaining all Dolbeault
components. Taking the trace in $x$ restores the integral over all
vertex positions, independently of $v_0$. The background arity
counts the inputs at the vertices and in the propagators.

\begin{proposition}\label{prop:equivariant-extension}
For $0<L<\infty$, each Taylor coefficient in $C\in\mathcal B_c$ of the two
graph forms in \eqref{eq:equivariant-graphform} extends smoothly
to $\overline{\mathscr S}_H(L)$. For $\omega_{H,v_0}^C$ the
extension is smooth in $x$ and rapidly decreasing in $x$ with
all derivatives, uniformly up to the boundary.
\end{proposition}

The proof is given in Section~\ref{app:flat-parameters}.
Let $\iota_H$ denote the inclusion of the total-collapse face
$\Delta_H^{\res}$, oriented as in \eqref{eq:UVop}.

\begin{definition}\label{def:equivariant-operation}
The boundary densities and the \emph{local operations in the
background $C\in\mathcal B_c$} on Lagrangian densities and local functionals,
respectively, are
\begin{equation}\label{eq:equivariant-UVop}
\begin{aligned}
 \mathcal U_{H,v_0}^C&=-\iota_H^*[\omega_{H,v_0}^C]_{m-1},
 &\mathcal O_{H,v_0}^C&=\int_{\Delta_H^{\res}}\mathcal U_{H,v_0}^C,\\
 \mathcal U_H^C&=-\iota_H^*[\omega_H^C]_{m-1},
 &\mathcal O_H^C&=\int_{\Delta_H^{\res}}\mathcal U_H^C.
\end{aligned}
\end{equation}
\end{definition}

By Proposition~\ref{prop:equivariant-extension}, the trace
commutes with restriction to the face and integration over it.
Thus
\[
 \mathcal O_H^C((J_v)_v)
   =\Tr\!\left(\mathcal O_{H,v_0}^C((\mathcal L_v)_v)\right).
\]
Replacing $\mathcal P_{t_e}^C$ by $\mathcal P_{t_e}$ in
\eqref{eq:equivariant-graphform} and keeping the vertex
densities unchanged, we obtain the flat local operations
$\mathcal O_{H,v_0}$ and $\mathcal O_H$ by the same construction.
The latter is precisely the operation defined in \eqref{eq:UVop}.

We now show that the local operations in the background $C\in\mathcal B_c$
can be expressed as finite sums of flat local operations on
subdivisions of $H$.

To interpret the factors $M_C$ in
\eqref{eq:Schwinger-subdivision} as vertices, consider the
local functional
\begin{equation}\label{eq:quadratic-background}
  K_C^{(2)}(\mu)=\frac12\Tr(C\mu_0^2).
\end{equation}
Its polarization in the two ordinary inputs is
\[
  (\alpha,\beta)\longmapsto
  \Tr(C\alpha\beta)=\Tr\bigl((M_C\alpha)\beta\bigr).
\]
Thus each factor $M_C$ inserts a vertex with two ordinary primary
inputs and one external background leg.

For $\mathbf r=(r_e)_{e\in E(H)}$, let $H_{\mathbf r}$ be
obtained from $H$ by inserting $r_e$ such vertices along each
edge $e$. We call the vertices of $H$ the \emph{original vertices}
of $H_{\mathbf r}$. They retain their densities $\mathcal L_v$.
Each inserted vertex carries the density $\tfrac12 C\mu_0^2$.
A self-loop of $H$ may become a chain returning to the same
original vertex. We discard a term by
Remark~\ref{rmk:hol-graphs} only if a self-loop remains in
$H_{\mathbf r}$.

\begin{proposition}\label{prop:analytic-background-collapse}
At each fixed background arity,
$\mathcal O_{H,v_0}^C((\mathcal L_v)_v)(x)$ is a Lagrangian
density involving only holomorphic derivatives of the external
fields at $x$. With the vertex decorations understood, we have
\begin{equation}\label{eq:analytic-background-collapse}
 \mathcal O_{H,v_0}^C
  =\sum_{\substack{r_e\geq0\\m+\sum_e r_e=Nb_1(H)+1}}
       \mathcal O_{H_{\mathbf r},v_0},
 \qquad
 \mathcal O_H^C
  =\sum_{\substack{r_e\geq0\\m+\sum_e r_e=Nb_1(H)+1}}
       \mathcal O_{H_{\mathbf r}} .
\end{equation}
\end{proposition}

\begin{proof}
Fix $x=z_{v_0}$ and $t_e>0$ for all edges of $H$.
By Lemma~\ref{lem:background-subdivision}, the term of
$\omega_{H,v_0}^C$ with $r_e$ insertions on each edge $e$
is the fiber integral of $\omega_{H_{\mathbf r},v_0}$ over
$\sum_{j=0}^{r_e}s_{e,j}=t_e$, with the convention of
\eqref{eq:Schwinger-subdivision}.

Indeed, first integrate the positions of the inserted vertices
along each chain. At least one segment has time
$s_{e,j}\geq t_e/(r_e+1)$. Starting from its smooth kernel, we
compose in both directions with the remaining heat operators,
derivatives and multiplications by $C$. The heat operators act
smoothly on rapidly decreasing functions down to time zero.
Thus the resulting kernel and its endpoint derivatives decrease
rapidly in the difference of the endpoints, uniformly over the
simplex. Applying these bounds along a spanning tree rooted at
$v_0$ gives an integrable bound in the remaining positions.
Fubini's theorem now allows us to interchange the remaining
spatial integrations with the simplex integrations.

Since $t_e=\sum_{j=0}^{r_e}s_{e,j}$, integration over the slice
$\sum_e t_e=\rho$, with $0<\rho<L$, gives
\[
 \int_{\sum_e t_e=\rho}\omega_{H,v_0}^C
 =
 \sum_{\mathbf r}
 \int_{\sum_{e,j}s_{e,j}=\rho}\omega_{H_{\mathbf r},v_0}
\]
at each fixed background arity. To check the orientations, it
suffices to subdivide one edge at a time. As in the proof of
Proposition~\ref{prop:defectflat}, we may order this edge first.
Subdividing it into $r+1$ segments gives the slice orientation
\[
 \dd s_{0,1}\wedge\cdots\wedge\dd s_{0,r}
 \wedge\dd t_1\wedge\cdots\wedge\dd t_{m-1},
\]
in agreement with \eqref{eq:Schwinger-subdivision}.
By Proposition~\ref{prop:equivariant-extension}, taking the
negative of the limit as $\rho\downarrow0$ gives the corresponding
identity for the local operations.

It remains to identify the flat terms on the right. Write
$G=H_{\mathbf r}$ and $\ell=|E(G)|$. In the relative coordinates
$z_v-x$, the component of ratio degree $\ell-1$ has degree
$N\ell-(\ell-1)$ in the relative antiholomorphic differentials.
By Step~1 of the proof of Proposition~\ref{thm:heatsymbol},
it contributes at the face only if
\[
 N\ell-(\ell-1)=N(|V(G)|-1),
 \qquad\text{equivalently}\qquad \ell=Nb_1(G)+1 .
\]
Indeed, the Gaussian calculation \eqref{eq:moment} takes place
entirely in the relative positions. In this degree the kernels
supply all relative antiholomorphic differentials, so the
external Dolbeault factors wedge at $x$, and \eqref{eq:moment}
involves only finitely many holomorphic derivatives of their
coefficients there. Since $b_1(G)=b_1(H)$, this proves the first
identity in \eqref{eq:analytic-background-collapse}. Taking the
trace gives the second.
\end{proof}

A tree thus contributes only for a single edge without insertions.

\begin{lemma}\label{lem:background-bridge}
If a connected graph $G$ has positive loop number and contains
a bridge, then
\[
 \mathcal O_{G,v_0}=0
\]
for every $v_0\in V(G)$. In particular, $\mathcal O_G=0$.
\end{lemma}

\begin{proof}
By Proposition~\ref{prop:analytic-background-collapse},
we may assume that $|E(G)|=Nb_1(G)+1$.
Deleting the bridge leaves $Nb_1(G)$ edges in two components
whose loop numbers sum to $b_1(G)$. Hence at least one
component with edges violates the Laman inequality.
By \cite[Proposition~5]{Wang}, the integrand itself vanishes.
\end{proof}
For the remainder of this subsection, we work with local
operations on local functionals.

Let $J$ be an even local interaction, possibly depending on $C$.
We assume that its classical part starts at ordinary arity three.
As in \eqref{eq:UVtotal}, put
\begin{equation}\label{eq:background-local-sum}
 (\cA_C(J))_n
   =\sum_{[H]}\frac{\hbar^{b_1(H)}}{|\Aut H|}
                 \mathcal O_H^C((J_v)_v).
\end{equation}
Here $H$ runs over connected graphs of positive loop number with
$n$ labeled ordinary external legs and at least one $J$-vertex.
At $v$ we take the polarization of $J$ in its ordinary inputs.
We write $\cA_0$ for the flat graph sum with all background slots
kept external. The sums are finite at fixed genus and arities. The same definition of $\cA_0$ applies to
$J+K_C^{(2)}$ and $K_C^{(2)}$, since each additional
bivalent vertex carries one background input.

\begin{proposition}\label{prop:background-comparison}
The positive-loop local operation in the background $C$ satisfies
\begin{equation}\label{eq:background-comparison}
\displaystyle
   \cA_C(J)=\cA_0(J+K_C^{(2)})-\cA_0(K_C^{(2)}).
\end{equation}
\end{proposition}
\begin{proof}
In the expansion of $\cA_0(J+K_C^{(2)})$, the second term in
\eqref{eq:background-comparison} removes all graphs without a
$J$-vertex. In each remaining graph a $K_C^{(2)}$-vertex has at
least one internal half-edge. If it has only one, the edge is a
bridge and the graph vanishes by Lemma~\ref{lem:background-bridge}.

Suppressing the bivalent $K_C^{(2)}$-vertices leaves a graph $H$
with $J$-vertices. Conversely, the subdivisions of $H$ give exactly
the terms in \eqref{eq:analytic-background-collapse}. Polarization
in the two ordinary slots cancels the factor $1/2$ in
\eqref{eq:quadratic-background}. For labeled background inputs,
$\Aut H$ acts on the labels at the vertices and the ordered lists
along the edges, reversing a list whenever it reverses the edge.
The stabilizer is the automorphism group of the decorated
subdivision. Summing the weight $1/|\Aut H|$ over the orbit gives
the reciprocal of the order of this stabilizer.
\end{proof}
We now compute the term $\cA_0(K_C^{(2)})$ subtracted in
\eqref{eq:background-comparison}.

\begin{proposition}\label{prop:pure-background}
Let $C\in\mathcal B_c$ and put $n=N+1$. Then
\[
 \cA_0(K_C^{(2)})=\frac{\hbar}{n!}\mathcal W_n(C,\ldots,C),
\]
where $\mathcal W_n$ is a graded symmetric $n$-linear local
functional with reduced symbol
\begin{equation}\label{eq:pure-background-symbol}
 \sigma_{\rd}(\mathcal W_n)(P,\eta)
 =\frac{1}{24}\det(\pp_1,\ldots,\pp_N)^2
    \sum_{i=1}^{n}\pp_i\cdot\eta_i .
\end{equation}
In particular, $\cA_0(K_C^{(2)})=0$ whenever $\Div C=0$.
\end{proposition}

\begin{proof}
We apply Proposition~\ref{thm:heatsymbol} to prove this. Each vertex has only two ordinary inputs. Thus a connected
graph of positive loop number must be a cycle, with one
background leg at each vertex and no ordinary external legs.
By \eqref{eq:flat-critical-edges} the cycle has $n=N+1$ edges.

Polarize in the $n$ background inputs. At each vertex the
two ordinary half-edges and the background leg give the cubic
primary vertex $\Tr(C_i\alpha\beta)$. Thus all vertex factors
in \eqref{eq:integratedsymbol} are one. Orient the cycle and
number the vertices in cyclic order, with vertex $i$ between
edges $i-1$ and $i$ modulo $n$. Put
\[
 q_0=0,\qquad q_a=\sum_{i=1}^a\pp_i\quad(1\leq a\leq N),
 \qquad \bar q=\sum_{a=0}^N\lambda_a q_a .
\]
In this case, the Kirchhoff equations \eqref{eq:currentcrit}
are easily solved, and we simply write down the solution:
\[
  \jj_a^0=q_a-\bar q.
\]
It follows that
\[
  \dd_\lambda f_a=-\jj_a^0\cdot\dd_\lambda\bar q.
\]

We now compute $\Phi_H$ explicitly. Write
\[
 D=\det(\pp_1,\ldots,\pp_N)=\det(q_1,\ldots,q_N),
 \qquad
 \dd\lambda=\dd\lambda_1\wedge\cdots\wedge\dd\lambda_N.
\]
Since $q_0=0$, we have
\[
 \dd_\lambda\bar q=\sum_{i=1}^N q_i\,\dd\lambda_i.
\]
By \eqref{eq:flat-odd-flux},
\[
\begin{aligned}
 \Phi_H
 &=\sum_{a=0}^N(-1)^{N-a}
   \bigl(\dd_\lambda f_0\wedge\cdots\wedge
   \widehat{\dd_\lambda f_a}\wedge\cdots\wedge
   \dd_\lambda f_N\bigr)\,\Deta f_a\\
 &=\sum_{a=0}^N(-1)^a
   \left(\bigwedge_{b\ne a}
   (\jj_b^0\cdot\dd_\lambda\bar q)\right)\Deta f_a\\
 &=\sum_{a=0}^N(-1)^a
   \det\bigl(\jj_b^0\cdot q_i\bigr)_{
      \substack{0\leq b\leq N,\ b\ne a\\1\leq i\leq N}}
   \dd\lambda\,\Deta f_a,
\end{aligned}
\]
where the wedge product is taken in increasing order of $b$.

The determinant in the last line factors as
\[
\begin{aligned}
\det(\jj_0^0,\ldots,\widehat{\jj_a^0},\ldots,\jj_N^0)
   \det(q_1,\ldots,q_N)=
 \det(q_0-\bar q,\ldots,\widehat{q_a-\bar q}, \ldots,q_N-\bar q)\,D=(-1)^a\lambda_a D^2,
\end{aligned}
\]
where the last equality follows by multilinearity of the
determinant and $\sum_a\lambda_a=1$. Thus
\[
\begin{aligned}
 \Phi_H
 &=D^2\,\dd\lambda\sum_{a=0}^N\lambda_a\Deta f_a\\
 &=D^2\,\dd\lambda\sum_{a=0}^N\lambda_a
       (q_a-\bar q)\cdot\Deta(q_a-\bar q)\\
 &=D^2\,\dd\lambda\left(
       \sum_{a=0}^N\lambda_a q_a\cdot\Deta q_a
       -\bar q\cdot\Deta\bar q\right)\\
 &=D^2\,\dd\lambda\sum_{a<b}\lambda_a\lambda_b
       (q_b-q_a)\cdot\Deta(q_b-q_a).
\end{aligned}
\]
Here the last equality follows by symmetrizing in $a$ and $b$.

It remains to sum over the labelings. Since $\sum_i\pp_i=0$,
the square $D^2$ is invariant under all permutations of the
$n$ inputs. For $k=b-a$, we have
\[
 (q_b-q_a)\cdot\Deta(q_b-q_a)
 =\sum_{i,j=a+1}^b\pp_i\cdot\eta_j.
\]
Averaging over all permutations of the $n$ inputs amounts
to averaging over all $k$-element subsets of
$\{1,\ldots,n\}$. Each fixed index belongs to
$\binom{n-1}{k-1}$ such subsets, while each pair of
distinct indices belongs to $\binom{n-2}{k-2}$ such
subsets. Hence
\[
\begin{aligned}
 &\operatorname{Av}\bigl(
   (q_b-q_a)\cdot\Deta(q_b-q_a)\bigr)\\
 &\quad=\frac{1}{\binom nk}
   \sum_{\substack{S\subseteq\{1,\ldots,n\}\\ |S|=k}}
   \sum_{i,j\in S}\pp_i\cdot\eta_j\\
 &\quad=\frac{k}{n}\sum_i\pp_i\cdot\eta_i
   +\frac{k(k-1)}{n(n-1)}
       \sum_{i\ne j}\pp_i\cdot\eta_j\\
 &\quad=\frac{k(n-k)}{n(n-1)}
       \sum_i\pp_i\cdot\eta_i,
\end{aligned}
\]
where the last equality follows from $\sum_i\pp_i=0$.
There are $n-k$ pairs $(a,b)$ with $b-a=k$. The total weight
of the labeled cycles is $n!/(2n)$, including the weight
$1/2$ for the two parallel edges when $n=2$. Thus the coefficient
of $D^2\sum_i\pp_i\cdot\eta_i$ in the polarized symbol is
\[
 \frac{n!}{2n(n+1)!}
 \sum_{k=1}^{n-1}(n-k)\frac{k(n-k)}{n(n-1)}
 =\frac1{24}.
\]
This proves \eqref{eq:pure-background-symbol}. The last assertion
follows since $\pp_i\cdot\eta_i$ is the symbol of $\Div$
acting on the $i$th input.
\end{proof}

\subsection{Equivariant quantization on flat space}\label{sec:Cartan}

We now turn to the equivariant quantization of BCOV theory
with respect to the Lie algebra of formal holomorphic
volume-preserving vector fields. In
Section~\ref{sec:background-operations} we allowed the background
field to be an arbitrary smooth compactly supported polyvector
field. Here we evaluate the resulting local operations on formal
jets to formulate and prove the equivariant local quantum master
equation. We call $\mu$ the \emph{ordinary BCOV field} and $B$
the \emph{background field}.

Throughout this subsection we write
\[
 I=I^{\C^N}=I_0+I_+,\qquad I_+=\sum_{g\geq1}\hbar^g I_g.
\]

\subsubsection{Volume-preserving vector fields and the universal background}

Write $\partial_i=\partial/\partial z^i$. A formal holomorphic vector
field $v=\sum_i v^i\partial_i$ satisfies
$\mathcal L_v\Omega=(\sum_i\partial_i v^i)\Omega$. Put
\begin{equation}\label{eq:lie}
 \mathfrak s_N
 =\left\{\sum_i v^i\partial_i\,\middle|\,
  v^i\in\C[[z^1,\ldots,z^N]],\ \sum_i\partial_i v^i=0\right\},
 \qquad \mathfrak a_N=\C^N\rtimes\mathfrak{sl}_N .
\end{equation}
Thus $\mathfrak a_N\subset\mathfrak s_N$ consists of the affine
volume-preserving vector fields. We equip the spaces of formal jets
with the jet topology and use continuous Chevalley--Eilenberg
cochains \cite[Chapter~1, \S3]{Fuks}.

Let $M$ be the space of Taylor jets at the origin of Dolbeault forms
with values in holomorphic polyvectors. In the coordinates of
Section~\ref{sec:flat-setup},
\[
 M=\C[[z^1,\ldots,z^N,\bar z^1,\ldots,\bar z^N]]
       \otimes\bigwedge(\theta_1,\ldots,\theta_N,
                              \dd\bar z^1,\ldots,\dd\bar z^N),
 \qquad E=M[[\zeta]][2].
\]
The action of $\mathfrak s_N$ on $M$ is the Lie derivative
\[
 \rho(v)\alpha=\sum_i v^i\partial_i\alpha
       -\sum_{i,j}(\partial_i v^j)\theta_j\partial_{\theta_i}\alpha .
\]
It extends to $E$ with $\zeta$ fixed. Since $v$ is holomorphic,
$\rho(v)$ commutes with $\dbar$. Contraction with $\Omega$ identifies
$\Div$ with the holomorphic differential on forms and intertwines
the Lie derivatives, since $\mathcal L_v\Omega=0$. Thus $\rho(v)$
also commutes with $\Div$ and hence with $Q$.

For an $\mathfrak s_N$-module $W$, write
$C^p_{\CE}(\mathfrak s_N;W)=\operatorname{Alt}^p_{\rm cont}
(\mathfrak s_N,W)$. Our convention for the differential is
\[
\begin{aligned}
 (d_{\CE}^W c)(v_0,\ldots,v_p)
 &=\sum_{i=0}^p(-1)^i v_i\cdot
     c(v_0,\ldots,\widehat v_i,\ldots,v_p)\\
 &\quad+\sum_{0\le i<j\le p}(-1)^{i+j}
     c([v_i,v_j],v_0,\ldots,\widehat v_i,\ldots,\widehat v_j,\ldots,v_p).
\end{aligned}
\]
We write $d_{\CE}$ for the differential with trivial scalar
coefficients. If $W$ has a differential $Q$ commuting with the
$\mathfrak s_N$-action, we extend $Q$ to cochains by the Koszul
sign rule. For $c\in C^p_{\CE}(\mathfrak s_N;W)$ we write
\[
 (Q\circ c)(v_1,\ldots,v_p)=Q\bigl(c(v_1,\ldots,v_p)\bigr),
 \qquad Qc=(-1)^p Q\circ c .
\]
Equivalently, $Q(\omega w)=(-1)^p\omega Qw$ for a scalar
$p$-cochain $\omega$ and $w\in W$. Since
$d_{\CE}^W(Q\circ c)=Q\circ d_{\CE}^W c$, we have
$d_{\CE}^W Q+Qd_{\CE}^W=0$. The total differential is therefore
$Q+d_{\CE}^W$. On $E$ we take $Q=\dbar-\zeta\Div$.

\begin{definition}
The \emph{universal background field} is the one-cochain
$B\in C^1_{\CE}(\mathfrak s_N;E)$ given by
\[
 B(v)=\sum_i v^i(z)\theta_i .
\]
Write $B=\sum_i b^i(z)\theta_i$ and $b=\sum_i b^i(z)\partial_i$.
For every multi-index $I$, $[z^I]b^i$ is the scalar one-cochain
$v\mapsto[z^I]v^i$. In particular,
\[
  \sum_i\partial_i b^i=0,\qquad \Div B=0,\qquad \dbar B=0 .
\]
The cochain degree and the polyvector degree of $B$ are both one.
With the shift in \eqref{eq:fields}, its total degree is zero.
\end{definition}

\begin{definition}\label{def:relative-CE}
A cochain $c\in C^p_{\CE}(\mathfrak s_N;W)$ is \emph{relative to
$\mathfrak a_N$} if it vanishes whenever one argument belongs to
$\mathfrak a_N$ and is $\mathfrak a_N$-equivariant. Thus
\[
  a\cdot c(v_1,\ldots,v_p)
    =\sum_{j=1}^p c(v_1,\ldots,[a,v_j],\ldots,v_p)
       \qquad(a\in\mathfrak a_N).
\]
These cochains form the relative complex
$C^\bullet_{\CE}(\mathfrak s_N,\mathfrak a_N;W)$.
\end{definition}

The equivariant local quantum master equation is an equality of
local functionals. For descent we also need to specify their
density representatives. We adapt the definitions of
Section~\ref{sec:flat-setup} to formal jets.

\begin{definition}\label{def:equivariant-lagrangian-density}
Put
\[
 W_n=\operatorname{Hom}_{\rm cont}(\Sym^n E,M),
 \qquad W_0=M,
\]
with the action induced by the Lie derivatives on $E$ and $M$.
An \emph{equivariant Lagrangian density} of genus $g$, ordinary
arity $n$ and background arity $m$ is a cochain
$\mathcal L\in C^m_{\CE}(\mathfrak s_N;W_n)$ of the form
\[
\begin{aligned}
 &\mathcal L(v_1,\ldots,v_m)
 \bigl(\zeta^{k_1}\mu^{(1)}_{k_1},\ldots,
       \zeta^{k_n}\mu^{(n)}_{k_n}\bigr)\\
 &\quad=
 \left.
 D^{(m)}_{g;\mathbf k}
 \left(
   \prod_{a=1}^m v_a(w_a,\vartheta_a)
   \prod_{i=1}^n \mu^{(i)}_{k_i}(z_i,\theta_i)
 \right)
 \right|_{\mathrm{diag}} .
\end{aligned}
\]
For each $\mathbf k=(k_1,\ldots,k_n)$, the operator
$D^{(m)}_{g;\mathbf k}$ is a polynomial in
$\partial_z,\partial_\theta,\partial_w,\partial_\vartheta$
with constant coefficients, as in \eqref{eq:symbol-local-vertex}.
We also allow finite sums of such expressions multiplied by
monomials in the output variables $\theta_1,\ldots,\theta_N$.

We call $\mathcal L$ a \emph{relative equivariant Lagrangian
density} if and only if
\[
 \mathcal L\in C^m_{\CE}(\mathfrak s_N,\mathfrak a_N;W_n).
\]
We denote the spaces of equivariant and relative equivariant
Lagrangian densities by $\mathrm{Dens}^{\mathrm{eq}}$ and
$\mathrm{Dens}^{\mathrm{rel}}$, respectively. In both cases we take the
product over $g,n,m\geq0$, with genus $g$ weighted by $\hbar^g$.
\end{definition}

For compactly supported fields, Stokes' theorem implies
that adding a total holomorphic divergence or a total
Dolbeault derivative to a Lagrangian density leaves the
associated local functional unchanged. We impose the
same relations in the formal setting.

\begin{definition}
\label{def:equivariant-local-functional}
Let
\[
 M^{N,\bullet}
 =\C[[z,\bar z]]\,\Theta\otimes
   \bigwedge(\dd\bar z^1,\ldots,\dd\bar z^N)
 \subset M.
\]
At fixed genus and arities, the top polyvector component
of an equivariant Lagrangian density $\mathcal L$ is
\[
 \mathcal L_{\rm top}:=\Theta[\Theta]\mathcal L
 \in C^m_{\CE}\!\left(\mathfrak s_N;
   \operatorname{Hom}_{\rm cont}(\Sym^n E,M^{N,\bullet})
 \right).
\]
For $\star\in\{\mathrm{eq},\mathrm{rel}\}$, put
\[
 \mathrm{Dens}_{\rm top}^{\star}
 :=\{\mathcal L_{\rm top}\mid
       \mathcal L\in\mathrm{Dens}^{\star}\}.
\]
We define the spaces of \emph{equivariant local functionals}
and \emph{relative equivariant local functionals} by
\[
 \cO_{\loc}^{\star}
 :=
 \frac{
   \mathrm{Dens}_{\rm top}^{\star}
   +\dbar\mathrm{Dens}_{\rm top}^{\star}
 }{
   \left\{
     \Theta\sum_{i=1}^N\partial_i[\theta_i]\mathcal G
     \,\middle|\,
     \mathcal G\in\mathrm{Dens}^{\star}
   \right\}
   +\dbar\mathrm{Dens}_{\rm top}^{\star}
 },
 \qquad
 \star\in\{\mathrm{eq},\mathrm{rel}\}.
\]
Here $\dbar$ and $\partial_i$ act on the output of the
densities, and $[\theta_i]$ extracts the coefficient of
the monomial $\theta_i$, retaining all Dolbeault degrees.
We denote the class of $\mathcal L_{\rm top}$ by
$\Tr\mathcal L$ and $\Tr_{\rm rel}\mathcal L$
in the equivariant and relative equivariant cases,
respectively.
\end{definition}

Forgetting the relative conditions gives a commutative diagram
\[
\begin{array}{ccc}
 \mathrm{Dens}^{\mathrm{rel}}
 &\xrightarrow{\quad\Tr_{\rm rel}\quad}&
 \cO_{\loc}^{\mathrm{rel}}\\
 \big\downarrow && \big\downarrow{\scriptstyle\mathfrak f}\\
 \mathrm{Dens}^{\mathrm{eq}}
 &\xrightarrow{\quad\Tr\quad}&
 \cO_{\loc}^{\mathrm{eq}} .
\end{array}
\]
The left vertical map is the inclusion, and the right vertical
map is given by
\[
 \mathfrak f(\Tr_{\rm rel}\mathcal L)=\Tr\mathcal L.
\]
Thus $F\in\cO_{\loc}^{\mathrm{eq}}$ admits a relative
equivariant Lagrangian density representative if and only if
$F\in\operatorname{Im}\mathfrak f$.

On smooth compactly supported inputs one recovers the trace
\eqref{eq:trace} by taking the top Dolbeault component and
integrating.

\begin{lemma}\label{lem:relative-injectivity}
The forgetful map
\[
 \mathfrak f:\cO_{\loc}^{\mathrm{rel}}
 \longrightarrow\cO_{\loc}^{\mathrm{eq}}
\]
is injective in positive ordinary arity.
\end{lemma}

\begin{proof}
Let $\mathcal L\in\mathrm{Dens}_{\rm top}^{\mathrm{rel}}$
have ordinary arity $n\geq1$ and suppose that
$\Tr\mathcal L=0$. By
Definition~\ref{def:equivariant-local-functional},
$\mathcal L$ is a sum of a total holomorphic divergence and
a total Dolbeault derivative. Setting all jets involving
antiholomorphic derivatives of the ordinary fields to zero
eliminates the latter and leaves the other terms unchanged.

Polarize the ordinary inputs and move all holomorphic
derivatives off the last ordinary input by integration by
parts. Explicitly, for each component $f$ of this input,
we replace
\[
 (\partial^I f)A_I
 \quad\longmapsto\quad
 (-1)^{|I|}f\partial^I A_I.
\]
By the Leibniz rule, this procedure annihilates every total
holomorphic divergence. Hence the resulting density is zero.

On the other hand, each integration by parts changes
$\mathcal L$ by a relative divergence. Indeed, the
coefficients of the divergence are obtained by leaving one
derivative index free and contracting the remaining indices.
This construction is affine equivariant and preserves the
vanishing whenever a background input is affine.
Graded symmetrization restores the symmetry in the ordinary
inputs. Thus $\Tr_{\rm rel}\mathcal L=0$.
\end{proof}

Now we describe the \emph{equivariant differential}. Write $\mathcal L(\mu,B)$ for a density before polarization.
We first work in $\cO_{\loc}^{\mathrm{eq}}$.
As in \eqref{eq:dualdifferential},
the variation of the ordinary field by $Q$ is given by
\[
 (Q\mathcal L)(\mu,B)=[\tau]\mathcal L(\mu+\tau Q\mu,B),
 \qquad Q\mu=\dbar\mu-\zeta\Div\mu .
\]
Here $\tau$ is moved to the left of all cochain coefficients.
For $v\in\mathfrak s_N$, let $L_v$ vary the ordinary field by
$L_v\mu=-\rho(v)\mu$ and fix $B$. Write $L_B$ for the one-cochain
$v\mapsto L_v$, with cochain coefficients placed on the left.
Let $\delta=d_{\CE}$ act on the scalar coefficients of $B$ and
fix $\mu$. We set
\begin{equation}\label{eq:CE}
 Q_B=Q+\delta+L_B,\qquad
 \delta b^i=-\sum_j b^j\wedge\partial_j b^i,\qquad
 L_B\mu=-\rho(b)\mu .
\end{equation}
We extend these variations by the graded Leibniz rule and total
differentiation. For instance,
$L_B(\partial_i\mu)=-\partial_i(\rho(b)\mu)$.
These variations commute with total holomorphic derivatives.
Since $\dbar B=0$, the $\dbar$-terms from the ordinary inputs
sum to the total Dolbeault derivative of the output. Hence by
Definition~\ref{def:equivariant-local-functional},
\[
 (QF)(\mu,B)=[\tau]F(\mu-\tau\zeta\Div\mu,B),
 \qquad F\in\cO_{\loc}^{\mathrm{eq}}.
\]
The same formula holds for relative local functionals.

To compare $\delta+L_B$ with $d_{\CE}^{W_n}$, recall that the
action on $W_n$ also differentiates the output. For
$v\in\mathfrak s_N$ and $\alpha\in M$ we have
\[
 [\Theta]\rho(v)\alpha
    =\sum_{i=1}^N\partial_i\bigl(v^i[\Theta]\alpha\bigr),
\]
since $\sum_i\partial_i v^i=0$. Here $v$ is an additional
background input. Hence $\delta+L_B$ and $d_{\CE}^{W_n}$ give
the same result after applying $\Tr$. The expression
$\sum_i\theta_i v^i[\Theta]\alpha$ need not be relative.

On $\cO_{\loc}^{\mathrm{rel}}$ we retain the full
Chevalley--Eilenberg differential $d_{\CE}^{W_n}$ on representatives,
including the action on the output. It preserves the relative equivalence relation since each
$\rho(v)$ preserves polyvector degree and commutes with
both $\Div$ and $\dbar$.

On the ordinary field we have
\[
 [L_v,L_w]\mu
  =\bigl(\rho(w)\rho(v)-\rho(v)\rho(w)\bigr)\mu
  =L_{[v,w]}\mu .
\]
Hence $(\delta+L_B)^2=0$. Since $Q$ commutes with each $L_v$,
the cochain sign convention above gives $Q_B^2=0$.

For a polyvector $\alpha$ with scalar cochain coefficients, write
\[
 [B,\alpha]_{\Div}
  =\Div(B\alpha)-(\Div B)\alpha-B\Div\alpha .
\]
The left derivative gives $\partial_{\theta_i}B=-b^i$. Expanding
the right-hand side gives
\[
 [B,\alpha]_{\Div}
   =-\sum_i b^i\partial_i\alpha
    +\sum_{i,j}(\partial_i b^j)\theta_j\partial_{\theta_i}\alpha
   =-\rho(b)\alpha .
\]
Thus \eqref{eq:CE} acts on the two fields by
\begin{equation}\label{eq:QBonAB}
 Q_B B=\tfrac12[B,B]_{\Div},\qquad
 Q_B\mu=Q\mu+[B,\mu]_{\Div}.
\end{equation}
In the first formula $Q_B$ differentiates the scalar coefficients of
$B$ in the fixed basis $\theta_i$. Indeed,
$(\delta b^i)(v,w)=-[v,w]^i$.

\subsubsection{The equivariant local quantum master equation}
\label{sec:equivariant-local}

Let $H$ be a connected graph with at least one internal edge
and fix a vertex $v_0\in V(H)$. As in
Section~\ref{sec:background-subdivision}, we contract only
ordinary primary inputs. We graded-symmetrize the remaining
ordinary inputs and use the Chevalley--Eilenberg product in
the background inputs.

\begin{lemma}\label{lem:formal-density-operations}
The local operation $\mathcal O_{H,v_0}^C$ of
\eqref{eq:equivariant-UVop} extends canonically to formal jets,
giving
\[
 \mathcal O_{H,v_0}^B:
 \bigotimes_{v\in V(H)}\mathrm{Dens}^{\mathrm{eq}}
 \longrightarrow \mathrm{Dens}_{\rm top}^{\mathrm{eq}} .
\]
The first identity in \eqref{eq:analytic-background-collapse}
holds with $C$ replaced by the universal background field $B$.
\end{lemma}

\begin{proof}
By Borel's lemma on the realization of formal Taylor series
by smooth functions, we may realize the ordinary and background
inputs as Taylor series at the origin of smooth compactly
supported fields. The smooth background fields need not be holomorphic
or divergence-free. We apply $\mathcal O_{H,v_0}^C$ to these
fields and take the Taylor series of the output at the origin.

By Proposition~\ref{prop:analytic-background-collapse}, at each
coefficient the operation involves only finitely many holomorphic
derivatives of the external fields at the same point. Thus the
output series depends only on the prescribed jets. Since all
background inputs are external, identities among their formal
jets are preserved. Taking Taylor series in the first identity
of \eqref{eq:analytic-background-collapse} proves the last
assertion.
\end{proof}

We now show this operation preserves relative densities
and descends to local functionals.

\begin{proposition}\label{prop:relative-UV}
If all $\mathcal L_v$ are relative equivariant Lagrangian
densities, then
\[
 \mathcal O_{H,v_0}^B((\mathcal L_v)_v)
   \in\mathrm{Dens}_{\rm top}^{\mathrm{rel}} .
\]
The formulas
\[
\begin{aligned}
 \mathcal O_H^B((\Tr\mathcal L_v)_v)
   &=\Tr\!\left(\mathcal O_{H,v_0}^B((\mathcal L_v)_v)\right),\\
 \mathcal O_{H,\rm rel}^B((\Tr_{\rm rel}\mathcal L_v)_v)
   &=\Tr_{\rm rel}\!\left(\mathcal O_{H,v_0}^B((\mathcal L_v)_v)\right)
\end{aligned}
\]
define operations on equivariant and relative equivariant local
functionals, respectively, independent of the representatives
and of $v_0$. In particular, for $F_v\in\cO_{\loc}^{\mathrm{rel}}$,
\[
 \mathfrak f\bigl(\mathcal O_{H,\rm rel}^B((F_v)_v)\bigr)
    =\mathcal O_H^B((\mathfrak f(F_v))_v).
\]
\end{proposition}

\begin{proof}
\emph{Relative densities.}
The flat kernels and the trace are invariant under translations
and $SU(N)$. Since the external Dolbeault factors simply wedge
at the common point, complexification gives $SL(N,\C)$-equivariance
on the holomorphic jets of their coefficients.

Let one background input be $a(z)=b+Az\in\mathfrak a_N$.
If $a$ occurs at an original vertex, the corresponding density
vanishes by assumption.

Suppose that $a$ occurs in a propagator. In
\eqref{eq:Schwinger-subdivision}, first insert the trivalent
vertices carrying the other background inputs on the edges.
This gives a subdivision $H_{\mathbf r}$ of $H$. Keep all its
vertex decorations fixed. By \eqref{eq:analytic-background-collapse},
only $\ell=|E(H_{\mathbf r})|=Nb_1(H_{\mathbf r})$ can contribute,
since inserting $a$ adds one edge.

By Lemma~\ref{lem:formal-density-operations}, we may use the
affine polynomial $a$ itself in the Gaussian moments
\eqref{eq:moment}. To sum over its possible positions, use
$\mathcal P_t^{\epsilon B(a)}$ on each edge of $H_{\mathbf r}$,
where $\epsilon$ has degree one. By \eqref{eq:Schwinger-subdivision},
the coefficient of $\epsilon$ accounts for exactly one insertion
of $a$. It therefore suffices to show 
\[
 \left[\prod_{e\in E(H_{\mathbf r})}
       \mathcal P_{t_e}^{\epsilon B(a)}\right]_{\ell-1}=0,
\]
where the subscript denotes the degree in the time differentials.

For the flat propagators, this follows by counting degrees.
By \eqref{eq:superSchwinger}, the component of time degree
$\ell-1$ has relative Dolbeault degree
\[
 N\ell-(\ell-1)=N(|V(H_{\mathbf r})|-1)+1,
\]
which exceeds the number of independent relative
antiholomorphic differentials by one.

For the affine input, \eqref{eq:perturbed-heat} gives
\[
 V_{\epsilon B(a)}
   =-\epsilon\sum_{i,j} A^i_j\partial_i\iota_{\partial_{\bar z^j}} .
\]
This operator commutes with $H,\Div,\dbar^*$ and squares to zero.
Hence \eqref{eq:background-Duhamel} gives
$\mathcal P_t^{\epsilon B(a)}=(1-tV_{\epsilon B(a)})\mathcal P_t$.
Since $t\partial_i h_t(z)=-\bar z^i h_t(z)$, the product of these
propagators is obtained from the flat product by the simultaneous
substitution
\[
 \dd\bar z_v^j\longmapsto
 \dd\bar z_v^j-\epsilon\sum_i A^i_j\bar z_v^i
 \qquad(v\in V(H_{\mathbf r})).
\]
This substitution preserves the time degree and commutes with
the holomorphic and odd derivatives at the vertices. Thus the
component of time degree $\ell-1$ still vanishes, as claimed.

\smallskip
\noindent\emph{Independence of the vertex.}
Write $D_v=\mathcal O_{H,v}^B((\mathcal L_w)_w)$.
Choose another original vertex $v_1$ and put
$\xi_v=z_v-x$, where $x=z_{v_0}$.
For $1\leq i_1,\ldots,i_k\leq N$, define
\[
 D_{v_0}^{i_1\cdots i_k}(x)
 :=
 \mathcal O_{H,v_0}^B
 \left(
   \ldots,
   \underset{v_1}{
     \xi_{v_1}^{i_1}\cdots\xi_{v_1}^{i_k}
     \mathcal L_{v_1}},
   \ldots
 \right)(x).
\]
Here the additional scalar factor at $v_1$ is treated
as an external input, with $x$ held fixed.

Keep the same relative coordinates. For $z_{v_0}=x$ the
external fields are evaluated at $x+\xi_v$, whereas for
$z_{v_1}=x$ they are evaluated at $x+\xi_v-\xi_{v_1}$. By \eqref{eq:analytic-background-collapse}, we may work
on each subdivided graph, where the flat kernels depend
only on differences and all background fields are
external inputs. Taylor expansion in
this common translation therefore gives
\[
 D_{v_1}-D_{v_0}
  =\sum_{k\geq1}\frac{(-1)^k}{k!}
    \sum_{i_1,\ldots,i_k}
     \partial_{i_1}\cdots\partial_{i_k}
       D_{v_0}^{i_1\cdots i_k}.
\]
Indeed, by \eqref{eq:moment} the collapse uses only finitely
many holomorphic derivatives at $\xi=0$. Thus terms containing
$\bar\xi_{v_1}$ drop out and the sum is finite.

The inserted factors depend only on the two original vertices.
They are unchanged when the position of an affine insertion
varies. Hence for relative inputs the same vanishing argument
applies to these tensors. Contracting all but one of their
indices with the displayed derivatives gives a relative vector
field after extracting the coefficient of $\Theta$. Thus the
difference is a relative divergence. Without the relative
conditions the same formula gives an ordinary divergence.

\smallskip
\noindent\emph{Independence of representatives.}
Only the top polyvector components contribute. As in
Lemma~\ref{lem:relative-injectivity}, setting the antiholomorphic
derivatives of the ordinary inputs to zero reduces the comparison
to a holomorphic divergence at a vertex $v$. We may now choose
$v$ as the fixed vertex. Differentiating in $z_v$ gives
\[
 \mathcal O_{H,v}^B\left(\ldots,\Theta\sum_i\partial_i G^i,\ldots\right)
 =\sum_i\partial_i\mathcal O_{H,v}^B(\ldots,\Theta G^i,\ldots).
\]
The identity for the graph forms at positive times passes to
the face by Proposition~\ref{prop:equivariant-extension} and
then to formal jets by Lemma~\ref{lem:formal-density-operations}.
The first part applies with the vector index free, so the
divergence is relative for relative inputs. Compatibility with
$\mathfrak f$ follows from the definitions.
\end{proof}

Write $\cA_B$ and $\cA_{B,\rm rel}$ for the graph sums
\eqref{eq:background-local-sum} formed with $\mathcal O_H^B$
and $\mathcal O_{H,\rm rel}^B$, respectively. We denote the
corresponding one-edge brackets by $\br{-}{-}_0$ and
$\br{-}{-}_{0,\rm rel}$.

By Lemmas~\ref{lem:background-bridge} and
\ref{lem:formal-density-operations}, the proof of
Proposition~\ref{prop:background-comparison} applies unchanged
to formal jets. Thus \eqref{eq:background-comparison} holds
in $\cO_{\loc}^{\mathrm{eq}}$ with $C$ replaced by $B$.

On relative local functionals
we write $Q_{B,\rm rel}$ for the differential induced in ordinary
arity $n$ by $Q+d_{\CE}^{W_n}$, including the action on the output.

\begin{definition}\label{def:equivariant-QME}
Let $\widetilde J\in\cO_{\loc}^{\mathrm{rel}}$ be an even
interaction whose classical part starts at ordinary arity three.
The \emph{equivariant local quantum master equation} is
\begin{equation}\label{eq:relative-local-defect}
 \mathcal M_{B,\rm rel}(\widetilde J)
 :=Q_{B,\rm rel}\widetilde J
  +\tfrac12\br{\widetilde J}{\widetilde J}_{0,\rm rel}
  +\cA_{B,\rm rel}(\widetilde J)=0
 \quad\text{in }\cO_{\loc}^{\mathrm{rel}}.
\end{equation}
For an even interaction $J\in\cO_{\loc}^{\mathrm{eq}}$ with
the same arity condition, the \emph{weak equivariant local quantum
master equation} is
\begin{equation}\label{eq:equivariant-local-defect}
 \mathcal M_B(J)
 :=Q_BJ+\tfrac12\br{J}{J}_0+\cA_B(J)=0
 \quad\text{in }\cO_{\loc}^{\mathrm{eq}}.
\end{equation}
\end{definition}

By Proposition~\ref{prop:relative-UV} and the compatibility
of the differentials with $\mathfrak f$,
\[
 \mathfrak f\bigl(\mathcal M_{B,\rm rel}(\widetilde J)\bigr)
   =\mathcal M_B\bigl(\mathfrak f(\widetilde J)\bigr).
\]
Thus a solution of the equivariant local quantum master equation
gives a solution of the weak equation. Conversely, if
$\mathfrak f(\widetilde J)$ solves the weak equation, then by
Lemma~\ref{lem:relative-injectivity} only the term of ordinary
arity zero remains to be checked in
\eqref{eq:relative-local-defect}.
\subsubsection{The background insertion operator}
\label{sec:background-insertions}
We introduce the background insertion operator to construct
a solution of the weak equivariant local quantum master equation.
\begin{definition}
Let $B$ be the universal background field and write
$\mu=\sum_{k\geq0}\zeta^k\mu_k$. The
\emph{background insertion operator}
\[
 R_B\colon\mathrm{Dens}^{\mathrm{eq}}
 \longrightarrow\mathrm{Dens}^{\mathrm{eq}}
\]
is defined by
\[
 (R_B\mathcal L)(\mu,B)
 = [t]\,\mathcal L\!\left(
   \mu+t\left(B-B\sum_{k\geq0}\zeta^k\mu_{k+1}\right),B
   \right),
\]
where $t$ is a formal parameter of degree zero and $[t]$
extracts its linear coefficient.
\end{definition}

Thus $R_B$ is a derivation of total degree zero with
\[
 R_B\mu_k=\delta_{k0}B-B\mu_{k+1},
 \qquad R_B B=0.
\]
It commutes with total holomorphic derivatives and with
$\dbar$ since $\dbar B=0$. Hence it induces an operator
\[
 R_B\colon\cO_{\loc}^{\mathrm{eq}}
 \longrightarrow\cO_{\loc}^{\mathrm{eq}},
 \qquad
 R_B\Tr\mathcal L=\Tr(R_B\mathcal L).
\]

\begin{proposition}
For a formal parameter $u$ of degree zero and
$F\in\mathrm{Dens}^{\mathrm{eq}}$ or $F\in\cO_{\loc}^{\mathrm{eq}}$,
we have
\begin{equation}\label{eq:Rshift}
 \mu(u):=e^{uR_B}\mu
   =uB+\big[e^{-uB/\zeta}\mu\big]_{\geq0},
 \qquad (e^{uR_B}F)(\mu,B)=F(\mu(u),B),
\end{equation}
where $[\ ]_{\geq0}$ retains the nonnegative powers of $\zeta$.
The time-one operator $e^{R_B}$ is defined in the completion
by background arity.

Moreover, the flow $e^{uR_B}$ commutes with the flat local
operations. In particular, for
$F,G\in\cO_{\loc}^{\mathrm{eq}}$ and an even local interaction
$J$ as in \eqref{eq:equivariant-local-defect}, we have
\begin{equation}\label{eq:contractionshift}
 \begin{aligned}
 e^{uR_B}\br{F}{G}_0
   &=\br{e^{uR_B}F}{e^{uR_B}G}_0,\\
 e^{uR_B}\cA_0(J)
   &=\cA_0(e^{uR_B}J).
 \end{aligned}
\end{equation}
\end{proposition}

\begin{proof}
The $\zeta^k$ coefficient of the proposed flow is
\[
 \mu_k(u)=u\delta_{k0}B+
   \sum_{r\geq0}\frac{(-u)^r}{r!}B^r\mu_{k+r}.
\]
It satisfies
\[
 \frac{\dd}{\dd u}\mu_k(u)
   =\delta_{k0}B-B\mu_{k+1}(u),
 \qquad \mu_k(0)=\mu_k.
\]
Together with the chain rule, this proves \eqref{eq:Rshift}.
Each application of $R_B$ raises the background arity by one,
so each coefficient involves only finitely many powers of $u$.

Let $\alpha$ be an ordinary primary field. Since $\mu_0$
occurs in $\mu(u)$ only through the term $\mu_0$ itself,
we have
\[
 (e^{uR_B}F)(\mu+t\alpha,B)
   =F(\mu(u)+t\alpha,B).
\]
Taking the coefficient of $t$ shows that primary variations
commute with the flow.

Since the internal edges of every flat local operation
contract only ordinary primary inputs, the substitution
\eqref{eq:Rshift} commutes with all internal contractions.
It therefore acts by the same substitution at each vertex.
This proves \eqref{eq:contractionshift} by taking the
one-edge tree and summing over graphs of positive loop
number, respectively.
\end{proof}

For a functional $F(\mu,B)$ write
$F_{>0}(\mu,B)=F(\mu,B)-F(0,B)$ for its part of positive ordinary
arity.

\begin{proposition}\label{prop:shift}
For $g\geq1$,
\begin{equation}\label{eq:shiftintegral}
 \big(e^{uR_B}I_g\big)_{>0}
 =\sum_{n\geq1,\,m\geq0,\,\boldsymbol\ell}
 \frac{u^m}{n!\,m!}
 \Tr\!\left(
  \left.U^{(m)}_{g;n,\boldsymbol\ell}(\partial_z;\partial_w)
       \prod_{i=1}^n\mu_{\ell_i}(z_i)
       \prod_{a=1}^m B(w_a)\right|_{\mathrm{diag}}
 \right).
\end{equation}
Here $\partial_z$ and $\partial_w$ denote the holomorphic derivatives
in the ordinary and background positions, respectively. The ancestor
polynomial $U^{(m)}_{g;n,\boldsymbol\ell}$ is defined in
\eqref{eq:ancestorintro} using $f_m^*\psi_i$, where $f_m$ forgets
the $m$ background markings and stabilizes the curve. The sum runs
over $\ell_i\geq0$ with $|\boldsymbol\ell|=(3-N)g+n+m-3$.
\end{proposition}

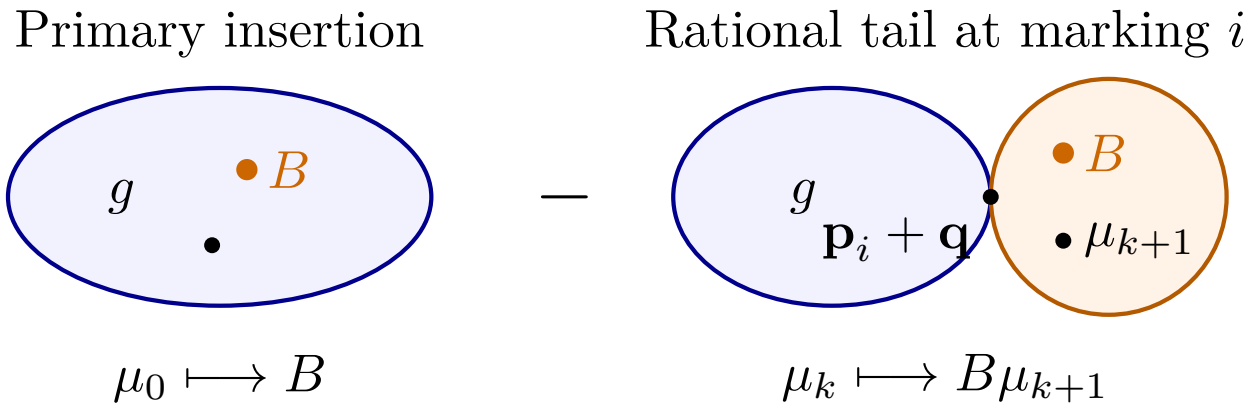
\begin{figure}[H]
\centering
\begin{tikzpicture}[font=\small,
  main/.style={draw=blue!55!black,fill=blue!5,thick},
  tail/.style={draw=orange!70!black,fill=orange!10,thick}]
  \draw[main] (0,0) ellipse (1.4 and .72);
  \node at (-.65,0) {$g$};
  \fill[orange!80!black] (.18,.18) circle (2pt) node[right] {$B$};
  \fill (-.05,-.32) circle (1.5pt);
  \node at (0,1.08) {Primary insertion};
  \node at (0,-1.2) {$\mu_0\longmapsto B$};
  \node at (2.28,0) {\Large $-$};
  \begin{scope}[xshift=4.8cm]
    \draw[main] (-.75,0) ellipse (1.05 and .72);
    \draw[tail] (1.08,0) circle (.78);
    \node at (-.94,0) {$g$};
    \fill (.30,0) circle (1.5pt);
    \node[below left] at (.30,0) {$\pp_i+\qq$};
    \fill[orange!80!black] (.78,.29) circle (2pt) node[right] {$B$};
    \fill (.78,-.29) circle (1.5pt) node[right] {$\mu_{k+1}$};
    \node at (0,1.08) {Rational tail at marking $i$};
    \node at (0,-1.2) {$\mu_k\longmapsto B\mu_{k+1}$};
  \end{scope}
\end{tikzpicture}
\caption{The two terms of the forgetful identity for the distinguished
background marking.}
\label{fig:shift-forgetful}
\end{figure}

\begin{proof}
Denote the right-hand side by $J_g(u)$. Differentiating with respect
to $u$ distinguishes one background marking, of momentum $\qq$. Apply the forgetful identity
\eqref{eq:forgetful} to this marking.

The first term retains the marking as a primary ordinary input.
Inserting $B$ in one of the $n+1$ ordinary slots gives the
substitution $\mu_0\mapsto B$. In the correction at marking $i$, the rational tail contains the
ordinary momentum $\pp_i$ and the background momentum $\qq$.
Contracting the tail replaces $\pp_i$ by $\pp_i+\qq$ and lowers
the index in the ancestor polynomial from $\ell_i$ to $k=\ell_i-1$.
By the Leibniz rule, the merged momentum differentiates
$B\mu_{k+1}$. Thus this correction gives the substitution
$\mu_k\mapsto-B\mu_{k+1}$, as illustrated in
Figure~\ref{fig:shift-forgetful}. Summing over the ordinary slots now gives
\[
 \frac{\dd}{\dd u}J_g(u)=(R_BJ_g(u))_{>0},
 \qquad J_g(0)=(I_g)_{>0}.
\]
The same equation holds for $(e^{uR_B}I_g)_{>0}$. This proves $(e^{uR_B}I_g)_{>0}=J_g(u)$.
\end{proof}

\begin{proposition}\label{prop:twojets}
Fix a coefficient of \eqref{eq:shiftintegral} with $m\geq1$. On the
space of neutral momenta eliminate the last ordinary momentum by
putting $\pp_n=-\sum_{i<n}\pp_i-\sum_b\qq_b$. Denote the resulting
polynomial in $\pp_1,\ldots,\pp_{n-1},\qq_1,\ldots,\qq_m$ by
$\widetilde U$. For every $a$ and every coordinate $\gamma$,
\begin{equation}\label{eq:twojets}
 \left.\widetilde U\right|_{\qq_a=0}=0,\qquad
 \left.\frac{\partial\widetilde U}{\partial q_a^\gamma}
 \right|_{\qq_a=0}=0 .
\end{equation}
The other independent momenta are arbitrary in both identities.
\end{proposition}

\begin{proof}
Let $h_a$ forget the marking $w_a$ alone. At $\qq_a=0$ the Green
differential has no source at $w_a$, so its periods are pulled back
along $h_a$. The ancestor classes are also pulled back, since
$f_m=f_{m-1}\circ h_a$ after relabeling. The integrand of
\eqref{eq:ancestorintro} is then a top-degree form pulled back from
a space of one lower complex dimension. This proves the first
vanishing.

For the derivative, take $\qq_a(t)=t e_\gamma$ and
$\pp_n(t)=\pp_n(0)-t e_\gamma$, with $e_\gamma$ the $\gamma$th
coordinate vector. All other sources are fixed. In a local
symplectic basis the period formula \eqref{eq:periodsintro} gives
\[
 \frac{\Theta(t)^{Ng}}{(Ng)!}
 =\prod_{\beta=1}^N\prod_{\nu=1}^g
   \bigl(\dd x_\nu^\beta(t)\wedge\dd y_\nu^\beta(t)\bigr),
\]
where $\dd$ differentiates on the moduli space at fixed $t$.
Differentiation in $t$ replaces just one period one-form in each
summand. At $t=0$ every other factor is pulled back along $h_a$.
The differentiated top form therefore vanishes on two tangent
vectors to the fiber of $h_a$, whose real dimension is two.
Proposition~\ref{prop:extension} gives smooth extension on the
compact logarithmic resolution, so the derivative may be taken under the integral.
This proves \eqref{eq:twojets} for real momenta and hence, by
polynomiality, for complex momenta.
\end{proof}

\begin{corollary}\label{cor:relative-sn-an-cochain}
For $g\geq1$ we have
\[
 (e^{R_B}I_g)_{>0}\in\Tr(\mathrm{Dens}^{\mathrm{rel}}).
\]
\end{corollary}

\begin{proof}
Eliminating $\pp_n$ amounts to integration by parts in the local
density. By \eqref{eq:twojets}, each monomial in this representative
has degree at least two in every $\qq_a$. It therefore takes at
least two holomorphic derivatives of each background input, and
vanishes if any such input is an affine vector field. This proves
horizontality. For invariance, translations preserve the constant
coefficients. Under a linear change of sources the period product
in the proof transforms by $(\det A)^{2g}$, as in \eqref{eq:SL},
and the ancestor classes are independent of the sources. Hence
$SL(N,\C)$ preserves the symbol as well as the polyvector product
and trace.
\end{proof}

\begin{figure}[H]
\centering
\begin{tikzpicture}[font=\small,line cap=round,
  primary/.style={inner sep=2pt},
  grouped/.style={draw=black!50,fill=black!5,rounded corners=1pt,
                  inner sep=2pt},
  vertex/.style={circle,draw,fill=white,inner sep=0pt,minimum size=4pt}]
  \node[anchor=east] at (-1.36,0)
    {$\displaystyle K_B=\frac12\int_0^1\!\mathrm{d}s$};
  \draw (-1.15,.94) -- (-1.30,.94) -- (-1.30,-.36) -- (-1.15,-.36);

  \foreach \offset/\leftarg/\rightarg/\leftstyle/\rightstyle in
    {0/\mu_0/\mu_0/primary/primary,
     3.65/\mu_0/\nu_s/primary/grouped,
     7.30/\nu_s/\nu_s/grouped/grouped}{
    \begin{scope}[xshift=\offset cm]
      \draw[semithick] (-.55,0) -- (.55,0);
      \node[\leftstyle,anchor=east] at (-.55,0) {$\leftarg$};
      \node[\rightstyle,anchor=west] at (.55,0) {$\rightarg$};
      \draw[densely dashed] (0,0) -- (0,.48) node[above] {$B$};
      \node[vertex] at (0,0) {};
    \end{scope}
  }
  \node at (1.83,0) {$+\;2$};
  \node at (5.48,0) {$+$};
  \draw (8.45,.94) -- (8.60,.94) -- (8.60,-.36) -- (8.45,-.36);

  \node at (0,-.69) {two primary inputs};
  \node at (3.65,-.69) {one primary input};
  \node at (7.30,-.69) {no primary inputs};
\end{tikzpicture}
\caption{The expansion of $B\mu_0(s)^2$ with $\nu_s=\mu_0(s)-\mu_0$. Here $\nu_s=sB+\sum_{r\geq1}(-s)^r B^r\mu_r/r!$ contains only backgrounds
and positive descendants. }
\label{fig:classical-background-insertion}
\end{figure}
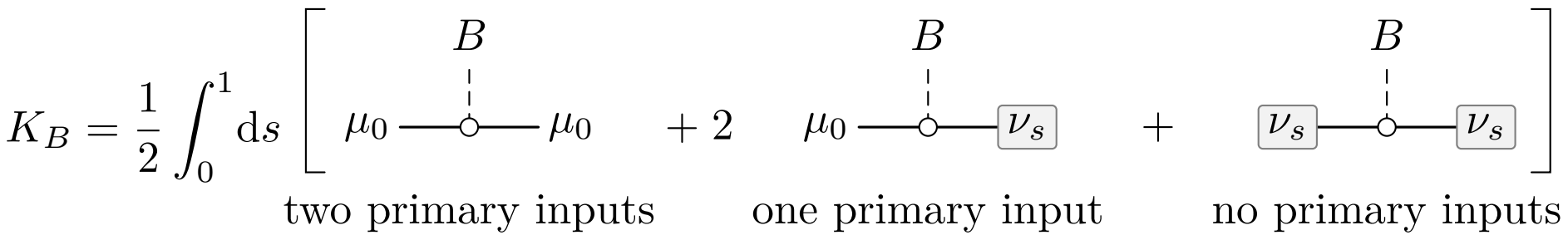

\begin{proposition}\label{prop:flow-I0-KB}
Let $V_0$ be the following Lagrangian density for the
classical BCOV interaction $I_0$ in \eqref{eq:classical},
\[
 V_0(\mu)(z)=\sum_{n\geq3}\frac1{n!}
 \sum_{\substack{k_1,\ldots,k_n\geq0\\\sum_i k_i=n-3}}
 \frac{(n-3)!}{\prod_i k_i!}\prod_{i=1}^n\mu_{k_i}(z),
 \qquad I_0(\mu)=\Tr(V_0(\mu)).
\]
For every formal $u$,
\begin{equation}\label{eq:classshift}
 R_BV_0=\tfrac12 B\mu_0^2,\qquad
 e^{uR_B}I_0-I_0
    =\tfrac12\int_0^u\Tr\!\left(B\mu_0(s)^2\right)\dd s .
\end{equation}
Put $K_B=e^{R_B}I_0-I_0$. Its part with two ordinary primary
inputs is the vertex of \eqref{eq:quadratic-background}, namely
\begin{equation}\label{eq:KB}
 K_B^{(2)}=\tfrac12\Tr(B\mu_0^2).
\end{equation}
Every term of $K_B-K_B^{(2)}$ has at most one ordinary primary input
as illustrated in Figure~\ref{fig:classical-background-insertion}.
\end{proposition}

\begin{proof}
Fix $r\geq3$ labeled ordinary inputs with descendant
indices $k_1,\ldots,k_r$. By the formula for $V_0$,
a contribution to $R_BV_0$ requires $\sum_i k_i=r-2$.

There are two ways to obtain $B\prod_{i=1}^r\mu_{k_i}^{(i)}$.
We either replace $\mu_0$ by $B$ in the $(r+1)$-linear
term of $V_0$, or replace $\mu_{k_i-1}$ by $-B\mu_{k_i}$
in the $r$-linear term for some $k_i>0$.
The resulting coefficient is
\[
 \frac{(r-2)!}{\prod_i k_i!}
 -\sum_{i:k_i>0}
   \frac{(r-3)!}{(k_i-1)!\prod_{j\ne i}k_j!}
 =
 \frac{(r-3)!}{\prod_i k_i!}
 \left(r-2-\sum_i k_i\right)=0.
\]
For $r=2$, only the substitution $\mu_0\mapsto B$
in the cubic term $\mu_0^3/3!$ contributes.
Thus $R_BV_0=\tfrac12 B\mu_0^2$.

Taking the trace and integrating
\[
 \frac{\dd}{\dd s}e^{sR_B}I_0
 =e^{sR_B}R_BI_0
 =\tfrac12\Tr\!\left(B\mu_0(s)^2\right)
\]
gives \eqref{eq:classshift}. Finally, since
$\mu_0(s)-\mu_0$ contains no ordinary primary inputs
by \eqref{eq:Rshift}, the last two assertions follow.
\end{proof}

We next relate $R_B$ to the action of vector fields. For
$v\in\mathfrak s_N$ identify $v$ with the primary polyvector
$B(v)$. Define $R_v$ by
\[
 R_v\mu_k=\delta_{k0}v-v\mu_{k+1},\qquad R_v B=0,
\]
and extend it to derivatives of the fields by total
differentiation. Recall that $L_v\mu_k=-\rho(v)\mu_k$.
The derivations $R_v$ and $L_v$ have degrees $-1$ and $0$,
respectively. Put $d_{\rm BV}=Q+\br{I_0}{-}_0$.

\begin{proposition}[Cartan identities]\label{prop:Cartan}
For $v,w\in\mathfrak s_N$ we have
\begin{equation}\label{eq:Cartan}
 \begin{gathered}
 [R_v,d_{\rm BV}]=L_v,\qquad [R_v,R_w]=0,\qquad
 [L_v,R_w]=R_{[v,w]},\\
 [L_v,L_w]=L_{[v,w]},\qquad [d_{\rm BV},L_v]=0 .
 \end{gathered}
\end{equation}
\end{proposition}
\begin{proof}
Take an odd scalar $\epsilon$ of degree one and put $C=\epsilon v$.
Then $R_C=\epsilon R_v$ is even and $\dbar C=\Div C=0$.
In the convention of \eqref{eq:dualdifferential} the field
differential acts on the coordinates by
$Q\mu_k=\dbar\mu_k-\Div\mu_{k-1}$, with $\mu_{-1}=0$.
Direct substitution gives
\[
 [R_C,Q]\mu_k=
 \begin{cases}
   -C\Div\mu_0, & k=0,\\
   \Div(C\mu_k)-C\Div\mu_k, & k\geq1 .
 \end{cases}
\]
For an even interaction $J$ the derivation inducing $\br{J}{-}_0$
acts on $\mu_0$ by $\Div(\delta J/\delta\mu_0)$ and vanishes on
$\mu_k$ for $k>0$. This follows from the one-edge contraction in
\eqref{eq:UVop}. Since primary variations commute with $R_C$ and
$R_C\mu_k$ is independent of $\mu_0$, we get
\[
 [R_C,\br{I_0}{-}_0]=\br{R_C I_0}{-}_0
   =\br{\tfrac12\Tr(C\mu_0^2)}{-}_0 .
\]
This adds $\Div(C\mu_0)$ at $k=0$. Hence
$[R_C,d_{\rm BV}]\mu_k=[C,\mu_k]_{\Div}$ for all $k$.
Taking the coefficient of $\epsilon$ proves the first identity.

The odd derivations $R_v,R_w$ anticommute by the formula on
$\mu_k$. The product rule for $\rho(v)$ gives
\[
 [L_v,R_w]\mu_k
   =\delta_{k0}\rho(v)w-(\rho(v)w)\mu_{k+1}=R_{[v,w]}\mu_k .
\]
We checked the fourth identity in the proof that $Q_B^2=0$.
The last follows from the first and $d_{\rm BV}^2=0$.
\end{proof}

\begin{proposition}\label{prop:BV-lift}
For $F\in\cO_{\loc}^{\mathrm{eq}}$ independent of $B$,
\begin{equation}\label{eq:BVlift}
 \bigl(Q_B+\br{I_0}{-}_0\bigr)e^{R_B}F
   =e^{R_B}\bigl(Q+\br{I_0}{-}_0\bigr)F .
\end{equation}
\end{proposition}
\begin{proof}
Recall from \eqref{eq:CE} that $Q_B=Q+\delta+L_B$ and
$(\delta B)(v,w)=-B([v,w])$. Placing cochain coefficients on
the left, \eqref{eq:Cartan} gives
\[
 [R_B,d_{\rm BV}]=L_B,\qquad [R_B,\delta]=-R_{\delta B},
 \qquad [R_B,R_{\delta B}]=0 .
\]
Here $R_{\delta B}$ is obtained by applying $v\mapsto R_v$ to
the values of $\delta B$. For the remaining commutator we have
\[
 [R_B,L_B](v,w)=[L_w,R_v]-[L_v,R_w]
                =-2R_{[v,w]}=2R_{\delta B}(v,w).
\]
It follows that
\[
\begin{aligned}
 e^{R_B}(d_{\rm BV}+\delta)e^{-R_B}
   &=d_{\rm BV}+\delta+L_B-R_{\delta B}
                         +\tfrac12(2R_{\delta B})\\
   &=Q_B+\br{I_0}{-}_0 .
\end{aligned}
\]
Apply both sides to $e^{R_B}F$ and use $\delta F=0$.
\end{proof}

\subsubsection{The equivariant quantum BCOV interaction}

We now combine the two ways in which the background enters a graph.
The forgetful maps determine its insertions at the vertices, and
Proposition~\ref{prop:background-comparison} accounts for the
insertions along the edges.

\begin{definition}
For the universal background $B$, define the \emph{equivariant local BCOV interaction}
\begin{equation}\label{eq:JB}
 \begin{aligned}
 J_B(\mu)
   &=I_0(\mu)+(e^{R_B}I_+)(\mu)\\
   &=I_0(\mu)+
     \sum_{g\geq1}\hbar^g
       I_g\!\left(B+\big[e^{-B/\zeta}\mu\big]_{\geq0}\right).
 \end{aligned}
\end{equation}
The second equality is by \eqref{eq:Rshift}.
Background slots are external. Setting $B=0$ recovers $I$.
\end{definition}

\begin{proposition}\label{prop:background-vertices}
There exists a relative equivariant Lagrangian density
$\mathcal L_B\in\mathrm{Dens}^{\mathrm{rel}}$ such that
\[
 \Tr\mathcal L_B=J_B,\qquad
 \mathcal L_B\big|_{\mu=0}=0.
\]
Moreover, $\mathcal L_B$ can be chosen to involve only
products of ordinary and background fields and their
holomorphic derivatives.

Its genus-zero part is $V_0$. In genus $g\geq1$, its
coefficients are given by \eqref{eq:shiftintegral} at $u=1$,
omitting the trace, eliminating the last ordinary
momentum as in Proposition~\ref{prop:twojets}, and
graded-symmetrizing in the ordinary inputs.
\end{proposition}

\begin{proof}
The classical density $V_0$ of
Proposition~\ref{prop:flow-I0-KB} is affine equivariant
and has no background inputs, so
$V_0\in\mathrm{Dens}^{\mathrm{rel}}$.
In positive genus and positive ordinary arity, the
assertions follow from Proposition~\ref{prop:shift}
and Corollary~\ref{cor:relative-sn-an-cochain}.

It remains to consider the vacuum term.
At $\mu=0$, the flow gives
$(e^{R_B}I_g)(0)=I_g(B)$.
Each primary input $B$ has polyvector degree one, so
the trace can contribute only with exactly $N$ inputs.
Their momenta sum to zero and span a space of dimension
at most $N-1$. By \eqref{eq:rankvanish}, the reduced
symbol therefore vanishes. Thus $J_B|_{\mu=0}=0$,
and we take the corresponding density to be zero.
\end{proof}

\begin{proposition}\label{prop:backgroundMI}
The interaction $J_B$ satisfies the weak equivariant local quantum
master equation \eqref{eq:equivariant-local-defect}
\begin{equation}\label{eq:backgroundMI}
 \mathcal M_B(J_B)
 =Q_BJ_B+\tfrac12\br{J_B}{J_B}_0+\cA_B(J_B)=0
 \quad\text{in }\cO_{\loc}^{\mathrm{eq}}.
\end{equation}
\end{proposition}

\begin{proof}
Since $I_0$ is independent of $B$, we have $\delta I_0=0$.
For $v\in\mathfrak s_N$ the product rule gives
\[
 (L_B I_0)(v)(\mu)=-\Tr\!\left(\rho(v)V_0(\mu)\right)=0,
\]
since the top polyvector coefficient is a total divergence. Thus $Q_BI_0+\tfrac12\br{I_0}{I_0}_0=0$.

Put $F=e^{R_B}I_+$. The proof of Proposition~\ref{prop:cancellation}
gives cancellation of the reduced symbols in positive arity
and vanishing of the flat vacuum graphs. Total holomorphic
derivatives vanish in $\cO_{\loc}^{\mathrm{eq}}$ by
Definition~\ref{def:equivariant-local-functional}, and
$[\Theta]$ annihilates total $\theta$-derivatives. Thus the flat
equation holds in $\cO_{\loc}^{\mathrm{eq}}$ at background
arity zero. Applying $e^{R_B}$ to its positive-genus part
and using \eqref{eq:BVlift} and \eqref{eq:contractionshift}, we get
\[
 (Q_B+\br{I_0}{-}_0)F+\tfrac12\br{F}{F}_0+e^{R_B}\cA_0(I)=0 .
\]

Since the substitution commutes with primary variations and
total derivatives, it replaces each vertex $I$ by
$e^{R_B}I=J_B+K_B$. By Proposition~\ref{prop:flow-I0-KB},
each vertex from $K_B-K_B^{(2)}$ has at most one ordinary
primary input. In a connected graph of positive loop number
its only incident internal edge would be a bridge. Thus
Lemma~\ref{lem:background-bridge} and the formal version of
\eqref{eq:background-comparison} give
\begin{equation}\label{eq:shifted-flat-master}
\begin{aligned}
 e^{R_B}\cA_0(I)
    &=\cA_0(J_B+K_B)\\
    &=\cA_0(J_B+K_B^{(2)})\\
    &=\cA_B(J_B)+\cA_0(K_B^{(2)}).
\end{aligned}
\end{equation}
In \eqref{eq:pure-background-symbol}, each summand contains
the symbol of $\Div$ on one background input. Since $\Div B=0$,
we obtain
\begin{equation}\label{eq:A0(KB)}
  \cA_0(K_B^{(2)})=0 .
\end{equation}
Thus $e^{R_B}\cA_0(I)=\cA_B(J_B)$. Adding the classical
equation proves \eqref{eq:backgroundMI}.
\end{proof}

\subsubsection{Proof of the equivariant local quantum master equation}
\label{sec:vacuum}

In this subsection we complete the proof of the equivariant
local quantum master equation by lifting the weak solution
$J_B$ of Proposition~\ref{prop:backgroundMI} to a relative
equivariant local functional.

The key ingredient is the injectivity of the forgetful map
$\mathfrak f$. In positive ordinary arity this was established
in Lemma~\ref{lem:relative-injectivity}. We first prove its
analogue in ordinary arity zero when the number of background
inputs exceeds the complex dimension.

\begin{lemma}\label{lem:vacuum-injectivity}
The forgetful map
\[
 \mathfrak f:\cO_{\loc}^{\mathrm{rel}}
 \longrightarrow\cO_{\loc}^{\mathrm{eq}}
\]
is injective in ordinary arity zero and background
arity $m>N$.
\end{lemma}

\begin{proof}
Let $\Theta F\in\mathrm{Dens}_{\rm top}^{\mathrm{rel}}$
have ordinary arity zero and background arity $m>N$.
Suppose that $\Tr(\Theta F)=0$.
Since all inputs are holomorphic, $F$ is a total
holomorphic divergence.
We may assume $N\geq2$ since $\mathfrak s_1=\mathfrak a_1$.

For a background input $v=\sum_i v^i\partial_i$,
take symbols by $\partial^I v^i\mapsto q^I e_i$,
where $e_1,\ldots,e_N$ are the standard basis vectors.
Put
\[
 R=\C[q^1,\ldots,q^N],\qquad
 L=\frac{\bigoplus_i Re_i}{Rq},\qquad
 q=\sum_i q^i e_i,\qquad J=L_{\geq2}.
\]
The relation $q=0$ in $L$ expresses the divergence-free
condition, and $J$ consists of the symbols vanishing
on affine inputs.

Write $p=\sum_{a=1}^m q_a$ for the symbol of the total
derivative. Since $F$ is relative and is a divergence,
\[
 \sigma(F)\in J^{\otimes m}\cap(p)L^{\otimes m}.
\]
All tensor products are over $\C$.
We embed $L$ into the free $R$-module
$P=\bigwedge_R^2 R^N$ by $[u]\mapsto q\wedge u$.
This map is injective since the components of $q$
are relatively prime.

Put $S=\C[p^1,\ldots,p^N]$. We claim that the inclusion
\[
 J^{\otimes m}\subset P^{\otimes m}
\]
admits an $S$-linear splitting.

Indeed, taking the $m$th tensor power over $\C$ of
the two-term complex $P\to P/J$, the K\"unneth formula
gives an exact sequence
\[
 0\longrightarrow J^{\otimes m}
 \longrightarrow P^{\otimes m}
 \longrightarrow C^1\longrightarrow\cdots
 \longrightarrow C^m\longrightarrow0,
\]
where $C^k$ is the direct sum of tensor products with
$k$ factors $P/J$ and $m-k$ factors $P$.
For $k<m$, each summand contains a free factor $P$,
say in position $a$. The change of variables
\[
 q_a=p-\sum_{b\ne a}q_b
\]
shows that this summand is free over $S$.

Thus $D=P^{\otimes m}/J^{\otimes m}$ fits into
an exact sequence
\[
 0\longrightarrow D
 \longrightarrow C^1\longrightarrow\cdots
 \longrightarrow C^{m-1}\longrightarrow C^m
 \longrightarrow0
\]
with $m-1\geq N$ free $S$-modules between $D$ and $C^m$.
By Hilbert's syzygy theorem
\cite[Lemma~4.1.6 and Corollary~4.3.8]{Weibel},
$D$ is projective. This proves the claim.

Let $\pi:P^{\otimes m}\to J^{\otimes m}$ be an
$S$-linear projection. Writing
$\sigma(F)=\sum_i p^i h^i$ with $h^i\in L^{\otimes m}$,
we obtain
\[
 \sigma(F)=\pi(\sigma(F))
 =\sum_i p^i\pi(h^i),
 \qquad \pi(h^i)\in J^{\otimes m}.
\]
Antisymmetrizing in the background inputs and averaging
the corresponding vector field over $SU(N)$ preserve
its divergence $F$. Complexification gives
$SL(N,\C)$-equivariance, and constant coefficients give
translation equivariance. Thus
$\Tr_{\rm rel}(\Theta F)=0$.
\end{proof}

\begin{theorem}\label{thm:equivariant-local-QME}
The solution $J_B$ of the weak equivariant local quantum
master equation \eqref{eq:backgroundMI} admits a unique
lift $\widetilde J_B\in\cO_{\loc}^{\mathrm{rel}}$ with
zero vacuum term, that is,
\[
 \mathfrak f(\widetilde J_B)=J_B,\qquad
 \widetilde J_B\big|_{\mu=0}=0.
\]
Moreover, $\widetilde J_B$ satisfies the equivariant local
quantum master equation
\[
 Q_{B,\rm rel}\widetilde J_B
 +\tfrac12\br{\widetilde J_B}{\widetilde J_B}_{0,\rm rel}
 +\cA_{B,\rm rel}(\widetilde J_B)=0
 \quad\text{in }\cO_{\loc}^{\mathrm{rel}}.
\]
\end{theorem}

\begin{proof}
By Proposition~\ref{prop:background-vertices}, we may choose
a relative equivariant Lagrangian density
$\mathcal L_B\in\mathrm{Dens}^{\mathrm{rel}}$ such that
\[
 \Tr\mathcal L_B=J_B,\qquad
 \mathcal L_B\big|_{\mu=0}=0.
\]
Then $\widetilde J_B=\Tr_{\rm rel}\mathcal L_B$ gives the
desired lift. Its uniqueness follows from
Lemma~\ref{lem:relative-injectivity}.

By Proposition~\ref{prop:relative-UV} and
\eqref{eq:backgroundMI},
\[
 \mathfrak f\bigl(\mathcal M_{B,\rm rel}(\widetilde J_B)\bigr)
   =\mathcal M_B(J_B)=0.
\]
Applying Lemma~\ref{lem:relative-injectivity} once more,
we are left with the vacuum term of
$\mathcal M_{B,\rm rel}(\widetilde J_B)$.
By Lemma~\ref{lem:vacuum-injectivity}, it suffices to show
that every nonzero vacuum contribution has background arity
$m>N$. In fact, we will show that $m=N+1$.

Since $Q_{B,\rm rel}$ preserves ordinary arity, only the
bracket and $\cA_{B,\rm rel}$ contribute at $\mu=0$.
For each graph $H$, choose an original vertex $v_0$.
By Proposition~\ref{prop:relative-UV}, we may use the
relative Lagrangian density
\[
 \left.
 \mathcal O_{H,v_0}^B
   ((\mathcal L_B)_{v\in V(H)})
 \right|_{\mu=0}.
\]

Apply \eqref{eq:analytic-background-collapse} to count
the background inputs, including the one-edge tree for
the bracket. Let a subdivided graph have $E$ edges,
$V$ vertices, first Betti number $h$, and $m$ background
inputs. Each edge supplies $N-1$ polyvector generators
and each background input supplies one. The vertex
densities chosen in Proposition~\ref{prop:background-vertices}
involve no odd derivatives, and both the vertex traces
and the projection at $v_0$ select polyvector degree $N$.
Hence
\[
 m+(N-1)E=NV.
\]
On the other hand, by \eqref{eq:flat-critical-edges},
\[
 E=Nh+1,\qquad V=E-h+1.
\]
It follows that $m=N+1$, completing the proof.
\end{proof}

\subsubsection{Smooth extension of graph integrals in a background field}
\label{app:flat-parameters}

We prove Proposition~\ref{prop:equivariant-extension} in this section. We keep
$x=z_{v_0}$ unintegrated and show that the extension of
$\omega_{H,v_0}^C$ is rapidly decreasing in $x$ with all
derivatives. The assertion for $\omega_H^C$ then follows by
taking the trace.

\begin{proof}
By the positive-time calculation in the proof of
Proposition~\ref{prop:analytic-background-collapse}, each
coefficient is a finite sum of fiber integrals of flat graph
forms. Fix a subdivision $G=H_{\mathbf r}$. We may assume
that $G$ has no self-loops. Write
\[
 s_{e,j}=t_e u_{e,j},\qquad
 u_e\in\Delta_{r_e}
 =\Bigl\{u_{e,j}\geq0:\sum_{j=0}^{r_e}u_{e,j}=1\Bigr\}.
\]
Since the simplices are fixed and compact, it suffices to prove
the asserted extension and bounds for $\omega_{G,v_0}$ on
\begin{equation}\label{eq:segment-product}
 \overline{\mathscr S}_H(L)\times\prod_e\Delta_{r_e}.
\end{equation}

We first show that the Kirchhoff current $\jj^0_G(s;w)$
extends smoothly to \eqref{eq:segment-product} for any fixed
vertex sources $w$ of sum zero. Orient each chain along its
original edge and denote the segment currents by $\jj_{e,j}$.
Put
\[
 \overline{\jj}_e=\sum_j u_{e,j}\jj_{e,j},\qquad
 \jj_{e,j}-\overline{\jj}_e
   =\sum_k u_{e,k}(\jj_{e,j}-\jj_{e,k}).
\]
Conservation at the inserted vertices determines the differences
$\jj_{e,j}-\jj_{e,k}$ from the sources alone. Thus replacing
the endpoint currents by $\overline{\jj}_e$ changes the sources
at the original vertices by polynomials in $u$. Moreover, every
cycle $c$ of $H$ lifts to a cycle of $G$, so
\[
 \sum_e c_e t_e\overline{\jj}_e
   =\sum_{e,j}c_e s_{e,j}\jj_{e,j}=0.
\]
By \eqref{eq:currentcrit}, $\overline{\jj}$ is the Kirchhoff
current of $H$ for the modified sources and the times $t_e$.
It is linear in the sources and smooth in the Schwinger
coordinates by Lemma~\ref{lem:Kirchhoff-smooth}. Indeed, on
the sector $t_0\leq\cdots\leq t_{m-1}$ the successive ratios
of the inverse lengths in \eqref{eq:sector} are $t_e/t_{e+1}$.
Hence each $\jj_{e,j}$ extends smoothly as claimed.

Let $B$ be the incidence matrix of $G$ with the row of $v_0$
deleted and put $M=B\operatorname{diag}(s_a^{-1})B^t$.
By \eqref{eq:ycurrent}, in reduced coordinates
\[
 B^tM^{-1}w=\operatorname{diag}(s_a)\jj_G^0(s;w).
\]
Each component of $M^{-1}w$ is a signed sum of $s_a\jj_a^0$
along a path from $v_0$. Thus $M^{-1}$ also extends smoothly
to \eqref{eq:segment-product}.

As in the proof of Proposition~\ref{prop:heatinput}, collect the
external coefficients and their derivatives at each vertex $v$
into a factor $f_v(z_v)$. Let $S$ be the set of vertices with
external inputs, including the inserted vertices. For $v\in S$
the factor $f_v$ is smooth and compactly supported. Elsewhere
$f_v=1$. If $S$ is empty, each coefficient of the integrand in
the relative positions is a Gaussian times a polynomial in the
conjugate relative positions with zero constant term. Indeed,
each edge in \eqref{eq:superSchwinger} contributes a factor of
$y_e$, and holomorphic derivatives only add such factors.
Under the simultaneous rotation
$z_v-x\mapsto e^{\mathrm i\alpha}(z_v-x)$, the Gaussian and
the integration measure are invariant, while each homogeneous
term of degree $k>0$ in the polynomial acquires a factor
$e^{-\mathrm ik\alpha}$. Since $\alpha$ is arbitrary, the
integral of each such term vanishes. Hence $\omega_{G,v_0}=0$.

Suppose $S\ne\varnothing$. Fourier-expand each $f_v$ with $v\in S$
and write $z_v=x+\xi_v$, with $\xi_{v_0}=0$. After integration over
the relative positions each coefficient is a sum of terms of the form
\[
 \int e^{\mathrm i\langle x,\sum_{v\in S} k_v\rangle}
      A(t,u;k)\prod_{v\in S}\bigl(\widehat f_v(k_v)\,\dd k_v\bigr),
\]
where the $k_v$ are real Fourier variables. By the calculation
in \cite[(3.1)--(3.2) and the proof of Lemma~5]{Wang}, $A$
is a polynomial in the momenta times a Gaussian with
nonnegative quadratic form. Its dependence on the parameters
is through $M^{-1}$, the matrix of the Kirchhoff current and
their differentials. All mixed derivatives of $A$ in the
momenta and the coordinates of \eqref{eq:segment-product}
therefore have uniform polynomial bounds in the momenta.

The factors $\widehat f_v$ are rapidly decreasing with all
derivatives, so we may differentiate under the integral in
$x$ and in the parameters. For any $v\in S$, multiplication
by a coordinate of $x$ amounts to integration by parts in the
corresponding component of $k_v$. This gives uniform rapid
decay in $x$ to every order, even when $v_0\notin S$.
Integrating over the simplices proves the proposition.
\end{proof}

\bigskip

{\small
\noindent
\textsc{S. Li}: Yau Mathematical Sciences Center, Tsinghua University, Beijing, China\\
\textit{Email address:}
\href{mailto:your-email}{\texttt{sili@mail.tsinghua.edu.cn}}

\medskip

\noindent
\textsc{M. Wang}: Department of Mathematics, East China Normal University,  Shanghai, China.\\
    \hspace*{1.8em}Institute of Mathematical Sciences, the Chinese University of Hong Kong, Hong Kong, China.\\
\textit{Email address:}
\href{mailto:your-email}{\texttt{wmh18@tsinghua.org.cn}}
}

\end{document}